\documentclass[12pt]{article}
\pdfoutput=1
\usepackage[T1]{fontenc}
\usepackage{pdfsync}
\usepackage[utf8]{inputenc}
\usepackage[english]{babel}
\usepackage{nomencl}
\usepackage{eqnarray}
\usepackage{glossaries}
\usepackage{tocloft}
\usepackage{stmaryrd}
\usepackage{color}  
\usepackage{pgfplots}
\pgfplotsset{compat=newest}
\usepackage{cite}
\usepackage{slashed}
\usepackage{amssymb}
\usepackage{xcolor}
\definecolor{Green}{RGB}{0,100,0}
\usepackage{graphicx}
\usepackage{subcaption}

\usepackage{lmodern}
\usepackage{tikz}
\usetikzlibrary{arrows.meta,positioning,calc}

\definecolor{ink}{HTML}{25344A}
\definecolor{muted}{HTML}{627187}
\definecolor{lblue}{HTML}{EAF2FB}
\definecolor{green}{HTML}{EAF6F1}
\definecolor{amber}{HTML}{FFF5E5}
\definecolor{purple}{HTML}{F2EDFA}
\definecolor{rose}{HTML}{FBECEF}
\tikzset{
  section/.style={draw=ink!35, rounded corners=3pt, line width=.5pt,
    minimum width=43mm, minimum height=17mm, align=center,
    text width=39mm, inner sep=4pt, font=\sffamily\small, text=ink},
  common/.style={section, fill=lblue},
   path0/.style={section, fill=purple},
  patha/.style={section, fill=green},
  pathb/.style={section, fill=amber},
  pathc/.style={section, fill=rose},
  required/.style={-{Stealth[length=2.4mm]}, draw=ink!75, line width=.8pt},
  helpful/.style={-{Stealth[length=2.4mm]}, draw=ink!65, line width=.7pt, dashed},
  caption/.style={font=\sffamily\footnotesize, text=muted, align=center}
}

\usepackage{mathabx, eufrak}

\usepackage{amscd,amsmath}
\usepackage{mathrsfs}
\usepackage{geometry}
\usepackage{lipsum}
\usepackage{imakeidx}
\usepackage{physics}

\usepackage{tikz-feynman}
\usepackage[pre-1.03]{feynmp}
\tikzfeynmanset{compat=1.1.0}

\usepackage{bbold}
\usepackage{bm}

\usepackage{cancel}

\usepackage{amsthm}

\usepackage{authblk}

\usepackage{hyperref}
\hypersetup{
    colorlinks=true,
    citecolor=blue,    
    linkcolor=red,     
    urlcolor=magenta   
}

\usepackage{titlesec}

\titleformat{\paragraph}
{\normalfont\normalsize\bfseries}{\theparagraph}{1em}{}
\titlespacing*{\paragraph}
{0pt}{3.25ex plus 1ex minus .2ex}{1.5ex plus .2ex}

\theoremstyle{definition}

\theoremstyle{remark}

\theoremstyle{plain}
\newcommand{\QL}{Q^{\Lambda}_{-2}}

\newcommand{\db}{\bar\partial}

\newcommand{\Z}{\mathbb{Z}}
\newcommand{\C}{\mathbb{C}}

\def\tf{\text{\tiny{TF}}}

\newcommand{\p}{\partial}

\newcommand{\g}{\mathfrak{g}}

\newcommand{\scri}{{\mathscr I}}

\def\d{\delta}

\def\bz{\bar{z} }

\newcommand{\cO}{\mathcal{O}}
\newcommand{\cL}{\mathcal{L}}

\newcommand{\cE}{\mathcal{E}}
\newcommand{\cD}{\mathcal{D}}

\newcommand{\cQ}{\mathcal{Q}}

\newcommand{\eps}{{\bold{\epsilon}}}

\def\heq{\,\hat{=}\,}

\newcommand{\f}{\frac}

\newcommand{\lbr}{\llbracket}
\newcommand{\rbr}{\rrbracket}

\def\bea#1\eea{\begin{align}#1\end{align}}
\def\be#1\ee{\begin{align}#1\end{align}}
\newcommand{\beq}{\begin{equation}}
\newcommand{\eeq}{\end{equation}}

\newcommand{\la}{\label}

\def\a{\alpha}
\def\b{\beta}
\def\g{\gamma}
\def\d{\delta}
\def\eps{\epsilon}

\def\et{\eta}
\def\th{\theta}

\def\l{\lambda}
\def\m{\mu}
\def\n{\nu}

\def\r{\rho}

\def\s{\sigma}
\def\t{\tau}

\def\om{\omega}

\def\D{\Delta}

\def\L{\Lambda}

\def\bz{\bar{z} }

\newcommand{\im}{\mathrm{Im}}

\def\eb{\bar{\eth}}
\def\eu{\eth_u}

\newcommand{\pa}{\mathop{}\!\partial}

\makeatletter

\newcommand{\GTZ}[2]{G_{#1}^{#2,{\rm TZ}}}
\newcommand{\DCFT}{\Delta_0}

\newcommand{\OCFT}[1]{O_{#1}}
\newcommand{\OCCFT}[1]{\widehat{O}_{#1}}

\title{\Large\textbf{
A gravitational phase space realization of  $\mathcal{L}_{\Lambda}w_{1 + \infty}$ 
}}

\author[1,2,3]{Lorenzo Di Giacomo
\footnote{\href{mailto:digiacomo.lorenzo@spes.uniud.it}{digiacomo.lorenzo@spes.uniud.it} }
}
\author[4]{Maitá Micol\footnote{\href{mailto:maita.micol@kcl.ac.uk}{maita.micol@kcl.ac.uk} }}
\author[1,2]{Daniele Pranzetti
\footnote{\href{mailto:daniele.pranzetti@uniud.it}{daniele.pranzetti@uniud.it} }
}
\author[4]{Ana-Maria Raclariu\footnote{\href{mailto:ana-maria.raclariu@kcl.ac.uk}{ana-maria.raclariu@kcl.ac.uk} }}
\date{}

\affil[1]{\small\emph{Università degli Studi di Udine, via Palladio 8, I-33100 Udine, Italy}}

\affil[2]{\small\emph{Institute for Fundamental Physics of the Universe (IFPU), Via Beirut 2, 34151 Trieste, Italy}}
\affil[3]{Istituto Nazionale di Fisica Nucleare, sezione di Trieste, Italy}
\affil[4]{\small\emph{Department of Mathematics, King’s College London,
Strand, London, WC2R 2LS, United Kingdom}}

\begin{document}
\newgeometry{right=2.5cm, left=2.5cm, bottom=2.9cm, top=2.9cm}
\maketitle

\vspace{-1cm}
\begin{abstract}
\vspace{5pt}

 We construct an infinite tower of generalized gravitational detector observables, or charges, in four-dimensional (4d) asymptotically (anti-)de Sitter spacetimes which satisfy the $\cL_\Lambda w_{1+\infty}$ algebra on a restricted chiral gravitational phase space parametrized by a boundary fluctuating metric and its canonically conjugate component of the holographic stress tensor. We explain the relation between these classical observables and Weyl tensor components, whose dynamics is governed by a hierarchy of recursive differential equations arising from the Newman-Penrose equations to all orders in an asymptotic expansion and quadratic order in perturbations.  
 The charges arise as solutions to this hierarchy to quadratic order in gravitational perturbations and linear order in $\Lambda$. We show that they transform as primaries of dimension $\Delta=3$ and positive integer spin $s$ with respect to the common $\mathfrak{so}(3,1)$ subalgebra of the 4d (A)dS isometry algebras. We establish a representation theorem for the higher-spin symmetry action on the gravitational phase space which implies that the charges obey the  $\cL_\Lambda w_{1+\infty}$ algebra. 
 Finally, we derive a bulk-boundary dictionary relating the charges to non-local moments of the holographic stress tensor and explain their relation to the cosmological deformation of the 2d (celestial) graviton OPE identified by Taylor and Zhu.

\end{abstract}

\newpage
\tableofcontents

\section{Introduction}

It is widely expected that quantum theories of gravity should admit a background independent formulation in which physical information is encoded by an algebra of diffeomorphism-invariant observables and their correlation functions. Formally, the gravitational path integral with sources for asymptotic observables  realizes this idea as it is defined by integrating over all possible diffeomorphism-inequivalent metric and matter configurations satisfying specified asymptotic boundary conditions. 
The computation of this object in higher-dimensional Lorentzian spacetimes is notoriously difficult and it is already far from obvious that it would be well-defined \cite{GIBBONS1978141,Feldbrugge:2017kzv,Marolf:2022ybi}. Lots of progress has been made in discrete models \cite{DOUGLAS1990635,TuraevViro1992,DittrichSteinhaus2012,Borissova:2023izx,Hartman:2025ula}, low-dimensional Euclidean gravity \cite{Maloney:2007ud,Saad:2019lba,Cotler:2019nbi,CollierEberhardtZhang2023}, and string theory in asymptotically anti-de Sitter (AdS) spacetimes \cite{Bhattacharyya:2012ye,Iliesiu:2022kny,Kurlyand:2026cyz}, where the gravitational path integral is conjecturally equal to the path integral of a lower-dimensional CFT on a fixed background \cite{Aharony:1999ti}.

A stepping stone in computing gravitational path integrals is to identify the algebra of asymptotic observables and establish its completeness \cite{PhysRevD.93.024030,Donnelly:2016auv,Chowdhury:2021nxw,Penington:2023dql}. This work will revisit this problem in the context of higher-dimensional asymptotically anti-de Sitter and de Sitter (A)dS spacetimes. We will focus on pure gravity in $(3+1)$-dimensional spacetimes, but expect our methods to generalize to any spacetime dimension and in the presence of matter. While the anti-de Sitter/conformal field theory (AdS/CFT) correspondence has led to many insights in this direction from the boundary CFT perspective and our work is certainly inspired by these, our analysis is completely independent of the existence of such a correspondence. 

We will study the algebra of observables from a purely bulk perspective, taking as input the gravitational phase space, the associated constraints, and their quantization.
In particular, we will identify a tower of generalized gravitational detector observables, or charges, transforming in representations of dimension $\Delta = 3$ and integer spin $s$ of an $\mathfrak{so}(3,1)$ subalgebra of the asymptotic isometry algebra. We will construct these charges order by order in the gravitational perturbations and the cosmological constant $\Lambda$. For technical and practical reasons, we restrict our analysis to quadratic order in perturbations and linear order in $\Lambda$. We will  show that our construction furnishes a closed algebra and that this algebra coincides with a $\Lambda$-deformation of the $\mathcal{L} w_{1 + \infty}$ algebra, the $\mathcal{L}_{\Lambda}w_{1 + \infty}$ algebra \cite{Kac1968,Xu2000,Taylor:2023ajd,BittlestonEtAl2024}. By construction, our charges reduce to the gravitational charges generating the $\mathcal{L}w_{1 + \infty}$ algebra in asymptotically flat spacetimes \cite{Guevara:2021abz,Strominger:2021mtt,Adamo:2021lrv} in the $\Lambda \rightarrow 0$ limit. Furthermore, we will show that the $\mathcal{L}_{\Lambda}w_{1 + \infty}$ charge algebra contains the chiral half of the $\Lambda$-BMS algebra identified in \cite{Compere:2019nbc,Compere:2020lrt} as a subalgebra.

A major motivation for this work is the progress in characterizing and quantizing the phase space of theories of gravity in asymptotically flat spacetimes (AFS) \cite{Ashtekar:1978zz,Ashtekar:1981bq,Ashtekar:1981sf,Ashtekar:1990gc,Strominger:2013jfa,Strominger:2014pwa,Freidel:2015gpa,Freidel:2020xyx,Freidel:2020svx, Freidel:2020ayo, Freidel:2021cbc} and identifying its symmetries \cite{Wald:1999wa,LeeWald,Barnich:2001jy, Barnich:2009se, Barnich:2010eb,Kapec:2014opa}. In $(3+1)$-dimensional AFS, the phase space has long been known to be parameterized by the canonically conjugate shear $(C_{zz}, C_{\bz\bz})$ and news $(N_{\bz\bz}, N_{z z})$ variables encoding the two polarizations of gravitational radiation, together with an infinite tower of ``corner'' variables, including the Bondi mass aspect, angular momentum aspect and all higher multipole moments of the gravitational field evaluated at a cut of the conformal boundary. Once the corner variables are specified at one cut, the gravitational constraints (or flux-balance laws) together with appropriate matching conditions across spacelike infinity determine them at any other cut in terms of the radiative data. 

In pure gravity, one typically assumes that all corner data vanish at the future boundary $(\mathscr{I}^+_+)$ of future null infinity $(\mathscr{I}^+)$. In this case, the gravitational constraints imply that the Bondi mass and angular momentum at spatial infinity can be expressed as functionals of the shear and news variables. Quantization then promotes these local charges to operators on the perturbative space of asymptotic scattering states and their conservation turns out to be equivalent to the leading and subleading soft graviton theorems \cite{Strominger:2014pwa,Kapec:2014opa}. Under the same assumptions, it was shown in \cite{Freidel:2021dfs, Freidel:2021ytz} that the whole tower of gravitational multipole moments given by coefficients in a large-$r$ expansion of the Newman--Penrose (NP) scalar $\Psi_0$ can be expressed in terms of a tower of non-linear charges whose conservation truncated to quadratic order in gravitational perturbations is equivalent to the tower of (sub)$^s$-leading ($s \geq 2$) soft graviton theorems identified in \cite{Hamada:2018vrw,Guevara:2019ypd}. 

These facts are compactly encoded in the hierarchy of recursion relations 
\begin{equation}
    \label{eq:flat-rr}
    \eu Q_s = \eth Q_{s - 1} + \frac{s + 1}{2} C Q_{s - 2}, \quad s \in \mathbb{Z}, ~~ s \geq -1,
\end{equation}
and its complex conjugates. Here $Q_{s}$ are functions on the conformal boundary and for $s = 0, 1, 2$ they coincide in Bondi gauge with the leading components in an asymptotic, large-$r$ expansion of the NP scalars $\Psi_2, \Psi_1$ and $\Psi_0$, respectively, and their evolution equations reproduce the corresponding leading-order Bianchi identities \cite{Newman:1961qr} for these scalars. The $s > 2$ equations are related to an all-order large-$r$ expansion of the $\Psi_0$ Bianchi identities, with $Q_{s>2}$ encoding the subleading radial components of $\Psi_0$, as discussed before. The map between the former and the latter has not been explicitly constructed for $s \geq 6$, although its existence is plausible and should amount to a change from the asymptotic null frame to a local bulk Lorentz frame \cite{Geiller:2024bgf}. Alternatively, expressing the asymptotic expansion of the Einstein equations with respect to the asymptotic frame will necessarily induce non-linear corrections to \eqref{eq:flat-rr} for $s > 3$ \cite{Freidel:2021ytz, Geiller:2024bgf} which remain to be better understood. 

One can also uncover \eqref{eq:flat-rr} by recasting the leading components in a large-$r$ expansion of the non-radial Einstein equations in terms of spacetime Lorentz primaries \cite{Freidel:2021qpz, Donnay:2021wrk}. In other words, the simple hierarchy \eqref{eq:flat-rr} emerges by reorganizing the asymptotic data in terms of irreducible representations of an $\mathfrak{so}(3,1)$ subalgebra of the 4d Poincar\'e algebra of dimensions $\Delta = 3$ and spin $s$. In the linearized theory, the Lorentz primaries are directly related to conformal primary gravitons in a 2d ``celestial'' conformal field theory (CFT) \cite{deBoer:2003vf,Pasterski:2016qvg, Pasterski:2017kqt}. In particular, solving the linearized hierarchy implied by \eqref{eq:flat-rr} expresses $Q_s$ in terms of holomorphic primary descendants of negative-helicity Lorentz primaries of dimension $\Delta = 1 - s$ and helicity $-2$ \cite{Freidel:2021ytz}. Using 2d CFT methods, the algebra of modes of the latter was shown to close in \cite{Himwich:2021dau} and the algebra of the former was identified with the $\mathcal{L}w_{1 + \infty}$ in \cite{Strominger:2021mtt}. On the other hand, upon regularization \cite{Freidel:2021ytz,Geiller:2024bgf,Kmec:2024nmu,Cresto:2024mne}, the solutions $q_s(z)$ to \eqref{eq:flat-rr} provide a non-linear, perturbative realization of Lorentz primaries, whose Poisson brackets on the bulk phase space were shown in \cite{Freidel:2021ytz,Freidel:2023gue} to satisfy the $\mathcal{L} w_{1 + \infty}$ algebra
\begin{equation}
\label{eq:w-inf}
    \{q_s(z), q_{s'}(z')\} ~\propto~ (s+1) q_{s + s' - 1}(z) \eth' \delta(z,z') - (s'+1) q_{s + s' - 1}(z') \eth \delta(z,z').
\end{equation}
It is not hard to check that, by definition, $q_s$ are gravitational generalizations of detector operators in  CFT and quantum field theory \cite{Kravchuk:2018htv,Caron-Huot:2022eqs,Cordova:2018ygx,Himwich:2025ekg,Himwich:2026exq}.\footnote{See also \cite{Hu:2023geb,Moult:2025njc,Oertel:2026wsm,Gonzalez:2025ene,Diaz:2026yef,Raclariu:2026mfs} for explicit recent related observations and \cite{Herrmann:2026kue} for computations involving the soft and hard components of $Q_0$.} In addition to transforming covariantly under the Lorentz subalgebra of Poincar\'e, we expect these operators to be invariant under local spacetime diffeomorphisms. As such, we expect that $q_s$ provide a particularly nice set, and potentially complete basis \cite{Freidel:2022skz} of asymptotic observables in 4d AFS. 

It is therefore natural to search for an analogous construction in another commonly studied class of spacetimes, namely asymptotically (A)dS ones \cite{Ashtekar:1984zz,Henneaux:1985tv,Anninos:2010zf,Ashtekar:2014zfa}. Interestingly, the $\mathfrak{so}(3,1)$ algebra is the  maximal Lie subalgebra of the global isometry algebra of all $(3+1)$-dimensional asymptotically constant curvature spacetimes. This suggests that organizing the asymptotic data in terms of primaries with respect to this subalgebra could isolate universal aspects, common to all theories of gravity in these spacetimes, from those specifically tied to the choice of asymptotics. This work carries out the first step in exploring this idea, by constructing the (A)dS$_4$ analogs of the $\Delta = 3$, spin $s$ $\mathfrak{so}(3,1)$ primaries in AFS. In other words, we will construct a closed algebra of classical, generalized gravitational detector observables or charges $q_s^{\Lambda}$ in (A)dS$_4$. In this context, $\Delta = 3$ is special, as it coincides with the dimension of the stress tensor in a 3d CFT. In particular, we will see that the linear (or soft) terms in our charges can be expressed as non-local linear combinations of components of the holographic stress tensor of vacuum (A)dS$_4$. Just as in AFS, quadratic terms in our charges are necessary in order to obtain a non-trivial bulk algebra and, in pure gravity, they can be turned on by allowing for flux through a boundary subregion. Remarkably, our construction naturally yields the known $\Lambda$-deformation of the $\mathcal{L}w_{1+\infty}$ algebra \eqref{eq:w-inf},
\begin{equation}
\label{eq:ldef}
\begin{split}
    \{q^{\Lambda}_s(z), q^{\Lambda}_{s'}(z') \} &~\propto ~(s+1) q^{\Lambda}_{s + s' - 1}(z) \eth' \delta(z,z') - (s'+1) q^{\Lambda}_{s + s' - 1}(z') \eth \delta(z,z')\\
    &+ \Lambda \left[ (s - 1) q^{\Lambda}_{s+s'+1}(z)\bar{\eth}' \delta(z,z') - (s' - 1) q^{\Lambda}_{s+s'+1}(z') \bar{\eth} \delta(z,z')\right].
    \end{split}
\end{equation}

In the following, we outline the construction of the charges $q_s^{\Lambda}$ in (A)dS$_4$ and highlight its novelties with respect to the AFS case.  The starting point is the asymptotic expansion of the Einstein equations in $\Lambda \neq 0$ spacetimes. To make the parallel to AFS most manifest, it will be convenient to work in the Bondi gauge. 
This choice of gauge ensures that the leading coefficients in a large-$r$ expansion of the $\Psi_2, \Psi_1, \Psi_0$ NP scalars transform as $\mathfrak{so}(3,1)$ primaries.  \\

\noindent {\bf Recursion relations from NP equations.}~ The NP formalism allows for the Einstein equations to be reorganized as evolution equations for all spin connection coefficients and the 10 real scalars obtained by projecting the Weyl tensor onto a null frame, see \eqref{eq:metric_tetrad}. These equations can be solved systematically by expanding all data in powers of $r^{-1}$ and first solving the radial equations \cite{Newman:1961qr,Mao:2019ahc}. We review this in Section \ref{sec:NP} and Appendix \ref{app:NP} working to quadratic order in perturbations and extend the results in the literature to \textit{all orders} in $r^{-1}$. As a result, all subleading terms in the expansions are determined in terms of the leading data. One can see from \eqref{eq:rho_r}-\eqref{eq:XA_r} that the free data encoded in the spin coefficients are the boundary metric at a cut, $\alpha_1$ the associated connection coefficient, $\gamma_0$ measuring the change of its conformal scale along ``time'' ($u$), and the shear $\sigma_2$. Similarly, the subleading NP coefficients in a $r^{-1}$ expansion are determined in terms of the leading ones.

The Bianchi identities then determine the $u$-evolution of the Weyl scalars via \eqref{eq:family}. It is the large-$r$ expansion of these equations that yield the (A)dS$_4$ analogue of \eqref{eq:flat-rr}, namely
\begin{equation}
\label{eq:exact-eq}
    \eth_uQ_s=\eth Q_{s-1}+\frac{s+1}{2}\,C\,Q_{s-2}-\Lambda\bar\eth Q_{s+1}
 +\frac{1-s}{2}\,\Lambda^2\,\bar C\,Q_{s+2},\qquad s=-1,0,1.
\end{equation}
These equations are exact, subject to the identifications \eqref{eq:chargedef} (see \cite{Geiller:2024bgf} for the AFS analogues) relating the charges $Q_s$ to the free data in the NP scalars. In Section \ref{sec:NPevolution} and Appendix \ref{app:NP} we also present the evolution equations for all components of $\Psi_0$ in a $r^{-1}$ expansion to quadratic order in perturbations, which we have not encountered in the literature. We show by direct computation up to and including $s = 3$ and linear order in $\Lambda$ that, subject to appropriate $\Lambda$-dependent corrections in the relations \eqref{eq:chargedef},  the Bianchi identities can be put into the form \eqref{eq:exact-eq}. In this work we will \textit{assume}, motivated by the AFS analysis \cite{Freidel:2021ytz}, that these relations admit an extension for all positive integer $s$, namely
\begin{equation}
\label{eq:Lambda-eq}
    \eth_uQ_s=\eth Q_{s-1}+\frac{s+1}{2}\,C\,Q_{s-2}-\Lambda\bar\eth Q_{s+1} + \mathcal{O}(\Lambda^2),\qquad s \in \mathbb{Z}, ~~ s \geq -1.
\end{equation}
It is obvious that \eqref{eq:Lambda-eq} reduces to \eqref{eq:flat-rr} in the $\Lambda  = 0$ limit. \vspace{-5pt}\\

\noindent {\bf Boundary conditions and phase space.}~Following \cite{Freidel:2021ytz}, we expect that solving  \eqref{eq:Lambda-eq} recursively subject to appropriate boundary conditions should yield a tower of (A)dS charges obeying an interesting algebra. Unlike in flat space, the negative helicity sector $\bar{C}$ mixes into the hierarchy already at low spins. Note that setting $\bar{C} = 0$ eliminates the last term in \eqref{eq:exact-eq} at finite $\Lambda$ and it follows from the analysis in Section \ref{sec:NPevolution} that this relation extends up to and including (at least) $s = 3$. Alternatively, this last term automatically drops out when working to linear order in $\Lambda$. We restrict our analysis to the positive helicity $C$ sector and negative helicity charges by setting $\bar{C} = 0$ in which case we expect \eqref{eq:Lambda-eq} to be exact to linear order in $\Lambda$ after appropriate identification of the relation between the NP coefficients and the charges $Q_s$.

It is important to distinguish the restriction \(\bar C=0\) from the self-dual truncation of gravity. Both restrictions can be compared and contrasted within complexified gravity, where \(C\) and \(\bar C\) become independent variables. However,
while the former amounts to setting to zero one of the two helicity components of the asymptotic shear, thereby restricting the radiative boundary data, the latter is a covariant restriction on the bulk geometry requiring the vanishing of the anti-self-dual part of the Weyl tensor. In particular, setting \(\bar C=0\) does not imply the vanishing of the entire tower of anti-self-dual Weyl coefficients, which may contain independent Coulombic and subleading data unrelated to the asymptotic shear. Furthermore, unlike in asymptotically flat spacetimes, even in the absence of such data, one still does not  obtain a self-dual truncation since both the self-dual and anti-self-dual components of the Weyl tensor remain non-vanishing due to $\psi_4^0 ~\propto~ \Lambda^2 \bar{\psi}_0^0$ for $\bar{C} = 0.$ As such, self-duality naively imposes a stronger, non-linear set of constraints on the gravitational phase space.
\footnote{The Schwarzschild solution provides a simple illustration of this distinction: although both components of the asymptotic shear vanish in the standard Bondi frame, $C=\bar C=0$, both the self-dual and anti-self-dual parts of the Weyl tensor are nonvanishing for nonzero mass. In Newman–Penrose language (see the expansion \eqref{eq:Weylexp}), this is reflected in the nonvanishing Coulombic coefficients $\psi_2^{0}=\bar\psi_2^{0}=M$ (up to conventions). Thus, Schwarzschild belongs to the shear-free sector but not to the self-dual sector of gravity.} 

We furthermore assume that the conformal scale of the metric at a boundary cut is time-independent ($\gamma_0 = 0$). As a result, the boundary symplectic form is given by
 \begin{equation}
    \Omega^\Lambda=\delta \Theta^\Lambda = -\frac{4}{\kappa^2} \int_{\scri_{\geq 0}} \delta Q_{-2} \wedge \delta \left(\p_u^{-1} C\right).
    \la{Omega-rest-0}
\end{equation}
In this case, just as in AFS, \eqref{eq:Lambda-eq} can be solved recursively, order by order in a small-$\Lambda$ expansion and in perturbations, in terms of the phase space data $(Q_{-2}, C)$. In this case, the symplectic form \eqref{Omega-rest-0} is essentially the only input in the computation of the bulk charge algebra. We emphasize that it is necessary in our construction to allow for the boundary metric to become dynamical. This is a departure from the usual AdS/CFT correspondence where boundary conditions are usually chosen such that the boundary symplectic form vanishes.\footnote{Note that Dirichlet, Neumann and mixed boundary conditions will all lead to a vanishing boundary symplectic form.} (A)dS boundary subregions that allow for a non-vanishing symplectic form  share similarities with future and past null infinities $(\mathscr{I}^{\pm})$ in asymptotically flat spacetimes, so better understanding if and how our setup could be embedded into the standard AdS/CFT framework should lead to insights into flat space holography. 

In order to use the evolution equations \eqref{eq:Lambda-eq} to express the higher spin charges in terms of the phase space data \eqref{Omega-rest-0}, we will impose the boundary condition $Q_s|_{u=+\infty}=0$.
Although this condition  can be imposed in asymptotically flat and asymptotically (A)dS spacetimes, its geometrical and physical interpretation depend on the sign of the cosmological constant, the global structure of the  conformal boundary and the choice of other boundary conditions. 
We will discuss this point in more detail in Section
\ref{subsec:MCDR}.

We will restrict our construction of the charges to linear order in $\Lambda$. 
The motivation for working perturbatively in $\Lambda$ is two-fold. On the one hand, the solutions to \eqref{eq:Lambda-eq} in this case will, by construction, admit a flat space limit and reduce to those constructed in \cite{Freidel:2021ytz} after an appropriate identification of the phase space variables, see \eqref{eq:redefJC}. We will show this explicitly in Section \ref{sec:hssym}. On the other hand, the $\mathcal{L}_{\Lambda} w_{1 + \infty}$ algebra involves a correction linear in $\Lambda$ with respect to the $\mathcal{L} w_{1 +\infty}$ algebra, hence this algebraic structure should be already visible at linear order in $\Lambda$. It would be interesting to generalize this construction to finite $\Lambda$.\footnote{It was recently suggested in \cite{Goodenbour:2026wkp} from a twistor perspective that solving \eqref{eq:Lambda-eq} by expressing $Q_{s+1}$ in terms of the lower spin data yields the same algebra. Since the bulk charges were not computed in that work, it remains to be understood how these naively different constructions are related. See Section \ref{sec:disc} for a direct comparison. } \vspace{-5pt}\\ 

\noindent {\bf Relation to $\Lambda$-BMS and the holographic stress tensor.}~ The analysis could have been done directly in the metric formalism, which is significantly more cumbersome. We do this explicitly in Section \ref{sec:BC} up to $s = 2$ for the same phase space restrictions discussed before. This generalizes the $\Lambda$-BMS analysis of \cite{Compere:2019bua} to include the $s = 2$ generator. We also extend the analysis of \cite{Compere:2020lrt} by explicitly showing in Appendix \ref{subsec:lambdabmsrepthm} that the $\Lambda$-BMS charges provide a representation of the $\Lambda$-BMS algebra on the gravitational phase space. 
Furthermore, we  show in Appendix \ref{subsection:lambdabmsmastercharge} and \ref{app:chiral} that the $Q_0$ and $Q_1$ form a closed subalgebra which coincides with a chiral half of the $\Lambda$-BMS algebra.  These results are (A)dS$_4$ counterparts of those established in AFS in \cite{Freidel:2021qpz, Freidel:2021ytz, Cresto:2024fhd, Cresto:2024mne}. 

We explain the relation between the NP charges and the Lorentz primaries $M^{\Lambda}$ and $N_A^{\Lambda}$ identified therein in Section \ref{subsec:bondiweyldictionary}. The latter are simply linear combinations of the former and, as such, the different sets of variables are related to each other by a simple change of basis. In particular, while $Q_0$ and $Q_1$ are the leading coefficients in a $r^{-1}$ expansion of the Weyl tensor projected onto a null frame, $M^{\Lambda}$ and $N_A^{\Lambda}$ are instead the leading coefficients in a projection of the Weyl tensor to a boundary-adapted (timelike or spacelike) frame -- see \eqref{eq:Weyl-bdry}. 
The relation between the $s \leq 2$ charges and the Fefferman-Graham stress tensor then follows from \eqref{eq:holo-st} and \eqref{eq:Weyl-bdry}. In particular, $Q_{-2} = \Lambda^2  \bar{Q}_{2}$ (c.f. \eqref{Q-2}) corresponds to the $T_{\bz\bz}$ component of the holographic stress tensor.  We expect the construction of our higher-spin charges to be precisely bulk dual to that generalizing the boundary computation of the $\mathcal{L}w_{1 + \infty}$ generators from modes of the 3d stress tensor \cite{deGioia:2025mwt} to first order in the Carrollian limit. We outline the expected relation to the more recent and naively unrelated construction of the $\mathcal{L}_{\Lambda}w_{1 + \infty}$ algebra in CFT$_3$ \cite{Strominger:2026ota,Goodenbour:2026wkp} in Section \ref{sec:disc}. \vspace{-5pt}\\

\noindent {\bf Master charge and dual recursion relations.} The perturbative solutions to the AFS hierarchy \eqref{eq:flat-rr} yield a tower of non-linear higher spin detector operators which are divergent at late times and need to be regularized \cite{Freidel:2021ytz}. An efficient method of constructing finite solutions to \eqref{eq:flat-rr} was proposed in \cite{Cresto:2024mne} (see also \cite{Kmec:2024nmu} for a twistor space perspective), which we generalize to the $\Lambda \neq 0$ setting in this work.  The starting point is the functional or master charge
\be
 \cQ^{\Lambda}[T](u)\equiv\f{8}{\kappa^2} \sum_{n=-1}^\infty \int_S T_n(u,z,\bz) Q_n(u,z,\bz),
 \la{cQ0-intro}
\ee
where $Q_n(u,z,\bz)$ are solutions to the asymptotic hierarchy, in our case \eqref{eq:Lambda-eq}. Following \cite{Cresto:2024mne, Cresto:2024fhd}, we demand that \eqref{cQ0-intro} is conserved at a cut of the boundary, which yields a tower of dual recursion relations for the parameters $T_n(u,z,\bz)$ given in \eqref{puT}. Conservation together with the boundary condition that \eqref{cQ0-intro} vanishes at $u = \infty$ then implies that the master charge can be expressed entirely in terms of the phase space data, as in \eqref{QL0}, where the parameters are determined by the dual recursion relations in terms of top-spin data for each spin $s$. We describe this procedure in Section \ref{sec:hssym}, one of whose challenges was to properly account for time-dependence of the boundary frame.  This procedure has two main outcomes: \vspace{-5pt}\\

\noindent 1. Explicit formulas for (A)dS$_4$ higher-spin charges to linear order in $\Lambda$ and quadratic order in gravitational perturbations, see \eqref{Q0s} and \eqref{QL1s}. By construction, these formulas reduce to those derived in \cite{Freidel:2021ytz} in the $\Lambda \rightarrow 0$ limit.\footnote{There is a subtlety concerning the renormalization procedure adopted in \cite{Freidel:2021ytz} with respect to the master charge construction of \cite{Cresto:2024mne, Kmec:2024nmu} which we explain in Section \ref{sec:flatMC}.} \vspace{-5pt}\\

\noindent 2. A compact way to compute the action of the higher spin charges on boundary data via their Noether charge representation \eqref{QL0}. Note that \eqref{QL0} naively assumes the same form as in AFS \eqref{cQ0-2}, however the explicit charges and their actions are different since the parameters $T_{-1}$ and $T_0$ are solutions to different dual recursion relations subject to different initial conditions, as discussed in Sections  \ref{subsec:MCDR}, \ref{sec:hssym} and  \ref{sec:lambda-bracket}. \vspace{-5pt}\\

\noindent {\bf Charge representation theorem. } We  use these results to show that the Noether charge represents the $\mathcal{L}_{\Lambda} w_{1 + \infty}$ bracket $\lbr T',T\rbr ^{\Lambda}$ defined in \eqref{T-algebroid}. Specifically, we show in Section \ref{sec:lambda-bracket} that 
\be
[\delta^{\Lambda}_{T'},\delta^{\Lambda}_{T}](\partial_u^{-1}C)\hat{=}-\delta^{\Lambda}_{\lbr T',T\rbr ^{\Lambda}}(\partial_u^{-1}C),
\la{rep-th-intro}
\ee
where $\delta_T^{\Lambda} \p_u^{-1}C$ is given in \eqref{eq:nc}, provided that the parameters satisfy the dual recursion relations \eqref{eq:drr} (hatted equality). The $\Lambda$ dependence in the LHS above enters explicitly through the action of the Noether charge on $C$ \eqref{dTC}, as well as \eqref{commdD}. We show that these contributions are precisely cancelled on-shell by the $\Lambda$ correction to  the flat space $\mathcal{L}w_{1 + \infty}$ Lie algebroid bracket first introduced in \cite{Cresto:2024fhd}. This result implies that the master charges obey the algebra
\be
\{\cQ^\Lambda[T'], \cQ^\Lambda[T]\}\hat{=}-\cQ\left[\lbr T',T\rbr ^{\Lambda}\right].
\ee
As such, the higher-spin charges obey the $\mathcal{L}_{\Lambda} w_{1 + \infty}$ algebra which, for completeness, we verify by explicit computation in Section \ref{sec:algebra}.  \vspace{-5pt}\\

\noindent {\bf Taylor-Zhu OPE = charge algebra.} We demonstrate in Section \ref{sec:TZ} that the higher-spin bulk charges that we constructed provide a non-linear, gravitational bulk realization in asymptotically (A)dS$_4$ spacetimes of the $\Lambda$-corrected OPE in a 2d CFT  proposed by Taylor and Zhu (TZ) in \cite{Taylor:2023ajd}. In particular, we establish the following correspondence (up to normalization)
\begin{equation}
\label{eq:OPE-bracket}
-i \{q_s^{\Lambda (1)}(z), q_{s'}^{\Lambda (0)}(z') \} \leftrightarrow \p^{s+2} \mathcal{G}_s^{-, {\rm TZ}}(z) \p^{s'+2} \mathcal{G}_{s'}^{-, {\rm TZ}}(z')  
\end{equation}
between the Poisson bracket of the bulk higher-spin charges and the OPE of primary operators in a 2d CFT of dimensions $\Delta = 3$ and spin $s$. Here $q_{s'}^{\Lambda (0)}$ and $q_s^{\Lambda (1)}$ are respectively the $\Lambda$-corrected linear and quadratic charge aspects constructed in Section \ref{sec:hssym} and $\mathcal{G}_s^{-, {\rm TZ}}(z)$ are 2d conformal primary operators obeying the TZ OPE  \cite{Taylor:2023ajd}. Our construction provides a precise definition of the latter in terms of bulk gravitational degrees of freedom, namely 
\begin{equation}
\la{eq:AdScpg}
   \mathcal{G}_{s}^{- {\rm TZ}} =  \frac{8\pi }{\kappa}\frac{i^s}{(s+1)!}\int_{0}^{\infty} du u^{s+1} Q_{-2}^{\Lambda}, 
\end{equation}
with 
\begin{equation}
\label{eq:qld}
    Q_{-2}^{\Lambda} \equiv \left(1 + \Lambda \p_{u,\infty}^{-2} \p \bar{\p}(\hat\Delta + 1) \right) Q_{-2}, \quad \hat{\Delta} = u \p_u + 1.
\end{equation}

Equivalently, primary descendants of the TZ graviton operators are identified precisely with the linearized higher-spin charge aspects constructed in \eqref{Q0s}. We note that \eqref{eq:AdScpg} takes the precise form as the definition of a conformal primary graviton in AFS, in which case $Q_{-2}^{\Lambda}$ is replaced with the ($u$-derivative of the) negative-helicity news tensor component $N$. We therefore identify the TZ operators as the (A)dS$_4$ versions of conformal primary gravitons, to linear order in $\Lambda$. We justify this definition in Section  \ref{sec:subalg}, where we demonstrate that these operators transform as primaries with respect to an $\mathfrak{so}(3,1)$ subalgebra of the (A)dS$_4$ isometry algebra to linear order in $\Lambda$. We note that in the presence of boundary flux, the Lie algebra generators become field dependent and one has to carefully account for this in order to establish this result. This issue is not present in AFS where the field dependence in the Lorentz generators is suppressed by at least one power of $r^{-1}$ \cite{Barnich:2010eb}. Additionally, in Section \ref{sec:subalg} we also identify another $\mathfrak{so}(3,1)$ primary constructed from the boundary metric $C$ via the action of the same differential operator in \eqref{eq:qld}, see \eqref{eq:cc-lin}. We prove that their Poisson bracket with \eqref{eq:qld} is the same as that implied by \eqref{Omega-rest-0}. Furthermore, we also compute the higher-spin charge action on this operator and show that it takes a particularly nice form, see \eqref{eq:hscl}. It will be interesting to understand how this other primary fits into the algebra of detector observables in (A)dS$_4$. 

The equivalence \eqref{eq:OPE-bracket} generalizes that established in AFS in \cite{Freidel:2021ytz,Freidel:2023gue} to asymptotically (A)dS spacetimes (see also \cite{Pranzetti:2025flv} for generalizations of this correspondence involving shadow transforms). The correspondence \eqref{eq:OPE-bracket} provides another derivation with 2d CFT methods of the fact that the bulk higher-spin charges constructed herein obey the $\mathcal{L}_{\Lambda} w_{1 + \infty}$ algebra. A direct computation of the charge algebra from the fundamental bracket implied by \eqref{Omega-rest-0} is presented in Section \ref{sec:algebra}.

We summarize the contents of the paper in Figure \ref{fig:contents}. Various technical results are collected in the Appendices. A more concise summary of our results has recently appeared in our companion letter \cite{DiGiacomo:2026oku}.

\begin{figure}
\resizebox{\linewidth}{!}{
\begin{tikzpicture}[x=1mm,y=1mm]
  \node[font=\sffamily\bfseries\Large, text=ink, anchor=west] at (-24,33)
    {Contents of this paper};
  \node[common] (intro) at (0,-22) {\textbf{Section 1}\\Introduction};
  \node[path0] (background0) at (53,-2) {\textbf{Section 2}\\Bondi gauge expansions, \\ phase space, brackets};
   \node[path0] (background1) at (53,-38) {\textbf{Section 3}\\NP hierarchy and\\ charges};
  \node[path0] (a1) at (108,-20) {\textbf{Section 3.4}\\Summary of phase space and brackets};
  \node[pathb] (a2) at (108,10) {\textbf{Section 4.1}\\Review of higher-spin charges and $\mathcal{L} w_{1+\infty}$ in AFS};
  \node[pathb] (a3) at (158,-20)  {\textbf{Sections 4.2, 4.3}\\Construction of higher-spin charges in (A)dS$_4$};
    \node[pathb] (a4) at (158,10)  {\textbf{Section 4.4}\\$\mathcal{L}_{\Lambda} w_{1 +\infty}$ bracket\\ and charge representation theorem};

  \node[pathc] (b2) at (108,-50) {\textbf{Sections 5.1, 5.2}\\Review of $\mathcal{L} w_{1 + \infty}$ and $\mathcal{L}_{\Lambda} w_{1 + \infty}$ from celestial graviton OPE};
   \node[pathc] (b3) at (158,-50) {\textbf{Section 5.3}\\ 2d conformal primaries in (A)dS$_4$};
    \node[pathc] (b4) at (208,-50) {\textbf{Sections 5.4, 5.5}\\ Charge bracket = TZ OPE};
    \node[pathc] (b5) at (208,-20) {\textbf{Sections 5.6}\\ $\mathcal{L}_{\Lambda}w_{1 + \infty}$ from charge bracket};
      \node[patha] (b6) at (208,10) {\textbf{Sections 6}\\Discussion and relation to recent works};


  \draw[required] (a1) -- (a3);
  \draw[helpful] (intro) -- ++(25,0) |- (background0);
   \draw[required] (intro) -- ++(25,0) |- (background1);
  \draw[required] (background0.east) -- ++(4,0) |- (a1.west);
    \draw[required] (background1.east) -- ++(4,0) |- (a1.west);
  \draw[helpful] (a1) -- (a2);
    \draw[required] (a2) -- ++(25,0) |- (a3);
     \draw[required] (a3) -- (a4);
      \draw[helpful] (a1) -- (b2);
       \draw[required] (b2) -- ++(25,0) |- (a3);
          \draw[required] (b3) --  (b4);
           \draw[required] (a3) --  (b3);
              \draw[required] (a4) -- ++(25,0) |- (b6);
                \draw[required] (b4) -- (b5);
                  \draw[required] (b5) -- (b6);

  \draw[required] (-22,-77) -- (-8,-77);
  \node[caption,anchor=west] at (-6,-77) {Prerequisite};
  \draw[helpful] (44,-77) -- (58,-77);
  \node[caption,anchor=west] at (60,-77) {Review, may be skipped if familiar with related previous works};
\end{tikzpicture}}
\caption{The paper may be read by following one of the connected paths. Sections 4.2 and 4.3 present the construction of the (A)dS$_4$ generalized gravitational detector operators or charges that generate the $\mathcal{L}_{\Lambda}w_{1 + \infty}$ algebra on the \textit{bulk} phase space. The orange sections focus on a purely gravitational perspective, while the red sections present the relation between the gravitational construction and 2d CFT.}
\label{fig:contents}
\end{figure}
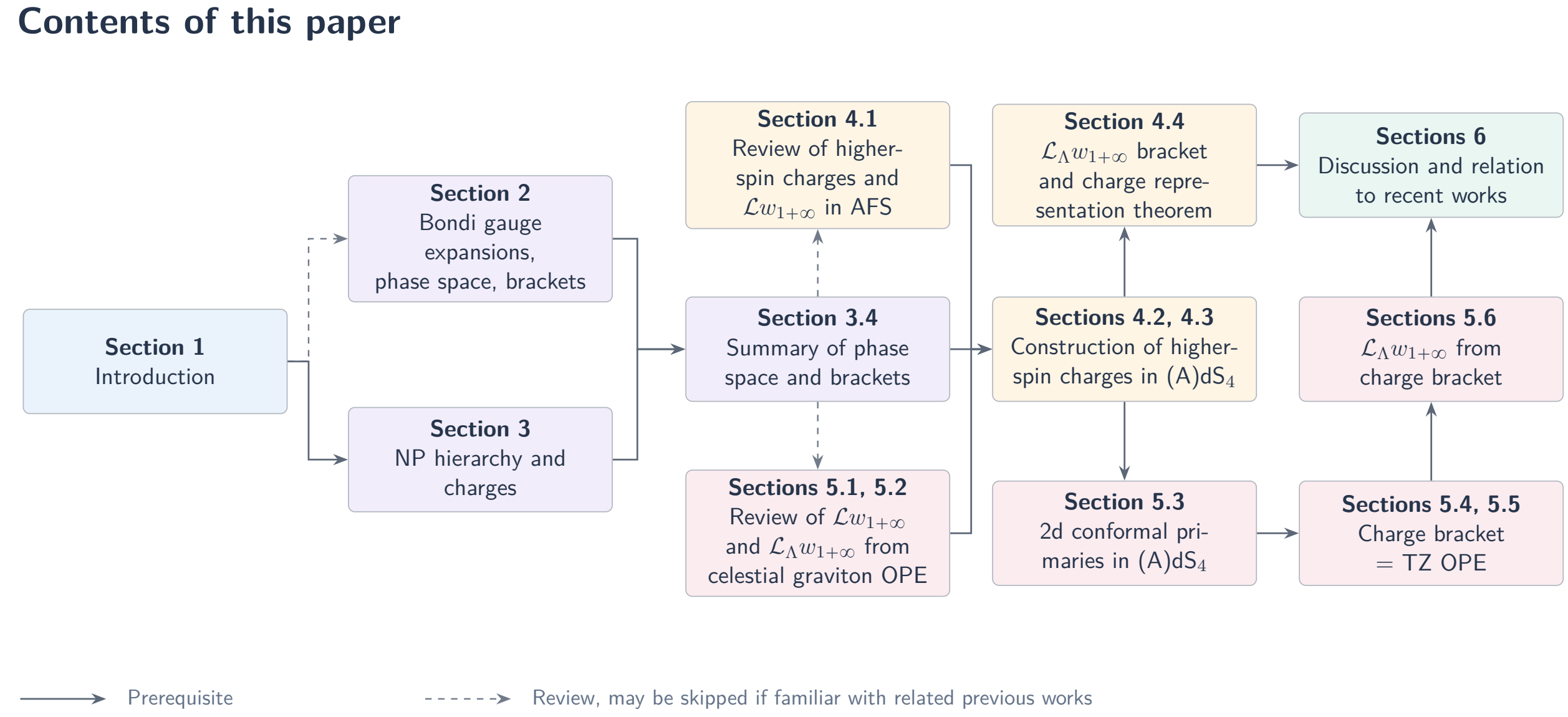

\section{Bondi coordinates and Phase Space}\la{sec:bs}

We start by reviewing gravity in asymptotically (A)dS$_4$ spacetimes in the Bondi gauge \cite{Bondi:1960jsa,Bondi62,Poole:2018koa,Compere:2019bua,Geiller:2022vto}. After setting up the conventions and deriving the constraints imposed by the asymptotic Einstein equations (EE), we  discuss the phase space relevant for our analysis and the associated canonical bracket.

\subsection{Bondi coordinates and the Einstein equations}
\la{sec:BC}

 We denote the  Bondi--Sachs (BS) coordinates \cite{Bondi:1960jsa,Bondi62} by $x^\mu=(u,r,x^A)$. Here $u$ is a retarded time labelling outgoing null, twist-free, geodesics. Each null ray evolves along a direction parametrized by the angular coordinates\footnote{Two common choices are the real sphere coordinates $x^A=(\theta,\phi)$ and the complex stereographic coordinates $x^A=(z,\bar z )$.} $x^A$. A point on a given null ray is specified by the radial coordinate $r$ which is chosen to be the areal distance. The hypersurface corresponding to $r=+\infty$, denoted as $\mathscr{I}$, is a subset of conformal infinity and it is timelike (spacelike) for cosmological constant $\Lambda<0$ ($\Lambda>0$). 
 
 This choice of coordinates is equivalent to imposing the following, so-called Bondi gauge conditions \cite{Bondi:1960jsa} on the metric components
 \begin{equation}\label{BondiGauge}
    g_{rr}=0,\qquad g_{rA}=0,\qquad\partial_r\left(\frac{\text{det}(g_{AB})}{r^4}\right)=0.
\end{equation}
 As a result, a general Ansatz for the line element\footnote{The function $B$ appearing in the line element is usually called $\beta$ in the literature related Bondi coordinates. We make this choice to avoid a notational clash with the spin coefficient $\beta$.} is
\begin{equation}\label{BSLineElement}
    ds^2=e^{2B}\frac Vr du^2 - 2e^{2B}dudr +g_{AB}\big(dx^A-U^Adu\big)\big(dx^B-U^Bdu\big).
\end{equation}

We will be interested in asymptotic solutions to the (pure) EE with $\Lambda \neq 0$,
\begin{equation}
\label{eq:EE}
    \mathrm{E}_{\mu\nu} \equiv R_{\mu\nu} - \frac{1}{2} g_{\mu\nu} R + 6\Lambda g_{\mu\nu} = 0.
\end{equation}
Note that our definition of $\Lambda$ differs from the conventional one by a factor of $6$ which has been introduced for future convenience. In particular, the relation to the AdS$_4$ radius $\ell$ is given by
\begin{equation}
    \ell=\sqrt{\frac{1}{2\lvert\Lambda\rvert}}.
\end{equation}
The Bondi gauge solutions can be obtained by first specifying boundary conditions, then setting up an expansion of the metric in powers of $r^{-1}$ compatible with this choice. For now, we will only require the boundary metric to be conformal to 
\begin{equation}
\label{eq:conf-bdry-metric}
    d\hat{s}^2 = 2\Lambda du^2 + q_{AB} dx^A dx^B,
\end{equation}
where $q_{AB}$ is a generic function of $(u,x^A)$. We will denote the covariant derivative with respect to $q_{AB}$ by $D_A$ and the associated scalar curvature by $R(q)$. It follows that the transverse metric $g_{AB}$ admits the near-boundary expansion
\begin{equation}
\label{AngularMetricExpansion} g_{AB}=r^2q_{AB}+rC_{AB}+D_{AB}+\frac{E_{AB}}{r}+\mathcal{O}(r^{-2}).
\end{equation}
In general, one would expect this expansion to also contain $(\log r)^m/r^n$ terms. However, it was shown in  \cite{Skenderis:1999nb,Skenderis:2000in,deHaro:2000vlm}, that such terms do not appear in even-dimensional spacetimes with $\Lambda \neq 0$. The absence of $\log(r)$ terms in the expansion is related to the absence of a local Weyl anomaly for odd-dimensional boundaries \cite{DeserSchwimmer1993,HenningsonSkenderis1998}.

The determinant condition \eqref{BondiGauge} can be shown to be equivalent to 
\begin{equation}
    g^{AB} \partial_r g_{AB} = \frac{4}{r},
\end{equation}
and amounts to the following constraints on the traces of the coefficients appearing in \eqref{AngularMetricExpansion}
\begin{equation}
\la{trace}
    \begin{split}
        q^{AB}C_{AB}&=0,\\
        D_{AB}&=\frac{1}{4}q_{AB}C_{EF}C^{EF}+D^{\tf}_{AB},\\
        E_{AB}&=\frac{1}{2}D_{CD}^{\tf}C^{CD}q_{AB}+E^{\tf}_{AB},
    \end{split}
\end{equation}
where $D^{\tf}_{AB}, E^{\tf}_{AB}$ are the tracefree components of the $D_{AB}$ and $E_{AB}$.  

We next assume the large-$r$ expansions of the remaining parameters in \eqref{BSLineElement}
\begin{equation}
\label{eq:large-r-exp}
\begin{split}
 B &= \sum_{n = 2}^{\infty} r^{-n}B_{n}(u,x^A) \\
    \frac{V}{r} &= 2\Lambda r^2 + \sum_{n = -1}^{\infty} r^{-n} V_{n}(u,x^A), \\
    U^A &= \sum_{n = 2}^{\infty} r^{-n}U^{A}_n(u,x^A). \\
    \end{split}
\end{equation}
As discussed in \cite{Compere:2019bua}, the most general solutions compatible with \eqref{eq:conf-bdry-metric} allow for the expansions of $B$ and $U^A$ to start at $n = 0$, where $B_0$ and $U^A_0$ are free data. We will choose to study a restricted  class of solutions where both vanish and furthermore we set $l \equiv \frac{1}{2}q^{AB} \p_u q_{AB} = 0$. It can be shown that $\mathrm{E}_{rA} = 0$ together with  $B_0 = 0$ imply $U_1^A = 0$, while $B_1 = 0$ on-shell. The leading term in $r^{-1} V$ is fixed by demanding that \eqref{BSLineElement} solves \eqref{eq:EE}. For $B_n = U_n^A = V_0 = 0$ and $\partial_u q_{AB} = R(q) = 0$, the solutions are exact and correspond to the (A)dS$_4$ vacuum solutions. 

We will be interested in more general solutions that allow for flux in a finite boundary interval which, as we will see, requires $\partial_u q_{AB} \neq 0$. This necessarily implies that all subleading terms in the $r^{-1}$ expansions \eqref{eq:large-r-exp} are non-vanishing. These components are related to the leading data via the EE, as we review next. The full derivations to the leading non-trivial order in the $r^{-1}$ expansion can be found in \cite{Compere:2019bua}. 

We start by solving the radial equations $\mathrm{E}_{r\mu} = 0$. 
Solving the $\mathrm{E}_{rr} = 0$ equation order by order in $r^{-1}$ determines the expansion of $B$. To $\mathcal{O}(r^{-5})$, we find
\begin{equation}
    \begin{split}
    \mathrm{E}_{rr}=0\implies
    B_2&=-\frac{1}{32}C_{AB}C^{AB},\\
    B_3&=-\frac{1}{12}D^{\tf}_{AB}C^{AB}.
    \end{split}
\end{equation}

Solving $\mathrm{E}_{rA} = 0$ to $\mathcal{O}(r^{-5})$,
\begin{equation}
\begin{split}
\mathrm{E}_{rA}=0 \implies {U_2^A} &=  -  \frac{1}{2} D_B C^{AB}, \\
{U_3^A} &= - \frac{2}{3}  \Big[ N^A - \frac{1}{2} C^{AB} D^C C_{BC} +  \frac{1}{3} D_B {D}^{\tf}_{AB} \Big],
\end{split} \label{eq:EOM_UA}
\end{equation}
where $N_A$ remain undetermined by the radial equations.
Finally, solving $\mathrm{E}_{ur} = 0$ determines $V_n$. To $\mathcal{O}(r^{-4})$ we find
\begin{equation}
\begin{split}
   \mathrm{E}_{ur} = 0 \implies 
   V_{0} &= -\frac{3\Lambda}{8} C_{AB} C^{AB} - \frac{1}{2} R(q), \\
   V_{1} & = 2M, \\
   V_2 &= -\frac{1}{2} D_A U^A_3 - \frac{1}{32} D_A D^A (C_{BC} C^{BC}) - \frac{9\Lambda}{8} C^{AB} E_{AB},
   \end{split}
\end{equation}
where $M$ is left unconstrained. These equations agree with eq. (2.28) of \cite{Compere:2019bua}, although one needs to expand eq. (2.27) therein to one extra subleading order in $r^{-1}$, as $V_2$ will enter the $u$-evolution equations to $\mathcal{O}(r^{-2})$ below. The only other equation which imposes a non-trivial constraint at orders lower than $\mathcal{O}(r^{-2})$ is ${\rm E}_{AB} = 0$. We find at $\mathcal{O}(r^{-1})$ that it implies
\begin{equation}
\label{eq:puqab}
    \partial_uq_{AB}= 2\Lambda C_{AB}.
\end{equation}

The remaining equations, namely the Einstein constraints $\mathrm{E}_{uu} = \mathrm{E}_{Au} = 0$ and $\mathrm{E}_{AB} = 0$ determine the time evolution of the (A)dS Bondi mass aspect, angular momentum aspect and the subleading components in the expansion
\eqref{AngularMetricExpansion} of $g_{AB}$.  
Just as in asymptotically flat spacetimes, the leading non-trivial contribution to these equations is the $\mathcal{O}(r^{-2})$ coefficient which yields, working to quadratic order in perturbations
\begin{equation}
\label{eq:euu}
    \begin{split}
        \mathrm{E}_{uu} = 0 \implies &\p_u M + \frac{1}{8} N_{AB} N^{AB} - \frac{1}{4} D_{A} D_B N^{AB} - \frac{1}{8} D_A D^A R(q) \\
        &+ \frac{3\Lambda}{2} D_A K^A + \frac{9\Lambda}{32} D_C D^C (C_{AB} C^{AB}) - \frac{\Lambda}{4} \left( D^A C_{AB} D_C C^{CB} + 2 C^{AB} D_A D^C C_{CB}\right)\\
        &- \frac{3\Lambda^2}{2} C^{AB} E_{AB} = 0,
    \end{split}
\end{equation}
\begin{equation}
\label{eq:eua}
    \begin{split}
        \mathrm{E}_{uA} = 0 \implies &\p_u N_A - D_A M - \frac{1}{4} C_{AB} D^B R(q) - \frac{1}{16} D_A(N_{BC} C^{BC}) + \frac{1}{4} N^{BC} D_{A}C_{BC} \\
        &+ \frac{1}{4}D_B(C^{BC} N_{AC} - N^{BC} C_{AC}) + \frac{1}{4}D_B(D^B D^C C_{AC} - D_A D_C C^{CB}) \\
        &+ 3\Lambda D^B E_{AB}  = 0
    \end{split}
\end{equation}
and
\begin{equation}
\label{eq:tfab}
    \begin{split}
       \mathrm{E}_{AB} = 0  \implies &\p_u E_{AB} - \frac{1}{2} D_{(A} K_{B)} - \frac{1}{2} M C_{AB} - \frac{1}{32} D_{A} D_B (C_{CD} C^{CD})\\ 
       &+ \frac{1}{8} C_{AB} D_C D_D C^{CD} - \frac{1}{4} C_{C(A} D_{B)} D_D C^{CD} - 2\Lambda F_{AB} \Big|^{\tf} = 0.
    \end{split}
\end{equation}
Here we defined
\begin{equation}
    N_{AB} \equiv \p_u C_{AB},
\end{equation}
\begin{equation}
    K_A = -g_{AB} U^B \left. \right|_{r^{-1}} = \frac{2}{3} N_A + \frac{1}{6} C_A^{~B} D^C C_{CB},
\end{equation}
and the LHS of \eqref{eq:tfab} is restricted to its trace-free component. It is straightforward to see that the $\Lambda = 0$ limit of these expressions agree with the corresponding formulas in asymptotically flat spacetimes.

As shown in \cite{Compere:2019bua, Freidel:2021qpz}, these formulas simplify upon replacing $M$, $N_A$ and $E_{AB}$ by quantities transforming as primaries \textit{at a $u = 0$ cut} of the boundary under the Lorentz subalgebra of the global isometry algebra
\begin{equation}
\label{eq:lcq}
\begin{split}
    M^{\Lambda} &= M + \frac{1}{16} \p_u(C_{AB} C^{AB}), \\
    N^{\Lambda}_A &= N_A - \frac{1}{4\Lambda} D^B N_{AB} - \frac{1}{8\Lambda} \p_A R(q) + \frac{9}{32} \p_A(C_{AB} C^{AB}) , \\
    J_{AB} &= -E_{AB} - \frac{1}{12\Lambda^2} \p_u N_{AB} + \frac{1}{4\Lambda} q_{AB} C^{CD} N_{CD} - \frac{1}{6\Lambda}\left(D_{(A} D^C C_{B)C} -\frac{1}{2} q_{AB} D^C D^D C_{CD}\right)\\
    & + \frac{1}{12\Lambda^2} \Big[D_A D_B \p_u \ln\sqrt{\text{det}(q)}\Big]^{\rm TF} + \frac{R(q)}{12\Lambda} C_{AB},
    \end{split}
\end{equation}
where we have restricted the formulas in \cite{Compere:2019bua} to quadratic order in perturbations, for consistency with the same truncation of the evolution equations. The evolution equations \eqref{eq:euu}-\eqref{eq:tfab} then become
\begin{equation}
    \begin{split}
        &\p_u M^{\Lambda} + \Lambda D^A N_A^{\Lambda} + \frac{3\Lambda^2}{2} C^{AB} J_{AB} = 0, \\
        &\p_u N_A^{\Lambda} - \p_A M^{\Lambda} - 3\Lambda D^B J_{AB} = 0, \\
       & \Big[\p_u J_{AB}  + \frac{1}{3} D_{(A} N^{\Lambda}_{B)} + \frac{1}{2} C_{AB} M^{\Lambda} + 2\Lambda F_{AB}^{\Lambda} \Big]^{\rm TF}= 0,
    \end{split}
    \la{eom}
\end{equation}
for an appropriate redefinition of $F_{AB} \rightarrow F_{AB}^{\Lambda}$ whereby $F_{AB}^{\Lambda}$ transforms as a Lorentz primary at $u = 0$ of $\Delta = 4$ and $s = 2.$ The formula for $F_{AB}$ is rather lengthy and can be found in Appendix \ref{app:eom}. The Newman--Penrose formalism significantly simplifies this analysis, as we will discuss in Section \ref{sec:NP}.

The Lorentz covariant quantities appearing in \eqref{eq:lcq} can be identified with components of the holographic stress tensor \cite{Compere:2019nbc} via
\begin{equation}
\label{eq:holo-st}
    T_{ab} = \frac{6\eta}{\kappa^2\ell} \left(\begin{matrix}
        - \frac{4}{3} M^{\Lambda} && -\frac{2}{3} N_B^{\Lambda}\\
        -\frac{2}{3} N_A^{\Lambda} && J_{AB} + \frac{1}{3\Lambda} q_{AB} M^{\Lambda}
    \end{matrix} \right),
\end{equation}
where $a,b$ are boundary indices and $\eta=-\text{sign}(\Lambda)=\pm 1$. Their transformation properties under the AdS  isometry algebra are directly inherited from those of the stress tensor under boundary diffeomorphisms, namely
\begin{equation}
\label{eq:stress-tensor-transform}
    \delta_{\xi} T_{ab}  = \mathcal{L}_{\xi} T_{ab} + \frac{1}{2}\left( D_A Y^A  - 2 w\right) T_{ab},
\end{equation}
where 
\begin{equation}
\label{eq:vf}
  \xi = f \p_u + Y^A \p_A, 
\end{equation}
and $w$ is the Weyl factor defined by $g^{AB} \mathcal{L}_{\xi} g_{AB} = 4w$. For a fixed, conformally flat background, the global components of \eqref{eq:vf} generate the (A)dS$_4$ isometry algebra and induce boundary conformal Killing vectors. The transformation law of the stress-tensor \eqref{eq:stress-tensor-transform} in this case reduces to that of a 3d conformal primary of dimension $\Delta = 3$ and spin $2$. Furthermore, it can be shown, using the fact that
\begin{equation}
    \Gamma^A_{~uB} = \frac{1}{2} q^{AC} \partial_u q_{CB},
\end{equation}
that the $u$ and $A$ components of the conservation equations for the holographic (boundary) stress tensor \eqref{eq:holo-st} imply the first two equations in \eqref{eom} respectively \cite{Compere:2020lrt}.

\subsection{\texorpdfstring{$\Lambda$-BMS vector field algebra}{Lambda-BMS vector algebra}} 

In this section we review the derivation of the vector fields that preserve the Bondi gauge \eqref{BondiGauge}, the falloffs implied by \eqref{eq:large-r-exp} together with the determinant condition \eqref{eq:rest}. Just as in asymptotically flat spacetimes, these vector fields form an infinite dimensional algebra, the $\Lambda$-BMS algebra \cite{Compere:2019nbc,Compere:2020lrt}, which enhances the global isometry algebra of (A)dS$_4$. 

We start by considering the variation of the full $4$d metric 
\begin{equation}
    \delta_{\xi}g_{\mu\nu}=\mathcal{L}_{\xi}g_{\mu\nu}.
\end{equation}
Demanding that the first two Bondi gauge conditions are preserved then implies
\begin{equation}
    \begin{split}
        \mathcal{L}_{\xi}g_{rr}&=0\implies\xi^{u}=f(u,x^A),\\
        \mathcal{L}_\xi g_{rA}&=0\implies g_{AB}\partial_r\xi^B-e^{2B}\partial_Af=0.
    \end{split}
\end{equation}
As a result, we have
\begin{equation}
 \xi^u=f(u,x^A),\qquad \xi^A=Y^A(u,x^A)+I^A,\qquad I^A=-\partial_Bf\int_r^\infty dr'\,
                   e^{2B}g^{AB}.
\end{equation}
Furthermore, imposing that the determinant gauge condition is preserved implies that
\begin{equation}
\label{eq:detc1}
    \delta_{\xi}\left[\partial_r\left(\frac{\text{det}(g_{AB})}{r^4}\right)\right]=0\implies g^{AB}\delta_{\xi}g_{AB}=4 w(u,x^A),
\end{equation}
where $f(u,x^A)$, $Y^A(u,x^A)$, $w(u,x^A)$ are arbitrary integration constants. On the other hand, we can compute directly 
\begin{equation}
    \begin{split}
    \label{eq:detc2}
g^{AB}\mathcal{L}_{\xi}g_{AB}&=fg^{AB}\partial_ug_{AB}+\xi^{r}g^{AB}\partial_rg_{AB}+\xi^Cg^{AB}\partial_Cg_{AB}\\
    &+2\partial_A\xi^A-2U^A\partial_Af\\
    &=2fl+\frac{4\xi^r}{r}+2D_A\xi^A-2U^A\partial_Af,
    \end{split}
\end{equation}
where we used that $\text{det}(g_{AB})=r^4\text{det}(q)$, $g^{AB}\partial_Cg_{AB}=2\partial_C(\ln\sqrt{{\rm det}(q)})$ and $l= \frac{1}{2}q^{AB}\partial_uq_{AB}$. 
Equating \eqref{eq:detc1} and \eqref{eq:detc2}, we obtain
\begin{equation}
    \xi^r=-r\left(\frac{1}{2}D_A\xi^A+\frac12 fl-\frac12U^A\partial_Af- w\right).
\end{equation}

So far, we have not imposed falloff conditions or other restrictions on the phase space. Following the analysis in the previous section, we will restrict our attention to the phase space where 
\be
 U_0^A = B_0 = 0
\la{rest}
\ee
and 
\be
q^{AB} \p_u q_{AB} = 0.
\ee
We therefore also need to ensure that these conditions are preserved under the symmetry action generated by $\xi$.  To this end, we compute the variations of $\text{det}(q)$, $B$ and $U_A$. The first one can be computed using the variation of the boundary metric 
\begin{equation}\label{eq:varq}
    \delta_{\xi}q_{AB}=f\partial_uq_{AB}
    +(\cL_Y-D_CY^C+2w)q_{AB}
\end{equation}
and yields
\begin{equation}
    \delta_\xi\text{det}(q)=4\text{det}(q)w. 
    \la{dq}
\end{equation}
The variation of $B$ can be obtained by comparing
\begin{equation}
    \delta_{\xi}g_{ur}=-2e^{2B}\delta_{\xi}B
\end{equation}
and
\begin{equation}
    \begin{split}
\mathcal{L}_{\xi}g_{ur}&=-2e^{2B}\xi^\mu\partial_{\mu}B-e^{2B}\partial_uf-e^{2B}\partial_r\xi^r-g_{AB}U^B\partial_r\xi^A\\
        &=-e^{2B}(2\xi^\mu\partial_{\mu}B+\partial_uf+\partial_r\xi^r+U^A\partial_Af),
    \end{split}
\end{equation}
which gives
\begin{equation}\label{eq:betavar}
   \delta_{\xi}B=\xi^\mu\partial_{\mu}B+\frac{1}{2}(\partial_uf+\partial_r\xi^r+U^A\partial_Af).
\end{equation}
Similarly, comparing $\delta_{\xi}g_{uA}$ and $\mathcal{L}_{\xi}g_{uA}$, we obtain the variation of $U^A$
\begin{equation}\label{eq:uavar}
    \begin{split}
        \delta_{\xi} U^A
        &= \xi^\mu \partial_\mu U^A
        -\partial_u \xi^A
        -U^B \partial_B \xi^A \\
        &+U^A\left(\partial_u f+U^B\partial_B f\right)
        +e^{2B}g^{AB}
        \left(\partial_B\xi^r-\frac{V}{r}\partial_B f\right),
    \end{split}
\end{equation}
where, again, we used \eqref{eq:varq}.

We can derive the implications of the restrictions
\begin{equation}
\label{eq:rest}
    \delta_\xi \text{det}(q)=0, \qquad l=0, \qquad B_0=0,\qquad U_0^A=0
\end{equation}
on the vector fields $\xi$. 
We clearly have
\begin{equation}
    \delta_{\xi}\text{det}(q)=0\implies w=0,
\end{equation}
which also ensures that the condition $l=0$ is preserved. The last two equations in \eqref{eq:rest} are preserved when the leading orders of \eqref{eq:betavar} and \eqref{eq:uavar} satisfy
\begin{equation}
    \begin{split}
    0&=\delta_{\xi}B\big\lvert_{\mathcal{O}(r^0)}=\frac{1}{2}\left(\partial_uf-\frac{1}{2}D_AY^A\right),\\
        0&=\delta_\xi U^A\big\lvert_{\mathcal{O}(r^0)}=-\partial_uY^A-2\Lambda q^{AB}\partial_Bf.
    \end{split}
\end{equation}
Thus, preserving the gauge requires a non-trivial time evolution for the parameters\footnote{The evolution equations \eqref{eq:paramsevoeq} correspond to the dual recursion relations (see Section \ref{subsec:MCDR}) corresponding to the $\Lambda$-BMS subsector of $\mathcal{L}_{\Lambda}w_{1+\infty}$.}
\begin{equation}\label{eq:paramsevoeq}
    \begin{split}
        \partial_uf&=\frac{1}{2}D_AY^A,\\
        \partial_uY^A&=-2\Lambda q^{AB}\partial_Bf.
    \end{split}
\end{equation}
 
The pullback to $\mathscr{I}$ of the asymptotic Killing vectors is given by the vector fields 
\begin{equation}
    \bar\xi(f,Y^A)=f\partial_u+Y^A\partial_A
\end{equation}
which satisfy the $\Lambda$-BMS algebra
\begin{equation}
        \left[\bar{\xi}^{(1)}(f^{(1)},Y^{(1)A}),\ \bar{\xi}^{(2)}(f^{(2)},Y^{(2)A})\right]_{\text{Lie}}=\bar{\xi}\left(\hat f,\hat Y^{A}\right),
\end{equation}
where
\begin{equation}\label{eq:lambdabmsalgebra}
\begin{split}
    \hat f&=Y^{(1)A}\partial_Af^{(2)}+\frac12 f^{(1)}D_AY^{(2)A} - \big(1\leftrightarrow2\big),\\
    \hat Y^A&= Y^{(1)B}\partial_BY^{(2)A}-2\Lambda f^{(1)} D^Af^{(2)} - \big(1\leftrightarrow2\big).
\end{split}
\end{equation}

To exhibit the global (A)dS$_4$ isometry algebra, we
consider the vacuum boundary geometry in a conformally flat
planar frame, with
\begin{equation}
    q_{AB}dx^Adx^B=2\,dz\,d\bar z,
    \la{qflat}
\end{equation}
consistently with the normalization adopted in Appendix
\ref{subsection:lorentzalgebra}. In this frame, the equations \eqref{eq:paramsevoeq}
admit the following solutions generating the global
(A)dS$_4$ isometry algebra:
\begin{equation}
\label{eq:global-gens}
\begin{split}
    f &= t_0+t_1z+\bar t_1\bz+t_2z\bz
    +u({\rm Re}(b)+cz+\bar c\bz)
    -\Lambda t_2u^2,\\
    Y^z &= a+bz+cz^2
    -2\Lambda u(\bar t_1+t_2z)
    -\Lambda\bar c u^2,
    \qquad
    Y^{\bz}=\widebar{Y^z}.
\end{split}
\end{equation}
Here $t_0,t_2\in\mathbb R$ and
$t_1,a,b,c\in\mathbb C$, giving ten independent real
generators, as expected. In the presence of a time-dependent
boundary metric, the vector fields \eqref{eq:global-gens}
acquire shear-dependent corrections determined by
\eqref{eq:paramsevoeq}, with initial data inherited
from the vacuum isometry generators. 
Provided that the
metric on the reference cut is fixed to \eqref{qflat},
the resulting field-dependent generators realize the
same algebra with respect to the field-dependent bracket introduced in \cite{Barnich:2010eb} (see also \eqref{BTbra} in Appendix \ref{subsec:lambdabmsrepthm}).
Properly accounting for this field
dependence will be crucial in identifying primaries with
respect to the Lorentz subalgebra, as discussed in Section
\ref{sec:subalg} and Appendix \ref{subsection:lorentzalgebra}.

\subsection{Symplectic form and canonical bracket} The symplectic structure of (A)dS$_4$ depends on the choice of boundary conditions. It is standard in AdS/CFT to fix the boundary metric by imposing Dirichlet boundary conditions. This, however, eliminates completely the symplectic flux through the boundary and is too restrictive for our purposes. We will work in the setting of \cite{ Compere:2019nbc, Compere:2020lrt} where the angular boundary metric is allowed to fluctuate while keeping its determinant fixed.  We briefly outline the process of finding a finite symplectic potential and the associated canonical
bracket obtained by imposing the trace and determinant constraints through the
Dirac bracket procedure.

The starting point is the Einstein--Hilbert action augmented with boundary terms
\begin{equation}\label{eq:actionwithcounterterms}
\begin{split}
    S&=\frac{2}{\kappa^2}\int_\mathcal{M}d^{4}x\sqrt{\lvert\text{det}(g)\rvert}\left({}^{(4)}R-12\Lambda\right)+\frac{2}{\kappa^2}\eta\int_{\mathscr{I}}d^3x\sqrt{\lvert\text{det}(\gamma)\rvert}2K\\
    &+\frac{2}{\kappa^2}\int_{\mathscr{I}} d^3x\sqrt{\lvert\text{det}(\gamma)\rvert}\left(-\ell{}^{(3)}R-\eta\frac{4}{\ell}\right).
\end{split}
\end{equation}
Here $K$ is the trace of the extrinsic curvature, $\gamma$ is the $3$-metric obtained by pulling back $g_{\mu\nu}$ on $\mathscr{I}$, ${}^{(3)}R$ is the associated Ricci scalar and $\eta = \pm 1$ depending on whether the boundary is timelike or spacelike. The first boundary term is the Gibbons--Hawking--York term, which ensures a well-defined variational problem with Dirichlet boundary conditions.\footnote{Different choices of boundary conditions require the addition of boundary terms to \eqref{eq:actionwithcounterterms} in order to render the variational principle well posed. Such terms will change the Lagrangian form as ${\rm L} \rightarrow {\rm L} + d {\rm B}$ and therefore the symplectic potential by a phase space exact term. These terms will therefore not affect the symplectic form which is the only input to our analysis. On the other hand, corner terms arising from spacetime exact shifts of the symplectic potential could modify the symplectic form and we leave their analysis to future work.} The second term cancels the divergences that arise when the conformal boundary is approached. Varying \eqref{eq:actionwithcounterterms} yields the renormalized symplectic potential 
\begin{equation}
    \begin{split}
        \theta^r\lvert_\mathscr{I}&=-\frac{1}{2}\sqrt{\lvert \text{det}(g^{(0)})\rvert}T^{ab}\delta g^{(0)}_{ab}=\frac{6\Lambda}{\kappa^2}\sqrt{\text{det}(q)}J^{AB}\delta q_{AB}+\frac{4}{\kappa^2}M^{\Lambda}\delta \sqrt{\text{det}(q)},\\
        \delta\sqrt{\text{det}(q)}&\equiv0 \quad\implies\quad \theta^r\lvert_\mathscr{I}=\frac{6\Lambda}{\kappa^2}\sqrt{\text{det}(q)}J^{AB}\delta q_{AB},
    \end{split}
\end{equation}
where $g^{(0)}_{ab}$ is the boundary metric \eqref{eq:conf-bdry-metric} and $J_{AB}$ was defined in \eqref{eq:lcq} and is proportional to the traceless, angular part of holographic stress-energy tensor \eqref{eq:holo-st}. The radiative symplectic 2-form on $\mathscr{I}$ follows
\begin{equation} \label{eq:symplecticformtensorial}
    \Omega^\Lambda\equiv\int_{\mathscr{I}}dud\Omega^2\ \delta\theta^r=\frac{6\Lambda}{\kappa^2}\int_{\mathscr{I}}d\iota \ \delta J^{AB}\wedge\delta q_{AB},
\end{equation}
where we denoted the measure on $\mathscr{I}$ by $d\iota=\sqrt{\text{det}(q)}dud\Omega^2$.

We next derive the associated canonical bracket. We notice that the relation $q_{AB}J^{AB}=0$ among the conjugate variables is a first-class constraint. This can be seen by introducing the naive symmetrized Poisson bracket
\begin{equation}\label{eq:naivebracket}
    \begin{split}
        &\{J^{AB}(\iota),q_{CD}(\iota')\}_S= \frac{\kappa^2}{6\Lambda}\delta_{(C}^A\delta^B_{D)}\delta(\iota,\iota')\\
        &\{J^{AB}(\iota),J^{CD}(\iota')\}_S=\{q_{AB}(\iota),q_{CD}(\iota')\}_S=0,
    \end{split}
\end{equation}
together with the constraint function
\begin{equation}\label{eq:tracecontstraint}
    \mathrm{T}(\iota)=q_{AB}(\iota)J^{AB}(\iota).
\end{equation}
The first bracket in \eqref{eq:naivebracket} is not compatible with the constraint $T = 0$ since 
\begin{equation}
    \{ T(\iota), q_{CD}(\iota')\}_S = \frac{\kappa^2}{6\Lambda} q_{CD} \delta(\iota, \iota') \neq 0.
\end{equation}
Moreover, we have that
\begin{equation}
    \{\mathrm{T}(\iota),\mathrm{T}(\iota')\}_S=\frac{\kappa^2}{6\Lambda}(\mathrm{T}(\iota)-\mathrm{T}(\iota'))\delta(\iota,\iota')=0.
\end{equation}
In order to remedy this problem, one can follow Dirac's algorithm \cite{HenneauxBook}.

 Since \eqref{eq:tracecontstraint} generates local scale transformations on the phase space,
in order to obtain a system of second-class constraints we further fix the determinant equal to the one of a reference metric $q_{0AB}$
\begin{equation}
    \text{det}(q)=\text{det}(q_0).
\end{equation}
The associated constraint matrix is 
\begin{gather}
 C_{ij}(\iota,\iota')=\begin{pmatrix} \{\mathrm{T}(\iota),\mathrm{T}(\iota')\}_S & \{\mathrm{T}(\iota),\text{det}(q)(\iota')\}_S \\ \{\text{det}(q)(\iota),\mathrm{T}(\iota')\}_S & \{\text{det}(q)(\iota),\text{det}(q)(\iota')\}_S \end{pmatrix}
 =
  \frac{\kappa^2}{3\Lambda}\begin{pmatrix}
   0 &
   \text{det}(q)\delta(\iota,\iota') \\
   -\text{det}(q)\delta(\iota,\iota') &
   0 
   \end{pmatrix}.
\end{gather}
Then, the Dirac bracket $\{\cdot,\cdot\}$ is defined by 
\begin{equation}
    \{f,g\}=\{f,g\}_S-\int d\iota d\iota'\{f,\Phi_i(\iota)\}_S(C^{-1})_{ij}(\iota,\iota')\{\Phi_j(\iota')\, , g\}_S,
\end{equation}
with $\Phi_1(\iota)=T(\iota)$ and $\Phi_2(\iota)= \text{det}(q)(\iota)-\text{det}(q_0)(\iota)$.
This results in\\

\begin{equation}
    \begin{split}
        \label{eq:diracbracket}
        &\{q_{AB}(\iota),q_{CD}(\iota')\}=0,\\
        &\{J^{AB}(\iota),q_{CD}(\iota')\}=\frac{\kappa^2}{6\Lambda}\left(\delta_{(C}^A\delta^B_{D)}-\frac{1}{2}q^{AB}q_{CD}\right)\delta(\iota,\iota'),\\
        &\{J^{AB}(\iota),J^{CD}(\iota')\}=\frac{\kappa^2}{12\Lambda}(q^{AB}J^{CD}-q^{CD}J^{AB})\delta(\iota,\iota').
    \end{split}
\end{equation}
 The third equation in \eqref{eq:diracbracket} is the main consequence of the application of Dirac's algorithm. All constraints have vanishing Dirac brackets with the phase space variables and can therefore be imposed strongly prior to quantization.
 The brackets \eqref{eq:diracbracket} can be used to prove a charge representation theorem for $\Lambda$-BMS through an explicit computation. Details of this rather lengthy computation are presented in Appendix \ref{subsec:lambdabmsrepthm}.

\section{Newman--Penrose formalism and Recursion Relations}\la{sec:NP}

In this section, we introduce the Newman--Penrose (NP) formalism~\cite{Newman:1961qr}, which will allow us to recast the asymptotic Einstein equations and the phase space variables into a convenient form for our purposes. This formalism relies on a choice of null tetrad $(\ell,n,\hat{m},\hat{\bar{m}})$,\footnote{Previously, $\ell$ was used to denote the (A)dS radius. The meaning associated with the symbol $\ell$ should be clear from the context.} with $\ell,n$ real and $\hat{\bar{m}}$ the complex conjugate of $\hat m$, satisfying\footnote{Before complexification, barred Newman--Penrose quantities
denote complex conjugates of their unbarred counterparts.
After complexification, the same notation denotes the
independent variables in the opposite chiral sector.
Accordingly, references to complex conjugation of the
field equations are understood as the corresponding
exchange of chiral sectors.}
\be\la{eq:metric_tetrad}
g_{\mu\nu} = -2\ell_{(\mu}n_{\nu)}+2\hat m_{(\mu}\hat{\bar{m}}_{\nu)},
\ee
where $\ell\cdot n=-1$, $\hat m\cdot\hat{\bar{m}}=1$, and all other contractions vanish. The Weyl scalars are defined as
\be\label{eq:WeylNP}
\Psi_0 = -W_{\ell \hat m\ell \hat m}, \quad \Psi_1 = -W_{\ell n\ell \hat m},\quad \Psi_2 = -W_{\ell \hat m\hat{\bar{m}} n}, \quad \Psi_3 = -W_{\ell n\hat{\bar{m}} n}, \quad \Psi_4 = -W_{n\hat{\bar{m}} n \hat{\bar{m}}},
\ee
where $W_{\ell\hat m\ell\hat m}=W_{\mu\nu\rho\sigma}\ell^\mu\hat m^\nu\ell^\rho\hat m^\sigma$, and similarly for the other contractions.

\subsection{Newman--Penrose tetrad and helicity scalars}
\la{sec:NPscalars}

The Newman--Penrose tetrad \eqref{eq:metric_tetrad} associated with the line element \eqref{BSLineElement} is given by the null vectors
\begin{equation}\label{eq:nptetrad}
    \ell=\partial_r,\quad n=e^{-2B}\left(\partial_u+\frac{V}{2r}\partial_r+U^A\partial_A\right),\quad \hat{m}^A,\quad \hat{\bar{m}}^A.
\end{equation}
 Since $g_{AB}$ diverges as $r^2$, it is useful to introduce the rescaled vectors $m^A=r\hat{m}^A$ and $\bar{m}^A=r\hat{\bar{m}}^A$. The expansion \eqref{AngularMetricExpansion} induces an expansion (up to internal rotations)
\begin{equation}
    \begin{split}
        m^A&=m_0^A+\frac{m_1^A}{r}+\mathcal{O}(r^{-2}),\\
   \bar{m}^A&=\bar{m}_0^A+\frac{\bar{m}_1^A}{r}+\mathcal{O}(r^{-2}).
    \end{split}
\end{equation}
The leading orders $m_0$ and $\bar{m}_0$ satisfy 
\begin{equation}\label{eq:dyadfundamental}
q_{AB}=m_{0A}\bar{m}_{0B}+m_{0B}\bar{m}_{0A}
\end{equation}
and we will refer to the set $\{m_0,\bar{m}_0\}$ as the dyad. Given a dyad, we can perform a local $U(1)$ transformation parametrized by an angle $\theta=\theta(u,x^A)$
\begin{equation}\label{eq:helicitytransf}
    \begin{split}
        m_0^A&\to e^{i\theta}m_0^A\\
        \bar{m}_0^A&\to e^{-i\theta}\bar{m}_0^A,
    \end{split}
\end{equation}
which preserves \eqref{eq:dyadfundamental}. These transformations allow us to introduce the notion of helicity.
A field $O_{s}$ is said to have helicity $s$ if it transforms under \eqref{eq:helicitytransf} as
\begin{equation}
    O_{s}\to e^{is\theta}O_{s}\ .
\end{equation}
By definition, $s(m_0^A)=1$ and $s(\bar{m}_0^A)=-1$. In the following we will be interested in helicity scalars, obtained by contracting all indices of a tensor $T_{A_1\dots A_n}$ with the dyad. In particular, a symmetric traceless tensor of vanishing helicity carrying $s$ indices is completely represented in terms of two scalars of helicity $s$ and $-s$,
\begin{equation}
    \begin{split}
        T_{A_1\dots A_s}&\ = T\bar{m}_{0A_1}\dots\bar{m}_{0A_s}+\bar{T}m_{0A_1}\dots m_{0A_s},\\
        T&\equiv T_{A_1\dots A_s}m_0^{A_1}\dots m_0^{A_s},\\
        \bar{T}&\equiv T_{A_1\dots A_s}\bar{m}_0^{A_1}\dots \bar{m}_0^{A_s}.
    \end{split}
\end{equation}
The last ingredient we need are the differential operators defined by their action on a helicity-$s$ scalar $\eta_s$
\begin{equation}
    \begin{split}
        \eth\eta_s\equiv m_0^A\partial_A\eta_s-s\eta_sD_Am_0^A,\\
        \bar{\eth}\eta_s\equiv \bar{m}_0^A\partial_A\eta_s+s\eta_sD_A\bar{m}_0^A.
    \end{split}
    \la{eth}
\end{equation}
These operators satisfy 
\begin{equation}
    s(\eth\eta_s)=s+1, \quad s(\bar\eth\eta_s)=s-1
\end{equation}
and
\begin{equation}\label{eq:ethbarethcomm}
    [\bar\eth,\eth]\eta_s=\frac{s}{2}R(q)\eta_s.
\end{equation}

The helicity formalism allows us to express the phase space variables as
\begin{equation}
    \begin{split}
        C_{AB}= C\bar{m}_{0A}\bar{m}_{0B}+\bar{C}m_{0A}m_{0B},\\
        J^{AB}= J\bar{m}_0^A\bar{m}_0^B+\bar{J}m_0^Am_0^B.
    \end{split}
    \label{eq:C_J}
\end{equation}
The time evolution of $q_{AB}$ \eqref{eq:puqab},  together with the gauge fixing \eqref{eq:rest} imply that the dyad is time dependent. To see this, we write
\begin{equation}
\begin{split}
    \partial_um_{0A}&=am_{0A}+b\bar{m}_{0A}\\
    \partial_u\bar{m}_{0A}&=\bar{a}\bar{m}_{0A}+\bar{b}{m}_{0A}.
\end{split}
\end{equation}
Comparing with \eqref{eq:puqab}, we see that
\begin{equation}
    \text{Re}(a)=0,\quad b=\Lambda C.
\end{equation}
On the other hand, Im$(a)$ is unconstrained, which is a reflection of the $U(1)$ redundancy introduced by the dyad formalism. We can therefore use the rotation freedom \eqref{eq:helicitytransf} to set $\text{Im}(a)=0$ in which case
\begin{equation}\label{eq:dyadevo}
    \partial_um_{0A} = \Lambda C\bar{m}_{0A}, \quad \partial_u\bar{m}_{0A} = \Lambda \bar{C}m_{0A}.
\end{equation}
The non-trivial time evolution of the dyad leads to the following non-vanishing commutation relations among differential operators
\begin{equation}
[\partial_u,\eth]\eta_s=\Lambda(- C\bar{\eth}+s\bar\eth C)\eta_s,\quad [\partial_u,\bar\eth]\eta_s=\Lambda(- \bar{C}{\eth}-s\eth \bar{C})\eta_s.
    \la{pucomm}
\end{equation}
Moreover, we can recast the fundamental brackets \eqref{eq:diracbracket} as 
\begin{equation}\label{eq:helicitybrackets}
    \begin{split}
        \{\bar{J}(\iota),C(\iota')\}&=\frac{\kappa^2}{12\Lambda^2}\partial_{u'}\delta(\iota,\iota'),\\
        \{{J}(\iota),\bar{C}(\iota')\}&=\frac{\kappa^2}{12\Lambda^2}\partial_{u'}\delta(\iota,\iota'),\\
        \{C,C\}=\{C,\bar{C}\}&=\{J,J\}=\{J,\bar{J}\}=0.
        \end{split}
\end{equation}
Notice that, in its  helicity scalar form, the phase space field $J$ commutes with itself, contrary to the tensorial case \eqref{eq:diracbracket}.

\subsection{Weyl scalars and Bondi quantities}\label{subsec:bondiweyldictionary}

In this section, we derive expressions for the Weyl scalars~\eqref{eq:WeylNP} in the Bondi gauge and relate them to the tensorial quantities introduced in Section~\ref{sec:bs}. 

The large-$r$ expansion of the null tetrad \eqref{eq:nptetrad} takes the form
\begin{equation}\label{eq:tetradexpansion}
    \begin{split}
        n&=\left(1+\frac{1}{16r^2}C_{AB}C^{AB}+\mathcal{O}(r^{-4})\right)\partial_u \\
        &+\left(\Lambda r^2-\frac14R(q)
        -\frac{\Lambda}{8}C_{AB}C^{AB}+\frac Mr+\mathcal{O}(r^{-2})\right)\partial_r\\
        &+\left(\frac{U_2^A}{r^2}+\frac{U_3^A}{r^3}+\mathcal{O}(r^{-4})\right)\partial_A,\\
        m^A&=m_0^A-\frac{1}{2r}C^{A}{}_{B}m_0^B+\mathcal{O}(r^{-2}),
    \end{split}
\end{equation}
while that of the Weyl scalars is 
\begin{equation}\label{eq:weylscalars}
    \begin{split}
        \Psi_0&
        =\frac{1}{r^5}\mathcal{E}_{AB}m_0^Am_0^B+\mathcal{O}(r^{-6}) ,
        \\
        \Psi_1&
        =\frac{1}
{r^4}\mathcal{P}_Am_{0}^A+\mathcal{O}(r^{-5}),
\\
        \Psi_2&
        =\frac{1}{r^3}(\mathcal{M}+i\tilde{\mathcal{M}})+\mathcal{O}(r^{-4}),
        \\
        \Psi_3&
        =\frac{1}{r^2}\mathcal{J}_A\bar{m}_{0}^A+\mathcal{O}(r^{-3}),
        \\
        \Psi_4&
        =\frac{1}{r}\mathcal{N}_{AB}\bar{m}_0^{A}\bar{m}_0^{B}+\mathcal{O}(r^{-2}).\\
    \end{split}
\end{equation}
The coefficients appearing in this expansion are \cite{Geiller:2022vto}
\begin{equation}
\label{eq:covf}
    \begin{split}
        \mathcal{E}_{AB}&=3E_{AB}-\frac{3}{16}C_{AB}C^{CD}C_{CD},\\
        \mathcal{P}_{A}&=N_A+\frac{1}{4}C_{AB}D_CC^{BC}+\frac{3}{32}D_A\left(C_{CD}C^{CD}\right),\\
        \mathcal{M}&=M+\frac{1}{16}\partial_u(C_{AB}C^{AB}),\\
        \tilde{\mathcal{M}}&=\frac{1}{4}\epsilon^A{}_CD_AD_BC^{CB}-\frac{1}{8}\epsilon^A{}_C\partial_uC_{AB}C^{CB},\\
        \mathcal J_A&=\frac12D^B(\partial_u C_{AB})+\frac14D_A R(q)-\Lambda N_A-\frac{11\Lambda}{32}D_A (C_{CD}C^{CD})
  -\frac{\Lambda}{4}C^{BC}D_B C_{CA},\\
  \mathcal N_{AB}
&=3\Lambda^2E_{AB}
  -\frac{27\Lambda^2}{16}C_{CD}C^{CD} C_{AB}
  -\frac{\Lambda}{2}R(q)C_{AB}
  +\frac12\partial_u^2 C_{AB}-\frac{3\Lambda}{2}q_{AB}C^{CD}\partial_u C_{CD}\\
&+\frac{\Lambda}{2}
  \left(
    D_A D^C C_{BC}
    +D_B D^C C_{AC}
    -q_{AB}D^C D^D C_{CD}
  \right),
  \end{split}
\end{equation}
and they transform covariantly under a subalgebra of the isometry algebra. We will therefore refer to them as \textit{covariant functionals}. 

We can compare \eqref{eq:covf} with the quantities $\{M^{\Lambda},N_A^{\Lambda},J_{AB}\}$ from \eqref{eq:lcq} which allow us to identify the relations
\begin{equation}\label{eq:BondiToCovFuncs}
    \begin{split}
   M^{\Lambda}=\mathcal{M},\quad N_A^{\Lambda}=-\frac{1}{2\Lambda}(\mathcal{J}_A-\Lambda\mathcal{P}_A), \quad J_{AB}=-\frac{1}{6\Lambda^2}\left(\mathcal{N}_{AB}+\Lambda^2\mathcal{E}_{AB}\right).
    \end{split}
\end{equation}
These relations appear accidental at first sight, but they are easily explained by introducing a tetrad  adapted to the conformal boundary $\mathscr{I}$.
The normalized, orthogonal timelike and spacelike vectors can be expressed as linear combinations of the null tetrad components \eqref{eq:nptetrad}
 \begin{equation}
        T=\frac{1}{\sqrt{2}}\left(\eta\zeta \ell+\zeta^{-1}n\right),\quad
        R=\frac{1}{\sqrt{2}}\left(\zeta\ell-\eta\zeta^{-1}n\right),
 \end{equation}
 where $\zeta$ is to be chosen such that $T$ is tangent to the  boundary. Since the boundary is defined by $\Omega=\frac{1}{r}=0$, we need to ensure that
 \begin{equation}
\lim_{r\to+\infty}r T[\Omega]=\lim_{r\to+\infty}\left(\eta\zeta+\zeta^{-1} e^{-2B}\frac{V}{2r}\right)\left(-\frac{1}{\sqrt{2}r}\right)=0.
 \end{equation}
 We see that $\zeta$ is not determined uniquely, but it is sufficient that the $\Lambda r^2$ term in $\frac{V}{r}$ is cancelled so the vector field $T$ becomes tangent asymptotically. A natural choice is 
 \begin{equation}
    \zeta^2=-\eta e^{-2B}\frac{V}{2r}=|{\Lambda}|r^2+\mathcal{O}(1).
    \la{o2}
 \end{equation}
 Now we can contract the Weyl tensor with these vectors
 \begin{equation}
 \label{eq:Weyl-bdry}
     \begin{split}
         W_{RTRT}&=-(\Psi_2+\bar{\Psi}_2)=\frac{1}{r^3}\left(-2M^{\Lambda}\right)+\mathcal{O}(r^{-4}),\\
         W_{RTR\hat{m}}&=-\frac{1}{\sqrt{2}}(\zeta\Psi_1+\eta\zeta^{-1}\overline{\Psi}_3)=\frac{1}{r^3}\left(-\sqrt{\frac{|\Lambda|}{2}}\right)\left(\mathcal{P}_A-\frac{\mathcal{J}_A}{\Lambda}\right)m_0^A+\mathcal{O}(r^{-4})\\
         &=-\f1{r^3} \sqrt{2|\Lambda|}N^{(\Lambda)}_Am_0^A+\mathcal{O}(r^{-4}),\\
         W_{R \hat{\bar{m}} R \hat{\bar{m}}}&=-\frac{1}{2}\left(\zeta^2\overline{\Psi}_0+\zeta^{-2}\Psi_4\right)=\frac{1}{r^3}\left(-\frac{1}{2|\Lambda|}\right)(\mathcal{N}_{AB}+\Lambda^2\mathcal{E}_{AB})\bar{m}_{0}^A\bar{m}_{0}^B+\mathcal{O}(r^{-4})\\
         &=\frac{1}{r^3}\left(3|\Lambda|\right)J_{AB}\bar{m}_{0}^A\bar{m}_{0}^B + \mathcal{O}(r^{-4}).
     \end{split}
 \end{equation}
 We conclude that the Bondi quantities are proportional to projections of the Weyl tensor onto a tetrad adapted to $\mathscr{I}$. The boundary-adapted Weyl scalars therefore encode the same information as the holographic stress  tensor \eqref{eq:holo-st}. In the next section, we show that the Bianchi identities in (A)dS$_4$ can be recast as recursion relations similar to those obtained in asymptotically flat spacetimes in \cite{Freidel:2021qpz,Freidel:2021ytz}. 
 
\subsection{Charge evolution from the Newman--Penrose equations}
\label{sec:NPevolution}
 
In this section we derive the evolution equations of the Weyl scalar coefficients directly from the Newman--Penrose (NP) equations
\cite{Newman:1961qr,Mao:2019ahc,Geiller:2022vto} with non-zero cosmological constant $\Lambda\neq0$. We work to quadratic order in perturbations around a stationary, shear-free (A)dS background and show that the Bianchi identities can be put into the form of evolution equations for a tower of charges
$Q_s$ of helicity $s\geq-1$,
\begin{equation}\label{eq:preview}
  \eth_u Q_s=\eth Q_{s-1}+\frac{s+1}{2}\,C\,Q_{s-2}-\Lambda\bar\eth Q_{s+1}.
\end{equation}
To linear order in  perturbations this equation holds for all $s\geq-1$ and finite $\Lambda$. At quadratic order in perturbations and linear order in $\Lambda$, we establish it for $-1\le s\le 3$, while a similar procedure can be used to obtain the evolution equations for $s\ge4$. Intermediate results are collected in
Appendix~\ref{app:NP}.
 
\subsubsection{Conventions}
\label{subsec:NPconventions}
 
The NP formalism is usually formulated in mostly-minus signature\cite{Newman:1961qr,Newman:1962cia,Mao:2019ahc}. Passing to the signature $(-,+,+,+)$ used here, we keep vectors unchanged and compensate the change of sign of covectors with an overall sign in the definition of the spin coefficients for the null tetrad~\eqref{eq:metric_tetrad} 
\begin{equation}\label{eq:spincoeffs}
\begin{aligned}
 \kappa&=-\hat m^\mu\ell^\nu\nabla_\nu\ell_\mu, &\quad
 \sigma&=-\hat m^\mu\hat m^\nu\nabla_\nu\ell_\mu, &\quad
 \rho&=-\hat m^\mu\hat{\bar m}^\nu\nabla_\nu\ell_\mu, &\quad
 \tau&=-\hat m^\mu n^\nu\nabla_\nu\ell_\mu,\\
 \pi&=\hat{\bar m}^\mu\ell^\nu\nabla_\nu n_\mu, &
 \mu&=\hat{\bar m}^\mu\hat m^\nu\nabla_\nu n_\mu, &
 \lambda&=\hat{\bar m}^\mu\hat{\bar m}^\nu\nabla_\nu n_\mu, &
 \nu&=\hat{\bar m}^\mu n^\nu\nabla_\nu n_\mu,
\end{aligned}
\end{equation}
\begin{equation}\label{eq:spincoeffs2}
\begin{aligned}
 \epsilon&=-\tfrac12\big(n^\mu\ell^\nu\nabla_\nu\ell_\mu
   -\hat{\bar m}^\mu\ell^\nu\nabla_\nu\hat m_\mu\big), &\quad
 \gamma&=-\tfrac12\big(n^\mu n^\nu\nabla_\nu\ell_\mu
   -\hat{\bar m}^\mu n^\nu\nabla_\nu\hat m_\mu\big),\\
\b&=-\tfrac12\big(n^\mu\hat m^\nu\nabla_\nu\ell_\mu
   -\hat{\bar m}^\mu\hat m^\nu\nabla_\nu\hat m_\mu\big), & \alpha&=-\tfrac12\big(n^\mu\hat{\bar m}^\nu\nabla_\nu\ell_\mu
   -\hat{\bar m}^\mu\hat{\bar m}^\nu\nabla_\nu\hat m_\mu\big).
\end{aligned}
\end{equation}

Although the asymptotic constraints imposed by the tensorial form of Einstein equations are usually studied in the Bondi gauge~\eqref{BondiGauge}, the Newman--Penrose analysis of the same equations simplifies considerably in the Newman--Unti (NU) gauge
\cite{Newman:1962cia}, where we can impose\footnote{In the metric formalism, the NU gauge amounts to replacing the determinant condition by $g_{ru} = -1$. With $\ell=\p_r$, this condition implies $\kappa = \epsilon + \bar{\epsilon} = 0,~ \rho = \bar{\rho},~ \tau = \bar{\alpha} + \beta$. Then ${\rm Im}(\epsilon) = 0$ and $\pi = 0$ follow from a choice of tetrad.}
\begin{equation}\label{eq:gauge_choice}
 \kappa=\pi=\epsilon=0,\qquad \rho=\bar\rho,\qquad \tau=\bar\alpha+\beta,
\end{equation}
such that $\ell$ is an affinely parametrized, hypersurface-orthogonal null
geodesic congruence and $(n,\hat m,\hat{\bar m})$ are parallel transported
along it. 

The Bondi frame \eqref{eq:nptetrad} is not compatible with~\eqref{eq:gauge_choice}, but it is mapped to a NU frame satisfying these conditions by a combination of local Lorentz transformations and a reparametrization of the radial coordinate. We find that the linearized spin coefficients are unchanged after this transformation. Moreover, since the leading coefficients in $\Psi_i$ and the full radial expansion of $\Psi_0$ agree in both frames up to and including the quadratic order, the evolution equations derived in the NU frame also hold in the BS frame to this order. As these transformations leave the boundary data untouched, the phase space of Section~\ref{sec:NPscalars} is unaffected (for details, see Appendix~\ref{app:NP_gauge}).

The resulting tetrad takes the form\cite{Mao:2019ahc}
\be\label{eq:NUtetrad}
 \ell=\partial_r,\qquad n=\partial_u+U\partial_r+X^A\partial_A,\qquad
 \hat m=\omega\,\partial_r+L^A\partial_A,
\ee
where the radial coordinate here is an affine parameter along $\ell$. The normalization of the tetrad~\eqref{eq:metric_tetrad} implies $L^A\bar L_A=1$ and $L^AL_A=0$. It is convenient to introduce the directional derivatives along each basis vector
\be
D = \ell^\m \p_\m, \qquad \D = n^\m \p_\m, \qquad \d = \hat m^\m\p_\m.
\ee
In terms of the radial expansions introduced below, the boundary spin- and boost-covariant derivatives, acting on a scalar $\et$ of spin and boost weights $(s,\Delta)$, are given by\footnote{After imposing~\eqref{eq:gauge_choice}, there is still a residual freedom in the phase rotation $\hat m\rightarrow e^{i\theta}\hat m$, with $\p_r \theta =0$ in order to keep $\eps =0$. It shifts $\im\, \g_0 \rightarrow \im\, \g_0 + \frac12\p_u\th$. We can use this freedom to set $\im\, \g_0=0$, which is equivalent to the condition $\im (a) =0$ of the previous section. With this condition, the boost-covariant derivative $\eu$ takes the form given in~\eqref{eq:ethNP}.}
\be\label{eq:ethNP}
\eth\et=\left(L_1^A\p_A+2s\bar\a_1\right)\et,\qquad
 \bar\eth\et=\left(\bar L_1^A\p_A-2s\a_1\right)\et,\qquad
\eth_u\et=\left(\p_u+2\Delta\g_0\right)\et.
\ee
 
\subsubsection{Radial NP equations}
\label{subsec:NPdictionary}
 
In analogy with the expansion of the Bondi metric functions, we assume a large-$r$ expansion of the spin coefficients and tetrad components as
\begin{equation}
 \alpha=\sum_{n}r^{-n}\alpha_n(u,x^A),
\end{equation}
while for the Weyl scalars~\eqref{eq:WeylNP} we
factor out the Penrose–Sachs peeling falloff\footnote{See~\cite{Geiller:2022vto} for a discussion on the absence of logarithmic terms in the $4$-dimensional (A)dS solution space in both BS and NU gauges.} and write
\begin{equation}\label{eq:Weylexp}
\Psi_i=\sum_{k\geq0}\frac{\psi_i^k(u,x^A)}{r^{5-i+k}},
 \qquad i=0,\dots,4,
\end{equation}
with $\psi_i^k\equiv0$ for $k<0$.

We obtain expressions for the spin coefficients and tetrad fields to linear order in perturbations, in view of deriving evolution equations for the Weyl tensor components valid to quadratic order.
Integrating the linearized radial NP equations for these coefficients (Appendix~\ref{app:NP_radial}) and imposing
the non-radial ones (Appendix~\ref{app:NP_nonradial}), yields
{\allowdisplaybreaks
\bea
 \r&=-\frac1r,\la{eq:rho_r}\\
 \s&=\frac{\s_2}{r^2} +\sum_{k=0}^{\infty}\frac{\psi_0^k}{(k+2)}\frac{1}{r^{k+4}},\\
 \t&=\sum_{k=0}^{\infty}\frac{\psi_1^k}{(k+2)}\frac{1}{r^{k+3}},\\
 \a&= \frac{\a_1}r +\frac{\bar\a_1\bar\s_2}{r^2} +\sum_{k=0}^{\infty}
 \frac{\bar\a_1\bar\psi_0^k}{(k+2)(k+3)}\frac{1}{r^{k+4}},\\
 \b&= -\frac{\bar\a_1}r -\frac{\a_1\s_2}{r^2} -\sum_{k=0}^{\infty}\frac{\a_1\psi_0^{k}}{(k+2)(k+3)}\frac{1}{r^{k+4}}+\sum_{k=0}^{\infty}
 \frac{\psi_1^k}{(k+2)}\frac{1}{r^{k+3}},\\
 \m&=\L r+\frac{\m_1}r
 +\sum_{k=0}^{\infty}
 \frac{\psi_2^k}{(k+1)}\frac{1}{r^{k+2}},\\
 \l&=\L\bar\s_2 +\frac{\eu\bar\s_2}r
 -\frac{\m_1\bar\s_2}{r^2}-\L\sum_{k=0}^{\infty}
 \frac{\bar\psi_0^k}{(k+1)(k+2)}\frac{1}{r^{k+2}} -\sum_{k=0}^{\infty}\frac{\m_1\bar\psi_0^k}{(k+2)(k+3)}\frac{1}{r^{k+4}},\\
 \g&=-\L r+\g_0 +\sum_{k=0}^{\infty}\frac{\psi_2^k}{(k+2)}\frac{1}{r^{k+2}} -\sum_{k=0}^{\infty}\frac{\a_1\psi_1^k-\bar\a_1\bar\psi_1^k}
 {(k+2)(k+3)}\frac{1}{r^{k+3}},\\
 \n&=2\left(\eb\g_0
    -\L\eth\bar\s_2\right) +\sum_{k=0}^{\infty}\frac{(k+2)\psi_3^k-\L\bar\psi_1^k}{(k+1)(k+2)}\frac{1}{r^{k+1}} -\sum_{k=0}^{\infty}\frac{\m_1\bar\psi_1^k}{(k+2)(k+3)}\frac{1}{r^{k+3}}, \la{nu}\\[3ex]
U&=\L r^2
     -2\g_0r + \m_1 + \sum_{k=0}^{\infty}
     \frac{\psi_2^k+\bar\psi_2^k}{(k+1)(k+2)}\frac{1}{r^{k+1}},\\
 \om&=\frac{\eb\s_2}{r} + \sum_{k=0}^{\infty}\frac{\psi_1^k}{(k+1)(k+2)}\frac{1}{r^{k+2}},\\
 L^A&=\frac{L_1^A}{r}
    -
    \frac{\s_2\bar L_1^A}{r^2} - \sum_{k=0}^{\infty}\frac{\bar L_1^A\psi_0^k}{(k+2)(k+3)}\frac{1}{r^{k+4}},\\
 X^A&=-\sum_{k=0}^{\infty}\frac{L_1^A\bar\psi_1^k+\bar L_1^A\psi_1^k}{(k+2)(k+3)}\frac{1}{r^{k+3}},\la{eq:XA_r}
\eea
}where we retained all radial orders. In the expressions above, the zeroth order integration parameters $L^A_1$, $\alpha_1$ and $\mu_1$, together with the first order variable $\gamma_0$ are related to the boundary dyad as
\begin{equation}\label{eq:dictionary}
\begin{gathered}
 L_1^A=m_0^A,\qquad \alpha_1=-\tfrac12 D_A\bar m_0^A,\qquad \gamma_0=\tfrac14\partial_u\ln\sqrt{{\rm det
 }(q)},
\end{gathered}
\end{equation}
while $\s_2$ is identified with the shear as $\s_2=\tfrac12 C$. In deriving \eqref{eq:rho_r}-\eqref{nu}, we first solved the linearized radial equations for $\rho$, $\sigma$ and $\tau$. We then used the gauge condition~\eqref{eq:gauge_choice} to decouple and solve the equations for $\alpha$ and $\beta$. These solutions determine $\gamma$ completely. Furthermore, to linear order, the radial equation for $\mu$ decouples and determines $\mu$, which can then be substituted into the linearized equation for $\lambda$ and $\nu$. Here $\l_1$, $\nu_0$, $U_0$ and $\omega_1$ were fixed by the non-radial NP equations~\cite{Mao:2019ahc} (see also Appendix \ref{app:NP_nonradial}).

The radial equations for Weyl scalars (eqs.~(78)--(81) of \cite{Mao:2019ahc}) form a single
family,
\begin{equation}\label{eq:fam}
 D\Psi_i-(5-i)\rho\Psi_i=\big(\bar\delta-2s_{i-1}\alpha\big)\Psi_{i-1}
 -(i-1)\lambda\Psi_{i-2},\qquad i=1,\dots,4,
\end{equation}
where $s_i=2-i$ is the spin weight of $\Psi_i$. Inserting the radial solutions above and matching powers of $r$ gives the recursion
\be\label{eq:recursion}
 k\psi_i^k=-\eb\psi_{i-1}^{k-1}+\mathcal R_i^k,
 \qquad 1\le i\le4,\quad k\geq1,
\ee
with the quadratic source $\mathcal R_i^k$ given in~\eqref{eq:Rsource}. We note that $\mathcal{R}_i^{0} = 0$ and $\mathcal{R}_i^{1} = (i - 1) \Lambda \bar{\sigma}_2 \psi_{i - 2}^0$. At
linear order the recursion is solved by
\begin{equation}\label{eq:lin_radial}
 \psi_i^k\big|_{\rm lin}=\frac{(-1)^p\,(k-p)!}{k!}\eb^{\,p}\,
 \psi_{i-p}^{k-p},\qquad p=\min(i,k),
\end{equation}
which can be inserted back in the expression for the quadratic source. As a result, all subleading Weyl coefficients are determined by the leading ones
$\psi_i^0$ and by the tower $\psi_0^k$. Of the leading coefficients,
$\im\, \psi_2^0$, $\psi_3^0$ and $\psi_4^0$ are further fixed by the
non-radial equations~\eqref{eq:psi20}--\eqref{eq:psi40}.
 
\subsubsection{Bianchi identities}
\label{subsec:NPevolution}
 
The evolution equations for the Weyl scalars (eqs.~(95)--(98) of \cite{Mao:2019ahc}) can
likewise be written as one family,
\beq\la{eq:family}
\D\Psi_i=\left(\d+2s_{i+1}\bar\a\right)\Psi_{i+1}
+i\,\n\Psi_{i-1}+\left[2s_i\g-(i+1)\m\right]\Psi_i
+3(i-2)\t\Psi_{i+1}+(3-i)\s\Psi_{i+2},
\eeq
with $i=0,\ldots,3$. Inserting the radial solutions for the spin coefficients and reading off the coefficient of
$r^{-(5-i+k)}$ gives
\beq
\eth_u\psi_i^k=\eth\psi_{i+1}^k
+(k+1)\Lambda\,\psi_i^{k+1}
+(k+3-2i)\,\m_1\psi_i^{k-1}
+(3-i)\,\s_2\,\psi_{i+2}^k
+\mathcal S_i^k,
\label{eq:evolution}
\eeq
with $\eth_u\psi_i^k=\p_u\psi_i^k+2(k+3)\g_0\psi_i^k$~\footnote{The boost weight of the Weyl coefficient $\psi_i^k$ is $\Delta=3+k$, as $\Delta\big(\psi_i^0\big)=3$ and $\Delta(r)=1$.} and the quadratic source $\mathcal S_i^k$ given in \eqref{eq:source-nonr}. It is clear from \eqref{eq:source-nonr} that $\mathcal{S}_i^k$ is  non-vanishing only for $k > 0$. Recall that one can insert the radial linear solution~\eqref{eq:lin_radial} into quadratic terms, i.e. the last two terms on the RHS.
 
\paragraph{Linear order}

We define linear charges of spin $s\ge-2$ from the leading Weyl coefficients and the
$\Psi_0$ tower as\footnote{Note that this definition implies that all charges have boost weight $\Delta=3$.}
\begin{equation}\label{eq:chargedef}
 \psi_i^0=Q_{2-i}\quad(0\le i\le4),\qquad
 \psi_0^k=\frac{(-1)^k}{k!}\,\bar\eth^{\,k}Q_{2+k}\quad(k\geq0).
\end{equation}

By~\eqref{eq:weylscalars}, we identify the linear charges $Q_{-2},\dots,Q_{2}$ with the helicity
components of the covariant functionals $\mathcal N_{AB},\mathcal J_A,\mathcal M+i\tilde{\mathcal M},\mathcal P_A,\mathcal E_{AB}$. The radial solution~\eqref{eq:lin_radial} gives the linear dictionary
\begin{equation}\label{eq:lin_dict}
 \psi_i^k\big|_{\rm lin}=\frac{(-1)^k}{k!}\,\bar\eth^{\,k}Q_{2+k-i},
\end{equation}
which is the same linear relation found for $\L=0$.

Inserting~\eqref{eq:lin_dict} into the linear part of~\eqref{eq:evolution}, the $\mu_1$ term is cancelled by the zeroth-order commutator~\eqref{eq:zeroth_comm} $[\eth,\bar\eth^{\,k}]Q_{s-1}=k(2s-k-1)\mu_1\bar\eth^{\,k-1}Q_{s-1}$, such that one finds
\begin{equation}
 \bar\eth^{\,k}\Big[\eth_uQ_s-\eth Q_{s-1}+\Lambda\bar\eth Q_{s+1}\Big]=0,
 \qquad s\ge-1,
\end{equation}
where we also used that $\eth_u$ commutes with $\eb$ at
zeroth order by~\eqref{eq:ethu_eb}.
For $k=0$ ($-1\le s\le2$) and for $k\geq1$ ($s=k+2$) this implies\footnote{At
zeroth order the boundary metric has constant curvature, as follows from
\eqref{eq:psi30}. Expanding in spin-weighted harmonics,
$\bar\eth\,{}_sY_{\ell m}\propto\sqrt{(\ell+s)(\ell-s+1)}\;{}_{s-1}Y_{\ell m}$
with $\ell\geq|s|$, so $\bar\eth^{\,k}$ has trivial kernel on spin-$s$
fields whenever $k\le 2s$, in particular for $k=s-2$. In the local planar formulation employed below, the
corresponding angular inversions are understood with a
prescription fixing the homogeneous solutions. The global
existence and completeness of this dictionary are discussed
in Section \ref{sec:disc}.}
\begin{equation}\label{eq:lin_Q}
 \eth_uQ_s=\eth Q_{s-1}-\Lambda\bar\eth Q_{s+1},\qquad s\geq-1,
\end{equation}
valid for finite $\Lambda$.
 
\paragraph{Quadratic order}
 
The leading equations are found by setting $k=0$ in~\eqref{eq:evolution},
\be\la{eq:psi_i^0}
\eth_u\psi_i^0=\eth\psi_{i+1}^0
+(3-i)\,\s_2\,\psi_{i+2}^0 +\Lambda\,\psi_i^1, \qquad i=0,\cdots,3.
\ee

Using the exact form of the recursion~\eqref{eq:recursion} for $i\neq0$, i.e. $\psi_i^1=-\eb\psi_{i-1}^0+(i-1)\L\bar\s_2\psi_{i-2}^0$, and the definition~\eqref{eq:chargedef} of $Q_s$ for $s\le 2$, we obtain
\begin{equation}\label{eq:leading}
 \eth_uQ_s=\eth Q_{s-1}+\frac{s+1}{2}\,C\,Q_{s-2}-\Lambda\bar\eth Q_{s+1}
 +\frac{1-s}{2}\,\Lambda^2\,\bar C\,Q_{s+2},\qquad s=-1,0,1,
\end{equation}
which is valid for finite $\L$. In what follows, we work perturbatively in the cosmological constant to linear order. From the above equation it is straightforward to obtain the charge evolution~\eqref{eq:preview} for $-1\le s \le 1$. 

For $i=0$, the recursion~\eqref{eq:recursion} leaves $\psi_0^1$ undetermined. From~\eqref{eq:psi_i^0}, we recover the $s = 2$ evolution equation
\begin{equation}
    \eth_uQ_2 =\eth Q_{1}+\frac{3}{2}\,C\,Q_{0} - \Lambda \bar\eth Q_3,
\end{equation}
after using the flat space relation\footnote{Note that the linearized relation~\eqref{eq:chargedef} for $\psi_0^1$ is not modified at quadratic order for $\L=0$. This condition comes from enforcing the flat space evolution equations, i.e. $\eth_u Q_s=\eth Q_{s-1}+\frac{s+1}{2}\,C\,Q_{s-2}$, for $s=3$. The $\L$-correction to $\psi^1_0 = -\bar\eth Q_3-\Lambda\bar \sigma_2 Q_4 + \cdots$ obtained in equation \eqref{eq:psi_0^1_dict} extends the validity of~\eqref{eq:leading} at $\cO(\L^2)$ to $s=2$, provided that the charge $Q_2$ receives a corresponding non-local $\L^2$-correction.} $\psi_0^1\big|_{\Lambda=0}=-\bar\eth Q_3$ and $\psi_i^0 = Q_{2-i}$ at $\cO(\L)$.
 
The quadratic terms generated in \eqref{eq:evolution} for $i=0$, $k\geq1$, namely $s \geq 3$, can
be absorbed into a non-local quadratic completion of the dictionary
\eqref{eq:chargedef} for the higher-spin charges. We show this explicitly in the derivation of the $s=3$ charge evolution equation. We expect the higher-spin equations to follow analogously (see also \cite{Geiller:2024bgf} for a partial analysis of the $\Lambda = 0$ case). For $s=3$, using $\mathcal{S}_0^1 = -\sigma_2 \bar{\eth} \psi_1^0 - 4 \bar{\eth} \sigma_2 \psi_1^0$, equation \eqref{eq:evolution} becomes
\be\la{eq:psi_0^1}
\eth_u\psi_0^1=-\eth\eb\psi_0^0+4\m_1\psi_0^0-4\eb\s_2\psi_1^0-\s_2\eb\psi_1^0+3\s_2\psi_2^1 + 2\L \psi_0^2.
\ee

From the $s=4$ flat space equation, we obtain a charge evolution equation satisfying~\eqref{eq:preview} for $\L=0$ provided we identify\footnote{See~\eqref{eq:ethuinv} for the definition of the inverse-derivative operator $\eth_u^{-1}$, where we assume a reference cut at $u=+\infty$. This expression for the flat space $\psi_0^2$ agrees with~\cite{Geiller:2024bgf} to quadratic order if we flip the sign of spin coefficients and set $\g_0=0$, in which case e.g. $Q_{-2}=\p_u^2\bar\s_2$. With this restriction $\eth_u$ reduces to $\partial_u$ and
$\eth_u^{-1}$ to $\partial_{u,\infty}^{-1}=\int_{+\infty}^u du'$. See also the definition in~\eqref{Iu}.} (details are given in Appendix~\ref{app:weyl_ev})
\be
\psi_0^2\big|_{\L=0}=\frac12\eb^2 Q_4 + \bar \s_2\eth Q_3 + 3\eth\bar \s_2 Q_3 - \frac12 \eth_u\left(\bar \s_2 Q_4\right) + \eth_u^{-1} \cE,
\ee
where
\begin{equation}\label{eq:Edef}
 \mathcal E=\tfrac12 Q_{-2}Q_4-3\,Q_{-1}Q_3+\frac{15}{2}\,Q_0Q_2-5\,Q_1^2.
\end{equation}

For the remaining Weyl coefficients in~\eqref{eq:psi_0^1}, we use the linear map~\eqref{eq:lin_dict} to the charges inside quadratic terms and recall the uncorrected relation $\psi_0^0 = Q_2$ at $\cO(\L)$ to obtain
\be\la{eq:Lpsi_0^1}
\eth_u\psi_0^1 = -\eb\big[\eth Q_2 + 4\s_2 Q_1-\L\eb Q_4\big] + 2\L\big[\bar \s_2\eth Q_3 + 3\eth\bar \s_2 Q_3\big] - \L\eth_u(\bar \s_2 Q_4) + 2\L\eth_u^{-1} \cE,
\ee
where we used $[\eth, \bar{\eth}] Q_2 = 4 \mu_1  Q_2$ and dropped cubic order terms in perturbations. We write $\psi_0^1=-\eb Q_3+\cdots$ and use~\eqref{eq:ethu_eb} to compute the commutator 
\be
[\eth_u,\eb\,]Q_3=-2\L\left[ \bar\s_2\eth Q_3+3\eth \bar\s_2 Q_3\right],
\ee
which cancels exactly against the second term in brackets in equation~\eqref{eq:Lpsi_0^1}. We can therefore define the $\cO(\L)$ coefficient $\psi_0^1$ as
\be\la{eq:psi_0^1_dict}
\psi_0^1 = -\eb Q_3 - \L\bar \s_2 Q_4   + 2\L\eth_u^{-2} \mathcal E,
\ee
to obtain
\be
\eb\left[\eth_u Q_3-\eth Q_2 - 4\s_2 Q_1+\L\eb Q_4\right]=0,
\ee
thereby extending the validity of the charge evolution equations~\eqref{eq:preview} to $s=3$. Note that this $\L$-correction to $\psi_0^1$ will proliferate to the relation between the Weyl tensor components and leading charges as $\mathcal{O}(\Lambda^2)$ corrections if we insert it back into \eqref{eq:psi_i^0}.

Altogether, we find, to quadratic order in perturbations and linear order in $\Lambda$, that the evolution equations for the leading Weyl scalar coefficients and the first two terms of the $\psi_0^k$ tower are equivalent to the recursion relations
\begin{equation}\label{eq:quad_charge}
\eth_uQ_s=\eth Q_{s-1}+\frac{s+1}{2}\,C\,Q_{s-2}
 -\Lambda\,\bar\eth Q_{s+1}\,,\qquad -1\le s\le3\,.
\end{equation}
We stress that the restrictions $\partial_u\ln\sqrt{{\rm det}(q)}=0$ ($\g_0=0$) and $\bar C=0$ ($\bar\s_2=0$) were not necessary for this derivation, although both conditions are used in the rest of the paper. In what follows, we assume that~\eqref{eq:quad_charge} holds for all $s\geq-1$ and study its solutions to \textit{linear} order in $\Lambda$.

\subsection{Summary of phase space restrictions and canonical brackets}\la{sec:PS-rest}

The phase space variables used in the rest of the paper, together with their associated bracket, follow from the restrictions we have imposed on the phase space, which we summarize below. In Section \ref{sec:bs} we assumed the falloff conditions on the metric functions
\begin{equation}
    \begin{split}
        B &= \mathcal{O}(r^{-2}),\\
        U^A &=\mathcal{O}(r^{-2}).
    \end{split}
\end{equation}
In particular, we chose to set the free data $B_0=0=U_0^A$. This amounted to fixing the metric on the boundary $\mathscr{I}$ to
\begin{equation}
    d\hat{s}^2=2\Lambda du^2+q_{AB}dx^Adx^B.
\end{equation}
Einstein's equations allow for generic functions $q_{AB}=q_{AB}(u,x^A)$. We further restricted to fixed area metrics on cuts of $\mathscr{I}$, namely
\begin{equation}\label{l}
    l=\frac{1}{2}q^{AB}\partial_uq_{AB}=0\iff\partial_u\sqrt{{\rm det}(q)}=0.
\end{equation}
Equivalently, the evolution of $q_{AB}$ along $\mathscr{I}$ is determined purely by the shear. The latter restriction, together with an internal gauge-fixing for the dyad,  sets the leading spin coefficient
\begin{equation}\label{eq:noexpansioncoeff}
    \gamma_0=0.
\end{equation}
In deriving the recursion relations for $Q_k$ \eqref{eq:quad_charge}, upon complexification of the NP quantities, we set the leading spin coefficient 
\begin{equation}\label{eq:nosigmabar}
    \bar{\sigma}_{2}=0.
\end{equation}
The restrictions \eqref{eq:noexpansioncoeff} and \eqref{eq:nosigmabar} force a simple algebraic relationship between $Q_{-2}$ and $\bar{Q}_2$. The non-radial equations \cite{Mao:2019ahc}  imply that the leading spin coefficients $\nu_0=\lambda_0=0$, see Appendix \ref{app:NP_nonradial}. Therefore, we have
\begin{equation}
Q_{-2}=\Lambda^2\bar{Q}_2\implies-3\Lambda^2\bar{J}=Q_{-2}.    
\label{Q-2}
\end{equation}

For the remaining helicity shear component, we consider instead configurations with
\be
C=0\qquad {\rm for}~u<0,
\la{C0}
\ee
and arbitrary non-vanishing $C(\iota)$ for $u\geq0$. We choose to define the charges and specify initial conditions for the dual parameters on the reference cut $u=0$. Clearly, there is physically nothing special about this specific cut and all our expressions in the following can be generalized to an arbitrary finite cut $u=\alpha$. 
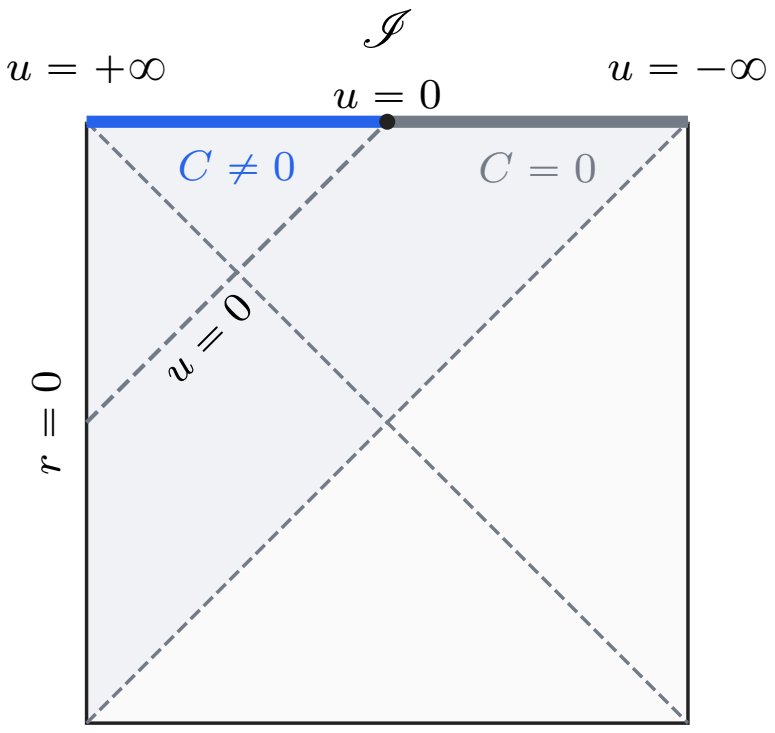
\begin{figure}[!htbp]
    \centering
    \captionsetup{font=small}
    \captionsetup[subfigure]{font=footnotesize}
    \definecolor{figtwoblue}{HTML}{2563EB}
    \definecolor{figtwogrey}{HTML}{737B87}
    \definecolor{figtwoadsgrey}{HTML}{78808E}
    \definecolor{figtwooutline}{HTML}{222222}
    \definecolor{figtwopale}{HTML}{C2C8D0}
    \definecolor{figtwodsfill}{HTML}{FAFAFA}
    \definecolor{figtwodsshade}{HTML}{F0F2F5}
    \definecolor{figtwoadsfill}{HTML}{F7F7F7}
    \begin{subfigure}[t]{0.45\textwidth}
        \centering
        \begin{tikzpicture}[
            x=1bp,y=1bp,
            every node/.style={font=\normalfont\scriptsize,
                              inner sep=0pt, outer sep=0pt},
            line cap=butt,
            dsnull/.style={draw=figtwogrey,line width=.65bp,
                           dash pattern=on 2.41bp off 1.04bp}
        ]
            \path[use as bounding box] (-28,-1.5) rectangle (140.76,128);
            \coordinate (BL) at (0,0);
            \coordinate (BR) at (112.76,0);
            \coordinate (TL) at (0,112.76);
            \coordinate (TR) at (112.76,112.76);
            \coordinate (T) at (56.38,112.76);
            \coordinate (L) at (0,56.38);

            \fill[figtwodsfill] (BL) rectangle (TR);
            \fill[figtwodsshade] (BL) -- (TR) -- (TL) -- cycle;
            \draw[figtwooutline,line width=.65bp]
                (TL) -- (BL) -- (BR) -- (TR);

            \draw[dsnull] (BL) -- (TR);
            \draw[dsnull] (TL) -- (BR);
            \draw[figtwogrey,line width=.78bp,
                  dash pattern=on 2.9bp off 1.25bp]
                (L) -- (T)
                node[pos=.34,sloped,below=2.2bp,text=black] {$u=0$};

            \draw[figtwoblue,line width=2.28bp] (TL) -- (T);
            \draw[figtwogrey,line width=2.28bp] (T) -- (TR);
            \fill[figtwooutline] (T) circle[radius=1.5bp];

            \node[above=7bp] at (TL) {$u=+\infty$};
            \node[above=2.6bp] at (T) {$u=0$};
            \node[above=7bp] at (TR) {$u=-\infty$};
            \node[text=figtwoblue] at (28.19,104.1) {$C\neq 0$};
            \node[text=figtwogrey] at (84.57,104.1) {$C=0$};
            \node[above=14bp,font=\normalfont\footnotesize]
    at (T) {$\scri$};
            \node[rotate=90] at (-7.5,56.38) {$r=0$};
        \end{tikzpicture}
        \caption{Penrose diagram of de Sitter spacetime, where
        the condition $C=0$ for $u<0$ restricts the shear
        deformation to one portion of the spacelike
        conformal boundary.}
        \label{fig:dS_boundary}
    \end{subfigure}
    \hfill
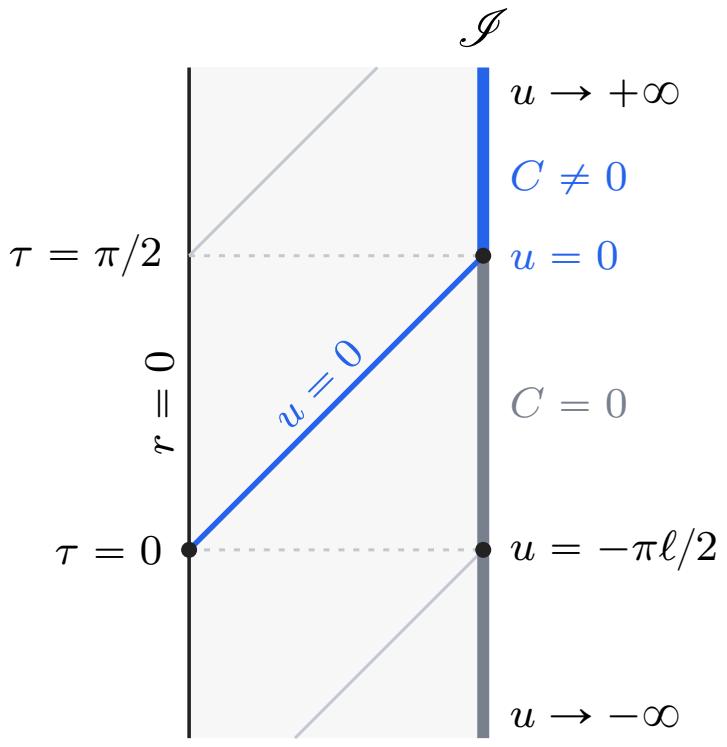
    \begin{subfigure}[t]{0.48\textwidth}
        \centering
        \begin{tikzpicture}[
            x=1bp,y=1bp,
            every node/.style={font=\normalfont\scriptsize,
                              inner sep=0pt,outer sep=0pt},
            line cap=butt,
            adscut/.style={draw=figtwopale,line width=.56bp,
                          dash pattern=on 1.12bp off 1.68bp}
        ]
            \path[use as bounding box] (-44,-1.5) rectangle (122,128);
            \coordinate (O) at (0,35.30);
            \coordinate (B) at (55.15,35.30);
            \coordinate (A) at (0,90.45);
            \coordinate (U) at (55.15,90.45);

            \fill[figtwoadsfill] (0,0) rectangle (55.15,125.74);
            \draw[figtwooutline,line width=.67bp]
                (0,0) -- (0,125.74);

            \draw[adscut] (O) -- (B);
            \draw[adscut] (A) -- (U);
            \draw[figtwopale,line width=.56bp]
                (A) -- (35.29,125.74);
            \draw[figtwopale,line width=.56bp]
                (19.85,0) -- (B);

            \draw[figtwoadsgrey,line width=2.24bp] (55.15,0) -- (U);
            \draw[figtwoblue,line width=2.24bp] (U) -- (55.15,125.74);
            \draw[figtwoblue,line width=1.01bp]
                (O) -- (U)
                node[midway,sloped,above=2.4bp,text=figtwoblue] {$u=0$};

            \foreach \p in {O,B,U}
                \fill[figtwooutline] (\p) circle[radius=1.5bp];

            \node[anchor=east] at (-5,90.45) {$\tau=\pi/2$};
            \node[anchor=east] at (-5,35.30) {$\tau=0$};
            \node[rotate=90] at (-5.5,62.88) {$r=0$};
            \node[above=4bp,font=\normalfont\footnotesize]
    at (55.15,125.74) {$\scri$};

            \node[anchor=west] at (60.15,120.9) {$u\to+\infty$};
            \node[anchor=west,text=figtwoblue] at (60.15,105.1) {$C\neq 0$};
            \node[anchor=west,text=figtwoblue] at (60.15,90.45) {$u=0$};
            \node[anchor=west,text=figtwoadsgrey] at (60.15,62.88) {$C=0$};
            \node[anchor=west] at (60.15,35.30) {$u=-\pi\ell/2$};
            \node[anchor=west] at (60.15,4.0) {$u\to-\infty$};
        \end{tikzpicture}
        \caption{Penrose diagram of global AdS on its universal cover,
where $\tau\in\mathbb{R}$ denotes the dimensionless global time and $\ell$ is the AdS radius. The outgoing null cone emitted from the origin at $\tau=0$ reaches the timelike conformal boundary $\scri$ at $\tau=\pi/2$. On the boundary, the Bondi retarded time is related to the global time by
$u=\ell(\tau-\pi/2)$. The grey and blue portions of
$\scri$ correspond, respectively, to the regions
where $C=0$ and where $C$ is allowed to be nonvanishing.}
        \label{fig:AdS_boundary}
    \end{subfigure}
    \caption{Geometrical interpretation of the phase space
    restriction $C=0$ for $u<0$ in asymptotically (A)dS
    spacetimes. The grey and blue portions of the conformal
    boundary correspond, respectively, to the regions where
    $C$ vanishes and where it is allowed to be nonvanishing.
    The reference cut $u=0$ separates these two regions.}
    \label{fig:AdS_dS_boundary_conditions}
\end{figure}

For a nonvanishing cosmological constant, the physical interpretation of the condition \eqref{C0} is particularly transparent in view of the relation between the asymptotic shear and the $u$-dependence of the boundary metric \eqref{eq:puqab}. In asymptotically de Sitter spacetimes, since future infinity is spacelike, this restriction should  be understood as a spatial support condition on the asymptotic data, localizing the corresponding shear deformation on one side of a chosen cut of the conformal boundary. 
Furthermore, whenever the past end of the Bondi conformal frame, $u\to-\infty$, admits a smooth conformal completion to a point, the absence of shear deformations in a neighbourhood of this endpoint can be motivated by regularity considerations. This restriction may allow a smooth extension of the boundary geometry across the added point, although it does not guarantee regularity of the full asymptotic gravitational data, as illustrated by the Schwarzschild–de Sitter solution (see also the discussion in footnote \ref{foot}). 
When a retarded description in terms of a localized bulk source is available, it can additionally be motivated by requiring the absence of pre-existing shear perturbations before the activation of the source.

In asymptotically AdS spacetime, $u$ is a time coordinate on the timelike boundary and imposing $C_{AB}=0$ for $u<0$ amounts to imposing standard Dirichlet boundary conditions for $u < 0$. From a boundary point of view, allowing for a dynamical boundary metric for $u \geq 0$ amounts to coupling the boundary stress tensor to a dynamical source. This situation is rather unusual from the AdS/CFT perspective, although it may fit into a more general framework for holographic defect CFTs \cite{AlmheiriEtAl2020PageCurve,Chen:2020uac}. Note that in neither case does the absence of shear imply that of all gravitational excitations, since independent Coulombic and subleading curvature data may remain nonvanishing.

Since there is a second specific cut that will enter our charge construction, namely the cut $u=+\infty$ where boundary conditions for the charges are specified, it will be convenient to
 introduce the operator 
 \be
\pa_{u,\alpha}^{-n}f(u)  \equiv \int_{\alpha}^{u} d u_1 \int_{\alpha}^{u_1} d u_2 \cdots \int_{\alpha}^{u_{n-1}} d u_n f(u_n),
\la{Iu}
 \ee
defined with respect to an arbitrary base point  $\alpha$. For identities where the base point takes the specific value $\alpha=0$ we will simply adopt the notation $\p_u^{-1}$ to avoid clutter.

With these specifications for the asymptotic shear behaviour, the relations \eqref{Q-2} and \eqref{eq:helicitybrackets} yield the final form of symplectic bracket that will be used throughout the paper\footnote{We are assuming $Q_{-2}$ has support away from the $u = 0$ cut, otherwise the first bracket in \eqref{eq:fundamentalbracket} receives an additional contribution that ensures its vanishing at $u = 0$.}
\begin{equation}\label{eq:fundamentalbracket}
    \begin{split}
        \{\partial_u^{-1}C(\iota),Q_{-2}(\iota')\}&=\frac{\kappa^2}{4}\delta(\iota,\iota'),\\
        \{\partial_u^{-1}C(\iota),\partial_u^{-1}C(\iota')\}&=\{Q_{-2}(\iota),Q_{-2}(\iota')\}=0,
    \end{split}
\end{equation}
while the symplectic form is given by
 \begin{equation}
    \Omega^\Lambda=\delta \Theta^\Lambda = -\frac{4}{\kappa^2} \int_{\scri_{\geq 0}} \delta Q_{-2} \wedge \delta \left(\p_u^{-1} C\right),
    \la{Omega-rest}
\end{equation}
where we denote $\int_{\scri_{\geq 0}}\equiv\int_0^{\infty}du\int_S$. 
The restriction of the original symplectic structure to
the chiral sector is in general presymplectic. In the
following, we work with its reduced canonical sector,
parametrized by $\p_u^{-1}C$ and $Q_{-2}$, treating any
remaining independent boundary data not entering
\eqref{Omega-rest} as fixed data or presymplectic null
directions.

An important subtlety concerns the flat limit of the restricted
phase space. The restriction $\bar C=0$ at non-vanishing
$\Lambda$ is compatible with a non-zero $Q_{-2}$, which is
related to an independent component of the holographic stress
tensor through \eqref{Q-2}. In contrast, in asymptotically flat
spacetimes, $Q_{-2}=\frac12\p_u^2\bar C$, so that imposing
$\bar C=0$ directly on the flat space radiative phase space
would imply $Q_{-2}=0$.

The flat limit considered in our canonical construction is
instead taken at fixed phase space variables $(C,Q_{-2})$,
for which the symplectic structure \eqref{Omega-rest} remains
finite. In this limit the asymptotically flat negative-helicity
radiative data are reconstructed from the appropriately
rescaled holographic stress tensor according to the matching
prescription
\begin{equation}
\label{eq:redefJC}
    -3\Lambda^2\bar J
    \xrightarrow{\Lambda\to0}
    \frac12\p_u^2\bar C_{\rm AFS}.
\end{equation}
In particular, $\bar C_{\rm AFS}$ is not the direct limit of the finite-$\Lambda$ shear
component $\bar C$, namely $
\bar C_{\mathrm{AFS}}
\neq
\lim_{\Lambda\to0}\bar C$.
This prescription defines a contraction of the reduced canonical
phase space and its symmetry algebra. Whether it can be realized
as a smooth flat limit of families of bulk gravitational
solutions satisfying our boundary conditions requires a
separate investigation, in particular because the large-radius
and small-$\Lambda$ limits need not commute \cite{Navarro:2026rna,Lowe:2026dad}.

\section{Master Charge, Dual Recursion and Representation Theorem}\la{sec:MC}

In this section we construct a master charge parameterized by a tower of functions on the conformal boundary. We obtain a tower of dual recursion relations satisfied by these parameters by requiring that the flux of the master charge be expressed entirely
in terms of the fundamental phase space data.
This allows us to construct a finite tower of higher-spin charges by  evaluating the master charge for parameters that solve the dual evolution equations
subject to appropriate initial conditions. At the same time, the on-shell master charge can be identified with a Noether charge generating canonical transformations on the gravitational phase space. We use this canonical action to prove a representation theorem for a $\Lambda$-deformed algebroid bracket associated with the $\cL_\Lambda w_{1+\infty}$ symmetry. We start by reviewing this construction in the flat case, following the  analysis of \cite{Cresto:2024fhd,Cresto:2024mne}. We then extend this construction to the $\Lambda\neq 0$ case.

\subsection{Review of the flat case}\la{sec:flatMC}

In the flat $\Lambda=0$ case, the higher-spin charge aspects introduced in \cite{Freidel:2021ytz} satisfy the  following recursive relations 
\bea
\p_u Q_{-1}&=\eth Q_{-2},
\cr
\p_u Q_n&=\eth Q_{n-1}+\f{(n+1)}{2} C Q_{n-2}\,,\quad \forall n\geq0,
\la{NRrec-0}
\eea
with $Q_{-2}=\f12 \p_u N$ given by the $u$-derivative of the Bondi News. We recall that, in the flat case, the helicity-scalar versions of the shear and news tensors are related by $N=\p_u \bar C$. The {\it master charge} is defined by smearing these aspects with $u$-dependent dual parameters $T_n(u,z,\bz)$ living on $\scri^+$ and summing over all spins
\be
 \cQ[T](u)\equiv\f{8}{\kappa^2} \sum_{n=-1}^\infty \int_S T_n(u,z,\bz) Q_n(u,z,\bz).
 \la{cQ0}
\ee
Requiring that \eqref{cQ0} is conserved on a non-radiative cut defined by the condition
\be
Q_{-2}=0,
\la{NR0}
\ee
yields the dual recursion equations
\be
    \partial_uT_n =\eth T_{n+1}
 -\frac{(n+3)}{2}CT_{n+2},\qquad n\geq-1.
 \la{puT0}
\ee
Imposing the boundary condition $\cQ[T](+\infty)=0$, the recursion relations \eqref{NRrec-0}, \eqref{puT0} allow us to rewrite the master charge \eqref{cQ0} as
\bea
 \cQ[T](u)&=\f{8}{\kappa^2} \sum_{n=-1}^\infty \p_{u,\infty}^{-1}\int_S \left(\p_u T_n(u,z,\bz) Q_n(u,z,\bz)
 +T_n(u,z,\bz) \p_uQ_n(u,z,\bz)
 \right)
 \cr
 &=\f{8}{\kappa^2} \p_{u,\infty}^{-1} \int_S\left( T_{-1} \eth Q_{-2}+\f12T_{0}C Q_{-2}\right).
 \la{cQ0-2}
\eea

The renormalized spin-$s$ charge constructed in \cite{Freidel:2021ytz} can be recovered from \eqref{cQ0-2} by plugging in the solutions to \eqref{puT0} obtained in an expansion in powers of $C$
\be
T_n=T_n^{(0)}+T_n^{(1)}+\mathcal{O}(C^2),
\ee
with initial conditions given by \cite{Cresto:2024fhd,Cresto:2024mne}
\bea
T^{(0)}_s(u=0,z,\bar z)&=\tau_s(z,\bar z),
\cr
T^{(0)}_n(u=0,z,\bar z)&=0,\quad   \forall n\neq s
\cr
T^{(1)}_n(u=0,z,\bar z)&=0,\quad \forall n.
\la{ini-0}
\eea
Explicitly, the initial conditions \eqref{ini-0} yield the solutions
\bea
T^{(0)}_n(\tau)&=\frac{u^{s-n}}{(s-n)!}\eth^{s-n}\tau_s, \quad -1\leq n\leq s,
\cr
T_n^{(1)}(\tau)
&= -\frac{1}{2}\sum_{k=0}^{s-n-2}(n+k+3)
   \eth^k(\p_{u}^{-1})^{k+1}
   \bigl(C T^{(0)}_{n+k+2}\bigr),
\quad  -1\leq n\leq s-2.
\la{Tn-0}
\eea
Substituting these into \eqref{cQ0-2} and evaluating it at the cut $u=-\infty$, we obtain  the spin-$s$ charge up to quadratic order in the fields
\bea
\cQ_s[\tau]&=\f12\f{8}{\kappa^2}\int_{S}\tau_s \eth^{s+2}\int_{-\infty}^{+\infty}  du  \f{(-)^{s+1}u^s}{s!} N
\cr
&-\f14 \f{8}{\kappa^2} \sum_{\ell=0}^{s} \int_{\scri} 
(-)^{\ell+1} (\ell+1) \eth^{s-\ell}\tau_s (\p_{u}^{-1})^{\ell-1} \left(C  \f{u^{s-\ell}}{(s-\ell)!} \right )
\eth^{\ell} N.
\la{Qs-0}
\eea
In the first line above, we recognize the (sub)$^s$-leading soft graviton operator
\begin{equation}
    \mathcal{G}_s^{-}(z,\bz) = -\frac{4\pi i^s}{\kappa s!} \int du u^s N(u,z,\bz),
    \la{Gs}
\end{equation}
 which agrees exactly with the conformal primary gravitons constructed from Mellin transforms of asymptotic gravitons of negative helicity \cite{Pasterski:2017kqt,Pate:2019lpp,Guevara:2019ypd,Himwich:2021dau} and (up to normalization) with the renormalized linear spin-$s$ charge of \cite{Freidel:2021ytz}. The quadratic contribution in the second line does not correspond exactly to the expression for the renormalized charges derived in \cite{Freidel:2021ytz}. In fact, as first pointed out in \cite{Geiller:2024bgf} and then formalized in \cite{Cresto:2024mne}  (see also  \cite{Kmec:2024nmu} for a twistor space perspective), the original renormalization procedure introduced in  \cite{Freidel:2021ytz} needs to be augmented by the inclusion of additional terms in order for the charges to be conserved on non-radiative cuts beyond the linear order  in $C$. These extra terms recombine with the original ones and yield exactly the expression in the last line of \eqref{Qs-0}. This can be easily seen by integrating over $\scri$ the expression (6.29) in \cite{Geiller:2024bgf} and using the fall-off condition of the news as $u\to\pm\infty$; see \cite{Pranzetti:2026pdg} for an explicit derivation and further clarification on the different renormalization procedures in the literature.

The master charge \eqref{cQ0-2} evaluated at $u=-\infty$ represents the Noether charge given by the
(holomorphic)
Ashtekar--Streubel symplectic potential \cite{Ashtekar:1981bq} and induces the shear transformation \cite{Cresto:2024mne}
\be
\d_TC&=-2 \eth^2T_{0} +2T_{1} \eth C+  3C\eth T_{1}+ T_{0}\p_{u}C
-\f32 T_2 C^2,
\la{dTC-0}
\ee
via the canonical bracket of \eqref{cQ0-2} with $C$. As a final consistency check, using the dual parameter solutions \eqref{Tn-0}, it is straightforward to verify that the linear action
\bea
\d_TC\left. \right|_{\rm lin.} &=-2 \eth^2T^{(1)}_{0} +2T^{(0)}_{1} \eth C+  3C\eth T^{(0)}_{1}+ T^{(0)}_{0}\p_{u} C
\eea
reproduces exactly the action of the quadratic contribution of \eqref{Qs-0} on the shear computed in \cite{Freidel:2021ytz}. Explicitly, for a given spin-$s$ charge, this action can be expressed in terms of the $\tau_s$ parameter as
\bea
\label{eq:lin-C-flat}
\d_{\tau_s}C\left. \right|_{\rm lin.} &=
 \sum_{\ell=0}^{s-2}(\ell+3) \eth^{\ell+2}\left[\eth^{s-\ell-2}\tau_s(\p_{u}^{-1})^{\ell+1} \left(C
 \f{u^{s-\ell-2}}{(s-\ell-2)!} \right)\right]
\cr
&+2\f{u^{s-1}}{(s-1)!} \eth^{s-1}\tau_s \eth C+  3C\f{u^{s-1}}{(s-1)!} \eth^{s}\tau_s+ \f{u^{s}}{s!} \eth^{s}\tau_s \p_{u} C
\eea
using
the Leibniz rule from pseudo-differential calculus  \cite{Gelfand-Dickey, Adler, DickeyB, Bakas:1989um, Bonora:1994fq} 
\be \la{Leibn2}
\pa_{u}^{\alpha}\left( \frac{u ^k}{k!} C(u )\right)
= \sum_{n=0}^{k} \frac{(\alpha)_n}{n!}\frac{u ^{(k-n)}}{(k-n)!}\pa_{u}^{\alpha -n }C(u ) 
= \frac{1}{k!}(\hat\Delta + \alpha - 1)_{k} \p_{u }^{\alpha - k}C(u )
\,,\quad \forall~ k\geq 0\,,\alpha\in \Z.
\ee 
Here  we defined
\begin{equation}
    \hat\Delta = 1 + u  \p_u,
    \label{delta-u}
\end{equation}
while $(x)_n = x(x - 1)...(x - n + 1)$ is the falling factorial. 
The action \eqref{eq:lin-C-flat} can be further expressed as
\bea
\label{eq:lin-int-flat}
\d_{\tau_s}C\left. \right|_{\rm lin.} 
&=
 \sum_{\ell=0}^{s-2 }
  \sum_{n=0}^{\ell+2 }
 \f{(\ell+3) (\hat\Delta -\ell- 2)_{s-\ell-2} }{(s-\ell-2)!} 
 \f{(\ell+2)!}{n!(\ell+2-n)!}
\left[\eth^{s-n}\tau_s
 \eth^n(\p_{u}^{-1})^{s-1} 
 C\right]
\cr
&+2\f{u^{s-1}}{(s-1)!} \eth^{s-1}\tau_s \eth C+  3C\f{u^{s-1}}{(s-1)!} \eth^{s}\tau_s+ \f{u^{s}}{s!} \eth^{s}\tau_s \p_{u} C
\cr
&=
\sum_{n=0}^{s}
(n+1)\binom{\hat\Delta+2}{s-n}
\eth^{s-n}\tau_s
 \eth^n(\p_{u}^{-1})^{s-1} 
 C
 \cr
& -
\eth^{s}\tau_s\binom{\hat\Delta}{s} (\p_{u}^{-1})^{s-1} 
 C
 -
2
\left( \eth^{s-1}\tau_s \eth +\eth^{s}\tau_s 
\right)
 \binom{\hat\Delta-1}{s-1}(\p_{u}^{-1})^{s-1} 
 C
  \cr
&+2\f{u^{s-1}}{(s-1)!} \eth^{s-1}\tau_s \eth C+  3C\f{u^{s-1}}{(s-1)!} \eth^{s}\tau_s+ \f{u^{s}}{s!} \eth^{s}\tau_s \p_{u} C.
\eea
Finally, using the identities
\bea
\binom{\hat\Delta}{s}\left(\partial_{u}^{-1}\right)^{s-1}C(u)
&=
\frac{u^{s-1}}{(s-1)!}C(u)+\frac{u^s}{s!} \p_u C(u),
\\
\binom{\hat\Delta-1}{s-1}
\left(\partial_{u}^{-1}\right)^{s-1}
C(u)
&=
\frac{u^{\,s-1}}{(s-1)!}\,C(u),
\eea
we can simplify \eqref{eq:lin-int-flat} to 
\bea
\d_{\tau_s}C\left. \right|_{\rm lin.} 
&=
\sum_{n=0}^{s}
(n+1)\binom{\hat\Delta+2}{s-n}
\eth^{s-n}\tau_s
 \eth^n(\p_{u}^{-1})^{s-1} 
 C,
 \la{flat-hsa}
\eea
which coincides with the expected action of the spin-$s$ quadratic charge on $C$ \cite{Himwich:2021dau,Freidel:2021ytz}.

Having recovered the explicit expression of the higher spin charges to quadratic order in terms of the celestial ($u$-independent) parameters $\tau_s$, and their action on the shear, it follows from \cite{Himwich:2021dau,Freidel:2021ytz} that the master charge \eqref{cQ0-2} evaluated on the solutions \eqref{Tn-0} provides a canonical representation of the $\cL w_{1+\infty}$ asymptotic symmetry algebra
\be
 \{\cQ_s[\tau], \cQ_{s'}[\tau'] \} = -\cQ_{s+ s' - 1}[(s+1) \tau_s \eth\tau'_{s'}-(s' + 1) \tau'_{s'} \eth  \tau_s ].
 \la{w1infty}
\ee

It was pointed out in \cite{Cresto:2024fhd} that the full realization of this infinite dimensional algebra is tied to the topology of the celestial sphere corresponding to the cylinder $S=\C/\{0\}$ (the sphere with two points removed). For other topologies such as $S=S^2$ (the global sphere) and $S=\C$ (the sphere with one point removed) one obtains different sub-algebras of $\cL w_{1+\infty}$. These restrictions come from the observation that  inclusion of supertranslations enforces the wedge condition $\eth^{s+2} \tau_s=0$ on the dual parameters in order for the Jacobi identity to be satisfied---see \cite{Pranzetti:2026pdg} for the role of the wedge condition in the mixed-helicity sector. This led \cite{Cresto:2024fhd,Cresto:2024mne} to propose a more general symmetry algebra defined on any Riemann surface $S$ by a  shifted Schouten--Nijenhuis graded Lie bracket. In terms of the dual $u$-dependent parameters, this bracket takes the form
\be
[T',T]^C_s\equiv\sum_{n=0}^{s+1}(n+1)(T'_n(\cD T)_{s-n}-T_n(\cD T')_{s-n}),
\la{Cbra}
\ee
where the  covariant derivative 
\be
(\cD T)_s\equiv\eth T_{s+1}-\f{(s+3)}2 CT_{s+2}
\ee
encodes the effects of a non-vanishing shear $C$ at the cut $S$. Furthermore, it was shown in \cite{Cresto:2024fhd,Cresto:2024mne} that the spin $s$ equips the space of parameters with a graded structure
\be
\mathsf V(\scri)\equiv\bigoplus_{s=-1}^\infty \mathsf V_s.
\ee
Elements of $\mathsf V (\scri)$ are denoted by $T$, with $(T)_s\equiv T_s$ its grade $s$ element. The inclusion map $\iota: \mathsf V_s \to \mathsf V(\scri)$ sends the $T_s$ element to the series $\iota(T_s)=(0,\dots,0,T_s,0,\dots)$.

In terms of its components, the bracket \eqref{Cbra} can  be written as
\be
[\iota(T'_q),\iota(T_p)]^C_{s=p+q-1}\equiv (q+1)T'_q(\cD T)_{p-1} -(p+1)T_p(\cD T')_{q-1},
\la{C-bra-s}
\ee
which, for $C=0$, reproduces the $\cL w_{1+\infty}$ bracket. 
The   $C$-bracket \eqref{Cbra} suffers from a Jacobi anomaly which is proportional to the variation \eqref{dTC-0}. Therefore, the covariant wedge condition $\d_TC=0$ guarantees that the $C$-bracket is a well-defined Lie algebra bracket. Imposing this condition implies that the shear  is a functional constant which plays the role of a background structure. In order to overcome this restriction, the authors of \cite{Cresto:2024mne} employed 
the algebroid bracket \cite{Barnich:2010xq}
\be
\lbr T',T \rbr_s\equiv  [T',T]^C_s+(\d_T T')_s-(\d_{T'}T)_s\,,\quad s\geq -1,
\la{dbra}
\ee
and showed that the transformation \eqref{dTC-0} realizes the corresponding algebroid action
\be
[ \d_{T'}, \d_T ]C=-\d_{\lbr T',T \rbr} C
\la{C-rep}
\ee
on shell of the dual parameter evolution equations
\be
\p_uT_s=(\cD T)_s\,,\quad s\geq0.
\ee
Furthermore, they proved that the property \eqref{C-rep} implies that the Lie algebroid bracket \eqref{dbra} satisfies the Jacobi identity without any additional restrictions.

We therefore see that the Lie algebroid bracket \eqref{dbra} is a useful algebraic tool to describe the asymptotic symmetry content of AFS. Later on in Section \ref{sec:lambda-bracket}, we extend these results to the case of a non-vanishing cosmological constant. In particular, we will introduce a $\Lambda$-deformation of \eqref{dTC-0} and \eqref{dbra} such that the representation theorem \eqref{C-rep} continues to hold.

\subsection{Master charge and dual recursion relations for $\Lambda\neq0$}\label{subsec:MCDR}

In this section, we show that the construction of the higher-spin charges in AFS reviewed in Section \ref{sec:flatMC} generalizes to (A)dS. 

Our starting point will again be the all orders large-$r$ expansion of the Bianchi identities for the Weyl scalars. As discussed in 
Section \ref{sec:NP}, at $\Lambda\neq0$, these can be recast as a tower of recursion relations for arbitrary spin charges  
\bea
\p_u Q_{-1}&=\eth Q_{-2}-\Lambda\bar \eth Q_{0},
\cr
\p_u Q_n&=\eth Q_{n-1}+\f{(n+1)}{2} C Q_{n-2}-\Lambda\bar \eth Q_{n+1},\quad \forall n\geq0,
\la{NRrec}
\eea
where now $Q_{-2}$ is no longer simply given by the time derivative of the news field, but is instead a transverse component of the holographic stress tensor, see \eqref{Q-2}. Following the construction in the asymptotically flat case, we define the 
master charge 
\be
 \cQ^\Lambda[T](u)\equiv \f{8}{\kappa^2} \sum_{n=-1}^\infty \int_S T_n(u,z,\bz) Q_n(u,z,\bz),
 \la{cQ}
\ee
where the dual parameters $T_n$ now live on the conformal boundary $\scri$  of asymptotically locally (A)dS$_4$ spacetimes.

We determine the evolution of the dual parameters by requiring that the flux of the master charge \eqref{cQ} be expressed entirely in terms of the fundamental phase space data $(Q_{-2},\partial_u^{-1}C)$ and the dual parameters. 
This requirement is satisfied provided that the dual parameters satisfy the evolution equations adjoint to the hierarchy \eqref{NRrec}, yielding the dual recursion relations
\bea
 \partial_uT_{-1} &=\eth T_{0}
 -CT_{1},
 \cr
    \partial_uT_n &=\eth T_{n+1}
 -\frac{(n+3)}{2}CT_{n+2}-\Lambda\bar \eth T_{n-1},\qquad n\geq 0.
 \la{puT}
\eea
  In particular, the master charge is conserved on any non-radiative cut, defined by $Q_{-2}=0$. We emphasize, however, that the existence of such a cut is not required for the derivation of the dual recursion relations or for the subsequent construction of the charges.

Employing  \eqref{NRrec}, \eqref{puT} and the boundary condition 
\be
\cQ^\Lambda[T](+\infty)=0,
\la{bcQ}
\ee
the master charge  on a generic $u$-cut of $\scri$ takes again the form
\be
 \cQ^\Lambda[T](u)=\f{8}{\kappa^2} \p_{u,\infty}^{-1} \int_S\left( T_{-1} \eth Q_{-2}+\f12T_{0}C Q_{-2}\right),
 \la{QL0}
 \ee
but  with $T_{-1} ,T_0$ now determined via  \eqref{puT}. Comparing this with the expression of the symplectic potential on $\scri$ in the helicity scalar form obtained in Section \ref{sec:PS-rest}, we can express the master charge at the cut $u=0$  as the
 Noether charge\footnote{Within the covariant phase space formalism, $I_{\d_T}$ denotes the field space interior product along the gravitational phase space vector field $\d_T$  generated by the symmetry parameters $T_n$.
} 
\be
\cQ^\Lambda[T]=\lim_{u\to 0} \cQ^\Lambda[T](u)=-\f{4}{\kappa^2} \int_{\scri_{\geq 0}} Q_{-2} \delta^\Lambda_T (\p_u^{-1} C)
=I_{\d_T}\Theta^\Lambda.
\la{eq:nc}
\ee
This charge generates the canonical action
 \be
  \delta^\Lambda_T (\p_u^{-1} C)
  =\{\cQ^\Lambda[T], \p_u^{-1} C \}= -2\eth T_{-1}+ T_{0}C.
  \la{dTuC}
 \ee
The commutators \eqref{pucomm} and \eqref{puT} then allow us to obtain the canonical action on the shear 
\bea
 \d^\Lambda_T C&=  \p_u\d_T (\p_u^{-1} C) 
 \cr
 &=-2[\p_u,\eth]T_{-1}-2 \eth\p_u T_{-1}+\p_u T_{0} C+T_{0}\p_u C
 \cr
 &=\Lambda (C \bar \eth T_{-1}
 -2 T_{-1} \bar \eth C)
 -2 \eth(\eth T_0-CT_1)
 +C\eth T_1
 -\f32 C^2T_2
+ T_{0}\p_u C.
 \la{dTC}
\eea
The first two terms on the RHS correct the flat space transformation of the shear \eqref{dTC-0} by $\Lambda$-dependent terms arising due to the curved spacetime background.


We conclude this section with a clarification on the boundary
conditions \eqref{C0} and \eqref{bcQ}.
We examine first the preservation of the phase space restriction
\eqref{C0} under the canonical transformations generated by the
master charge. On the portion of the conformal boundary $u\leq 0$,
where $C=0$, assuming smoothness at the reference cut, the angular
derivative operators reduce to $\eth=\p$ and
$\bar{\eth}=\bar{\p}$. The transformation \eqref{dTC} then
reduces to
\begin{equation}
    \delta_T^\Lambda C=-2\p^2 T_0,
\end{equation}
while the dual recursion relations \eqref{puT} become
\begin{align}
    \p_u T_{-1}&=\p T_0,\\
    \p_u T_n&=\p T_{n+1}
    -\Lambda\bar{\p}T_{n-1},\qquad n\geq 0.
\end{align}
Introducing the quantities
\begin{equation}
    W_n:=\p^{n+2}T_n,\qquad n\geq -1,
\end{equation}
these equations imply
\begin{align}
    \p_u W_{-1}&=W_0,\\
    \p_u W_n&=W_{n+1}
    -\Lambda\p\bar{\p}W_{n-1},\qquad n\geq 0.
\end{align}
Since this is a homogeneous system of evolution equations for
the $W_n$, the wedge conditions imposed on the reference cut,
\begin{equation}
    \left.\p^{n+2}T_n\right|_{u=0}=0,
    \qquad n\geq -1,
\end{equation}
propagate throughout the shear-free portion of the conformal
boundary, order by order in the perturbative expansion.
In particular, together with \eqref{dTuC}, they imply
\begin{equation}
    \left.\delta_T^\Lambda C\right|_{u\leq 0}=0,
    \qquad
    \left.\delta_T^\Lambda(\p_u^{-1}C)
    \right|_{u\leq 0}=0.
\end{equation}
For the initial conditions \eqref{ini-1} and \eqref{ini-2},
these constraints reduce to the familiar wedge condition
\begin{equation}
    \p^{s+2}\tau_s=0.
\end{equation}
The restriction to the wedge subalgebra therefore has a twofold
motivation. On the algebraic side, it ensures closure of the
space of symmetry parameters under the $\Lambda$-deformed
bracket \eqref{Lbra} evaluated on the reference cut, consistently
with the role of the covariant wedge condition in the flat space
construction of \cite{Cresto:2024fhd,Cresto:2024mne}.
On the geometric side, it ensures that the higher-spin
transformations preserve the shear-free region of the conformal
boundary and the reference boundary metric.

A sufficient condition for the convergence of the flux integral
in \eqref{QL0} is that $Q_{-2}$, together with its angular
derivatives, belongs to the Schwartz space provided that the shear and the dual
parameters grow at most polynomially in $u$.  The boundary condition \eqref{bcQ}  on the other hand doesn't follow from the Schwartz condition on $Q_{-2}$ and must therefore be
imposed independently. Within the perturbative regime considered here, the rapid decay
of $Q_{-2}$ towards $u=+\infty$ is preserved by the hard
higher-spin transformations \eqref{dsQ}, since inverse time
derivatives with integration base point at $u=+\infty$,
$\p_{u,\infty}^{-n}$, ordinary derivatives and multiplication
by powers of $u$ preserve this fall-off behaviour. 

The Schwartz condition was assumed in the AFS construction of the higher-spin charges \cite{Freidel:2021ytz, Freidel:2022skz} and physically amounts to the restriction that all gravitational perturbations are wavepackets localized in retarded time. We see no reason why similar wavepackets cannot be physically constructed in asymptotically (A)dS$_4$ spacetimes and indeed, such constructions have explicitly appeared, mostly for non-gravitational perturbations, in a large body of literature on flat space limits of AdS/CFT starting with \cite{Susskind1999FlatSpace,GaryGiddingsPenedones2009,GaryGiddings2009FlatSpace}. By no means do we claim that our setup is generic, as illustrated by the simple case of Schwarzschild-de Sitter.\footnote{\la{foot}
Schwarzschild–de Sitter provides an instructive example of this distinction. Its induced boundary metric in the Bondi conformal frame coincides with that of pure de Sitter, namely $q=du^2/\ell^2+d\Omega^2$, and hence the intrinsic boundary geometry admits a conformal compactification to the round three-sphere by adding the two points corresponding to $u=\pm\infty$. Nevertheless, the Coulombic Weyl coefficient remains nonvanishing, $\psi_2^{0}=-M$, throughout the conformal
boundary. For nonzero mass, the rescaled Weyl curvature becomes singular at the two added points in the spherical conformal frame, obstructing a smooth conformal completion of the full spacetime. This is consistent with the distinction drawn in \cite{Ashtekar:2014zsa} between globally asymptotically de Sitter spacetimes, for which $\mathscr I\simeq S^3$, and asymptotically Schwarzschild–de Sitter spacetimes, for which $\mathscr I\simeq S^2\times\mathbb R$. Requiring regularity of the full gravitational data at the two endpoints of the Bondi conformal frame therefore constitutes an additional restriction on the gravitational phase space. The vanishing of the charges may therefore follow from global regularity only under additional assumptions on their conformal transformation properties and on the gravitational data. }
We leave an investigation of whether the Schwartz condition is necessary for the construction of the higher spin charges in asymptotically maximally symmetric spacetimes to future work. At least in AFS, recent encounters of the $w_{1+\infty}$ algebra also in the presence of logarithmic tails \cite{Banerjee:2026keq} suggest that it may in fact not be. Finally, we recall from the analysis in Section \ref{sec:NPevolution} that setting $\bar{C} = 0$ is also not necessary (at least for $s \leq 3$) in the construction to the leading perturbative order in $\Lambda$. It remains to be seen if this condition, which can only be imposed upon complexifying spacetime,\footnote{This is very natural in twistor constructions of self-dual gravity \cite{Mason:1991rf}.} can be lifted at finite $\Lambda$.


\subsection{Higher-spin symmetries for $\Lambda \neq 0$}
\label{sec:hssym}

In this section, we show that the master charge \eqref{QL0} gives rise to a tower of higher spin charges in constant curvature backgrounds. Generalizing the flat space construction of \cite{Freidel:2021ytz, Cresto:2024mne} reviewed in section \ref{sec:flatMC}, we will show that these can be obtained by solving the $\Lambda$-corrected dual recursion relations subject to appropriate initial data for $T_{-1}$ and $T_{0}$. We will construct perturbative solutions to these equations to linear order in $\Lambda$ and $C$. 

We start by introducing the notation
\begin{equation}
    T_{n} = T_n^{(0,0)} + \Lambda T_n^{(1,0)} + T_n^{(0,1)} + \Lambda T_n^{(1,1)} + \mathcal{O}(\Lambda^2, C^2),
\end{equation}
where the first two terms solve \eqref{puT} with $C = 0$, while the last two terms represent the correction to linear order in $C$. It will be convenient to further define the $\mathcal{O}(C^0)$ $\Lambda$-corrected dual parameter
\begin{equation}
  T_n^{\Lambda(0)} \equiv  T_n^{(0,0)} + \Lambda T_n^{(1,0)} + \mathcal{O}(\Lambda^2)
\end{equation}
and the $\mathcal{O}(C)$ $\Lambda$-corrected dual parameter
\begin{equation}
  T_n^{\Lambda(1)} \equiv  T_n^{(0,1)} + \Lambda T_n^{(1,1)} + \mathcal{O}(\Lambda^2).
\end{equation}

 One notable difference with respect to the flat case is the fact that the boundary metric is now time-dependent and related to the shear through \eqref{eq:puqab}. 
Therefore, the angular derivative operators $\eth, \bar \eth$ are in general both time- and field-dependent. In order to account for this new feature, it will  be convenient  to expand them  around a boundary reference cut equipped with a flat metric. We take this cut to be at $u=0$, which is where we impose the initial conditions for the dual parameters (see below). Thus, $\eth(u=0)=\p, \bar \eth(u=0)=\bar\p$ and 
\be
 \eth(u)-\p=\int_0^udu'\partial_{u'}\eth(u').
\ee
Using the first commutator in \eqref{pucomm}, we can write angular derivative action as
\be
\eth\eta_s
=\p\eta_s-\Lambda(\p_{u}^{-1} C)\bar \eth\eta_s
+s\Lambda\bar \eth(\p_{u}^{-1} C)\eta_s+\cO(\Lambda^2,C^2).
\la{ethu}
\ee
On the other hand, working in the restricted phase space of Section \ref{sec:PS-rest}, where $l=0, \bar C=0$,  implies that $\bar\eth$ is time-independent and field-independent and hence
\be
\bar \eth\eta_s
=\bar\p\eta_s.
\la{barethu}
\ee
We can then plug the expansions \eqref{ethu}, \eqref{barethu} into the evolution equations \eqref{puT} to obtain
for $n>-1$
\begin{subequations}
\begin{align}
\p_u  T_n^{(0,0)}&=\p T_{n+1}^{(0,0)}, \la{Tn00}
\\
\p_u  T_n^{(0,1)}&=\p T_{n+1}^{(0,1)}-\frac{(n+3)}{2}CT_{n+2}^{(0,0)}, 
\la{Tn01}
\\
\p_u  T_n^{(1,0)}&=\p T_{n+1}^{(1,0)}-\db T_{n-1}^{(0,0)},
\la{Tn10}
\\
\p_u  T_n^{(1,1)}&=\p T_{n+1}^{(1,1)}-\db T_{n-1}^{(0,1)}-\frac{(n+3)}{2}CT_{n+2}^{(1,0)}
-(\p_{u}^{-1} C)\db T_{n+1}^{(0,0)}-(n+1)\db(\p_{u}^{-1} C)T_{n+1}^{(0,0)}. 
\la{Tn11}
\end{align}
\end{subequations}
At the bottom of the tower, $T_{-2}=0$ and
\begin{subequations}
\begin{align}
\p_u  T_{-1}^{(0,0)}&=\p T_0^{(0,0)},
&\p_u  T_{-1}^{(0,1)}&=\p T_0^{(0,1)}-CT_1^{(0,0)},
\la{T-10}
\\
\p_u  T_{-1}^{(1,0)}&=\p T_0^{(1,0)},
&\p_u  T_{-1}^{(1,1)}&=\p T_0^{(1,1)}-CT_1^{(1,0)}-(\p_{u}^{-1} C)\db T_0^{(0,0)}.
\la{T-11}
\end{align}
\end{subequations}

\subsubsection{Solving the dual recursion relations}
\label{sec:drr}

We start by solving the $\mathcal{O}(C^0)$  dual recursion relations. Iterating \eqref{puT}, we can express the solution in terms of $T_s^{\Lambda(0)}$ as
\begin{equation}
\label{eq:dsol0}
\begin{split}
    T_n^{\Lambda(0)} &= \p_{u}^{-1}\partial T_{n+1}^{\Lambda(0)} - \Lambda \p_{u}^{-1}\bar{\partial} T_{n-1}^{\Lambda(0)}\\
    &= (\p_{u}^{-1}\partial)^{s-n} T_s^{\Lambda(0)} -\Lambda (s - n) (\p_{u}^{-1}\partial)^{s - n + 1} \p_{u}^{-1} \bar{\partial} T_{s}^{\Lambda(0)} + \mathcal{O}(\Lambda^2),
    \end{split}
\end{equation}
 where $T_s^{\Lambda(0)}$ are subject to 
\begin{equation}
\label{eq:top-data}
    \begin{split}
    \p_u T_{s+1}^{\Lambda(0)} &= - \Lambda \bar{\partial} T_s^{\Lambda(0)}, \\
    \p_u T_s^{\Lambda(0)} &= \partial T_{s+1}^{\Lambda(0)} - \Lambda \bar{\partial} T_{s - 1}^{\Lambda(0)}.
    \end{split}
\end{equation}
Following the flat space analysis reviewed in Section \ref{sec:flatMC}, we again employ the initial conditions
\begin{equation}
\begin{split}
    T_{s}^{\Lambda(0)}(0,z,\bar z) &= \tau_s(z,\bz) ,\\
    T^{\Lambda(0)}_n(0,z,\bar z) &= 0,\qquad   \forall n \neq s.
\la{ini-1}
    \end{split}
\end{equation}
However, unlike in the flat space case, the $\Lambda$ correction to the dual recursion relations gives rise to $\mathcal{O}(\Lambda)$ corrections to $T_s^{\Lambda (0)}$ and $T_{s+1}^{\Lambda(0)}$ away from $u = 0$.
These take the form
\begin{equation}
\label{eq:lin-bc-d}
\begin{split}
T_{s+1}^{\Lambda(0)}(u,z,\bar z) &= -\Lambda u \bar{\p} \tau_s,\\
     T_s^{\Lambda(0)}(u, z, \bar{z}) &= \tau_s - \Lambda (\p_{u}^{-1})^2 \partial \bar{\partial} T_s^{\Lambda(0)} - \Lambda \p_{u}^{-1}\bar{\partial} T_{s - 1}^{\Lambda(0)} =\tau_s -\Lambda u^2 \bar{\partial} \partial \tau_s + \mathcal{O}(\Lambda^2).\\
     \end{split}
\end{equation}
Substituting \eqref{eq:lin-bc-d} into \eqref{eq:dsol0}, we obtain
\begin{equation}
\label{eq:drs-lin}
T_n^{\Lambda(0)} = \frac{u^{s - n}}{(s - n)!} \partial^{s - n}\tau_s  -\Lambda (s - n + 2)\frac{u^{s - n +2}}{(s - n + 2)!} \partial^{s - n +1} \bar{\partial} \tau_s + \mathcal{O}(\Lambda^2),
\quad 0\leq n\leq s+1.
\end{equation}
The bottom component is
\be
T_{-1}^{\Lambda(0)} =
\frac{u^{s +1}}{(s +1)!} \partial^{s +1}\tau_s
-\Lambda \f{(s+2)}{(s+3)!} u^{s+3}\p^{s+2}\bar \p \tau_s.
\la{T-1L}
\ee
Note that \eqref{T-1L} cannot be simply obtained by setting $n = -1$ in \eqref{eq:drs-lin} because that equation assumes $T_{n - 1} \neq 0$ which fails to hold for $n = -1$ since $T_{-2} = 0$.
At $\Lambda = 0$, we recover the first equation in \eqref{Tn-0}.

At $\mathcal{O}(C)$ and to linear order in $\Lambda$, we find that the solution to the recursion relations \eqref{Tn10} and \eqref{Tn11} for $-1\leq n\leq s-1$ can be written as
\begin{equation}
\begin{split}
    T_n^{\Lambda (1)} 
    &= (\p_{u}^{-1}\partial)^{s - n} T_s^{\Lambda(1)} -\Lambda \sum_{k = 0}^{s - n - 1}\p^k (\p_{u}^{-1})^{k+1}\left[(\p_{u}^{-1}C \bar{\partial} +(n+k+1) \bar{\p} \p_{u}^{-1}C)  T_{n+k+1}^{(0,0)}\right] \\
    &- \Lambda \sum_{k = 0}^{s - n - 1} 
(\p_{u}^{-1}\partial)^k(\p_{u}^{-1}\bar{\partial}) T_{n - 1 + k}^{(0,1)} - \frac{1}{2}\sum_{k = 0}^{s - n - 1}(n+3 + k)(\p_{u}^{-1}\partial)^k \p_{u}^{-1}(C T_{n+2+k}^{\Lambda(0)}),
    \end{split}
\end{equation}
where we recall that $T_{n}$ has helicity $-n$. 
The linear in $C$ component at $\Lambda = 0$ was given in \eqref{Tn-0}
\begin{equation}
\label{eq:q-ds}
    T_{n}^{(0,1)} = -\frac{1}{2}\sum_{k = 0}^{s - n - 2}(n+3 + k)(\p_{u}^{-1}\partial)^k \p_{u}^{-1}(C T_{n+2+k}^{(0,0)}),
\end{equation}
where the sum terminates at $k = s - n - 2$ because
\begin{equation}
    T_{s - 1}^{(0,1)} = -\f{(s+2)}2 \p_{u}^{-1}(C T_{s+1}^{(0,0)}) = 0,
\end{equation}
using the flat space boundary condition \eqref{eq:lin-bc-d}. 
Furthermore, imposing the initial conditions
\begin{equation}
\begin{split}
    T_n^{\Lambda (1)}(0, z, \bz) &= 0, \quad \forall n,
    \la{ini-2}
    \end{split}
\end{equation}
the $\mathcal{O}(C, \Lambda)$ solution to the dual recursion relations becomes
\begin{equation}
\label{eq:T11l}
    \begin{split}
    T_n^{(1,1)} 
    &=  - \sum_{k = 0}^{s - n - 1}\p^k (\p_{u}^{-1})^{k+1}\left[(\p_{u}^{-1}C \bar{\partial} + (n+k+1) \bar{\p} \p_{u}^{-1}C) T_{n+k+1}^{(0,0)}\right] \\
    &- \sum_{k = 0}^{s - n - 1} 
(\p_{u}^{-1}\partial)^k(\p_{u}^{-1}\bar{\partial}) T_{n - 1 + k}^{(0,1)} - \frac{1}{2}\sum_{k = 0}^{s - n - 1}(n+3 + k)(\p_{u}^{-1}\partial)^k \p_{u}^{-1}(C T_{n+2+k}^{(1,0)}).
    \end{split}
\end{equation}

We finally simplify each term using \eqref{eq:drs-lin} and \eqref{eq:q-ds}. We will repeatedly use the identity
\begin{equation}
    \p_{u}^{-n}[u^{\alpha} f(u)] = \p_u^{-n} (\hat\Delta - 1)_{\alpha} \p_u^{-\alpha} f(u) = (\hat\Delta - 1 - n)_{\alpha} \p_u^{-\alpha - n}f(u).
\end{equation}
We detail the steps involved in this simplification in Appendix \ref{app:drr} and simply quote the result
\begin{equation}
\begin{split}
 2 T_{n}^{(1,1)} &=  - 2\sum_{k = 0}^{s - n - 1}\left( \begin{matrix}\hat\Delta - k - 2\\
    s - n - k - 1 \end{matrix} \right) \p^k \left(((\p_{u}^{-1})^{s - n + 1}C \bar{\p}+( n + 1 + k)(\p_{u}^{-1})^{s - n +1} \bar{\p}C) \p^{s - n  - k-1}\tau_s\right)\\
 &+\sum_{k = 0}^{s - n - 1} (n+2+k)(k+1) \left(\begin{matrix}
        \hat\Delta - 3 - k\\
        s - n - k - 1
    \end{matrix} \right) \bar{\p} \p^k (\p^{s - n - 1 - k} \tau_s (\p_{u}^{-1})^{s - n + 1}C)\\
    &+ \sum_{k = 0}^{s - n - 1}(n+3 + k)(s - n  - k)\left(\begin{matrix}
        \hat\Delta - k - 2\\
        s - n - k
    \end{matrix} \right)\p^k \left( (\p_{u}^{-1})^{s - n + 1}C \p^{s - n - 1 - k}\bar{\p}\tau_s\right), \quad n \geq 0.
    \end{split}
    \la{T11n}
\end{equation}
For $n = -1$, the summation leading to the middle line above includes one less term due to the fact that $T_{-2}^{(0,1)} = 0$, as discussed in Appendix \ref{app:drr}.
Putting everything together, the $\mathcal{O}(C)$ solutions to the dual recursion relations take the form 
\begin{equation}
\begin{split}
    T^{\Lambda(1)}_n &= -\frac{1}{2}\sum_{k = 0}^{s - n - 2}(n+3 + k)\left( \begin{matrix}\hat\Delta - k - 2\\
    s - n - k - 2 \end{matrix} \right)\partial^k ((\p_u^{-1})^{s-n-1}C  \partial^{s - n-2-k}\tau_s)
    \\
    &- \Lambda \sum_{k = 0}^{s - n - 1}\left( \begin{matrix}\hat\Delta - k - 2\\
    s - n - k - 1 \end{matrix} \right) \p^k \left(((\p_{u}^{-1})^{s - n + 1}C \bar{\p}+( n + 1 + k)(\p_{u}^{-1})^{s - n +1} \bar{\p}C) \p^{s - n  - k-1}\tau_s\right)\\
 &+ \frac{\Lambda}{2}\sum_{k = 0}^{s - n - 1} (n+2+k)(k+1) \left(\begin{matrix}
        \hat\Delta - 3 - k\\
        s - n - k - 1
    \end{matrix} \right) \bar{\p} \p^k (\p^{s - n - 1 - k} \tau_s (\p_{u}^{-1})^{s - n + 1}C)\\
    &+ \frac{\Lambda}{2}\sum_{k = 0}^{s - n - 1}(n+3 + k)(s - n  - k)\left(\begin{matrix}
        \hat\Delta - k - 2\\
        s - n - k
    \end{matrix} \right)\p^k \left( (\p_{u}^{-1})^{s - n + 1}C \p^{s - n - 1 - k}\bar{\p}\tau_s\right), \quad n \geq 0 
    \la{T1nL}
    \end{split}
\end{equation}
 and 
\begin{equation}
\begin{split}
    T^{\Lambda(1)}_{-1} &=  -\frac{1}{2}\sum_{k = 0}^{s  - 1}(2 + k)\left( \begin{matrix}\hat\Delta - k - 2\\
    s  - k - 1 \end{matrix} \right)\partial^k ((\p_u^{-1})^{s} C  \partial^{s -1 -k}\tau_s) \\
    &- \Lambda \sum_{k = 0}^{s}\left( \begin{matrix}\hat\Delta - k - 2\\
    s - k \end{matrix} \right) \p^{k} \left(((\p_{u}^{-1})^{s + 2}C \bar{\p}+ k(\p_{u}^{-1})^{s +2} \bar{\p}C) \p^{s  - k}\tau_s\right)\\
 &+ \frac{\Lambda}{2}\sum_{k = 0}^{s} (1+k) k \left(\begin{matrix}
        \hat\Delta - 3 - k\\
        s - k 
    \end{matrix} \right) \bar{\p} \p^{k} (\p^{s - k} \tau_s (\p_{u}^{-1})^{s+2} C)\\
    &+ \frac{\Lambda}{2} \sum_{k = 0}^{s}(2 + k)(s +1  - k)\left(\begin{matrix}
        \hat\Delta - k - 2\\
        s +1 - k
    \end{matrix} \right)\p^{k} \left( (\p_{u}^{-1})^{s+2}C \p^{s - k}\bar{\p}\tau_s\right).
    \la{T-1}
    \end{split}
\end{equation}

\subsubsection{Higher-spin symmetry action on $C$}
\label{sec:hsact}

The solutions to the dual recursion relations constructed in section \ref{sec:drr} can be used to obtain the transformation of the boundary data. In this section we consider the transformation of the shear $C$ under the higher-spin symmetries generated by \eqref{QL0}. 

Starting with \eqref{dTuC} and using \eqref{ethu} to express $\eth$ in terms of $\p$ we obtain
\begin{equation}
    \delta_T^{\Lambda} (\p_u^{-1}C) = -2 \p T_{-1} + 2 \Lambda \p_u^{-1} C \bar{\p} T_{-1} - 2 \Lambda \p_u^{-1}\bar{\p} C T_{-1} + T_0 C.
\end{equation}
The $\Lambda = 0$ action was obtained in \cite{Freidel:2021ytz} and reviewed in Section \ref{sec:flatMC}, so we will focus on the correction at linear order in $\Lambda$ and $C$
\begin{equation}
\label{eq:partial-act}
\begin{split}
    \delta_T^{\Lambda} (\p_u^{-1}C) \left. \right|_{\mathcal{O}(\Lambda C)} &= -2 \Lambda \p T_{-1}^{(1,1)} + 2\Lambda \p_u^{-1}C \bar{\p} T_{-1}^{(0,0)} - 2 \Lambda \p_u^{-1} \bar{\p} C T_{-1}^{(0,0)} + \Lambda T_0^{(1,0)} C.
    \end{split}
\end{equation}
We can then substitute \eqref{T-1} into the first term and \eqref{eq:drs-lin}, \eqref{T-1L} into the remaining terms. Just as in the $\Lambda = 0$ case, the role of the last three terms in \eqref{eq:partial-act} is to extend the sums appearing in the first term to $k = -1$. We spell out the details of this computation in Appendix \ref{app:hsact}. The result is 
\begin{equation}
\begin{split}
     \delta_{s}^{\Lambda} (\p_u^{-1}C) \left. \right|_{\mathcal{O}(\Lambda C)} &= 2 \Lambda \sum_{k = -1}^{s}\left( \begin{matrix}\hat\Delta - k - 2\\
    s - k \end{matrix} \right) \p^{k+1} \left(((\p_{u}^{-1})^{s + 2}C \bar{\p}+ k(\p_{u}^{-1})^{s +2} \bar{\p}C) \p^{s  - k}\tau_s\right)\\
 &- \Lambda\sum_{k = -1}^{s} (1+k) k \left(\begin{matrix}
        \hat\Delta - 3 - k\\
        s - k 
    \end{matrix} \right) \bar{\p} \p^{k+1} (\p^{s - k} \tau_s (\p_{u}^{-1})^{s+2}C)\\
    &- \Lambda \sum_{k = -1}^{s}(2 + k)(s +1  - k)\left(\begin{matrix}
        \hat\Delta - k - 2\\
        s +1 - k
    \end{matrix} \right)\p^{k+1} \left( (\p_{u}^{-1})^{s+2}C \p^{s - k}\bar{\p}\tau_s\right) .
     \end{split}
\end{equation}
Shifting the summation variable $k \rightarrow k+1$ and applying $\p_u$, recalling that $\p_u(\hat\Delta+\alpha)_n=(\hat\Delta+\alpha+1)_n \p_u, \forall n\geq0, \alpha \in \Z$, we obtain
\begin{equation}
\label{eq:lac}
    \begin{split}
     \delta_{s}^{\Lambda} C \left. \right|_{\mathcal{O}(\Lambda C)} &= 2 \Lambda \sum_{k = -2}^{s-1}\left( \begin{matrix}\hat\Delta - k - 2\\
    s - k -1 \end{matrix} \right) \p^{k+2} \left(((\p_{u}^{-1})^{s + 1}C \bar{\p}+ (k+1)(\p_{u}^{-1})^{s +1} \bar{\p}C) \p^{s  - k-1}\tau_s\right)\\
 &- \Lambda\sum_{k = -2}^{s-1} (2+k) (k+1) \left(\begin{matrix}
        \hat\Delta - 3 - k\\
        s - k -1 
    \end{matrix} \right) \bar{\p} \p^{k+2} (\p^{s - k - 1} \tau_s (\p_{u}^{-1})^{s+1}C)\\
    &- \Lambda \sum_{k = -2}^{s-1}(3 + k)(s  - k)\left(\begin{matrix}
        \hat\Delta - k - 2\\
        s  - k
    \end{matrix} \right)\p^{k+2} \left( (\p_{u}^{-1})^{s+1}C \p^{s - k-1}\bar{\p}\tau_s\right) .
     \end{split}
\end{equation}
We hence see that, at $\mathcal{O}(\Lambda)$, just as for $\Lambda = 0$, the effect of the homogeneous terms in \eqref{dTC} is to supply the $k = -1, k = -2$ terms in the contribution from the inhomogeneous shift \eqref{T11n}. 

Finally, distributing the derivatives and performing the sums over the binomial coefficients yields 
\begin{equation}
\label{eq:higher-spin-act0}
\begin{split}
\delta^{\Lambda}_s C\left. \right|_{\rm lin.} &= \sum_{n=0}^{s}
(n+1)\binom{\hat\Delta+2}{s-n}
\p^{s-n}\tau_s
 \p^n(\p_{u}^{-1})^{s-1} 
 C\\
&-\Lambda \sum_{p = 0}^{s+1} \left[A(p) (\p_{u}^{-1})^{s + 1} \p^{p}C \bar{\p} \p^{s  +1-p}\tau_s + B(p)(\p_{u}^{-1})^{s +1} \bar{\p} \p^p C \p^{s  +1-p}\tau_s \right],
\end{split}
\end{equation}
where
\begin{equation}
\label{eq:A}
    A(p) = -2\left( \begin{matrix}\hat\Delta + 1\\
    s  - p + 1 \end{matrix} \right) + \bigl(p(\hat\Delta-2) +\hat\Delta\bigr)
\binom{\hat\Delta}{1-p+s}
+(1+p)(\hat\Delta-2)
\binom{\hat\Delta}{-p+s}
\end{equation}
and 
\begin{equation}
\label{eq:B}
    B(p) = (1+p) p \binom{2+\hat\Delta}{1 -p+s}  -4 p \binom{1+\hat\Delta}{1-p+s} +2 \binom{\hat\Delta}{1-p+s}.
\end{equation}
We spell out the details of this straightforward algebra in Appendix \ref{app:bins}.

\subsubsection{Higher spin generators}
\la{sec:charges}

By evaluating the master charge  \eqref{eq:nc} on the solutions of the dual recursion relations found in the previous section, one obtains the $\Lambda$-deformed spin-$s$ charges
\be
\cQ_s^\Lambda[\tau]=\cQ_s^{\Lambda(0)}[\tau]+\cQ_s^{\Lambda(1)}[\tau].
\la{QLs}
\ee
Using \eqref{T-1L}, the linear contribution is given by
\bea
\cQ_s^{\Lambda(0)}[\tau]&=\f8{\kappa^2}\int_{\scri_{\geq 0}} Q_{-2}\p T^{\Lambda(0)}_{-1}
\cr
&=\f8{\kappa^2}(-1)^s\int_{\scri_{\geq 0}}\tau_s 
\partial^{s +2}\left(
\frac{u^{s +1}}{(s +1)!} Q_{-2}
-\Lambda\f{(s+2)}{(s+3)!} u^{s+3}\p\bar \p Q_{-2}
\right).
\la{QL0s}
\eea
This can be expressed in a more illuminating form using  two identities we now derive. First, 
  given the pairing 
  \be
 \langle f,g\rangle\equiv  \int_{0}^{\infty} du f(u) g(u),
 \la{pairing}
 \ee 
   we have\footnote{Recall that we have adopted the convention $\p_{u,0}^{-1}=\p_{u}^{-1}$.}
 \bea
  \langle \p_{u}^{-1} f,g\rangle
 &=\int_{0}^{\infty} du  g(u)\int_0^u du' f(u')
 =\int_{0}^{\infty}du' f(u')\int_{u'}^{\infty}  du  g(u),
 \eea
 from which 
 \be
(\p_{u}^{-1})^T g(u)=-\int_{+\infty}^u du' g(u')\equiv  -\p_{u,\infty}^{-1} g(u).
\la{Iut}
 \ee
 We can thus write the formal transpose
 \be
(\p_{u}^{-1})^T =-\p_{u,\infty}^{-1}.
 \la{IT}
 \ee
 Using \eqref{IT} twice  yields the first identity
\be
\frac1{(s+2)(s+3)}\int_{0}^{\infty} du \,u^{s+3}f(u)
=
\int_{0}^{\infty} du\,\bigl[(\p_{u}^{-1})^2u^{s+1}\bigr]f(u)
=
\int_{0}^{\infty} du\,u^{s+1}(\p_{u,\infty}^{-1})^2 f(u)
.
\la{id1}
\ee
Furthermore, since $\hat\Delta+1=u\p_u+2$, one ordinary integration by parts gives the second useful identity
\be
-(s+2)\int_{0}^{\infty} \!\!du\,u^{s+3}Q_{-2}=
\int_{0}^{\infty} \!\!du\,u^{s+4}\p_uQ_{-2}
+2\int_{0}^{\infty} \!\!du\,u^{s+3}Q_{-2}
=\int_{0}^{\infty} \!\!du\,u^{s+3}(\hat\Delta+1)Q_{-2}.
\la{id2}
\ee
Combining \eqref{id1} and \eqref{id2}, 
we have
\be
-\frac1{s+3}\int_{0}^{\infty} du\,u^{s+3}Q_{-2}=
\int_{0}^{\infty} du\,u^{s+1}(\p_{u,\infty}^{-1})^2(\hat\Delta+1)Q_{-2}, 
\la{id3}
\ee
which allows us to rewrite
\be
\cQ_s^{\Lambda(0)}[\tau]=
\f8{\kappa^2}\frac{(-1)^s}{(s +1)!}\int_{\scri_{\geq 0}}\tau_s 
 u^{s +1} \partial^{s +2}
Q^\Lambda_{-2},
\la{Q0s}
\ee
where
\be
\QL\equiv \left[1+\Lambda(\p_{u,\infty}^{-1})^2\p\bar \p(\hat\Delta+1)\right]Q_{-2}.
\la{QL}
\ee
Hence, the $\Lambda$-deformed phase space variable \eqref{QL} allows us to express the $\Lambda$-corrected linearized spin-$s$ charge as its $\p^{s+2}$  descendant, in analogy with the flat case.

The quadratic contribution to the spin-$s$ charge \eqref{QLs} is given by 
\bea
\cQ_s^{\Lambda(1)}[\tau]&=\f8{\kappa^2}\int_{\scri_{\geq 0}} Q_{-2}
\left(\eth  T^{\Lambda(1)}_{-1}
-\f12 C T^{\Lambda(0)}_{0}
\right),
\la{QL1s}
\eea
 or equivalently, using \eqref{ethu},
\begin{equation}
\mathcal{Q}_s^{\Lambda(1)}[\tau]
=\frac{8}{\kappa^2}\int_{\mathscr I_{\geq 0}} Q_{-2}
\Bigl[
\partial T_{-1}^{\Lambda(1)}
-\frac{1}{2}C T_0^{\Lambda(0)}-\Lambda\bigl(\partial_u^{-1}C\bigr)\,\bar\partial T_{-1}^{(0,0)}
+\Lambda\bigl(\partial_u^{-1}\bar\partial C\bigr)\,T_{-1}^{(0,0)}
\Bigr],
\end{equation}
where $T^{\Lambda(0)}_{0}, T^{\Lambda(1)}_{-1}$  can be obtained respectively from \eqref{eq:drs-lin}, \eqref{T-1}. $\cQ_s^{\Lambda(1)}[\tau]$ are generalized  gravitational detector operators in (A)dS$_4$. At $\Lambda = 0$, the $s = 0$ operator measures the asymptotic energy flux carried by gravitational radiation and is therefore the AFS gravity analog of the ANEC operator in quantum field theory \cite{Yurtsever1990,WaldYurtsever1991,HofmanMaldacena2008}.

\subsection{$\Lambda$-deformed  algebroid bracket and its representation}
\label{sec:lambda-bracket}

In this section we show that the higher-spin charges we constructed represent the $\mathcal{L}_{\Lambda}w_{1 + \infty}$ algebra on our restricted gravitational phase space. We do this by showing that the Noether charge \eqref{QL0} represents the $\Lambda$-deformed field-dependent Lie bracket \eqref{T-algebroid} on the gravitational phase space, namely it obeys \eqref{rep-th}.

In the presence of a non-vanishing $\Lambda$, we introduce the $\Lambda$-deformed $C$-bracket
\be
[T',T]^\Lambda_s=[T',T]^C_s+\Lambda \sum_{n=-1}^{s}(n-1)(T'_n\bar \eth T_{s-1-n}-T_n\bar \eth T'_{s-1-n}),
\la{Lbra}
\ee
where the first contribution on the RHS is given by \eqref{Cbra}. The motivation for defining this $\Lambda$-deformation comes from the fact that the  $[\iota(T'_q),\iota(T_p)]^\Lambda_{s}$  has only two components: one for $s=p+q-1$, which reproduces \eqref{C-bra-s},
 and one for $s=p+q+1$ which gives
 \be
[\iota(T'_q),\iota(T_p)]^\Lambda_{s=p+q+1}&= \Lambda\left(
(q-1)T'_q\bar \eth T_p -(p-1)T_p\bar \eth T'_q
\right).
 \ee
The bracket \eqref{Lbra} reproduces the $\Lambda$-deformation of $\mathcal{L}w_{1+\infty}$ discussed in \cite{Taylor:2023ajd,Bittleston:2024rqe}.

The goal of this section is to show that the $\Lambda$-deformed action on $\partial_u^{-1}C$   \eqref{dTuC} provides a representation of the $\Lambda$-deformed algebroid bracket
\be
\lbr T',T \rbr^\Lambda_s\equiv  [T',T]^\Lambda_s
+(\d^\Lambda_T T')_s-(\d^\Lambda_{T'}T)_s
\,,\quad s\geq -1,
\la{T-algebroid}
\ee
in the case where the dual  evolution equations
\be
\p_uT_s=(\cD T)_s-\Lambda \bar \eth T_{s-1} \,,\quad s\geq-1,
\la{Teom}
\ee
with $T_{-2}=0$ are satisfied.
Explicitly, we prove the following {\it Representation theorem:}
\be
[\delta^{\Lambda}_{T'},\delta^{\Lambda}_{T}](\partial_u^{-1}C)\hat{=}-\delta^{\Lambda}_{\lbr T',T\rbr ^{\Lambda}}(\partial_u^{-1}C).
\la{rep-th}
\ee
where the hatted equality denotes the imposition of \eqref{Teom}.

\begin{proof}
From the action \eqref{dTuC}, we see that the $\Lambda$-deformed bracket components that are relevant to this computation are
\begin{equation}
    \begin{split}
        [T',T]^{\Lambda}_{-1}&=T_0'(\eth T_0-{CT_1})-2\Lambda T'_{-1}\bar{\eth }T_{-1} -(T\leftrightarrow T'),\\
        [T',T]^{\Lambda}_0&=T_0'\left(\eth T_1-\frac{3}{2}CT_2\right)+2T_1'(\eth T_0-{CT_1})+\Lambda\left(-2T'_{-1}\bar{\eth }T_0-T_0'\bar{\eth }T_{-1}\right) -(T\leftrightarrow T').
    \end{split}
    \la{repth}
\end{equation}
We have that
\begin{equation}
    \begin{split}
        &[\delta_{T'}^{\Lambda},\delta_T^{\Lambda}](\partial_u^{-1}C)+\delta^{\Lambda}_{\lbr T',T\rbr^{\Lambda} }(\partial_u^{-1}C)\\
        &=
        T_0\delta_{T'}^{\Lambda}C-T'_0\delta_{T}^{\Lambda}C
        -2[\delta^{\Lambda}_{T'},\eth ]T_{-1}
        +2[\delta^{\Lambda}_{T},\eth]T'_{-1}
        -2\eth [T',T]^{\Lambda}_{-1}
        +[T',T]^{\Lambda}_0C.
    \end{split}
    \la{repC}
\end{equation}
Note that, due to field dependence, $\delta_{T'}^{\Lambda}T\neq 0$. These terms are cancelled by the field-dependent  parameter contributions to  the bracket \eqref{dbra}, namely $\d^\Lambda_{\d_T T' -\d_{T'} T  }$, so they don't appear on the RHS of the equation above. We are left with three kinds of contributions, each consisting of a pair of terms. We compute first the $\cO(\Lambda^0)$ and $\cO(\Lambda)$ pieces of the last two kinds separately and then combine them. 

The second kind involves the commutator $[\delta^{\Lambda}_{T'},\eth ]$, whose action  on a helicity-$s$ scalar is derived in Appendix \ref{App-comm} and is given by
\begin{equation}
\begin{split}
    [\delta_T^\Lambda,\eth ]\eta_s &=-\Lambda\delta_T^\Lambda(\partial_u^{-1}C)\bar{\eth }\eta_s +\Lambda{s}\bar{\eth }\left(\delta^\Lambda_T(\partial_u^{-1}C)\right)\eta_s ,
    \\
[\delta^\Lambda_T,\bar{\eth }]\eta_s &=0.
\end{split}  
\la{commdD}
\end{equation} 
We thus see that the second pair of terms has no $\cO(\Lambda^0)$ contribution, while at $\cO(\Lambda)$ it yields
\begin{equation}
\begin{split}
    -2[\delta^{\Lambda}_{T'},\eth ]T_{-1}-(T\leftrightarrow T')
    &=-4\Lambda \eth T'_{-1}\bar{\eth }T_{-1}+2\Lambda C T_0'\bar{\eth }T_{-1}+4\Lambda T_{-1}\bar{\eth }\eth T'_{-1}-2\Lambda T_{-1}\bar{\eth }(T_0'C)
    \\
    &-(T\leftrightarrow T').
\end{split}
\la{commterm2}
\end{equation}
The third kind pair of terms in \eqref{repC}  involves \eqref{repth} and it yields a $\cO(\Lambda^0)$ contribution 
\begin{equation}
    \begin{split}
        &-2\eth \left(T_0'(\eth T_0-CT_1)\right)
        +C\left(T_0'\eth T_1+2T_1'\eth T_0-\frac{3}{2}C T_0'T_2\right)
        -(T\leftrightarrow T')
        \\
        &=-2T_0'\eth (\eth T_0-CT_1)+CT_0'\eth T_1-\frac{3}{2}C^2 T_0'T_2
        -(T\leftrightarrow T'),
    \end{split}
    \la{commtermNL}
\end{equation}
and a $\cO(\Lambda)$ contribution
\begin{equation}
    \begin{split}
        &4\Lambda (\eth T'_{-1}\bar{\eth }T_{-1}+T'_{-1}\eth \bar{\eth }T_{-1})-\Lambda C\left(2T'_{-1}\bar{\eth }T_0+T_0'\bar{\eth }T_{-1}\right)
        -(T\leftrightarrow T').
    \end{split}
 \la{commtermL}
\end{equation}
Summing the $\Lambda$-dependent terms   \eqref{commterm2} and \eqref{commtermL}, we obtain
\begin{equation}
\begin{split}
&\Lambda \left(C T_0'\bar{\eth }T_{-1}
-2 T_{-1} T_0'\bar{\eth } C\right)
-(T\leftrightarrow T'),
\end{split}
\end{equation}
where we used that $[\eth,\bar{\eth}]\eta_s=-\frac{s}{2} R\eta_s$ with $\eta_s=T_{-1}, T'_{-1}$. 
Putting everything together we thus obtain
\begin{equation}
\begin{split}
        &[\delta^{\Lambda}_{T'},\delta^{\Lambda}_{T}](\partial_u^{-1}C)+\delta^{\Lambda}_{\lbr T',T\rbr ^{\Lambda}}(\partial_u^{-1}C)\\
        &=T_0\delta^{\Lambda}_{T'}C-T_0\left(\Lambda(C\bar{\eth }T'_{-1}-2T'_{-1}\bar{\eth }C)-2\eth (\eth T_0'-CT_1')+C\eth T_1'-\frac{3}{2}C^2T_2'\right)\\
      &-(T\leftrightarrow T').
\end{split}
\end{equation}
We can now substitute for the $\Lambda$-deformed action \eqref{dTC}, to arrive at
\begin{equation}
\begin{split}
    &[\delta^{\Lambda}_{T'},\delta^{\Lambda}_{T}](\partial_u^{-1}C)+\delta^{\Lambda}_{\lbr T',T\rbr ^{\Lambda}}(\partial_u^{-1}C)\\
    &=
   T_0\left(-2\eth (\partial_uT'_{-1}-\eth T_0'+CT'_1)+C\left(\partial_uT'_0-\eth T_1'+\frac{3}{2}CT'_2+\Lambda\bar{\eth }T'_{-1}\right)\right)
   -(T\leftrightarrow T').
\end{split}
\end{equation}
It follows that $\delta^{\Lambda}_T$  is an algebroid action on-shell of the 
evolution equations for $T_{-1}$ and $T_0$ 
\begin{equation}
    \begin{split}
        \partial_uT_{-1}-\eth T_0+CT_1=0,
        \\
\partial_uT_0-\eth T_1+\frac{3}{2}CT_2+\Lambda\bar{\eth }T_{-1}=0,
    \end{split}
    \la{eq:drr}
\end{equation}
which proves \eqref{rep-th}. 
\end{proof}

In this proof we used the dual recursion relation \eqref{Teom} only for $s=-1,0$. However, just as in the flat case \cite{Cresto:2024mne}, demanding that 
the space of solutions to the evolution equations \eqref{Teom} is closed under the algebroid bracket \eqref{T-algebroid} implies \eqref{Teom} for all $s\geq-1$. To see this, we can use a recursive argument similar to \cite{Cresto:2024mne}. In particular, it is possible to show that assuming the validity of \eqref{Teom} for $T$ and $T'$ up to  spin $s$ and algebraic closure 
\be
\left((\p_u-\cD+\Lambda \bar \eth)\lbr T',T \rbr^\Lambda\right)_s=0,
\ee
 implies \eqref{Teom} for $s+1, s+2$, therefore establishing \eqref{Teom} for the entire tower. 
Notice that the proof above is non-perturbative in $C$. Moreover, since $[\delta_T^{\Lambda},\partial_u]=0$, \eqref{rep-th} implies also that
 \begin{equation}
     \la{ddd}[\delta^{\Lambda}_{T'},\delta^{\Lambda}_{T}]C\hat{=}-\delta^{\Lambda}_{\lbr T',T\rbr ^{\Lambda}}C,
 \end{equation}
with $\delta^{\Lambda}_{T}C$ given by \eqref{dTC}.


To establish the corresponding representation at the level of
the master charges, we first observe that, for initial data of
the dual recursion relations independent of $Q_{-2}$, the
symmetry parameters $T_n$ and the transformation
$\delta_T^\Lambda(\p_u^{-1}C)$ depend on $\p_u^{-1}C$ but not
on its conjugate variable $Q_{-2}$. The master charge
\eqref{eq:nc} is therefore homogeneous of degree one in
$Q_{-2}$.

Using the representation theorem \eqref{rep-th}, the canonical
action \eqref{dTuC} and the Jacobi identity of the Poisson
bracket, we obtain
\begin{equation}
    \left\{
    \{\cQ^\Lambda[T'],\cQ^\Lambda[T]\}
    +\cQ^\Lambda[\lbr T',T\rbr^\Lambda],
    \p_u^{-1}C
    \right\}\hat{=}0.
\end{equation}
It follows from the fundamental Poisson bracket
\eqref{eq:fundamentalbracket} that
\begin{equation}
    \frac{\delta}{\delta Q_{-2}}
    \left(
    \{\cQ^\Lambda[T'],\cQ^\Lambda[T]\}
    +\cQ^\Lambda[\lbr T',T\rbr^\Lambda]
    \right)\hat{=}0.
\end{equation}
On the other hand, since the Poisson bracket of two functionals
homogeneous of degree one in $Q_{-2}$ is itself homogeneous
of degree one in $Q_{-2}$, and since the algebroid bracket
\eqref{T-algebroid} is independent of $Q_{-2}$ for the class
of parameters considered here, the expression in parentheses
is homogeneous of degree one in $Q_{-2}$. Its independence
of $Q_{-2}$ therefore implies its vanishing. We thus obtain
\begin{equation}
    \{\cQ^\Lambda[T'],\cQ^\Lambda[T]\}
    \hat{=}
    -\cQ^\Lambda[\lbr T',T\rbr^\Lambda].
    \label{QQQ}
\end{equation}
This establishes the canonical realization of the
$\Lambda$-deformed algebroid bracket by the master charge,
without an additional extension, provided the charges are
well defined and functionally differentiable on the
restricted phase space. Geometrically, this result reflects
the fact that the master charge is the moment map associated
with the cotangent lift of the higher-spin action on the
configuration variable $\p_u^{-1}C$.

In Section \ref{sec:algebra}, we will explicitly verify that this result implies that all higher-spin charges obey the $\mathcal{L}_{\Lambda}w_{1 + \infty}$ algebra by substituting the solutions to the dual recursion relations \eqref{puT} into \eqref{QL0} and directly computing the Poisson brackets using the symplectic form \eqref{Omega-rest}.

\section{Bulk-boundary dictionary}
\label{sec:TZ}

In 4d asymptotically flat spacetimes, the bulk charges that generate the $\mathcal{L} w_{1 + \infty}$ algebra were shown in \cite{Freidel:2021qpz, Freidel:2021ytz} to be spacetime primaries with respect to the Lorentz subalgebra of Poincar\'e. In this section, we will show that the higher-spin charges constructed in Section \ref{sec:MC} are similarly primaries with respect to an $\mathfrak{sl}(2)$ subalgebra of the vacuum ($C = \bar{C} = 0$) (A)dS$_4$ isometry algebra. In the presence of non-vanishing flux, the (A)dS$_4$ isometry generators receive $C$-dependent corrections. Upon accounting for these, we establish that the linearized charges are in fact  $\mathfrak{so}(3,1)$ primaries just as in 4d AFS. We also identify an $\mathfrak{so}(3,1)$ primary operator canonically conjugate to the linearized charges constructed from the boundary metric and show that the deformation mapping the 4d AFS phase space data to the 4d (A)dS$_4$ data is a canonical transformation. This observation leads us to propose a new entry in the (A)dS$_4$ bulk-boundary dictionary that relates the higher-spin symmetry algebras canonically realized on the 4d gravitational phase space to the operator products of $\mathfrak{so}(3,1)$ covariant defects in the boundary 3d CFT.

\subsection{The celestial graviton OPE and the $\mathcal{L}w_{1 + \infty}$ algebra}

In this section we start by reviewing the derivation of the $\mathcal{L}w_{1 + \infty}$ algebra from the 2d OPEs of equal-helicity conformally soft gravitons \cite{Guevara:2021abz}. We will then review the relation between these OPEs and the Poisson brackets of the higher-spin charges extracted from an asymptotic expansion of the Einstein equations. 

The starting point of \cite{Guevara:2021abz} is the $\mathfrak{sl}(2)$ covariant OPE of conformal primary gravitons \cite{Pasterski:2016qvg,Pasterski:2017kqt,Pate:2019lpp,Guevara:2019ypd,Guevara:2021abz}\footnote{Our normalization of the conformal primary gravitons differs from that in \cite{Himwich:2021dau} by a factor of $\frac{i^{1 - \Delta} \kappa}{8\pi}$, see eq. \eqref{eq:cpg-mode}.}
\begin{equation}
\label{eq:neg-hel-OPE}
 G_{\Delta_1}^-(z_1)G_{\Delta_2}^-(z_2) \sim -i \frac{\kappa^2}{8\pi } \frac{1}{\bz_{12}} \sum_{n = 0}^{\infty} B(\Delta_1 - 1 + n, \Delta_2 - 1) \frac{z_{12}^{n+1}}{n!} \p^n G_{\Delta_1 + \Delta_2}^-(z_2).
 \end{equation}
Here $G_{\Delta}^-(z)$ are related to the outgoing  4d negative helicity graviton field or news tensor $N(u,z)$
by the integral transform
\begin{equation}
\label{eq:def-cpg}
    G_{\Delta}^-(z) \equiv  -\Gamma(\Delta - 1)\int_{-\infty}^{\infty} du (u+i\epsilon)^{1 - \Delta} N(u,z)
\end{equation}
and $B(x,y)$ is the Euler beta function.
Equivalently, using the mode expansion \cite{Strominger:2017zoo}
\begin{equation}
    N(u, \hat{q}) = -\frac{\kappa}{8\pi^2}\int_0^{\infty}d\omega \omega \left(e^{i\omega u} a_+^{\dagger}(\omega \hat{q})  + e^{-i\omega u} a_-(\omega \hat{q}) \right),
    \la{Nu}
\end{equation}
we obtain that conformal primary gravitons are related to the outgoing graviton modes by a Mellin transform \cite{Pasterski:2016qvg, Pasterski:2017kqt}
\begin{equation}
\label{eq:cpg-mode}
    G_{\Delta}^-(z) = \frac{i^{1-\Delta}\kappa}{4\pi} \int_0^{\infty}d\omega \omega^{\Delta - 1} a_-(\omega \hat{q}).
\end{equation}
As reviewed in Appendix \ref{sec:cpm-gm}, the $i\epsilon$ prescription in \eqref{eq:def-cpg} ensures that conjugate mode is projected out in \eqref{eq:cpg-mode}. These operators have definite dimension $\Delta$ and spin $-2$ under the Lorentz $\mathfrak{so}$$(3,1)$ subalgebra of the 4d Poincar\'e algebra. 

The OPE \eqref{eq:neg-hel-OPE} is universal in the following sense. The only input in its derivation are the leading order collinear and soft limits of gravitons and Lorentz invariance, specifically invariance under an $\mathfrak{sl}(2)$ subalgebra of the Lorentz algebra.  Indeed, it was shown in \cite{Fan:2019emx, Pate:2019lpp} that the $n = 0$ term in the OPE \eqref{eq:neg-hel-OPE} is entirely determined by the soft-collinear factorization of 4d graviton scattering amplitudes \cite{Bern:1998sv} after transforming to the conformal primary basis using \eqref{eq:cpg-mode}. Following \cite{Ferrara:1972uq}, it was then shown in \cite{Himwich:2021dau} that this OPE can be completed into an $\mathfrak{sl}(2)$-covariant OPE block using the identity
\begin{equation}
\label{eq:OPE-block}
     \sum_{n = 0}^{\infty} B(a + n,b) \frac{z_{12}^{n+c}}{n!} \p^n G_{\Delta}^-(z_2) = z_{12}^c \int_0^{1} dt t^{a - 1}(1 - t)^{b - 1} G_{\Delta}^-(z_2 + t z_{12}),
\end{equation}
with $a, b$ and $c$ subject to the constraints 
\begin{equation}
\label{eq:sl2-constr}
\begin{split}
     (\Delta_1 - 2 + c) - a &= 0, \\
    (\Delta_2 - 2 + c) + a &= \Delta - 2, \\
    a+b &= \Delta - 2,
    \end{split}
\end{equation}
where for the flat case the exchanged operator has dimension $\Delta=\Delta_1+ \Delta_{2}$.
We review the derivation of \eqref{eq:sl2-constr} from $\mathfrak{sl}(2)$ covariance in Appendix \ref{app:sl-cov}.

The central operators leading to the celestial $\mathcal{L}w_{1+\infty}$ algebra derived in \cite{Guevara:2021abz, Strominger:2021mtt} are conformally soft gravitons defined by 
\begin{equation}
\label{eq:csm}
    \mathcal{G}^-_{s}(z) \equiv  \frac{4\pi}{\kappa} {\rm Res}_{\Delta = 1-s} i^{\Delta -1}G_{\Delta}^-(z).
\end{equation}
Their OPE follows straightforwardly from \eqref{eq:neg-hel-OPE}
\begin{equation}
\la{DS-OPE}
    \mathcal{G}_{s_1}^-(z_1)  \mathcal{G}_{s_2}^-(z_2) \sim  -\frac{\kappa}{2} \frac{1}{\bz_{12}} \sum_{n = 0}^{s_1} \left(\begin{matrix} s_1 + s_2 - n\\
    s_1 - n
    \end{matrix} \right) \frac{z_{12}^{n+1}}{n!} \p^n \mathcal{G}_{s_1 + s_2 - 1}^-(z_2).
\end{equation}
The algebra of the modes defined by
\begin{equation}
\label{eq:modes-g}
    \mathcal{G}_{s, m}^- \equiv  \frac{1}{2\pi i} \oint dz z^{m - \frac{s+3}{2}} \mathcal{G}_s^-(z)
\end{equation}
with 
\begin{equation}
\label{eq:wedge}
 m \in [-\frac{s+1}{2}, \frac{s+1}{2}]
\end{equation}
was computed in\footnote{\cite{Guevara:2021abz} in fact considered the positive helicity graviton OPE and computed the algebra of their anti-holomorphic modes.} \cite{Guevara:2021abz} using its standard relation to the 2d CFT OPE \cite{Ferrara:1972uq}. The algebra takes the form
\begin{equation}
\label{eq:cpalgebra}
   [ \mathcal{G}_{s_1, m}^-,  \mathcal{G}^-_{s_2, n}] = -\frac{\kappa}{2}\left[n(1 + s_1) - m(1+s_2) \right] \frac{c(s_1 + s_2-1; m+n)}{c(s_1; m) c(s_2; n)} \mathcal{G}^-_{s_1 + s_2-1,m+ n},
\end{equation}
where 
\begin{equation}
\label{eq:coeff}
    c(s;m) = \Gamma\left(\frac{s+3}{2} -m \right) \Gamma\left( \frac{s+3}{2} + m\right).
\end{equation}
Absorbing the coefficients \eqref{eq:coeff} by a redefinition of the modes brings \eqref{eq:cpalgebra} into the form of the $\mathcal{L} w_{1 + \infty}$ algebra \cite{Strominger:2021mtt}. This redefinition was explicitly identified with a 2d light-transform in \cite{Himwich:2025ekg}. The restriction \eqref{eq:wedge} on the modes corresponds to the wedge-subalgebra of $\mathcal{L} w_{1 + \infty}$. 

For half-integer weights, the light transformed operator becomes an $\mathfrak{sl}(2)$ primary descendant of the seed operator \cite{Pasterski:2021dqe}. The bulk-boundary dictionary in 4d asymptotically flat spacetimes identifies primary descendants of the negative-helicity conformally soft gravitons with the linearized higher-spin charges \eqref{Qs-0}, namely 
\begin{equation}
    q^{(0)}_s(z) \equiv \frac{i^s}{\pi \kappa}\p^{s+2} \mathcal{G}_s^-(z),
\la{q0s-2}
\end{equation}
 where the normalization was chosen such that \eqref{q0s-2} agrees with \eqref{Qs-0} subject to the relation
\begin{equation}
    \mathcal{Q}_s^{(0)}[\tau] = \int_S \tau_s q_s^{(0)}
\end{equation}
between the linearized charge aspect and the associated charge.
The OPEs of $q^{(0)}_s$ with conformal primary and soft gravitons follow immediately from \eqref{eq:neg-hel-OPE} and are  given by 
\begin{equation}
     q^{(0)}_{s_1}(z_1)G_{\Delta_2}^-(z_2) \sim -i  \sum_{n = 0}^{s_1}  (-1)^{s_1 - n}\left(\begin{matrix}
        \Delta_2 - 2\\
        s_1 - n
    \end{matrix} \right) (n+1) \p^{s_1 - n}\delta^{(2)}(z_{12}) \p^n G^-_{1 - s_1 + \Delta_2}(z_2)
\la{q0GD}
\end{equation}
and 
\begin{equation}
    q^{(0)}_{s_1}(z_1)\mathcal{G}_{s_2}^-(z_2) \sim - i^{s_1} \sum_{n = 0}^{s_1}  \left(\begin{matrix}
        s_1+s_2-n\\
        s_1 - n
    \end{matrix} \right) (n+1) \p^{s_1 - n}\delta^{(2)}(z_{12}) \p^n \mathcal{G}^-_{s_1 + s_2 - 1}(z_2).
\la{q0Gs}
\end{equation}
Furthermore, the boundary OPE of these primary descendants is equivalent to the Poisson bracket of the linear and quadratic components of the bulk higher spin charges constructed from solutions to the hierarchy \eqref{eq:quad_charge} for $\Lambda = 0$, 
\begin{equation}
\label{eq:ope-br}
    q_{s_1}^{(0)}(z_1) q_{s_2}^{(0)}(z_2) \leftrightarrow -i \{ q_{s_1}^{(1)}(z_1), q_{s_2}^{(0)}(z_2)\}.
\end{equation}
It can then be shown by explicit computation that the linearized bulk Poisson brackets of the higher-spin charges \eqref{Qs-0} satisfy the $\mathcal{L} w_{1 + \infty}$ algebra \cite{Freidel:2021ytz}
\begin{equation}
    \{ q_{s_1}(z_1), q_{s_2}(z_2)\}^{(0)} = (s_1+1) \partial_{z_2}\delta(z_1,z_2) q_{s_1+s_2 - 1}^{(0)}(z_1) - (s_2+1)\partial_{z_1} \delta(z_1,z_2)q_{s_1+s_2 - 1}^{(0)}(z_2).
\la{w1infty-q}
\end{equation}
The restriction to the wedge subalgebra \eqref{eq:wedge} was not necessary in this computation. The result was extended to the quadratic charge sector in \cite{Freidel:2023gue}, subject to the wedge condition. It can likely be generalized, as in the Yang-Mills case \cite{Freidel:2023gue}, by accounting for the cubic contribution to the higher-spin charges.  

\subsection{$\mathcal{L}_{\Lambda} w_{1+\infty}$ deformation of the celestial OPE}
\label{sec:tz-rev}

The wedge subalgebra of $\mathcal{L}w_{1+\infty}$ admits several  physically motivated deformations \cite{Strachan1992,Takasaki1994,BuHeuvelineSkinner2022,Monteiro2023Moyal,TaylorZhu2024,Bittleston:2024rqe,BognaHeuveline2026}. In this paper we will focus on a $\Lambda$-deformation which is expected to modify the OPE of conformal primary gravitons scattering on curved backgrounds \cite{TaylorZhu2024,Bittleston:2024rqe}. Inspired by results on the scattering of gravitons on weakly-curved AdS backgrounds \cite{Alday:2022uxp, Alday:2022xwz}, Taylor and Zhu (TZ) proposed in \cite{Taylor:2023ajd} the following modification of the celestial graviton OPE \eqref{eq:neg-hel-OPE} 
\begin{equation}
\label{eq:TZ-OPE}
    \begin{split}
   \GTZ{\Delta_1}{-}(z_1)\GTZ{\Delta_2}{-}(z_2) &\sim - \frac{i\kappa^2}{8\pi } \frac{1}{\bz_{12}} \sum_{n = 0}^{\infty} B(\Delta_1 - 1 + n, \Delta_2 - 1) \frac{z_{12}^{n+1}}{n!} \p^n \GTZ{\Delta_1+\Delta_2}{-}(z_2)\\
    & -\Lambda \frac{i\kappa^2}{8\pi } \frac{(\Delta_1 + \Delta_2)}{\bz_{12}^2} \sum_{n = 0}^{\infty} B(\Delta_1 - 2 + n, \Delta_2 - 2) \frac{z_{12}^{n}}{n!} \p^n \GTZ{\Delta_1+\Delta_2-2}{-}(z_2)\\
    & -\Lambda \frac{i\kappa^2}{8\pi } \frac{\Delta_1}{\bz_{12}} \sum_{n = 0}^{\infty} B(\Delta_1 - 2 + n, \Delta_2 - 2) \frac{z_{12}^{n}}{n!} \bar{\p} \p^n \GTZ{\Delta_1+\Delta_2-2}{-}(z_2).
 \end{split} 
\end{equation}
We observe that the $\Lambda$ correction can be expressed in terms of the OPE block
\begin{equation}
\label{eq:lambda-block}
    \begin{split}
    \GTZ{\Delta_1}{-}(z_1)&\GTZ{\Delta_2}{-}(z_2) \left. \right|_{\Lambda}\\
    &\sim -\Lambda \frac{i\kappa^2}{8\pi } \left( \frac{\Delta_1 + \Delta_2}{\bz_{12}^2} + \frac{\Delta_1}{\bz_{12}} \bar{\p} \right)\int_0^1 dt t^{\Delta_1 - 3}(1 - t)^{\Delta_2 - 3}\GTZ{\Delta_1+\Delta_2-2}{-}(z_2 + t z_{12}).
 \end{split} 
\end{equation}
This block is manifestly $\mathfrak{sl}(2)$ covariant since it is of the form \eqref{eq:OPE-block} with 
\begin{equation}
    a = \Delta_1 - 2, \quad b = \Delta_2 - 2, \quad c = 0, \quad \Delta = \Delta_1 + \Delta_2 - 2,
\end{equation}
which obey the constraints \eqref{eq:sl2-constr}. 

Furthermore, we note that $\mathfrak{sl}(2)$ covariance is not affected by the differential prefactor in \eqref{eq:lambda-block}, which can be completely arbitrary as long as it depends on antiholomorphic variables only. In particular, the dimension dependence of the coefficients remains undetermined by $\mathfrak{sl}(2)$ alone.\footnote{Imposing full invariance of the OPE under the (A)dS$_4$ isometry algebra leads to additional constraints that will in general involve both the flat space OPE and its $\Lambda$-correction. It is not clear that the OPE \eqref{eq:TZ-OPE} or suitable corrections thereof could obey all such constraints. Similar issues are encountered when imposing full Poincar\'e invariance of the conformal primary graviton OPE. Partial Poincar\'e invariance was shown in \cite{Himwich:2021dau} to completely fix the higher-spin corrections to \eqref{eq:neg-hel-OPE}.} What fixes these coefficients is OPE associativity, or equivalently, the requirement that the $\Lambda$-corrected algebra of conformally soft modes \eqref{eq:csm} implied by \eqref{eq:TZ-OPE} obeys the Jacobi identity. 
The algebra of the negative-helicity conformally soft modes \eqref{eq:modes-g} was then shown by TZ to take the form
\begin{equation}
    \label{eq:Tz-mode-algebra}
    \begin{split}
   [ \mathcal{G}_{s_1, m,\bar{m}}^{-,{\rm TZ}},  \mathcal{G}^{-,{\rm TZ}}_{s_2, n,\bar{n}}] &= -\frac{\kappa}{2}\left[n(1 + s_1) - m(1+s_2) \right] \frac{c(s_1 + s_2-1; m+n)}{c(s_1; m) c(s_2; n)} \mathcal{G}^{-,{\rm TZ}}_{s_1 + s_2-1,m+ n, \bar{m}+\bar{n}},\\
   &+ \frac{\Lambda \kappa}{2} \left( (1-s_2)\bar{m} - (1-s_1) \bar{n} \right) \frac{c(s_1 + s_2+1; m+n)}{c(s_1; m) c(s_2; n)}\mathcal{G}^{-,{\rm TZ}}_{s_1 + s_2+1,m+ n, \bar{m}+\bar{n}},
    \end{split}
\end{equation}
where the coefficients $c(s, m)$ were defined in \eqref{eq:coeff} and 
\begin{equation}
\label{eq:Lambda-w-inf}
    \mathcal{G}_{s, m, \bar{m}}^{-,{\rm TZ}} \equiv  \frac{1}{2\pi i}\oint d\bz \bz^{\bar{m}+\frac{1 - s}{2}} \mathcal{G}_{s, m}^{-,{\rm TZ}},
\end{equation}
with
\be
\la{GTZs}
\mathcal{G}_{s}^{- {\rm TZ}}
=
\frac{4\pi}{\kappa}
{\rm Res}_{\Delta=1-s}
i^{\Delta-1}\GTZ{ \Delta}{-},
\ee
and $\mathcal{G}_{s, m}^{-,{\rm TZ}}$ defined as in \eqref{eq:modes-g}.
After the same redefinition proposed by \cite{Strominger:2021mtt},  \eqref{eq:Tz-mode-algebra} becomes the $\mathcal{L}_{\Lambda}w_{1+\infty}$ algebra \cite{Taylor:2023ajd}. Equivalently, defining the primary descendants
\begin{equation}
\label{eq:TZ-primary-desc}
    q^{\Lambda (0)}_s(z) \equiv  \frac{i^s}{\pi \kappa} \p^{s+2} \mathcal{G}_s^{-,{\rm TZ}}(z),
\end{equation}
the TZ OPE \eqref{eq:TZ-OPE} can be shown to imply the OPEs
\begin{equation}
\label{eq:lambda-ope1}
\begin{split}
    &q^{\Lambda (0)}_{s_1}(z_1) \GTZ{\Delta_2}{-}(z_2) \sim -i^{} \sum_{n = 0}^{s_1} (-1)^{s_1 - n} \left(\begin{matrix}
        \Delta_2 - 2\\
        s_1 - n
    \end{matrix} \right) (n+1)  \p^{s_1 - n}\delta^{(2)}(z_{12}) \p^n \GTZ{1 - s_1 + \Delta_2}{-}(z_2)
    \\
    &+ \Lambda i (1 - s_1 + \Delta_2) \sum_{n = 0}^{s_1+1} (-1)^{s_1 - n-1} \left(\begin{matrix}
        \Delta_2 -3 \\
        s_1 - n +1
    \end{matrix} \right)  \p^{s_1 - n + 1} \bar{\p} \delta^{(2)}(z_{12}) \p^n \GTZ{-1 -s_1 + \Delta_2}{-}(z_2)
    \\
    &-\Lambda i (1 - s_1)\sum_{n = 0}^{s_1+1} (-1)^{s_1 - n-1} \left(\begin{matrix}
        \Delta_2 - 3\\
        s_1 - n +1
    \end{matrix} \right) \p^{s_1 - n + 1}\delta^{(2)}(z_{12}) \bar{\p} \p^n \GTZ{-1-s_1 + \Delta_2}{-}(z_2)
    \end{split}
\end{equation}
and 
\begin{equation}
\label{eq:lambda-ope2}
\begin{split}
     q^{\Lambda (0)}_{s_1}(z_1) \mathcal{G}_{s_2}^{-,{\rm TZ}}(z_2) &\sim -i^{s_1} \sum_{n = 0}^{s_1} \left(\begin{matrix}
        s_1+s_2-n\\
        s_1 - n
    \end{matrix} \right) (n+1) \p^{s_1 - n}\delta^{(2)}(z_{12}) \p^n \mathcal{G}_{s_1 + s_2 - 1}^{-,{\rm TZ}}(z_2)
    \\
    &- i^{s_1}\Lambda (2 - s_1 -s_2) \sum_{n = 0}^{s_1+1}  \left(\begin{matrix}
        s_1+s_2-n +2\\
        s_1 - n + 1
    \end{matrix} \right)  \p^{s_1 - n + 1}\bar{\p}\delta^{(2)}(z_{12})  \p^n \mathcal{G}_{s_1+s_2+1}^{-,{\rm TZ}}(z_2)
    \\
    &+ i^{s_1}\Lambda (1 - s_1) \sum_{n = 0}^{s_1+1}  \left(\begin{matrix}
        s_1+s_2-n+2\\
        s_1 - n + 1
    \end{matrix} \right)  \p^{s_1 - n + 1}\delta^{(2)}(z_{12}) \bar{\p} \p^n \mathcal{G}_{s_1+s_2+1}^{-,{\rm TZ}}(z_2).
     \end{split}
\end{equation}
A derivation of these formulas was proposed in \cite{Bittleston:2024rqe}, where it was shown that the same $\mathcal{L}_{\Lambda}w_{1+\infty}$ algebra arises from the deformation of the Poisson structure of the twistor space of self-dual 4-dimensional spacetimes with non-vanishing cosmological constant $\Lambda$. 

Nevertheless, these works  left several, in our view, important questions open. Firstly, in 4d AFS, the conformal primary gravitons are clearly identified with moments of the asymptotic news tensor  \eqref{eq:def-cpg}. A similar definition in terms of asymptotic (A)dS$_4$ data remained unknown. Secondly, as reviewed in Section \ref{sec:flatMC}, the $\mathcal{L} w_{1+\infty}$ algebra of AFS was realized in \cite{Freidel:2021dfs, Freidel:2021ytz} as the algebra of a tower of \textit{non-linear} higher-spin, Lorentz-covariant charges. The $s = 0$ and $s  = 1$ charges in this tower were closely related to the generators of the extended BMS$_4$ group. Prior to our work, the (A)dS$_4$ boundary conditions and associated phase space that would allow for the construction of a similar tower of higher-spin charges were unknown. Finally, the relation between the TZ OPE and the OPE of local operators in a CFT$_3$ dual to gravity in (A)dS$_4$ remained unclear. It was recently shown in \cite{Strominger:2026ota} that generic CFT$_3$ admit a universal construction of a $\mathcal{L}_{\Lambda}w_{1+\infty}$ algebra from modes of light-ray operators associated with the stress tensor. For reasons that we will explain, the construction proposed in \cite{Strominger:2026ota} is naively unrelated to that in celestial or Carrollian CFT. In particular, the light-ray operators modes therein do not smoothly become modes of conformally soft gravitons at $\Lambda = 0$. In the remainder of this work we will address all these questions.

More precisely, we will provide a definition of
$\GTZ{\Delta}{-}$ in terms of the phase space variable
$Q_{-2}$ related to the (A)dS$_4$ holographic stress
tensor through \eqref{Q-2}. We will show that these operators are \textit{timelike/spacelike line operators}
constructed from the 3d CFT holographic stress tensor, with
definite quantum numbers under the complexified Lorentz
subalgebra
${\mathfrak{so}}(3,1)$$_{{\mathbb{C}}}$
    $\simeq
    {\mathfrak{sl}}$$(2,{\mathbb{C}})$$
    \,\oplus\,$$
    {\mathfrak{sl}}$$(2,{\mathbb{ C}})$
of the complexified 3d conformal algebra.
Consistently with the complexification of our gravitational
phase space, we treat the two chiral factors independently
without specifying a real form. We will first establish
the primary transformation properties of these operators
with respect to the holomorphic $\mathfrak{sl}(2)$ factor
to linear order in $\Lambda$ when $C = \bar{C} = 0$. We will then show that they
transform as primaries under the full complexified Lorentz
subalgebra of the (A)dS$_4$ isometry algebra upon properly accounting for the field-dependent
corrections to its generators induced by fluctuations of
the boundary metric.

In the flat limit, these operators make contact with the
conformal primary gravitons \eqref{eq:def-cpg}, subject
to the matching prescription discussed below, while the
reference cut is identified with a patch of the celestial
sphere, in line with
\cite{deGioia:2022fcn,Bagchi:2023fbj,deGioia:2023cbd,
deGioia:2024yne,deGioia:2025mwt}.
We will finally establish the correspondence between the
canonical action of the (A)dS higher-spin charges constructed
in Section \ref{sec:charges} and the OPEs
\eqref{eq:lambda-ope1} and \eqref{eq:lambda-ope2}, thereby
obtaining an (A)dS$_4$ counterpart of the 4d AFS bulk-boundary
dictionary \eqref{eq:ope-br}.

\subsection{(A)dS$_4$ isometry algebra and its subalgebras}
\label{sec:subalg}

The $\Lambda$-BMS algebra contains the global (A)dS$_4$ isometry algebra as a subalgebra. In a non-radiative region of the conformal boundary, we find from \eqref{eq:global-gens} that the latter is generated by the vector fields
\begin{equation}
\label{eq:confgens}
    \begin{split}
        P_1 &= \partial_u, \\
        P_2 &= z \partial_u -2 \Lambda u \partial_{\bar{z}},\\
        P_3 &= \bar{z} \partial_u -2 \Lambda u \partial_{z},\\
        P_4 &= \left(z \bar{z} -  \Lambda u^2  \right) \partial_u -2 \Lambda u \left( z\partial_z + \bar{z} \partial_{\bar{z}} \right), \\
        L_1^{(r)} &=  \partial_z, \quad L_2^{(r)} = \partial_{\bar{z}}, \quad L_3^{(r)} = z \partial_z - \bar{z} \partial_{\bar{z}}, \\
        L_1^{(b)} &= uz \partial_u - \Lambda u^2 \partial_{\bar{z}} + z^2 \partial_z, \quad L_2^{(b)} = u\bar{z} \partial_u -\Lambda u^2  \partial_{z} + \bar{z}^2 \partial_{\bz}, \\
        L_3^{(b)} &= z\partial_z + \bar{z} \partial_{\bar{z}} + u \partial_u.
    \end{split}
\end{equation}
In the flat space limit $\Lambda = 0$, $P_i$ become translations and $L_i^{(r)/(b)}$ become Lorentz transformations. $L_i^{(r)}$ are divergence-less. It is straightforward to show that the latter generate an $\mathfrak{so}(3,1)$ subalgebra of the 3d conformal algebra, whereby the standard basis is obtained by taking the linear combinations
\begin{equation}\label{eq:lorentzvectors}
\begin{split}
    L_0 = \frac{1}{2}\left(L_3^{(r)} + L_3^{(b)}\right), \quad L_{-1} = L_1^{(r)}, \quad L_1 = L_1^{(b)}, \\
     \bar{L}_0 = - \frac{1}{2}\left(L_3^{(r)} - L_3^{(b)}\right), \quad \bar{L}_{-1} = L_2^{(r)}, \quad \bar{L}_1 = L_2^{(b)}.
    \end{split}
\end{equation}

Upon complexification, the Lorentz algebra decomposes into
two commuting chiral factors,
${\mathfrak{so}}(3,1)$$_{{\mathbb{C}}}$
    $\simeq
    {\mathfrak{sl}}$$(2,{\mathbb{C}})$$
    \,\oplus\,$$
    {\mathfrak{sl}}$$(2,{\mathbb{ C}})$,
generated respectively by $L_i$ and $\bar L_i$.
The Lorentzian reality condition relates the two factors
by complex conjugation. Since our gravitational phase
space is complexified, we treat the two chiral factors
independently and refer to them as the left- and
right-moving $\mathfrak{sl}(2)$ subalgebras, without
specifying a real form.
Their action on 3d conformal primaries
$O_{\Delta_0,J}$ of dimension $\Delta_0$ and spin $J$
is given by
\begin{equation}
\label{eq:sl2act}
\begin{split}
    [L_{-1}, \OCFT{\DCFT, J}] &= \p \OCFT{\Delta_0, J}, \\
    [L_{0}, \OCFT{\DCFT, J}] &= \left(\frac{\DCFT + u\p_u + J}{2}  + z\p\right)  \OCFT{\DCFT, J}, \\
    [L_{1}, \OCFT{\DCFT, J}] &= \left( (\DCFT + u \p_u + J) z + z^2 \p - \Lambda u^2 \bar{\p} \right)\OCFT{\DCFT, J}, 
    \end{split}
\end{equation}
and similarly for $\bar{L}_i$. By definition, $\OCFT{\Delta_0, J}$ transform in irreducible representations of the 3d conformal algebra.

For notational simplicity, we will continue to denote the
complexified Lorentz algebra by $\mathfrak{so}(3,1)$ and
refer to its two commuting chiral factors as the left- and
right-moving $\mathfrak{sl}(2)$ subalgebras, without specifying
a real form. In the following, we will be interested in decomposing a 3d
conformal primary in terms of primaries with respect to the
$\mathfrak{so}(3,1)$ subalgebra and its chiral factors. Our goal is therefore to decompose irreducible
representations of the 3d conformal algebra into
representations of these 2d or 1d conformal subalgebras.
The analogous problem for 4d Poincar\'e led to the celestial holography program \cite{Pasterski:2021raf}, while the analogous construction for the lightcone subgroup of the conformal group led to the study of lightray operators in CFT \cite{Kravchuk:2018htv}. Related questions were studied in the de Sitter context in \cite{LimicNiederle1968,Hogervorst:2016hal,perezvaldes2026sporadic}. 

In the presence of a time-dependent boundary metric, the generators acquire $C$-dependent corrections. Unlike in AFS, these appear already at the boundary, namely in the limit $r \rightarrow \infty$ and they can be found by solving the equations \eqref{eq:paramsevoeq}. For $\bar{C} = 0$, only $P_3$, $P_4$ and $L_2^{(b)}$ receive corrections at $\mathcal{O}(\Lambda^2)$ since
\begin{equation}
    \p_u Y^{\bz} = -2 \Lambda \p_z f + 4 \Lambda^2 \p_u^{-1} C \p_{\bz} f.
\end{equation}
We therefore find the following corrections to \eqref{eq:confgens}
\begin{equation}
    \begin{split}
        \Delta P_3 &= 2\Lambda^2 \p_{\bz} \p_u^{-3}C \p_u + 4 \Lambda^2 \p_u^{-2}C \p_{\bz},\\
        \Delta P_4 &= z \Delta P_3, \\
        \Delta L_2^{(b)} &= 2\Lambda^2\partial_{\bar z}\p_{u}^{-2}(u\p_{u}^{-1}C) \partial_u +4\Lambda^2\p_{u}^{-1}(u\p_{u}^{-1}C)\partial_{\bz}.
    \end{split}
\end{equation}
The resulting generators obey the same algebra as \eqref{eq:confgens} with respect to the field-dependent (Lie algebroid) bracket introduced in Section \ref{sec:MC}. Further details can be found in Appendix \ref{subsection:lorentzalgebra}. These corrections will be important in our identification of the $\mathfrak{so}$$(3,1)$ primaries below.

\subsubsection{ $\mathfrak{sl}$$(2)$ and  $\mathfrak{so}$$(3,1)$ primaries in CFT$_3$}
\label{sec:sl2primary}

An irreducible representation of a subalgebra of the 3d conformal algebra can be constructed by picking an orbit with respect to the associated subgroup inside the conformal boundary and inducing the representation from its stabilizer. 
In terms of 3d conformal primaries, this construction amounts to searching for operators $\OCCFT{h}$ that diagonalize the  1d or 2d conformal actions, namely transform as primaries with respect to either one or both copies of the $\mathfrak{sl}$$(2)$ subalgebra 
\begin{equation}
\label{eq:sl2prim}
\begin{split}
    [L_{-1}, \OCCFT{h}] &= \p \OCCFT{h}, \\
     [L_{0}, \OCCFT{h}] &= (h  + z\p) \OCCFT{h}, \\
      [L_{1}, \OCCFT{h}] &= (2hz + z^2 \p) \OCCFT{h}, \\
      \end{split}
\end{equation}
and similarly for $\bar{L}_i$ with $h \rightarrow \bar{h}.$ In practice, this can be achieved by integrating the 3d conformal primaries against $\mathfrak{sl}$$(2)$ covariant kernels. 

For $\Lambda = 0$, taking $u$-moments of the 3d conformal primary as in \eqref{eq:def-cpg} can easily be seen to yield operators transforming as $\mathfrak{so}(3,1)$ primaries with respect to the 4d Poincar\'e algebra \cite{Donnay:2021wrk,Freidel:2021qpz}, whose dimensions depend on the power of $u$ in \eqref{eq:def-cpg} and whose spin is inherited from the corresponding Poincar\'e representation. One could try the same integral transform to construct 2d conformal primaries in 3d CFT, however it is easy to see that the last term in the action of $L_1$ and $\bar{L}_{1}$ (cf. \eqref{eq:sl2act}) violates the primary condition.

We will start by searching for $\mathfrak{sl}$$(2) \subset $$~\mathfrak{so}(3,1)$ primaries and, for consistency with our construction of the charges, require that the primary condition is satisfied to linear order in a small-$\Lambda$ expansion. We will take as input the 3d conformal primaries that parameterize the (A)dS$_4$ phase space, namely the boundary metric $ \p_u^{-1}C$  and the 3d stress tensor component $\bar{J}$ defined in \eqref{eq:puqab}, \eqref{Q-2} (see also \eqref{eq:C_J}). 
We recall that $Q_{-2}$ and therefore $\bar{J}$ has 3d conformal dimension $\Delta_0 = 3$ and spin $J = -2$, while $\p_u^{-1}C$ has dimension $\Delta_0 = 0$ and spin $J = 2$.

We will  show that 
\begin{equation}
\label{eq:lin-charge}
\begin{split}
  \mathcal{T}^-_s  &=\int_{0}^{\infty} du u^{s + 1} Q_{-2}^{\Lambda},\qquad
   Q_{-2}^{\Lambda} \equiv \left(1 + \Lambda \p_{u,\infty}^{-2} \p \bar{\p}(\hat\Delta + 1) \right) Q_{-2}
    \end{split}
\end{equation}
and 
\begin{equation}
\label{eq:cc-lin}
\begin{split}
    \mathcal H_s^+
    &\equiv \operatorname{FP}
    \int_0^\infty du\,u^{s+1}\p_u^{-1}C^\Lambda,\quad
    \p_u^{-1}C^\Lambda
    \equiv
    \left(1+\Lambda\p_u^{-2}\p\bar{\p}\hat\Delta\right)
    \p_u^{-1}C,
\end{split}
\end{equation}
are $\mathfrak{sl}$$(2)$ primaries, namely they transform according to \eqref{eq:sl2prim} with weight
\begin{equation}
    2h = \Delta_0 - s - 2 + J
\end{equation}
to $\mathcal{O}(\Lambda^2)$.

Here $\operatorname{FP}$ denotes the finite part of the
integral at $u=+\infty$. Unlike the moments
\eqref{eq:lin-charge}, the boundary metric moments may diverge
even for rapidly decaying shear data, since $\p_u^{-1}C$
generically approaches a non-zero constant at $u=+\infty$
and its $\Lambda$-deformation generates polynomial tails.
Assuming that, order by order in perturbation theory,
\begin{equation}
    \p_u^{-1}C^\Lambda
    =\sum_{k=0}^{K}a_k(z,\bar z)u^k
    +\text{rapidly decaying terms},
\end{equation}
the finite-part prescription amounts to
\begin{equation}
    \mathcal H_s^+
    =\lim_{U\to+\infty}
    \left[
    \int_0^U du\,u^{s+1}\p_u^{-1}C^\Lambda
    -\sum_{k=0}^{K}\frac{a_k}{s+k+2}U^{s+k+2}
    \right].
\end{equation}
This prescription accommodates configurations with non-vanishing
gravitational memory while preserving the conformal covariance
of the moments. We note that the polynomial subtraction commutes with angular derivatives and with the dilation operator and therefore it is sufficient to verify the primary condition at the level of the unrenormalized operator. $\mathcal{T}_s^-$ are already convergent under our assumption that $Q_{-2}$ belongs to the Schwartz space.

We define these moments over the portion $\scri_{\geq0}$ of the conformal boundary, consistently with the construction of the bulk charges and the canonical pairing. This restriction does not affect their conformal transformation properties, since the Lorentz generators considered here preserve the reference cut $u=0$. In particular, the integrations by parts entering the derivation below produce no corner contributions at $u=0$, owing to the explicit powers of $u$ in the integration kernels. The resulting operators therefore carry the same conformal weights as their full-line counterparts. 
Their relation to the standard conformally soft gravitons in asymptotically flat spacetimes is made manifest by introducing the effective radiative field
\be
\mathcal N^\Lambda(u)
=-2\Theta(u)
\int_u^\infty dv\, Q_{-2}^\Lambda(v),
\ee
where the integral defines the retarded extension of the effective news. The operators \eqref{eq:lin-charge} can then be expressed as moments of \(\mathcal N^\Lambda\) over the entire real line. In the flat limit, \(\mathcal N^\Lambda\) reduces to the Bondi news restricted to the future of the reference cut. For radiative configurations for which the reference cut precedes the onset of radiation, these moments coincide with the standard conformally soft graviton operators. More general radiative configurations can be accommodated by varying the reference cut and expressing the resulting moments in a common retarded-time frame.

The moments \eqref{eq:lin-charge} determine the linearized
higher-spin charges \eqref{Q0s} extracted from the master charge \eqref{eq:nc}, while \eqref{eq:cc-lin}
defines analogous moments of their conjugate boundary metric
variable. More precisely, it is the underlying deformed fields
$Q_{-2}^\Lambda$ and $\p_u^{-1}C^\Lambda$ that are related
to the original phase space variables by a canonical
transformation, to the perturbative order considered here.
Specifically, the $\Lambda$-deformation of $Q_{-2}$ and $\p_u^{-1} C$ defined in \eqref{eq:cc-lin} and \eqref{eq:lin-charge} is a canonical transformation with respect to \eqref{eq:fundamentalbracket}, namely \footnote{To derive \eqref{CRL} one uses \eqref{eq:fundamentalbracket} to first write
\be
\{\partial_u^{-1}C^\Lambda(\iota),Q^\Lambda_{-2}(\iota')\}&=\frac{\kappa^2}{4}
\left(
1+ \Lambda \p_{u}^{-2} \p \bar{\p} \hat\Delta
+ \Lambda \p_{u',\infty}^{-2} \p' \bar{\p'} (\hat\Delta'+1)
\right)
\delta(\iota,\iota') +\cO(\Lambda^2).
\la{CRL-2}
\ee
From the distributional identity
\be
\p_{u',\infty}^{-2} \p' \bar{\p'} (\hat\Delta'+1)
\delta(\iota,\iota') 
=\left[\p_{u,\infty}^{-2} \p \bar{\p} (\hat\Delta+1)\right]^T \delta(\iota,\iota'),
\ee
 the transposition identities
\be
(\p_{u,\infty}^{-1})^T =-\p_{u}^{-1}\,,\quad
\hat\Delta^T =1-\hat\Delta\,,\quad
(\p \bar{\p})^T =\p \bar{\p},
\ee
and the commutator $[\hat\Delta,\p_{u}^{-2}]=2 \p_{u}^{-2}$, it is immediate to see that the two $\Lambda$-corrections in \eqref{CRL-2} cancel each other.
}
\be
 \{\partial_u^{-1}C^\Lambda(\iota),Q^\Lambda_{-2}(\iota')\}&=\frac{\kappa^2}{4}\delta(\iota,\iota') +\cO(\Lambda^2).
 \la{CRL}
\ee

The computation amounts to computing the action of the $\mathfrak{sl}$$(2)$ generators on the kernel involved in the definition of $\mathcal{T}_s^-$ and $\mathcal{H}_s^+$. Since the translation generator $L_{-1}$ commutes with the kernel, we immediately find
\begin{equation}
\begin{split}
    [L_{-1}, \mathcal{T}_s^-] &= \int_0^{\infty} du u^{s + 1} \left(1 + \Lambda \p_{u,\infty}^{-2} \p \bar{\p}(\hat\Delta + 1) \right) \p Q_{-2} = \p \mathcal{T}_s^-,\\
    [L_{-1}, \mathcal{H}_s^+] &= \p \mathcal{H}_s^+.
\end{split} 
\end{equation}
 The action of the scaling generator on the charge is given by 
\begin{equation}
\begin{split}
    [L_{0}, \mathcal{T}_s^-] &= \int_0^{\infty} du u^{s + 1} \left(1 + \Lambda \p_{u,\infty}^{-2}  \p \bar{\p}(\hat\Delta + 1) \right) \left(\frac{1}{2}(1 + u\p_u) + z\p\right) Q_{-2} \\
    &= \left(\frac{1}{2}(-1 - s) + z\p \right) \int_0^{\infty} du u^{s + 1} Q_{-2} \\
    &+ \Lambda \int_0^{\infty} du \frac{u^{s+3}}{(s+3)(s+2)}(2 - s - 4) \left(\frac{1}{2}(1 - s - 4) \p \bar{\p} + \bar{\p} \p + z \p^2 \bar{\p} \right) Q_{-2}\\
    &= 
    \left(\frac{1}{2}(-1 - s) + z\p \right) \mathcal{T}_s^-.
\end{split} 
\end{equation}
For the boundary metric, we similarly find
\begin{equation}
[L_0, \mathcal{H}_s^+] = \left(-\frac{s}{2} + z\p \right)\mathcal{H}_s^+.
\end{equation} 
Finally, the action of a special conformal transformation on the charge is given by
\begin{equation}
\begin{split}
    [L_{1}, \mathcal{T}_s^-] &= \int_0^{\infty} du u^{s + 1} \left(1 + \Lambda \p_{u,\infty}^{-2}  \p \bar{\p}(\hat\Delta + 1) \right) \left((1 + u \p_u)z  + z^2 \p - \Lambda u^2 \bar{\p} \right) Q_{-2} \\
    &= \left((-1 - s) z + z^2 \p -\Lambda e^{2 \p_s} \bar{\p} \right)\int_0^{\infty} du u^{s+1} Q_{-2} \\
    &- \Lambda \int_0^{\infty} du \frac{u^{s+3}}{(s+3)}\left( (1 - s - 4) \bar{\p} + (1 - s - 4 + 2) z\p \bar{\p} + z^2 \p^2 \bar{\p} + \mathcal{O}(\Lambda)\right) Q_{-2}\\
    &= \left((-1 - s) z + z^2 \p\right) \mathcal{T}_s^- + \mathcal{O}(\Lambda^2),
\end{split} 
\end{equation}
where in the first equality we used \eqref{eq:sl2act}, the last equality follows from the cancellation of the $\Lambda$-dependent term in \eqref{eq:sl2act} against the $\Lambda$-correction to the integration kernel and $e^{2\p_s}$ is a weight-shifting operator sending $s \rightarrow s + 2$. 
The action of the same generator on the boundary metric is given by
\begin{equation}
\begin{split}
    [L_{1}, \mathcal{H}_s^+] &= \int_0^{\infty} du u^{s + 1} \left(1 + \Lambda \p_{u}^{-2}  \p \bar{\p} (1 + u \p_u) \right) \left((2 + u \p_u)z  + z^2 \p - \Lambda u^2 \bar{\p} \right) \p_u^{-1}C\\
    &= \left((- s) z + z^2 \p -\Lambda e^{2 \p_s} \bar{\p} \right)\int_0^{\infty} du u^{s+1} \p_u^{-1}C \\
    &- \Lambda \int_0^{\infty} du \frac{u^{s+3}}{(s+2)}\left( (2 - s - 4) \bar{\p} + (2 - s - 4 + 2) z\p \bar{\p} + z^2 \p^2 \bar{\p} + \mathcal{O}(\Lambda)\right) \p_u^{-1}C\\
    &= \left((- s) z + z^2 \p\right) \mathcal{H}_s^+ + \mathcal{O}(\Lambda^2).
\end{split} 
\end{equation}

One can repeat these computations with $L_i \rightarrow \bar{L}_i$. The actions of $\bar{L}_{-1}$ and $\bar{L}_0$ yield the expected transformation of primaries with right-moving $\mathfrak{sl}$$(2)$ weights 
\begin{equation}
    2\bar{h} = \Delta_0 - s - 2 - J.
\end{equation}
However, both $\mathcal{T}_s^-$ and $\mathcal{H}_s^+$ fail to transform as required under the field-independent action of $\bar{L}_{1}$.

As discussed before, this can be understood noticing that the expression for $\bar{L}_1$ in \eqref{eq:lorentzvectors} does not satisfy the evolution equations for the parameters \eqref{eq:paramsevoeq}, hence breaking the gauge chosen for $\Lambda$-BMS. In Appendix \ref{subsection:lorentzalgebra} we resolve this issue by including field-dependent contributions to this generator which ensure that it continues to satisfy the expected algebra under the field-dependent bracket $\llbracket\cdot,\cdot\rrbracket$. The expression found therein is\footnote{We need to keep these corrections even if they are $\mathcal{O}(\Lambda^2)$ because they contribute at $\mathcal{O}(\Lambda)$ to the transformation of $\p_{u}^{-1}C$.}
\begin{equation}\label{eq:modifiedbarlone}
    \bar{L}_1=\left(u\bz+2\Lambda^2\partial_{\bar z}\p_{u}^{-2}(u\p_{u}^{-1}C)\right)\partial_u -\Lambda u^2\partial_z+\left(\bz^2+4\Lambda^2\p_{u}^{-1}(u\p_{u}^{-1}C)\right)\partial_{\bz}.
\end{equation}
The computation of the transformation of $\mathcal{H}^{+}_s$ and $\mathcal{T}^-_s$ under \eqref{eq:modifiedbarlone} is rather involved and presented in Appendix \ref{subsection:lorentzalgebra}. In the end, we obtain the transformation laws
\begin{equation}
    \delta_{\bar L_1}\mathcal{H}^{+}_s=\left(-(s+4)\bz+\bz^2\bar\partial\right)\mathcal{H}^{+}_s, \quad \delta_{\bar L_1}\mathcal{T}^{-}_s =\left(-(s-3)\bar z +\bz^2\bar \partial\right)\mathcal{T}^{-}_s.
\end{equation} We conclude that these operators are in fact primaries under an $\mathfrak{so}(3,1)$ subalgebra of the global (A)dS$_4$ isometry algebra realized by field-dependent transformations in the presence of boundary flux. In order to establish a relation between our construction and the TZ OPE \eqref{eq:lambda-block} which is manifestly invariant under only one  $\mathfrak{sl}$$(2)$ copy, it is sufficient to consider the transformation properties with respect to the corresponding $\mathfrak{sl}$$(2)$ subalgebra of the 3d conformal algebra generated by \eqref{eq:confgens}.

\subsection{Higher-spin action on $\mathfrak{so}$$(3,1)$ primaries}\la{sec:primaries}

In this section we compute the action of the quadratic higher-spin charges on the $\mathfrak{so}$$(3,1)$ primaries identified in section \ref{sec:sl2primary}. We will see that all transformation properties follow from the action of the canonical charge \eqref{eq:nc} on the (A)dS$_4$ boundary data $C$, with parameters $T_n$ subject to the boundary conditions \eqref{ini-1}. We will be interested in the linear component of this action which is
\begin{equation}
\label{eq:lin-action}
    \delta_T^{\Lambda} C \left. \right|_{\rm lin.} = -  2\eth^2 T_0 + 3\eth T_1 C + 2 T_1\eth C + \Lambda C \bar{\eth}T_{-1} - 2\Lambda T_{-1}\bar{\eth} C + T_0 \p_u C.
\end{equation}

The higher-spin action was computed in Section \ref{sec:hsact} by substituting the linear in $\Lambda$ solutions  to the dual recursion relations derived in Section \ref{sec:drr} into \eqref{dTC}. It is given by 
\begin{equation}
\label{eq:higher-spin-act}
\begin{split}
\delta^{\Lambda}_s C\left. \right|_{\rm lin.} &= \sum_{n=0}^{s}
(n+1)\binom{\hat\Delta+2}{s-n}
\p^{s-n}\tau_s
 \p^n(\p_{u}^{-1} )^{s-1} 
 C\\
&-\Lambda \sum_{p = 0}^{s+1} \left[A(p) (\p_{u}^{-1})^{s + 1} \p^{p}C \bar{\p} \p^{s  +1-p}\tau_s + B(p)(\p_{u}^{-1})^{s +1} \bar{\p} \p^p C \p^{s  +1-p}\tau_s \right],
\end{split}
\end{equation}
where $A(p)$ and $B(p)$ were given in \eqref{eq:A} and \eqref{eq:B}.
We recall that just in the flat space case \cite{Cresto:2024fhd, Cresto:2024mne}, the $p \geq 2$ terms in \eqref{eq:higher-spin-act} arise from the first term in \eqref{eq:lin-action}, namely the ``hard'' part of the inhomogeneous shift term, while the remaining terms account for the $p = 0, 1$ terms.

\subsubsection{Higher spin transformation of the linearized charge}
In order to establish a relation between the (A)dS$_4$ charge actions and the TZ OPE, we will need the action of the higher-spin symmetries on (A)dS$_4$ conformally soft gravitons defined in \eqref{eq:lin-charge}. This is determined by the action of the higher-spin symmetries on the linearized charge $Q_{-2}^{\Lambda}$ which we compute next. We show in Appendix \ref{app:transpose-ops} that the higher spin action on $Q_{-2}$ is directly obtained as the  (negative of the) transpose of the higher-spin differential operator in \eqref{eq:higher-spin-act} with respect to the symplectic form and is given by 
\begin{equation}
\label{eq:haq2}
\begin{split}
    \delta_s^{\Lambda} Q_{-2} &= \sum_{k = 0}^s (1+k) \binom{\hat\Delta}{s - k}\p^{s - k}\tau_s \p^k\p_{u,\infty}^{1 - s}  Q_{-2}\\
    &-\Lambda\sum_{k = 0}^{s + 1}(4 - 2k + \hat\Delta(1 + k))\left(\begin{matrix}
        \hat\Delta - 1\\
        s - k + 1
    \end{matrix} \right)\bar{\p} \p^{s  + 1 - k} \tau_s  \p^k \p_{u,\infty}^{-s-1}   Q_{-2} \\
    &+\Lambda \sum_{k = 0}^{s  + 1} (k-1)\left(2 \left(\begin{matrix}
        \hat\Delta - 1\\
        s + 1 - k
    \end{matrix} \right) - k \left(\begin{matrix}
        \hat\Delta \\
        1 + s - k
    \end{matrix} \right)\right)\p^{s + 1 - k} \tau_s \bar{\p} \p^k \p_{u,\infty}^{-s-1}  Q_{-2}.
    \end{split}
\end{equation}
The action on $Q_{-2}^{\Lambda}$ then follows from the definition \eqref{eq:lin-charge}, which implies
\begin{equation}
\label{eq:hsca}
    \delta_s^{\Lambda} Q_{-2}^{\Lambda} =    \delta_s^{\Lambda} Q_{-2} + \Lambda \p_{u,\infty}^{-2} \p \bar{\p}(\hat\Delta + 1) \delta^0_s Q_{-2}.
\end{equation}
 The first term is obtained from \eqref{eq:haq2} by rewriting its RHS in terms of $Q_{-2}^{\Lambda}$ and keeping up to linear terms in $\Lambda$, namely
\begin{equation}
\begin{split}
    \delta_{s}^{0} Q_{-2} 
    &= \sum_{k = 0}^s (1+k) \p^{s - k}\tau_s  \binom{\hat\Delta}{s - k} \p^k\p_{u,\infty}^{1 - s}Q_{-2}^{\Lambda} \\
    &- \Lambda \sum_{k = 0}^s (1+k) \p^{s - k}\tau_s  \binom{\hat\Delta}{s - k} (\hat\Delta -s) \p_{u,\infty}^{-1 - s}\p^{k+1} \bar{\p}Q_{-2}^{\Lambda}.
    \la{ds0Q}
    \end{split}
\end{equation}
The second term is given by
\begin{equation}
\begin{split}
    \p_{u,\infty}^{-2} \bar{\p} \p(\hat\Delta + 1)& \delta^0_s Q_{-2} \\
    &= (\hat\Delta - 1) \sum_{k = 0}^{s+1} \left( (k+1)\left(\begin{matrix}
        \hat\Delta - 2 \\
        s - k
    \end{matrix} \right) +k\left(\begin{matrix}
        \hat\Delta - 2 \\
        s - k +1
    \end{matrix} \right) \right) \bar{\p} \p^{s - k + 1}\tau_s \p_{u,\infty}^{-1 - s} \p^k Q_{-2}\\
    &+(\hat\Delta - 1) \sum_{p = 0}^{s+1} \left( (k+1)\left(\begin{matrix}
        \hat\Delta - 2 \\
        s - k
    \end{matrix} \right) +k\left(\begin{matrix}
        \hat\Delta - 2 \\
        s - k +1
    \end{matrix} \right) \right)  \p^{s - k + 1}\tau_s \p_{u,\infty}^{-1 - s} \bar{\p}\p^k Q_{-2}.\\
    \end{split}
\end{equation}
Finally, we use the identities
\begin{equation}
\begin{split}
    (4 - 2k + \hat\Delta(1 + k))\left(\begin{matrix}
        \hat\Delta - 1\\
        s - k + 1
    \end{matrix} \right) &- (\hat\Delta - 1) \left( (k+1)\left(\begin{matrix}
        \hat\Delta - 2 \\
        s - k
    \end{matrix} \right) +k\left(\begin{matrix}
        \hat\Delta - 2 \\
        s - k +1
    \end{matrix} \right) \right) \\
    &= (\hat\Delta + 3 - s) \left(\begin{matrix}
        \hat\Delta - 1\\
        s - k + 1
    \end{matrix} \right)
    \end{split}
\end{equation}
and 
\begin{equation}
\begin{split}
   &-(k-1)\left(2 \left(\begin{matrix}
        \hat\Delta - 1\\
        s + 1 - k
    \end{matrix} \right) - k \left(\begin{matrix}
        \hat\Delta \\
        1 + s - k
    \end{matrix} \right)\right) - (\hat\Delta - 1)  \left( (k+1)\left(\begin{matrix}
        \hat\Delta - 2 \\
        s - k
    \end{matrix} \right) +k\left(\begin{matrix}
        \hat\Delta - 2 \\
        s - k +1
    \end{matrix} \right) \right) \\
    &+k   \binom{\hat\Delta}{s - k+1} (\hat\Delta -s) = -(s - 1)\left(\begin{matrix}
        \hat\Delta - 1\\
        1 + s - k
    \end{matrix} \right).
    \end{split}
\end{equation}
Working to linear order in $\Lambda$, these allow us to simplify \eqref{eq:hsca} to 
\be
\begin{split}
\delta_{s}^\Lambda\QL
&=\sum_{n=0}^{s}(n+1)\binom{\hat\Delta}{s-n}(\p^{s-n}\tau_s)\p^n(\p^{-1}_{u,\infty})^{s-1}\QL
\cr
&-\Lambda\sum_{n=0}^{s+1}\binom{\hat\Delta-1}{s+1-n}
\left[(\hat\Delta+3-s)(\p^{s+1-n}\bar \p\tau_s)\p^n
+(1-s)(\p^{s+1-n}\tau_s)\p^n\bar \p\right](\p^{-1}_{u,\infty})^{s+1}\QL.
\la{dsQ}
\end{split}
\ee
This particularly simple result turns out to agree precisely with the TZ OPE reviewed in Section \ref{sec:tz-rev} as we will explicitly show in Section \ref{sec:OPE}.

\subsubsection{Higher-spin transformation of the boundary metric}

It is interesting to also compute the higher-spin action on the $\mathfrak{so}$$(3,1)$ primary \eqref{eq:cc-lin} constructed from the boundary metric. The computation is analogous to that leading to \eqref{dsQ} and we defer the details to Appendix \ref{app:hsactc}. The result is
\begin{equation}
\label{eq:hscl}
        \begin{split}
             \delta_s^{\Lambda} C^{\Lambda} &= \delta_s^0 C^{\Lambda}\\
    &- \Lambda\sum_{p = 0}^{s+1} \Big[(\hat\Delta - s - 3)\left(\begin{matrix}
        \hat\Delta + 1\\
        1 + s - p
    \end{matrix} \right) \bar{\p} \p^{s  +1-p}\tau_s (\p_u^{-1})^{s + 1} \p^{p}C^{\Lambda}  \\
    &+ (1 - s)\left(\begin{matrix}
        \hat\Delta + 1\\
        1 + s - p
    \end{matrix} \right)\p^{s  +1-p}\tau_s(\p_u^{-1})^{s +1} \bar{\p} \p^p C^{\Lambda} \Big] + \mathcal{O}(\Lambda^2).
        \end{split}
    \end{equation}
Needless to say, this formula is significantly simpler than \eqref{eq:higher-spin-act}. We found this simplification to rely on the fact that $C^{\Lambda}$ is an $\mathfrak{so}$$(3,1)$ primary to linear order in $\Lambda$. It will be interesting to better understand the representation theoretic origin of this simplification.

\subsection{TZ OPE from charge bracket}\la{sec:OPE}

In this section we show that the bulk higher-spin charge algebra reproduces the $\Lambda$-corrected OPE of conformally soft gravitons proposed by Taylor and Zhu. 

We start by defining (A)dS$_4$ conformal
primary gravitons 
\begin{equation}
\label{eq:gdel-lam}
    G_{\Delta}^{\Lambda,-}
    \equiv -\Gamma(\Delta-2)
    \int_0^\infty du\,u^{2-\Delta}Q_{-2}^{\Lambda}.
\end{equation}
Using the effective radiative field $\mathcal N^\Lambda$
introduced above, we can equivalently express
\eqref{eq:gdel-lam} as
\begin{equation}
    G_{\Delta}^{\Lambda,-}
    =-\frac{1}{2}\Gamma(\Delta-1)
    \int_{-\infty}^{+\infty}du\,
    (u+i\epsilon)^{1-\Delta}\mathcal N^\Lambda(u).
\end{equation}
This equality follows by integration by parts in a domain
of convergence and subsequently by analytic continuation in
$\Delta$.

The full-line representation makes contact with the AFS
formula \eqref{eq:def-cpg}. In particular, the mode-selection
argument of Appendix \ref{sec:cpm-gm} applies to the Fourier
modes of $\mathcal N^\Lambda$. Notice, however, that these
modes do not generically coincide with the standard graviton
modes in the flat limit, since $\mathcal N^\Lambda$ reduces
to the Bondi news restricted to the future of the reference
cut. For radiative configurations for which the reference cut
precedes the onset of radiation, we recover
\begin{equation}
    \lim_{\Lambda\to0}G_{\Delta}^{\Lambda,-}
    =\frac{1}{2}G_{\Delta}^{-},
\end{equation}
where $G_{\Delta}^{-}$ is the standard conformal primary
graviton defined in \eqref{eq:def-cpg}, or equivalently in
\eqref{eq:cpg-mode}.
We emphasize that the computation of the higher-spin action
on \eqref{eq:gdel-lam} below is independent of the flat space limit.

In the following we will show that the charge action \eqref{dsQ} implies the OPE \eqref{eq:lambda-ope1}. 
Given the expression \eqref{Q0s}
and \eqref{eq:TZ-primary-desc} together with \eqref{GTZs},
we expect to find
\be
\la{GG}
G_{\Delta}^{\Lambda,-}=  \f{1}2\GTZ{ \Delta}{-}.
\ee
To confirm this, we simply use \eqref{dsQ} and \eqref{eq:gdel-lam} which imply that the (A)dS conformal primary gravitons transform under the higher-spin symmetry as
\begin{equation}
\label{eq:cpa}
\begin{split}
    \delta_s^{\Lambda} G_{\Delta_2}^{\Lambda, -} &= \sum_{n=0}^{s}(n+1)\binom{\Delta_2-2}{s-n}(\p^{s-n}\tau_s)\p^n G_{\Delta_2 - s + 1}^{\Lambda,-}
\cr
&-\Lambda\sum_{n=0}^{s+1}\binom{\Delta_2-3}{s+1-n}
\left[(\Delta_2+1-s)(\p^{s+1-n}\bar \p\tau_s)\p^n
+(1-s)(\p^{s+1-n}\tau_s)\p^n\bar \p\right]G_{\Delta_2 - s - 1}^{\Lambda,-},
\end{split}
\end{equation}
where we have used the identities
\begin{equation}
    \int_0^\infty du\,u^{2-\Delta_2}
    f(\hat\Delta)g(u)
    =
    f(\Delta_2-2)
    \int_0^\infty du\,u^{2-\Delta_2}g(u),
    \qquad
    \hat\Delta=1+u\p_u,
\end{equation}
and, for $n\geq1$,
\begin{align}
    \int_0^\infty du\,u^{2-\Delta_2}
    \left(\p_{u,\infty}^{-1}\right)^n g(u)
    & =
    \frac{(-1)^n}{(n-1)!}
    \int_0^\infty dv\,g(v)
    \int_0^v du\,u^{2-\Delta_2}(v-u)^{n-1}
    \nonumber\\
    &\quad =
    \frac{(-1)^n\Gamma(3-\Delta_2)}
    {\Gamma(3-\Delta_2+n)}
    \int_0^\infty du\,u^{2-\Delta_2+n}g(u)
    \nonumber\\
    &\quad =
    \frac{\Gamma(\Delta_2-n-2)}
    {\Gamma(\Delta_2-2)}
    \int_0^\infty du\,u^{2-\Delta_2+n}g(u).
\end{align}
The first identity follows by successive integrations by
parts for polynomial functions $f$, while the second follows
by exchanging the order of integrations and using the Euler
beta function identity. Assuming regularity of $g$ and its
derivatives at the reference cut and sufficiently rapid decay
at $u=+\infty$, both identities hold for
$\operatorname{Re}(\Delta_2)<3$ and can subsequently be extended
to generic $\Delta_2$ by meromorphic continuation. 
For $n=0$ the second identity is trivially satisfied, while
for negative integer $n$ it follows by repeated integration
by parts, initially in the more restrictive convergence
domain $\operatorname{Re}(\Delta_2)<3+n$.

On the other hand, integrating \eqref{eq:lambda-ope1} against $\tau_s(z_1)$, we obtain
\begin{equation}
\label{eq:lambda-ope1-cf}
\begin{split}
   \int_S \tau_{s}(z_1) q^{\Lambda (0)}_{s}(z_1) &\GTZ{\Delta_2}{-}(z_2) \sim -i \sum_{n = 0}^{s} \left(\begin{matrix}
        \Delta_2 - 2\\
        s - n
    \end{matrix} \right) (n+1) \p^{s - n}\tau_s \p^n \GTZ{1 - s + \Delta_2}{-}(z_2)
    \\
    &- \Lambda i (1 - s + \Delta_2) \sum_{n = 0}^{s +1}  \left(\begin{matrix}
        \Delta_2 -3 \\
        s - n +1
    \end{matrix} \right)  \p^{s - n + 1} \bar{\p} \tau_s \p^n \GTZ{-1 -s + \Delta_2}{-}(z_2)
    \\
    &-\Lambda i (1 - s)\sum_{n = 0}^{s+1}  \left(\begin{matrix}
        \Delta_2 - 3\\
        s - n +1
    \end{matrix} \right) \p^{s - n + 1}\tau_s \bar{\p} \p^n \GTZ{-1-s + \Delta_2}{-}(z_2).
    \end{split}
\end{equation}

We conclude that \eqref{eq:cpa} and \eqref{eq:lambda-ope1-cf} satisfy the OPE/bracket correspondence
\be
\cQ_s^{\Lambda(0)}[\tau] G_{\Delta}^{\Lambda, -}
\leftrightarrow 
-i\{\cQ_s^{\Lambda(1)}[\tau], G_{\Delta}^{\Lambda, -}\}
\ee
upon the identification \eqref{GG}  and $\Lambda \rightarrow -\Lambda$. 
This generalizes the OPE bracket correspondence \eqref{eq:ope-br} established in \cite{Freidel:2021ytz} to (A)dS$_4$ spacetimes. This sign flip in $\Lambda$ will manifest in the $\mathcal{L}_{\Lambda}w_{1+\infty}$ algebra of charges which we compute in the next section.

\subsection{The $\mathcal{L}_{\Lambda}w_{1+\infty}$ charge algebra}\la{sec:algebra}

To compute the algebra of the spin-$s$ charges obtained in Section \ref{sec:charges} up to  order  $\cO(C^0,\Lambda)$, we can use the quadratic charge action \eqref{dsQ} together with the expression \eqref{Q0s} for the linear charges. Explicitly, we have
\be
\{\cQ_{s_1}^{\Lambda}[\tau] , \cQ_{s_2}^{\Lambda}[\tau]\}^{(0)}
&=\{\cQ_{s_1}^{\Lambda(1)}[\tau] , \cQ_{s_2}^{\Lambda(0)}[\tau]\}
+\{\cQ_{s_1}^{\Lambda(0)}[\tau] , \cQ_{s_2}^{\Lambda(1)}[\tau]\}
\cr
&=\delta^\Lambda_{\tau_{s_1}}\cQ_{s_2}^{\Lambda(0)}[\tau] - \delta^\Lambda_{\tau_{s_2}}\cQ_{s_1}^{\Lambda(0)}[\tau].
\la{Qs120}
\ee
We will outline here the main steps of the derivation and present the detailed calculations in Appendix \ref{app:algebra}.

Before proceeding with the explicit computation of the charge
algebra, we recall that the preservation of the phase space
restriction \eqref{C0} is ensured by the wedge condition
$\p^{s+2}\tau_s=0$. Upon integration by parts on $S$, and
assuming the absence of angular boundary contributions, this
condition implies the vanishing of the linearized charges
\eqref{Q0s}, rendering their algebra at linear order in the
gravitational perturbations trivial. Nevertheless, we present
the calculation below for general symmetry parameters in
order to make the structure of the $\Lambda$-deformed algebra
manifest. That the same algebra is realized at quadratic order
in the gravitational perturbations on the wedge subspace is
a direct consequence of the representation theorem for the
master charges \eqref{QQQ}, which is not restricted to the
linearized charges.

It will  be convenient to introduce the $u$-moments defined in 
\eqref{eq:lin-charge}
so that the linear spin-$s$ charge can be written as
\begin{equation}
\cQ^{\Lambda(0)}_{s}[\tau]
=
\f8{\kappa^2}\frac{1}{(s+1)!}
\int d^2z\,
\mathcal{T}^-_s\, \partial^{s+2}\tau_s .
\la{Qs0u}
\end{equation}
We compute separately the $\cO(\Lambda^0)$ and $\cO(\Lambda)$ terms of the last line of \eqref{Qs120}.

\vspace{0.5cm}
\noindent {\it $\cO(\Lambda^0)$ contribution.}
Applying \eqref{dsQ} to the charge \eqref{Q0s}, we obtain
\be
\left.\delta^\Lambda_{\tau_{s_1}}\cQ^{\Lambda(0)}_{s_2}[\tau]\right|_{\Lambda^0}
&= \f8{\kappa^2} \frac{1}{(s_1+s_2)!}\int d^2z\,\mathcal{T}^-_{s_1+s_2-1}\,K_{s_1|s_2},
\ee
with the kernel
\be
K_{s_1|s_2}&=
 -\sum_{j=-1}^{s_1-1}(s_1-j)\binom{s_1+s_2+2}{j+1}X_j,
 \la{Kab-j}
\ee
and
\begin{equation}
 X_j\equiv (\p^{s_1+s_2+1-j}\tau_{s_2})(\p^{j+1}\tau_{s_1}),
 \label{Xj-def}
\end{equation}
Interchanging $s_1\leftrightarrow s_2$ gives
 the single full-range sum
\begin{equation}
 K_{s_1|s_2}-K_{s_2|s_1}
 =-\sum_{j=-1}^{s_1+s_2+1}(s_1-j)\binom{s_1+s_2+2}{j+1}X_j.
 \label{antisym-flat-fullrange}
\end{equation}

To compare this full kernel with the one of the expected bracket at $\cO(\Lambda^0)$, we expand
\be
\p^{s_1+s_2+1}\left[(s_2+1)\tau_{s_2}\p\tau_{s_1}-(s_1+1)\tau_{s_1}\p\tau_{s_2}\right]
=\sum_{j=-1}^{s_1+s_2+1}
C_jX_j,
\label{flat-final-kernel}
\ee
where
\begin{equation}
 C_j=(s_2+1)\binom{s_1+s_2+1}{j}-(s_1+1)\binom{s_1+s_2+1}{j+1}.
 \label{Cj-def}
\end{equation}
Finally, one can show that the coefficient $C_j$ matches exactly the one in \eqref{antisym-flat-fullrange}, namely
\be
 C_j
 =-(s_1-j)\binom{s_1+s_2+2}{j+1},
 \label{Cj-result}
\ee
Hence,
\begin{equation}
 K_{s_1|s_2}-K_{s_2|s_1}
=\p^{s_1+s_2+1}\Big[(s_2+1)\tau_{s_2}\p\tau_{s_1}-(s_1+1)\tau_{s_1}\p\tau_{s_2}\Big],
\label{flat-kernel-proved}
\end{equation}
and 
\be
\left.\left(\delta^\Lambda_{\tau_{s_1}}\cQ_{s_2}^{\Lambda(0)}[\tau] - \delta^\Lambda_{\tau_{s_2}}\cQ_{s_1}^{\Lambda(0)}[\tau]
  \right)\right|_{\Lambda^0}
 =\cQ^{\Lambda(0)}_{s_1+s_2-1}[\tau^{(0)}_{12}],
 \la{flatclosure}
\ee
with
\be
\tau^{(0)}_{12}=(s_2+1)\tau_{s_2}\p\tau_{s_1}-(s_1+1)\tau_{s_1}\p\tau_{s_2}.
\la{tau120}
\ee

\vspace{0.5cm}
\noindent {\it $\cO(\Lambda)$ contribution.}  
For the curvature term of \eqref{Qs120}
we follow the same strategy and derive first the action
\begin{equation}\label{curv-oneorder}
\left.\delta^\Lambda_{\tau_{s_1}}\cQ^{\Lambda(0)}_{s_2}[\tau]\right|_{\Lambda}
 = \f8{\kappa^2}\frac{\Lambda}{(s_1+s_2+2)!}
 \int d^2z\,\mathcal{T}^-_{s_1+s_2+1}
K^{\Lambda}_{s_1|s_2},
\end{equation}
with
\be
\label{kl}
K^{\Lambda}_{s_1|s_2}=K^{(1)}_{s_1|s_2}+K^{(2)}_{s_1|s_2},
\ee
and
where the two kernel contributions are given by
\begin{align}
 K^{(1)}_{s_1|s_2}
 ={}&(s_1+s_2-2)
 \sum_{n=0}^{s_1+1}
 \binom{s_1+s_2+2-n}{s_1+1-n}
 \p^n\left[(\p^{s_2+2}\tau_{s_2})
 (\p^{s_1+1-n}\bar \p\tau_{s_1})\right],
 \label{K1nested}
\end{align}
and
\begin{align}
 K^{(2)}_{s_1|s_2}
 ={}&-(s_1-1)
 \sum_{n=0}^{s_1+1}
 \binom{s_1+s_2+2-n}{s_1+1-n}
 \p^n\bar \p\left[(\p^{s_2+2}\tau_{s_2})
 (\p^{s_1+1-n}\tau_{s_1})\right].
 \label{K2nested}
\end{align}
Through some manipulations performed  in Appendix \ref{app:algebra}, \eqref{kl} can be expressed as
\bea
K^{\Lambda}_{s_1|s_2}
&=\sum_{j=0}^{s_1+1}\binom {s_1+s_2+3}j
\cr
&\times
\left[(s_1+s_2-2)
(\p^{s_1+s_2+3-j}\tau_{s_2})(\p^j\bar \p\tau_{s_1})
-(s_1-1)\bar\p\left(
(\p^{s_1+s_2+3-j}\tau_{s_2})(\p^j\tau_{s_1})
\right)\right].
\label{Kabordered}
\eea
Finally, one can show that the 
 full antisymmetrized kernel $K^{\Lambda}_{s_1,s_2}\equiv K^{\Lambda}_{s_1|s_2}-K^{\Lambda}_{s_2|s_1}$, after combining the  different contributions and rearranging  sum labels, can be written as
\begin{equation}
 K^{\Lambda}_{s_1,s_2}
 =\p^{s_1+s_2+3}\left[
 (s_2-1)\tau_{s_2}\bar \p\tau_{s_1}
 -(s_1-1)\tau_{s_1}\bar \p\tau_{s_2}
 \right].
 \label{Ktotalderivative}
\end{equation}
Using \eqref{Ktotalderivative}, the antisymmetrized curvature contribution is therefore
\begin{equation}
 \left.\left(
 \delta^\Lambda_{\tau_{s_1}}\cQ^{\Lambda(0)}_{s_2}[\tau]
 -\delta^\Lambda_{\tau_{s_2}}\cQ^{\Lambda(0)}_{s_1}[\tau]
 \right)\right|_{O(\Lambda)}
 =\cQ^{\Lambda(0)}_{s_1+s_2+1}[\tau^{(1)}_{12}],
 \label{curvclosure}
\end{equation}
where
\begin{equation}
 \tau^{(1)}_{12}
 =\Lambda\left[(s_2-1)\tau_{s_2}\bar \p\tau_{s_1}
 -(s_1-1)\tau_{s_1}\bar \p\tau_{s_2}
 \right].
 \label{tauminus}
\end{equation}

Combining \eqref{flatclosure} and \eqref{curvclosure}, gives
\be
\{\cQ_{s_1}^{\Lambda}[\tau] , \cQ_{s_2}^{\Lambda}[\tau]\}^{(0)}=
\cQ^{\Lambda(0)}_{s_1+s_2-1}
\left[[\tau_{s_1},\tau_{s_2}]_0\right]
+\cQ^{\Lambda(0)}_{s_1+s_2+1}
\left[[\tau_{s_1},\tau_{s_2}]_1\right],
\la{Qs12}
\ee
where
\be
[\tau_{s_1},\tau_{s_2}]_0=\tau_{12}^{(0)},\quad 
[\tau_{s_1},\tau_{s_2}]_1=\tau_{12}^{(1)}.
\la{taus12}
\ee
 We therefore recover the $\mathcal{L}_{\Lambda}w_{1 + \infty}$ first proposed in \cite{Taylor:2023ajd} up to a sign flip in $\Lambda$.
This sign can be eliminated by observing that the transformation
\begin{equation}
\label{eq:auto}
    \begin{split}
        q_s^{\Lambda} \rightarrow i^{s - 1} q_s^{\Lambda}, \quad \Lambda \rightarrow -\Lambda
    \end{split}
\end{equation}
defines an isomorphism between the complexified $\mathcal{L}_\Lambda w_{1+\infty}$ and $\mathcal{L}_{-\Lambda}w_{1+\infty}$ algebras. 
Consequently, we could have obtained an exact match between the TZ OPE and the (A)dS$_4$ charge algebra by introducing a relative phase in the definition \eqref{GG}. Note however that this phase would manifest in a relative phase between the symmetry action on external graviton states computed using the bulk Poisson bracket as opposed to the OPE with the normalization inherited from the AFS analysis in \cite{Freidel:2021ytz}. It might be interesting to understand if the isomorphism \eqref{eq:auto} has any physical meaning.

\section{Discussion and outlook}\la{sec:disc}

In this work, we constructed a spacetime realization of the $\mathcal{L}_{\Lambda}w_{1+\infty}$ algebra in four-dimensional asymptotically (A)dS spacetimes. Our construction generalizes the higher-spin charge construction in asymptotically flat spacetimes \cite{Himwich:2021dau, Strominger:2021mtt, Freidel:2021ytz} and provides a gravitational interpretation of the deformation of the celestial graviton OPE proposed by Taylor and Zhu \cite{Taylor:2023ajd}. A central ingredient in our analysis is the reorganization of the asymptotic Einstein equations into a hierarchy of evolution equations for higher-spin charges related to components of the Weyl tensor in a large-$r$ expansion. This allows us to construct the charges as functionals on the gravitational phase space variables and to establish, perturbatively in metric fluctuations and $\Lambda$, a representation of the $\Lambda$-deformed symmetry bracket. The emergence of the same algebra for either sign of the cosmological constant suggests that this structure captures universal properties of four-dimensional gravity which are not intrinsically tied to the null character of its conformal boundary.

Several aspects of our construction deserve further discussion, both in relation to the choice of gravitational phase space and in view of recent developments in the twistor and holographic descriptions of the $\mathcal{L}_\Lambda w_{1+\infty}$ algebra \cite{Strominger:2026ota,Goodenbour:2026wkp}.

\begin{itemize}

\item {\it Boundary conditions and gravitational phase space.}

A distinctive feature of our analysis is that we allow the conformal geometry of the boundary to fluctuate while keeping its conformal scale fixed. For a non-vanishing cosmological constant, the asymptotic Einstein equations in Bondi gauge relate the shear to the evolution of the boundary metric through \eqref{eq:puqab}.
Consequently, unlike in asymptotically flat spacetimes, the shear is directly related to the boundary geometry. Allowing for non-trivial shear configurations therefore requires  a departure from the standard boundary conditions employed in the AdS/CFT correspondence. This is essential for obtaining a non-vanishing boundary symplectic form and hence for realizing the higher-spin algebra as an algebra of canonical generators on the gravitational phase space considered here. 

In de Sitter, the conformal boundary is a Cauchy slice and similar metric fluctuations have been encountered early on in discussions of asymptotic symmetries at $\mathscr{I}$ \cite{Anninos:2010zf}. On the other hand, in AdS, the typical choices of boundary conditions employed for AdS/CFT applications typically ensure that the boundary symplectic form vanishes (although see \cite{Fiorucci:2020xto,McNees:2025acf} for  discussions of ``leaky'' boundary conditions). We emphasize that our construction does not necessarily rule out a realization of the bulk charge algebra within the usual setting of AdS/CFT (see e.g. \cite{Krishna:2026xxo}), but rather it calls for a better understanding of the boundary description of gravitational waves in AdS. For instance, one could consider a bulk source in  the fundamental domain ($\tau \in [-\frac{\pi}{2}, \frac{\pi}{2}]$) of Lorentzian AdS which starts to emit radiation at $\tau = 0$. The radiation will reach the boundary at $\tau \geq \frac{\pi}{2}$. On the other hand, AdS/CFT posits that this event should admit a boundary description in the fundamental domain, where one usually imposes Dirichlet boundary conditions. For our charge construction to carry through, it is also sufficient for the boundary metric to fluctuate outside the fundamental domain. Stokes' theorem suggests that one might be able to realize it in terms of data on a bulk AdS Cauchy slice subject to the Wheeler--De Witt constraints. This question has been addressed for scalars in \cite{Navarro:2026rna} and we aim to revisit the gravity version of this problem in future work.

Another interesting aspect of our analysis is the relation to flat space holography. The symplectic structure \eqref{Omega-rest} takes the same form as that on the radiative phase space of asymptotically flat gravity. Nevertheless, the physical interpretation of the conjugate variables is different. At non-zero cosmological constant, $Q_{-2}$ is related to a transverse component of the holographic stress tensor, while $\partial_u^{-1}C$ parametrizes a deformation of the boundary geometry.  In AFS on the other hand, the two are replaced by the news and the shear. This suggests a natural starting point for relating the holographic dictionaries in AdS and flat space and, in particular, might lead to a better understanding of the holographic stress tensor in AFS \cite{Kapec:2016jld} whose status as a local operator in the celestial CFT is still unclear \cite{Banerjee:2022wht,Himwich:2025bza,Pranzetti:2025flv}.

It would also be interesting to understand whether this phase space can be embedded into a more general formulation in which the conformal scale and both helicity components of the boundary metric are allowed to fluctuate, by relaxing our restriction  $\bar C=0$. This should not be confused with a self-dual truncation of the bulk theory. While the former suppresses one helicity component of the asymptotic shear, it does not eliminate the corresponding chirality of the Weyl tensor. Relaxing this restriction would require accounting for the coupling between the two helicity sectors, which becomes explicit in the charge evolution equations at higher orders in the cosmological constant. Whether the resulting algebra can be understood as an extension of the two chiral copies of $\mathcal{L}_\Lambda w_{1+\infty}$ remains an important open question.

\item {\it Relation to the ambitwistor construction and CFT$_3$ light-ray operators.}

A complementary construction of the $\mathcal{L}_\Lambda w_{1+\infty}$ charges in asymptotically AdS$_4$ spacetimes appeared in \cite{Goodenbour:2026wkp}. 
The authors take as their starting point the twistor realization of the $\mathcal{L}_\Lambda w_{1+\infty}$ algebra in terms of local holomorphic contact diffeomorphisms. They construct the associated Noether charges from a twistor action and, exploiting LeBrun's Heaven on Earth correspondence together with the Penrose transform, express these charges in terms of spacetime data at the conformal boundary. Their construction thereby establishes a dictionary between the twistor realization of the symmetry algebra and light-ray operators in the boundary CFT$_3$.

There are several points of contact between the two approaches, as well as important differences.

First, the phase spaces underlying the two constructions are different. The spacetime expressions of \cite{Goodenbour:2026wkp} are presented for linearized gravity around an AdS background with a fixed, conformally flat boundary metric. In this setting, the holographic stress tensor encodes the free asymptotic data, while the leading magnetic part of the Weyl tensor vanishes. The two chiral Weyl spinors are consequently not independent at the boundary. By contrast, our construction allows for fluctuations of the boundary conformal geometry and retains quadratic contributions to the gravitational charges. The latter are essential for realizing the algebra through the canonical bracket associated with the non-vanishing boundary symplectic form. The twistor construction accounts for bulk non-linearities in principle. In practice, it is not clear (to us at least) which aspects of the geometry of twistor space would single out our bulk construction of the non-linear charges, which relied on particular large-$r$ falloffs of the Lorentzian metric, phase space restrictions and a small-$\Lambda$ expansion.

This distinction is also reflected in the interpretation of the higher-spin transformations. In the ambitwistor construction, the higher-spin generators generally induce deformations of the boundary conformal structure and hence do not preserve the original Dirichlet phase space. In our construction, deformations of the boundary metric are instead incorporated into the phase space from the outset. It would therefore be interesting to determine whether the boundary conditions adopted here provide a natural enlargement of the Dirichlet phase space on which the ambitwistor transformations can be realized canonically, and whether their action agrees with the higher-spin transformations derived in Section \ref{sec:MC}.

Another point of comparison is the hierarchy of charge evolution equations. In the boundary coordinates employed in \cite{Goodenbour:2026wkp}, the linearized hierarchy takes the form
\be
\p_{\perp}\mathcal Q_s = \partial_+\mathcal Q_{s-1}
+
\partial_-\mathcal Q_{s+1},
\qquad s\in\mathbb Z.
\ee
After an appropriate spin-dependent normalization of the charge aspects and transformation to Bondi coordinates, this agrees locally with the linearization of our hierarchy,
\be
\eth_u Q_s = \eth Q_{s-1}
-\Lambda\bar\eth Q_{s+1}.
\ee
Nevertheless, the two constructions employ different strategies to solve the higher-spin hierarchy. While our prescription relies on inverse $u$-derivatives and treats the cosmological constant perturbatively, the prescription of \cite{Goodenbour:2026wkp} generates higher-spin charge aspects from lower-spin data by means of inverse angular derivatives. Formally, an analogous upward recursion can be obtained from our hierarchy by solving for $Q_{s+1}$ rather than for $Q_s$, namely
$$
Q_{s+1}=\frac{1}{\Lambda}\bar\eth^{-1}\left(\eth Q_{s-1}+\frac{s+1}{2}CQ_{s-2}-\eth_u Q_s\right)+O(\Lambda),
$$
subject to the existence of the angular inverse and up to possible homogeneous solutions. The explicit inverse power of the cosmological constant makes the flat limit of this prescription less manifest, although it does not necessarily render it singular since, for families of solutions admitting a smooth flat limit, the numerator vanishes at $\Lambda=0$ after imposing the flat-space recursion relations. Furthermore, the division by $\Lambda$ lowers the perturbative accuracy of the hierarchy by one order, so that reconstructing the higher-spin charges to linear order in $\Lambda$ through this prescription would require knowledge of the evolution equations to quadratic order in $\Lambda$. Establishing the equivalence between the two recursive constructions would therefore require 
extending our analysis beyond the leading perturbative order in $\Lambda$.

The difference between these two recursive prescriptions raises a more general question about the information encoded in the higher-spin charge aspects. Indeed, in the Fefferman–Graham description of asymptotically (A)dS$_4$ gravity, the boundary metric and the holographic stress tensor exhaust the independent data entering the formal asymptotic expansion of the metric, subject to the appropriate constraints. From this perspective, the higher-spin aspects should not contain any additional independent asymptotic gravitational data, but simply provide a distinguished reorganization of the same information. This expectation is consistent with the structure of the hierarchy at non-vanishing cosmological constant, whereby the equation for $Q_s$ determines an angular derivative of $Q_{s+1}$ in terms of lower-spin data and their derivatives. Subject to the angular integrability conditions and the specification of possible homogeneous solutions, the upward recursion may thus be understood as an alternative to the Fefferman–Graham reconstruction of the asymptotic gravitational field. On the other hand, solving the equations perturbatively in $\Lambda$ as we did, in general requires specifying an infinite set of corner variables at a cut of the conformal boundary. These have been chosen to vanish in our construction, but may be non-vanishing in the presence of matter and black holes.

Unlike the former, the latter situation is qualitatively  similar to that in asymptotically flat spacetimes, where the disappearance of the term proportional to $\Lambda\bar\eth Q_{s+1}$ renders the hierarchy triangular in spin. Solving the resulting evolution equations requires specifying additional corner integration data at each spin, which are not in general determined by the radiative data and the leading Weyl coefficients. This freedom is removed in the higher-spin charge construction by imposing $Q_s|_{u=+\infty}=0$. At non-vanishing cosmological constant, by contrast, the endpoint conditions should be understood as compatibility conditions on the boundary metric and stress tensor data from which the higher-spin aspects are reconstructed. The change in the recursive structure of the hierarchy reflects the change in the characteristic nature of the conformal boundary. In this sense, the flat limit, while smooth at the level of the symmetry algebra, is potentially degenerate at the level of the asymptotic reconstruction problem. It would be particularly interesting to understand how information encoded in the  (A)dS boundary data is reorganized into independent corner data in the strictly flat theory.

 Comparing our construction of the charges with that proposed in \cite{Goodenbour:2026wkp} suggests that asymptotically (A)dS$_4$ spacetimes admit several bases of generators that realize the $\mathcal{L}_{\Lambda}w_{1 + \infty}$ algebra. It appears that the choice of boundary conditions singles out a distinguished set. To see this, we can compare the charges constructed in \cite{Goodenbour:2026wkp} to those constructed herein. In both cases, these are related to the stress tensor, but the maps are different.

  In \cite{Goodenbour:2026wkp}, the latter is parameterized by the five charge aspects $ Q_s$, $-2\leq s\leq2$, through
\be
T_{ab}=\frac14
\left(
\begin{matrix}
4 Q_0&2 Q_1&2 Q_{-1}\\
2 Q_1& Q_2& Q_0\\
2 Q_{-1}& Q_0& Q_{-2}
\end{matrix}
\right),
\ee
in the boundary frame $(y^\perp,y^+,y^-)$. In our formulation, the relation between the holographic stress tensor and the NP charge aspects follows from \eqref{eq:holo-st} and \eqref{eq:Weyl-bdry} and is explicitly given by
\begin{equation}
T_{ab}=-\frac{\eta}{\kappa^2\ell}
\begin{pmatrix}
4(Q_0+\bar Q_0)
&
2\left(Q_1-\frac{\bar Q_{-1}}{\Lambda}\right)
&
2\left(\bar Q_1-\frac{Q_{-1}}{\Lambda}\right)
\\[5pt]
2\left(Q_1-\frac{\bar Q_{-1}}{\Lambda}\right)
&
Q_2+\frac{\bar Q_{-2}}{\Lambda^2}
&
-\frac{Q_0+\bar Q_0}{\Lambda}
\\[5pt]
2\left(\bar Q_1-\frac{Q_{-1}}{\Lambda}\right)
&
-\frac{Q_0+\bar Q_0}{\Lambda}
&
\bar Q_2+\frac{Q_{-2}}{\Lambda^2}
\end{pmatrix}.
\label{eq:stress_tensor_NP_charges}
\end{equation}

The comparison between the two expressions requires distinguishing the change of tetrad from the choice of boundary conditions. Indeed, while the holographic stress tensor is determined by the leading electric part of the Weyl tensor with respect to the boundary normal, its magnetic counterpart is determined by the Cotton tensor of the three-dimensional boundary metric. The two chiral Weyl spinors are related to the sum and difference of these electric and magnetic contributions. The conformally flat Dirichlet boundary conditions employed in \cite{Goodenbour:2026wkp} imply the vanishing of the leading magnetic Weyl tensor, amounting to relations of the form $Q_s\propto\bar Q_{-s}$ for all $-2\leq s\leq2$. On the other hand,  our restrictions $\bar C=0$ and $\gamma_0=0$ imply only the relation $Q_{-2}=\Lambda^2\bar Q_2$ without requiring the remaining magnetic Weyl components to vanish. The latter are determined by the Cotton tensor of our fluctuating boundary metric.
Consequently, while $Q_{-2}$ can be directly related to a transverse component of the holographic stress tensor, the remaining components of the stress tensor generally involve combinations of both chiralities of the NP charge aspects.
A precise identification of the two sets of charge aspects therefore requires accounting for these magnetic contributions, in addition to the change of tetrad and the relative normalization of the charges. It would be interesting to further elucidate the role of boundary conditions in the construction of the bulk charges and their symmetry action.

Finally, the two approaches suggest complementary interpretations of the celestial generators in terms of non-local operators in a three-dimensional boundary theory. The ambitwistor construction relates the charges to conserved boundary currents, whose integration over null surfaces gives rise to light-ray operators, including the averaged null energy operator and its conformal descendants \cite{Kravchuk:2018htv,Strominger:2026ota}. Our construction instead identifies the Taylor–Zhu conformal primary gravitons with moments of a $\Lambda$-corrected component of the holographic stress tensor \eqref{eq:lin-charge}.
At finite cosmological constant, the curves of integration in this expression are timelike in AdS and spacelike in dS. They become null generators of the conformal boundary only in the Carrollian limit. Thus, although the two constructions realize the same abstract symmetry algebra, their constituent non-local operators are not manifestly identical. Unlike \cite{Goodenbour:2026wkp} who set out to recover the construction of \cite{Strominger:2026ota}, we expect our analysis to be  bulk dual to a generalization of that in \cite{deGioia:2025mwt} accounting for first order corrections in the Carrollian limit of 3d CFT stress tensor OPE blocks. Since it was already emphasized in \cite{Strominger:2026ota} that their construction differs from \cite{deGioia:2025mwt}, understanding the precise relation will likely be non-trivial.

One possibility in relating the two sets of non-local operators is via Stokes' theorem applied to an appropriate set of generalized conserved currents. Establishing such a relation may require extending the relation between asymptotic and generalized symmetries \cite{Tizzano:2026rgr,Freidel:2026iia,Brennan:2026agt} to gravity and in particular, fluctuating bulk and/or boundary geometries. 
In addition to other interesting implications, such a comparison could provide a direct connection between the twistor, spacetime and boundary CFT realizations of the $\Lambda$-deformed celestial symmetry algebra, while clarifying how their respective flat limits are related.

\item{\it Beyond the perturbative approximation.}

There are several natural directions in which the present analysis could be extended. The first concerns the derivation of the higher-spin hierarchy directly from the Einstein equations. While we have established the nonlinear recursion relations through spin $s=3$, to quadratic order in gravitational perturbations and linear order in the cosmological constant, their extension to arbitrary spin has been assumed in the construction of the higher-spin generators. An all-order analysis of the asymptotic Bianchi identities would allow us to establish the precise relation between the higher-spin charges and the subleading coefficients in the radial expansion of the Weyl tensor. It would also clarify the role of the non-local corrections which already appear at low spin.

A second direction concerns the extension of the construction to finite cosmological constant. The fact that the abstract $\mathcal{L}_\Lambda w_{1+\infty}$ bracket contains only a linear deformation in $\Lambda$ does not imply that its gravitational realization truncates at the same order. Both the charges and their action on the phase space data may receive higher-order corrections. The twistor formulation, in which the deformation is encoded geometrically by the infinity twistor, may provide useful guidance in identifying these corrections. The twistor constructions \cite{Bittleston:2024rqe, Goodenbour:2026wkp} suggest that the $\Lambda$-deformation of the $\mathcal{L}w_{1 + \infty}$ algebra may be the unique classical family of deformations consistent with the Jacobi identity. We could not identify an abstract mathematical proof of this fact in the literature, or a classification of the allowed deformations of the $\mathcal{L}w_{1  + \infty}$ algebra.  Any result in this direction may highly constrain the allowed higher-order $\Lambda$ corrections of observables in (A)dS$_4$, possibly beyond the self-dual sector. It would also be important to establish the Jacobi identity for the full field-dependent $\Lambda$-deformed algebroid bracket and to understand its relation to the corresponding twistor symmetry bracket.

The preceding discussion regarding the independence of the higher-spin charge aspects should be distinguished from the question of their completeness as asymptotic observables. Indeed, even if the higher-spin aspects can be reconstructed from the boundary metric and stress tensor at nonvanishing cosmological constant, it does not follow that the converse reconstruction is possible. Already in the asymptotically flat linearized theory, the relation between $\psi_0^{k}$ and $\bar\eth^kQ_{k+2}$ does not capture the spin-2 spherical harmonics with angular momentum $2\leq l<k+2$. These sectors may contain additional integration data whose role in the symmetry algebra remains to be understood. It would therefore be interesting to characterize the kernel and image of the map from the asymptotic gravitational data to the higher-spin observables, both at finite cosmological constant and in the flat limit, and to determine whether additional observables are required to obtain a complete description of the gravitational phase space. 
An important step in this direction would be to establish the dictionary between our higher-spin observables and the canonical gravitational multipole moments. In asymptotically flat spacetimes, such a dictionary has been developed within the multipolar post-Minkowskian framework \cite{Blanchet:2020ngx,Compere:2022zdz,Blanchet:2023pce}, leading in particular to the reconstruction of the metric from an enlarged set of celestial charges in non-radiative regions \cite{Compere:2022zdz}. Related investigations have been carried out in asymptotically de Sitter spacetimes at quadrupolar order \cite{Compere:2023ktn,Compere:2024ekl}. It would be interesting to understand how these results can be incorporated into the higher-spin framework developed here.

Finally, it would be interesting to investigate the consequences of the symmetry algebra at the quantum level. In asymptotically flat gravity, the higher-spin charges are intimately related to soft graviton theorems and celestial OPEs. Our results suggest that an analogous structure survives at nonzero cosmological constant, with the asymptotic news replaced by suitable non-local combinations of the holographic stress tensor. Determining the corresponding Ward identities, their relation to correlation functions in a boundary CFT$_3$, and the possible quantum corrections to the algebra would constitute an important step towards understanding the role of celestial symmetries in gravitational theories beyond asymptotically flat spacetimes.  In particular, linking our construction to the infinite towers of soft theorems in dS \cite{Hinterbichler:2013dpa}, as well as to the problem of boundaries at finite distance which appear to exhibit related metric fluctuations \cite{Anninos:2024xhc,Anninos:2024wpy} would be of significant interest and we hope to report on progress in this direction in the near future.

More generally, the emergence of the same $\Lambda$-deformed algebra from apparently different descriptions suggests that the organization of gravitational observables into representations of a common $\mathfrak{so}(3,1)$ subalgebra may provide a useful framework for isolating universal aspects of four-dimensional gravitational dynamics. Understanding to what extent this organization survives beyond the perturbative regime, and how it depends on the global properties of the gravitational phase space, remains an open problem.

\end{itemize}

\section*{Acknowledgements}

We are grateful to Dionysios Anninos, Stefano Ansoldi, Nicolas Cresto, Laurent Freidel, Adam Kmec, N\'uria Navarro, Monica Pate, Romain Ruzziconi, Ahmed Sheta, Kostas Skenderis, Andrew Strominger and C\'eline Zwikel for discussions. A.R. would like to thank several grant referees over the past two years for providing her with a constant motivation boost through their conviction that some of the ideas materialized in this work could not be realized, and especially Dionysios Anninos and Laurent Freidel for moral support. M.M. is funded by STFC DTP under grant reference UKRI1780. \\

\noindent {\bf AI Statement.}   ChatGPT and Claude Opus 5.5 have been used to audit all computations. The authors are fully responsible for the ideas, their implementation and manuscript preparation. A.R. and M.M. acknowledge Anthropic for granting them free access to Claude since September 2026 through the Claude team plan for research labs.

\appendix

\section{Spin-2 equation}
\label{app:eom}

In this appendix we spell out the expression for $F^{\Lambda}_{AB}$ appearing in \eqref{eom}. This is obtained from the $\mathcal{O}(r^{-2})$ component of the ${\rm E}_{AB}$ equation by recasting it into the form \eqref{eom}. We find 
\begin{align}
F^{\Lambda}_{AB}
={}&
\Bigg[
F_{AB}
-\frac{1}{2\Lambda}\,\partial_u P_{AB}
+\frac{1}{24\Lambda^2}
 D_{(A}D^C\partial_u C_{B)C}
+\frac{1}{48\Lambda^2}D_A D_B R[q]
\nonumber\\
&\qquad
-\frac{1}{32\Lambda}D_A D_B
   \bigl(C_{CD}C^{CD}\bigr)
+\frac{1}{24\Lambda}
 D_{(A}\!\left(C_{B)}{}^C D^D C_{CD}\right)
\nonumber\\
&\qquad
-\frac{1}{16\Lambda}
 C_{AB}D_C D_D C^{CD}
+\frac{1}{8\Lambda}
 C_{C(A}D_{B)}D_D C^{CD}
\Bigg]^{\mathrm{TF}}
+\cdots,
\label{eq:F-Lambda}
\end{align}
where 
    \begin{equation}
P_{AB}
=
\Bigg[
-\frac{1}{12\Lambda^2}\,\partial_u^2 C_{AB}
-\frac{1}{6\Lambda}D_{(A}D^C C_{B)C}
+\frac{R[q]}{12\Lambda}C_{AB}
+ \frac{1}{12\Lambda^2} D_A D_B \p_u \ln \sqrt{{\rm det}(q)} \Bigg]^{\mathrm{TF}} ,
\label{eq:P-AB}
\end{equation}
\begin{equation}
X^{\mathrm{TF}}_{AB}
=
X_{(AB)}-\frac{1}{2}q_{AB}q^{CD}X_{CD}.
\end{equation}
and $\cdots$ denote higher-order contributions in the metric perturbations. 

\section{$\Lambda$-BMS related proofs}
\la{app:LBMS}

\subsection{\texorpdfstring{$\Lambda$-BMS charge and representation theorem}{Lambda-BMS charges and representation theorem}}\la{subsec:lambdabmsrepthm}

In this section we outline the derivation of the representation theorem for $\Lambda$-BMS via a direct use of the radiative Dirac bracket. The computation is rather lengthy, so we provide only some intermediate steps and the final result, avoiding all detailed calculations.

The charge associated with a $\Lambda$-BMS transformation is \cite{Compere:2020lrt}
\begin{equation}\label{eq:lambdabmscharge}
\begin{split}
    Q_{\xi}(u)&=\frac{2}{\kappa^2}\int_Sd\Omega^2(4fM^{\Lambda}+2Y^AN^{(\Lambda)}_A)\\
    &=\frac{2}{\kappa^2}\int_Sd\Omega^2\int_{+\infty}^{u}du'(4\partial_{u'}f M^{\Lambda}+4f\partial_{u'}M^{\Lambda}+2\partial_{u'}N^{(\Lambda)}_AY^A+2N^{(\Lambda)}_A\partial_{u'}Y^A)\\
    &=\frac{2}{\kappa^2}\int_Sd\Omega^2\int_{+\infty}^{u}du'\left(-6\Lambda^2fC_{AB}J^{AB}-6\Lambda D^{B}Y^AJ_{AB}\right),
\end{split}
\end{equation}
where we have used the evolution  equations \eqref{eom} for $M^{\Lambda}$, $N_A^{\Lambda}$  and for the parameters \eqref{eq:paramsevoeq} and assumed that boundary terms at $u = \infty$ vanish. As a result, the charge has been expressed entirely in terms of the canonical variables in \eqref{eq:symplecticformtensorial} and we can directly use the bracket \eqref{eq:diracbracket} to prove that \eqref{eq:lambdabmscharge} represents the algebra of vector fields \eqref{eq:lambdabmsalgebra}
\begin{equation}\label{eq:repthm}
    \{Q_{\bar\xi^{(1)}},Q_{\bar\xi^{(2)}}\}=-Q_{\lbr\bar\xi^{(1)},\bar\xi^{(2)}\rbr}.
\end{equation}
We should note that the evolution equations \eqref{eq:paramsevoeq} imply that the parameters are field dependent and have non-trivial Dirac brackets with the fundamental fields. The modified Lie bracket \cite{Barnich:2010eb}
\begin{equation}
    \lbr\bar{\xi}^{(1)}(f^{(1)},Y^{(1)A}),\ \bar{\xi}^{(2)}(f^{(2)},Y^{(2)A})\rbr\equiv \left[\bar{\xi}_1(f^{(1)},Y^{(1)A}),\ \bar{\xi}_2(f^{(2)},Y^{(2)A})\right]_{\text{Lie}}+\delta_{\bar{\xi}^{(2)}}\bar{\xi}^{(1)}-\delta_{\bar{\xi}^{(1)}}\bar{\xi}^{(2)}
    \la{BTbra}
\end{equation}
ensures that these contributions are exactly cancelled against the terms $\delta_{\bar{\xi}^{(1)}}\bar{\xi}^{(2)}-(1\leftrightarrow2)$.
In the following, we will restrict our attention to the remaining commutators. From the last line of \eqref{eq:lambdabmscharge} we see that we need to compute three contributions which will be referred to as the $CC$-term, $CY$-term and $YY$-term.

Introducing $\int d\iota_1 = \int_{\infty}^{u'} du_1 \int d \Omega_1^2$ and similarly for $\int d\iota_2$ with $u' \rightarrow u''$, the $CC$-term gives
\begin{equation}
    \begin{split}
         &\frac{144\Lambda^4}{\kappa^4}
         \int d\iota_1d\iota_2\,f_1^{(1)}f_2^{(2)}
         \{C_{1AB}J_1^{AB},C_{2CD}J_2^{CD}\}\\
         &=\frac{12\Lambda^2}{\kappa^2}
         \int_Sd\Omega^2\Big[\theta(u'-u'')\left.f^{(1)}f^{(2)}C_{AB}J^{AB}\right|_{u'}-\theta(u''-u')\left.f^{(1)}f^{(2)}C_{AB}J^{AB}\right|_{u''}\Big]\\
         &+
         \frac{6\Lambda^2}{\kappa^2}
         \int d\iota_1\,\theta(u_1-u'')
         C_{1AB}J_1^{AB}
         \bigl(f_1^{(1)}D_{1A}Y_1^{(2)A}-f_1^{(2)}D_{1A}Y_1^{(1)A}\bigr).
    \end{split}
\end{equation}
In the equation above we used the subscripts to keep track of the dependency on the point on $\mathscr{I}$, e.g $f^{(2)}_1\equiv f^{(2)}(\iota_1)$. The  $YY$-term gives
\begin{equation}
    \begin{split}
         &\frac{144\Lambda^2}{\kappa^4}
         \int d\iota_1d\iota_2\,
         \{D_{1A}Y^{(1)}_{1B}J_1^{AB},D_{2C}Y^{(2)}_{2D}J_2^{CD}\}\\
         &=-\frac{12\Lambda}{\kappa^2}
         \int d\iota_1\,\theta(u_1-u'')
         D_{1A}J_1^{AB}
         \bigl(
         Y_1^{(1)K}D_{{1}K}Y^{(2)}_{1B}
         -
         Y_1^{(2)K}D_{1K}Y^{(1)}_{1B}
         \bigr).
    \end{split}
\end{equation}
Finally, the $CY$-term gives
\begin{equation}
    \begin{split}
         &\frac{144\Lambda^3}{\kappa^4}
         \int d\iota_1d\iota_2\,f_1^{(1)}
         \{C_{1AB}J_1^{AB},J_2^{CD}D_{2C}Y^{(2)}_{2D}\}\\
         &=-\frac{12\Lambda}{\kappa^2}
         \theta(u''-u')
         \int_Sd\Omega^2\,
         \left.f^{(1)}J^{AB}D_AY^{(2)}_{B}\right|_{u''}\\
         &+
         \frac{24\Lambda^2}{\kappa^2}
         \int d\iota_1\,\theta(u_1-u'')
         (D_{1A}J_1^{AB})f_1^{(1)}D_{1B}f_1^{(2)}\\
         &-\frac{12\Lambda^2}{\kappa^2}\int d\iota_1\,\theta(u_1-u'')C_{1AB}J_1^{AB}Y_1^{(2)K}D_{1K}f_1^{(1)}\\
         &+\frac{24\Lambda^2}{\kappa^2}\int d\iota_1\,\theta(u_1-u'')J_1^{AB}(D_{1A}f_1^{(1)})(D_{1B}f_1^{(2)}).
    \end{split}
\end{equation}
The last term is symmetric under the simultaneous exchange
$(1,u')\leftrightarrow(2,u'')$ and therefore cancels when the
opposite mixed bracket is included. 

Combining these contributions reproduces the bulk charge with
the parameters $(\hat f,\hat Y)$ of
\eqref{eq:lambdabmsalgebra}, together with the finite-cut terms
\begin{equation}
    \begin{split}
         \{Q_{(f^{(1)},Y^{(1)})}(u')&,Q_{(f^{(2)},Y^{(2})}(u'')\}=-Q_{(\hat f,\hat Y)}\bigl(\max(u',u'')\bigr)\\
         &+
         \frac{12\Lambda^2}{\kappa^2}
         \int_Sd\Omega^2\,
         \Big[
         \theta(u'-u'')
         \left.f^{(1)}f^{(2)}C_{AB}J^{AB}\right|_{u'}
         -
         \theta(u''-u')
         \left.f^{(1)}f^{(2)}C_{AB}J^{AB}\right|_{u''}
         \Big]\\
         &+
         \frac{12\Lambda}{\kappa^2}
         \int_Sd\Omega^2\,
         \Big[
         \theta(u'-u'')
         \left.f^{(2)}J^{AB}D_AY^{(1)}_{B}\right|_{u'}
         -
         \theta(u''-u')
         \left.f^{(1)}J^{AB}D_AY^{(2)}_{B}\right|_{u''}
         \Big].
    \end{split}
\end{equation}

We restrict the symmetry
parameters to those preserving the reference boundary
metric. In view of \eqref{C0} and the restriction
$\bar C=0$, assuming smoothness at the reference cut,
this requires
\begin{equation}
\left.\delta_{\xi^{(i)}}q_{AB}\right|_{u=0}
=
\left.
\left(2D_{(A}Y^{(i)}_{B)}
-q_{AB}D_CY^{(i)C}\right)
\right|_{u=0}
=0,
\qquad i=1,2.
\end{equation}
Since $J^{AB}$ is tracefree, it follows that
\begin{equation}
\left.J^{AB}D_AY^{(i)}_B\right|_{u=0}=0.
\end{equation}
Together with the vanishing of $C_{AB}$ at the reference
cut, this ensures that all the corner contributions in
the bracket above vanish, and hence that
\eqref{eq:repthm} holds on this restricted sector of the
$\Lambda$-BMS algebra.

We emphasize that this argument does not require
$J^{AB}|_{u=0}=0$. The elimination of the corner
contributions is instead a consequence of restricting
the symmetry transformations to those preserving the
reference boundary geometry, consistently with the
higher-spin symmetry construction of Section
\ref{subsec:MCDR}.

\subsection{\texorpdfstring{$\Lambda$-BMS charge as a master charge}{Lambda-BMS charge as a master charge}}\label{subsection:lambdabmsmastercharge}
In this section we will recast the $\Lambda$-BMS charge \eqref{eq:lambdabmscharge} as a master charge. This will connect the construction from Section \ref{subsec:MCDR} to the standard charge associated with asymptotic spacetime symmetries. In particular it will show that the chiral $\Lambda$-BMS is a subalgebra of $\mathcal{L}_{\Lambda}w_{1+\infty}$.

We start by rewriting \eqref{eq:lambdabmscharge} in the helicity formalism and use the dictionary from Section \ref{subsec:bondiweyldictionary}. The charge then takes the form
\begin{equation}
    \begin{split}
        Q_{\xi}&=\frac{2}{\kappa^2}\int_Sd\Omega^2\left(4fM^{\Lambda}+2Y^AN_A^{\Lambda}\right)\\
        &=\frac{2}{\kappa^2}\int_Sd\Omega^2\left(2f(Q_{0}+\bar{Q}_0)+\bar{Y}Q_1+Y\bar{Q}_1-\frac{1}{\Lambda}(YQ_{-1}+\bar Y \bar{Q}_{-1})\right)\\
        &=\frac{4}{\kappa^2}\int_Sd\Omega^2\left(\sum_{n=-1}^1T_nQ_{n}+\sum_{n=-1}^1\bar{T}_n\bar{Q}_{n}\right)\\
        &=\frac{1}{2}\left(\mathcal{Q}^{\Lambda}[T]+\bar{\mathcal{Q}}^{\Lambda}[T]\right), \quad T_k=0 \ \text{for} \ k\geq2,
    \end{split}
\end{equation}
where we have used \eqref{eq:BondiToCovFuncs} and identified
\begin{equation}
\label{eq:idt}
    T_{-1}=-\frac{1}{2\Lambda}Y, \quad T_0=f, \quad T_1=\frac{1}{2}\bar{Y}.
\end{equation}
Above, we defined $Y\equiv Y^Am_{0A}$ and $\bar{Y}\equiv Y^A\bar m_{0A}$. After the identification in \eqref{eq:idt}, the evolution equations for $f$ and $Y^A$ \eqref{eq:paramsevoeq} become
\begin{equation}
    \begin{split}
        \partial_uT_{-1}&=\eth T_0-CT_1,\\
        \partial_uT_0&=\eth T_1-\Lambda\bar{\eth}T_{-1},\\
        \partial_uT_1&=-\Lambda\bar\eth T_0-\Lambda^2\bar{C}T_{-1}.
    \end{split}
\end{equation}
Upon imposing the restriction $\bar{C}=0$,  the equations above become exactly the dual recursion relations \eqref{puT} when $T_{k\geq2}=0$. It is important to notice that the requirement that $T_2=0$ identically implies that $\bar \eth T_1=0$ through the dual recursion equation for $T_2$. This condition can be understood as follows. Consider the $\Lambda$-BMS variation\cite{Compere:2019nbc}
\begin{equation}
    \delta_{\xi}q_{AB}=f\partial_{u}q_{AB}+2D_{(A}Y_{B)}-q_{AB}D_CY^C.
\end{equation}
Its negative helicity component is
\begin{equation}
    \bar{m}_0^A\bar{m}_0^B\delta_\xi q_{AB}=2\Lambda f\bar C +2\bar{\eth}\bar{Y}.
\end{equation}
Therefore the additional requirement $\bar{\eth}T_1=0$ and the phase space restriction $\bar{C}=0$ force negative-helicity $\Lambda$-BMS variations of the boundary metric to vanish. In other words, the subsector of $\mathcal{L}_{\Lambda}w_{1+\infty}$ with $T_{k\geq2}=0$ corresponds to the positive helicity sector of $\Lambda$-BMS. We further notice that the evolution equation $\partial_uT_1=-\Lambda\bar\eth T_0$, together with $[\partial_u,\bar\eth]=0$, forces $\bar\eth^2T_0=0$.

\subsection{Chiral $\Lambda$-BMS is a subalgebra of $\mathcal{L}_{\Lambda}w_{1+\infty}$}\la{app:chiral}

In Appendix \ref{subsection:lambdabmsmastercharge} we have identified chiral $\Lambda$-BMS with the sector of $\mathcal{L}_{\Lambda}w_{1+\infty}$ satisfying
\begin{equation}\label{eq:chiralbmsparams}
    \begin{split}
        \bar{\eth}T_1&=0,\\
        T_{k\geq2}&=0.
    \end{split}
\end{equation}
In order for this sector to constitute a subalgebra we need to show that the conditions \eqref{eq:chiralbmsparams} close under the $\Lambda$-deformed algebroid bracket \eqref{T-algebroid}.

Let us consider $T$ and $T'$ in the chiral $\Lambda$-BMS. Then we have that
\begin{equation}\label{eq:chiralbmsclosure1}
    \begin{split}
        \bar\eth\llbracket T',T\rrbracket^{\Lambda}_1&= \bar\eth\left(2T_1'\eth T_1-\Lambda T_0'\bar\eth T_0+ (\delta_T^{\Lambda}T')_1 - (T\leftrightarrow T')\right)\\
        &=2\bar\eth(T_1'\eth T_1-T_1\eth T_1')=2(T_{1}'[\bar\eth,\eth]T_1-T_{1}[\bar\eth,\eth]T'_1)=0.
    \end{split}
\end{equation}
In the first line we have used $[\bar\eth,\delta^\Lambda_T]=0$ and $\bar\eth^2 T_0=\bar\eth^2 T'_0=0$ . In the second line we have used the commutator \eqref{eq:ethbarethcomm} and $s(T_1)=s(T_1')=-1$. Moreover, we see immediately that
\begin{equation}\label{eq:chiralbmsclosure2}
    \begin{split}
        \llbracket T', T\rrbracket_2^{\Lambda}&=-\Lambda( T'_0\bar\eth T_1-T_0\bar\eth T_1')=0,\\
        \llbracket T',T\rrbracket_k^{\Lambda}&=0 \ \text{for}\ k>2.
    \end{split}
\end{equation}
The shear-dependent terms in \eqref{eq:chiralbmsclosure1} and \eqref{eq:chiralbmsclosure2} vanish because they involve $T_{k\geq2}=0$ (or $T'_{k\geq2}=0$). This completes the proof and  clarifies the relationship between $\Lambda$-BMS and $\mathcal{L}_{\Lambda}w_{1+\infty}$.
\subsection{Lorentz algebra as a subalgebra of $\Lambda$-BMS}\label{subsection:lorentzalgebra}
In this appendix we study how the Lorentz subalgebra of $\Lambda$-BMS is realized in our chiral phase space. In particular, we will show that it is necessary to include a $\mathcal{O}(\Lambda^2)$, field-dependent correction to $\bar{L}_1$ which contributes a $\mathcal{O}(\Lambda)$ correction to the transformation on $C$ under the subalgebra of $\Lambda$-BMS discussed in Section \ref{sec:subalg}. This term will ensure that the $\mathfrak{sl}(2)$ primaries defined in \eqref{eq:lin-charge}, \eqref{eq:cc-lin} transform as primaries with respect to the field dependent realization of the $\mathfrak{so}(3,1)$ subalgebra of $\Lambda$-BMS.

For simplicity, we choose to rewrite the metric $q_{AB}$ in our phase space in complex coordinates. We recall that
\begin{equation*}
        \bar{m}_{0A}(u)=\bar{m}_{0A}(0),\quad m_{0A}(u)=m_{0A}(0)+\Lambda(\p_{u}^{-1}C)\bar{m}_{0A}(0).
\end{equation*}
At the $u=0$ cut, we set the metric to  the one of the plane so that $m^A(0)\partial_A=\partial$ and $\bar{m}^A(0)\partial_A=\bar\partial$. Setting $dz=\bar{m}_A(0)dx^A$ and $d\bar z=m_A(0)dx^A$, it follows that the metric at a generic cut is given by
\begin{equation}\label{eq:complexmetric}
    q_{AB}dx^Adx^B=2dzd\bar z +2\Lambda(\partial^{-1}_{u}C)dz^2.
\end{equation}
In these coordinates, the evolution equations for the parameters \eqref{eq:paramsevoeq} become\\

\begin{equation}
\label{eq:ev-par}
    \begin{split}
        \partial_u f&=\frac{1}{2}(\partial_z Y^z+\partial_{\bar{z}} Y^{\bar z}),\\
        \partial_u Y^{z}&=-2\Lambda\partial_{\bar z} f,\\
        \partial_u Y^{\bar z}&=-2\Lambda\partial_{z} f+4\Lambda^2(\p_{u}^{-1}C)\partial_{ \bar z}f.
    \end{split}
\end{equation}
We immediately see that the naive Lorentz generator $\bar L_1=u\bar{z}\partial_u-\Lambda u^2\partial_z+\bar{z}^2\partial_{\bar z}$ in \eqref{eq:confgens} does not satisfy the third relation. To avoid notational confusion, we stress that these equations are the tensorial evolution equations in the particular coordinate system where $q_{AB}$ takes the form \eqref{eq:complexmetric}. Therefore $Y^z$ and $Y^{\bar z}$ are vector components and should not be confused with the helicity scalars of equation \eqref{eq:idt}. The latter are given by the linear combinations
$Y=m_AY^A=Y^{\bar{z}}+\Lambda\left(\p_{u}^{-1}C\right) Y^z$ and  $\bar{Y}=\bar{m}_AY^A=Y^z$. Moreover, in this coordinate system $\partial=\partial_z$ and $\bar\partial=\partial_{\bar z}$, so we can use the two notations interchangeably. 

It is important to note that one must keep up to and including $\mathcal{O}(\Lambda^2)$ terms in \eqref{eq:ev-par}. This is because
\begin{equation}
    \begin{split}
        \delta_\xi q_{zz}&=f\partial_uq_{zz}+\mathcal{L}_Yq_{zz}-(\partial_z Y^z+{\partial}_{\bar z}Y^{\bar z})q_{zz}\\
        &=2\Lambda(f\partial_u+Y^z\partial_z+Y^{\bar z}{\partial}_{\bar z})\p_{u}^{-1}C+2\Lambda(\partial_z Y^z-\partial_{\bar z} Y^{\bar z})(\p_{u}^{-1}C) +2\partial_z Y^{\bar z},\\
        \delta_\xi (\p_{u}^{-1}C)&=(f\partial_u+Y^z\partial_z+Y^{\bar z}{\partial}_{\bar z})\p_{u}^{-1}C + (\partial_z Y^z-{\partial}_{\bar z}Y^{\bar z})(\p_{u}^{-1}C)+\frac{1}{\Lambda}\partial_z Y^{\bar z},
    \end{split}
\end{equation}
and so, from the last term in second equation, we see that the $\mathcal{O}(\Lambda^2)$ corrections to $Y^{\bz}$ contribute at $\mathcal{O}(\Lambda)$ to the transformation of $\p_{u}^{-1}C$. Consequently, we need to work out the field-dependent corrections of order $\mathcal{O}(\Lambda^2)$ to $\bar{L}_1$, which ensure that the parameters satisfy the evolution equations up to $\mathcal{O}(\Lambda^3)$. 

We start by writing
\begin{equation}
    f=u\bar{z}+\delta f, \quad Y^z=-\Lambda u^2+\delta Y^z,\quad Y^{\bar z}=\bar{z}^2+\delta Y^{\bar z},
\end{equation}
where all the $\d$-terms are of order $\mathcal{O}(\Lambda^2)$.
The evolution equations then become
\begin{equation}
    \begin{split}
        \partial_u\delta f&=\frac{1}{2}(\partial_z\delta Y^z+ \partial_{\bar z}\delta Y^{\bar z}),\\
        \partial_u\delta Y^z&=-2\Lambda\partial_{\bar z}\delta f,\\
        \partial_u\delta Y^{\bar z}&=4\Lambda^2u(\p_{u}^{-1}C)-2\Lambda\partial_z\delta f+4\Lambda^2(\p_{u}^{-1}C){\partial}_{\bar z}\delta f.
    \end{split}
\end{equation}
Neglecting $\mathcal{O}(\Lambda^3)$ terms, the system above simplifies drastically and gives
\begin{equation}
    \begin{split}
        \delta Y^z&=0, \\
        \delta Y^{\bar z}&=4\Lambda^2\p_{u}^{-1}(u\p_{u}^{-1}C),\\
        \delta f &= 2\Lambda^2\partial_{\bar z}\p_{u}^{-2}(u\p_{u}^{-1}C).
    \end{split}
\end{equation}
At $u=0$, where $q_{AB}$ is the metric on the plane, we obtain the field-independent Lorentz generators. Now we have to show that under the bracket $\lbr\cdot,\cdot\rbr$ \eqref{BTbra} we obtain the correct algebra up to $\mathcal{O}(\Lambda^3)$ corrections. Let us start with
\begin{equation}
    \begin{split}
        \lbr\bar{L}_{-1},\bar{L}_{1}\rbr
        &=[\bar{L}_{-1},\bar{L}_1]-\delta_{\bar{L}_{-1}}\bar{L}_1\\
        &=\partial_{\bar z}\left(u\bar z+2\Lambda^2\partial_{\bar z}\p_{u}^{-2}(u\p_{u}^{-1}C)\right)\partial_u
        +\partial_{\bar z}\left(\bar z^2+4\Lambda^2\p_{u}^{-1}(u\p_{u}^{-1}C)\right)\partial_{\bar z}\\
        &-\left(2\Lambda^2\partial_{\bar z}\p_{u}^{-2}(u\partial_{\bar z}\p_{u}^{-1}C)\right)\partial_u
        -\left(4\Lambda^2\p_{u}^{-1}(u\partial_{\bar z}\p_{u}^{-1}C)\right)\partial_{\bar z}\\
        &=u\partial_u+2\bar z\partial_{\bar z}=2\bar{L}_0,
    \end{split}
\end{equation}
and
\begin{equation}
    \begin{split}
        \lbr\bar{L}_0,\bar{L}_1\rbr&=[\bar{L}_0,\bar{L}_1]-\delta_{\bar{L}_0}\bar{L}_1\\
        &= \left[\left(\bar{L}_0-\frac{1}{2}\right)\left(u\bar z+2\Lambda^2\partial_{\bar z}\p_{u}^{-2}(u\p_{u}^{-1}C)\right)\right]\partial_u\\
        &+\bar{L}_0(-\Lambda u^2)\partial_z+\left[\left(\bar{L}_0-1\right)\left(\bar z^2+4\Lambda^2\p_{u}^{-1}(u\p_{u}^{-1}C)\right)\right]\partial_{\bar z}\\
        &-2\Lambda^2\partial_{\bar z}\p_{u}^{-2}\left[u\left(\frac{u}{2}C+\bar z\partial_{\bar z}\p_{u}^{-1}C-\p_{u}^{-1}C\right)\right]\partial_u \\
        &-4\Lambda^2\p_{u}^{-1}\left[u\left(\frac{u}{2}C+\bar z\partial_{\bar z}\p_{u}^{-1}C-\p_{u}^{-1}C\right)\right]\partial_{\bar z}\\
        &=\left[u\bar z+\Lambda^2 u\partial_{\bar z}\p_{u}^{-1}\left(u\p_{u}^{-1}C\right)+2\Lambda^2\bar z\partial_{\bar z}^2\p_{u}^{-2}\left(u\p_{u}^{-1}C\right)-\Lambda^2\partial_{\bar z}\p_{u}^{-2}(u\p_{u}^{-1}C)\right]\partial_u\\
        &-\Lambda u^2\partial_z+\left[\bar z^2+2\Lambda^2u^2\p_{u}^{-1}C+4\Lambda^2\bar{z}\partial_{\bar z}\p_{u}^{-1}\left(u\p_{u}^{-1}C\right)-4\Lambda^2\p_{u}^{-1}(u\p_{u}^{-1}C)\right]\partial_{\bar z}\\
        &-2\Lambda^2\partial_{\bar z}\p_{u}^{-2}\left[u\left(\frac{u}{2}C+\bar z\partial_{\bar z}\p_{u}^{-1}C-\p_{u}^{-1}C\right)\right]\partial_u\\
        &-4\Lambda^2\p_{u}^{-1}\left[u\left(\frac{u}{2}C+\bar z\partial_{\bar z}\p_{u}^{-1}C-\p_{u}^{-1}C\right)\right]\partial_{\bar z}\\
        &=\left[u\bar z+2\Lambda^2\partial_{\bar z}\p_{u}^{-2}(u\p_{u}^{-1}C)\right]\partial_u-\Lambda u^2\partial_z +\left[\bar z^2+4\Lambda^2\p_{u}^{-1}(u\p_{u}^{-1}C)\right]\partial_{\bar z}\\
        &=\bar{L}_1,
    \end{split}
\end{equation}
where in the last equality we used the identities $\p_{u}^{-2}(u^2C)=u\,\p_{u}^{-1}(u\p_{u}^{-1}C)-3\p_{u}^{-2}(u\p_{u}^{-1}C)$, as well as $\p_{u}^{-1}(u^2C) = u^2 \p_{u}^{-1}C - 2 \p_{u}^{-1}(u\p_{u}^{-1}C)$ and we used that $\bar{L}_{-1}$ and $\bar{L}_{0}$ are field-independent.
To conclude the proof we also trivially have that 
\begin{equation}
    \lbr\bar{L}_1,\bar{L}_1\rbr=0.
\end{equation}
Now we shall prove that the quantities in \eqref{eq:lin-charge} and \eqref{eq:cc-lin} transform as primaries under the field-dependent $\bar{L}_1$. We can start from $\p_{u}^{-1}C^{\Lambda}$ and derive
\begin{equation}
    \begin{split}               \delta_{\bar{L}_1}\left(\p_{u}^{-1}C^{\Lambda}\right)&=\left(1 + \Lambda \p_{u}^{-2} \p \bar{\p} \hat\Delta  \right) \delta_{\bar{L}_1}\left(\p_{u}^{-1} C\right)\\
    &=\left(1 + \Lambda \p_{u}^{-2} \p \bar{\p} \hat\Delta  \right)\bigg(\left(u\bar z\partial_u+\bar z^2\bar\partial-2\bar z-\Lambda u^2\partial\right)(\p_{u}^{-1}C)+4\Lambda\partial\,\p_{u}^{-1}\left(u\p_{u}^{-1}C\right)\bigg)\\
    &=\left(u\bar z\partial_u+\bar z ^2\bar\partial-2\bar z\right)(\p_{u}^{-1}C) -\Lambda u^2\partial(\p_{u}^{-1}C)+4\Lambda\partial\,\p_{u}^{-1}\left(u\p_{u}^{-1}C\right)\\
    &+\left(\Lambda \p_{u}^{-2} \partial \bar{\partial} \hat\Delta\right)\left(u\bar z\partial_u
    +\bar z ^2\bar\partial-2\bar z\right)(\p_{u}^{-1}C)+\mathcal{O}(\Lambda^2)\\
    &=\left(u\bar z\partial_u+\bar z ^2\bar\partial-2\bar z\right)\left(\p_{u}^{-1}C^{\Lambda}\right)-\Lambda u^2\partial(\p_{u}^{-1}C)+4\Lambda\partial\,\p_{u}^{-1}\left(u\p_{u}^{-1}C\right)\\
    &+\left[\left(\Lambda \p_{u}^{-2} \partial \bar{\partial} \hat\Delta\right),\left(u\bar z\partial_u
    +\bar z ^2\bar\partial-2\bar z\right)\right]\left(\p_{u}^{-1}C\right)+\mathcal{O}(\Lambda^2).\\
    &=\left(u\bar z\partial_u+\bar z ^2\bar\partial-2\bar z\right)\left(\p_{u}^{-1}C^{\Lambda}\right)+\mathcal{O}(\Lambda^2),
    \end{split}
\end{equation}
where we used the following commutation relations
\begin{equation}
    \begin{split}
            \left[\hat\Delta,\left(u\bar z\partial_u
        +\bar z ^2\bar\partial-2\bar z\right)\right]&=0,\\
        \left[\partial,\left(u\bar z\partial_u
        +\bar z ^2\bar\partial-2\bar z\right)\right]&=0,\\
        \left[\bar\partial,\left(u\bar z\partial_u
        +\bar z ^2\bar\partial-2\bar z\right)\right]&=u\partial_u+2\bar z \bar \partial -2,\\
        \left[\p_{u}^{-2},\left(u\bar z\partial_u
        +\bar z ^2\bar\partial-2\bar z\right)\right]A&=-2\bar z\p_{u}^{-2}A,
    \end{split}
\end{equation}
that imply the commutation relation
\begin{equation}
    \begin{split}
        &\left[\left(\Lambda \p_{u}^{-2} \partial \bar{\partial} \hat\Delta\right),\left(u\bar z\partial_u
        +\bar z ^2\bar\partial-2\bar z\right)\right]\left(\p_{u}^{-1}C\right)\\
        &=\Lambda \p_{u}^{-2} \partial\left[\bar\partial,\left(u\bar z\partial_u
        +\bar z ^2\bar\partial-2\bar z\right)\right]\hat\Delta\left(\p_{u}^{-1}C\right)+\Lambda\left[\p_{u}^{-2},\left(u\bar z\partial_u
        +\bar z ^2\bar\partial-2\bar z\right)\right]\partial \bar{\partial} \hat\Delta\left(\p_{u}^{-1}C\right)\\
        &=\Lambda \p_{u}^{-2} \partial\left(u\partial_u+2\bar z \bar \partial -2\right)\hat\Delta\left(\p_{u}^{-1}C\right)-2\Lambda\left(\bar z\p_{u}^{-2}\right)\partial \bar{\partial} \hat\Delta\left(\p_{u}^{-1}C\right)\\
        &=\Lambda \p_{u}^{-2} \partial\left(u\partial_u -2\right)\hat\Delta\left(\p_{u}^{-1}C\right)
        \cr
        &=\Lambda(u\partial_u-4)\partial\p_{u}^{-2}\hat\Delta\left(\p_{u}^{-1}C\right)\cr
        &=\Lambda(u\partial_u-4)\partial\p_{u}^{-1}\left(u\p_{u}^{-1}C\right)\\
        &=\Lambda u^2\partial\left(\p_{u}^{-1}C\right)-4\Lambda\partial\p_{u}^{-1}\left(u\p_{u}^{-1}C\right).
    \end{split}
\end{equation}
Therefore, the operator defined in \eqref{eq:cc-lin} transforms as a primary with respect to $\bar{L}_1$, namely
\begin{equation}
    \begin{split}
        \delta_{\bar L_1}\mathcal{H}_s^{+}&=\int_{0}^{\infty} du u^{s + 1} \delta_{\bar L_1}\left(\p_{u}^{-1}C^{\Lambda}\right)
        =\int_{0}^{\infty} du u^{s + 1}\left(u\bar z\partial_u+\bar z ^2\bar\partial-2\bar z\right)\left(\p_{u}^{-1}C^{\Lambda}\right)\\
        &=\left(-(s+4)\bar z+\bar{z}^2\bar{\partial}\right)\mathcal{H}_s^{+},
    \end{split}
\end{equation}
 with $\bar h=-\frac{s+4}{2}$.  We have $J=h-\bar{h}=2$ as expected for fields of helicity $2$.
In order to show that also the objects defined in \eqref{eq:lin-charge} transform as primaries under this field-dependent $\bar{L}_1$, we can use the fact that $\p_{u}^{-1}C^{\Lambda}$ and $Q_{-2}^{\Lambda}$ are canonically conjugated \eqref{CRL}. We can hence infer $\delta_{\bar L_1}Q_{-2}^{\Lambda}$ from $\delta_{\bar{L}_1}\left(\p_{u}^{-1}C^{\Lambda}\right)$, as
\bea
\d^\Lambda_{\bar{L}_1} Q_{-2}^{\Lambda}&=
\{\cQ_{\bar{L}_1}^\Lambda[T],Q^{\Lambda}_{-2}\}=
-\f{4}{\kappa^2} \{\int_{\scri_{\geq0}} Q^{\Lambda}_{-2} \mathcal{D}_{\bar{L}_1} (\p_u^{-1} C^{\Lambda}),Q^{\Lambda}_{-2}\}
\cr
&=
-\f{4}{\kappa^2} \{\int_{\scri_{\geq0}} \mathcal{D}^T_{\bar{L}_1} Q^{\Lambda}_{-2} (\p_u^{-1} C^{\Lambda}),Q^{\Lambda}_{-2}\}
=-\mathcal{D}^T_{\bar{L}_1} Q^{\Lambda}_{-2}
\cr
&=\left(u\bar z\partial_u+\bar z ^2\bar\partial+5\bar z\right)Q_{-2}^{\Lambda}+\mathcal{O}(\Lambda^2).
\eea
Again, the transformation above implies that
\begin{equation}
    \begin{split}
        \delta_{\bar L_1}\mathcal{T}_s^{-}&=\int_{0}^{\infty} du u^{s + 1} \delta_{\bar L_1}Q_{-2}^{\Lambda}
        =\int_{0}^{\infty} du u^{s + 1}\left(u\bar z\partial_u+\bar z ^2\bar\partial+5\bar z\right)Q_{-2}^{\Lambda}\\
        &=\left(-(s-3)\bar z+\bar{z}^2\bar{\partial}\right)\mathcal{T}_s^{-}.
    \end{split}
\end{equation}
We see that $\bar{h}=-\frac{s-3}{2}$. We thus obtain $J=h-\bar h=-2$ as expected.

\section{Details on Newman--Penrose computations}\la{app:NP}

This section contains details of the Einstein equations and solution space in the Newman--Penrose formalism.

\subsection{From the BS frame to the NU frame}\la{app:NP_gauge}

The BS frame,
\be\label{eq:BStetrad}
 \ell=\partial_r,\qquad
 n=e^{-2B}\Big(\partial_u+\frac{V}{2r}\partial_r+U^A\partial_A\Big),\qquad
 \hat m=\hat m^A\partial_A,
\ee
can be converted into a frame satisfying~\eqref{eq:gauge_choice} with the following sequence of transformations. We start with a boost,
\be\la{eq:boost}
\ell\to e^{-2B}\ell, \quad n\to e^{2B}n,
\ee
which sets $\kappa=\epsilon+\bar\epsilon=0$, $\rho=\bar\rho$ and
$\tau=\bar\alpha+\beta$. This is followed by a null rotation about $\ell$,
\be\la{eq:nullrot}
 \hat m\to\hat m+\omega\,\ell,\qquad
 n\to n+\bar\omega\,\hat m+\omega\,\hat{\bar m}+\omega\bar\omega\,\ell,
\ee
with $\omega=r^{-1}\eb\s_2+\mathcal{O}(r^{-2})$ 
as fixed by the condition $\pi=0$, together with a spin rotation
\be
\hat m\to e^{i\theta}\hat m
\ee
setting $\epsilon=0$ and whose parameter
$\theta$ is at least quadratic in $\s_2$. Finally, we introduce an affine parameter $r_{\rm NU}$ along $\ell$, obtained by solving the equation $\partial_r r_{\rm NU}=e^{2B}$, i.e.
\be\la{eq:rNU}
 r_{\rm NU}=r+\frac{1}{16\,r}\,C_{AB}C^{AB}+\mathcal{O}(r^{-2}).
\ee

The integration function in \eqref{eq:rNU}, an arbitrary shift
$r_{\rm NU}\to r_{\rm NU}+f(u,x^A)$, has been set to zero. This choice implies that the coefficient $\rho_2=0$ and that the tensor $C_{AB}$ remains traceless in the NU gauge. From now on, we use $r$ to denote
$r_{\rm NU}$. 

The boost, spin rotation and radial shift are quadratic in perturbations, implying that Weyl scalar coefficients are modified only at cubic order. The null rotation~\eqref{eq:nullrot}, on the other hand, has a linear piece. One can however check that it leaves $\Psi_0$ invariant and acts as
$\Psi_i\to\Psi_i+\sum_{j=1}^{i}\binom{i}{j}\bar\omega^j\Psi_{i-j}$, implying that it affects the coefficients $\psi_i^k$ only for $k\geq2$ and $i\geq1$. With this, the evolution equations~\eqref{eq:evolution}, when written in terms of the leading coefficients $\psi_i^0$ and the tower $\psi_0^k$, coincide in the BS and NU frames to quadratic order.

\subsection{Radial solutions to NP equations}
\label{app:NP_radial}
 
In the NU gauge~\eqref{eq:gauge_choice}, the radial NP equations (eqs.~(65)--(73)
of \cite{Mao:2019ahc}, with $\Psi_i\to-\Psi_i$) read
\bea
D\rho&=\rho^2+\sigma\bar\sigma,\\
D\sigma&=2\rho\sigma-\Psi_0,\\
D\tau&=\tau\rho+\bar\tau\sigma-\Psi_1,\\
D\alpha&=\rho\alpha+\beta\bar\sigma,\\
D\beta&=\alpha\sigma+\rho\beta-\Psi_1,\\
D\mu&=\rho\mu+\sigma\lambda-\Psi_2+2\Lambda,\\
D\lambda&=\rho\lambda+\bar\sigma\mu,\\
D\gamma&=\tau\alpha+\bar\tau\beta-\Psi_2-\Lambda,\\
D\nu&=\bar\tau\mu+\tau\lambda-\Psi_3,
\eea
and the tetrad components obey (eqs.~(74)--(77) of \cite{Mao:2019ahc})
\bea
 DU &=\bar\tau\omega+\tau\bar\omega-(\gamma+\bar\gamma),\\
 D\omega &=\rho\omega+\sigma\bar\omega-\tau,\\
 DL^A &=\rho L^A+\sigma\bar L^A,\\
 DX^A &=\bar\tau L^A+\tau\bar L^A.
\eea
Dropping the quadratic term in the first equation gives $\rho=-1/r$, where
$\rho_2=0$ by the choice of origin of $r$ discussed above \eqref{eq:rNU}. We
also choose $\tau_1=0$, which by \eqref{eq:gauge_choice} implies
$\beta_1=-\bar\alpha_1$. Keeping terms linear in the perturbations, the remaining equations integrate to~\eqref{eq:rho_r}--\eqref{eq:XA_r}, where we already used equations~\eqref{eq:lam1}--\eqref{eq:om1} below.

It will be useful to introduce the radial antiderivative of the shear 
\be
S\equiv \int\s dr=-\frac{\s_2}{r}
-\sum_{k=0}^{\infty}\frac{\psi_0^k}{(k+2)(k+3)}\frac{1}{r^{k+3}},
\la{eq:S}
\ee
such that the expressions for $\a$ and $L^A$ simplify to
\be\la{eq:alpha_LA}
\a=\frac{1}{r}\Bigl(\a_1-\bar\a_1\bar S\Bigr),
\qquad
L^{A}=\frac{1}{r}\Bigl(L^A_1+\bar L^A_1 S\Bigr).
\ee

Inserting the radial solutions for spin coefficients and frame components into the family of radial equations for the Weyl scalars~\eqref{eq:fam} gives
\begin{equation}
 \Big(\partial_r+\frac{5-i}{r}\Big)\Psi_i
 =\frac1r\big(\bar\eth+\bar S\eth\big)\Psi_{i-1}
 +\bar\omega\,\partial_r\Psi_{i-1}-(i-1)\lambda\Psi_{i-2}.
\end{equation}
The quadratic source in the recursion~\eqref{eq:recursion} is
\bea
 \mathcal R_i^k &=  \bar\sigma_2\,\eth\psi_{i-1}^{k-2}
 +(k+4-i)\,\eth\bar\sigma_2\,\psi_{i-1}^{k-2}
 \nonumber\\ &\quad+\sum_{m=0}^{k-4}\frac{\bar\psi_0^m\,\eth\psi_{i-1}^{k-4-m}}{(m+2)(m+3)}
 +\sum_{m=0}^{k-3}\frac{(k+3-i-m)\,\bar\psi_1^m\,\psi_{i-1}^{k-3-m}}{(m+1)(m+2)}
 \nonumber\\
 &\quad+(i-1)\bigg[\Lambda\bar\sigma_2\,\psi_{i-2}^{k-1}+\eth_u \bar{\sigma}_2\,\psi_{i-2}^{k-2}
 -\mu_1\bar\sigma_2\,\psi_{i-2}^{k-3}
 \nonumber\\
 &\quad-\Lambda\sum_{m=0}^{k-3}\frac{\bar\psi_0^m\,\psi_{i-2}^{k-3-m}}{(m+1)(m+2)}
 -\mu_1\sum_{m=0}^{k-5}\frac{\bar\psi_0^m\,\psi_{i-2}^{k-5-m}}{(m+2)(m+3)}\bigg].
 \label{eq:Rsource}
\eea

To quadratic order the recursion is
solved by
\be
\psi_i^k=\frac{(-1)^p(k-p)!}{k!}\,\bar\eth^{\,p}\psi_{i-p}^{k-p}
 +\frac{1}{k!}\sum_{j=0}^{p-1}(-1)^j(k-j-1)!\;\bar\eth^{\,j}\mathcal R_{i-j}^{k-j},
 \qquad p=\min(i,k),
\ee
where \eqref{eq:lin_radial} should be used inside $\mathcal R$.

\subsection{Non-radial equations and commutator of boundary operators}
\label{app:NP_nonradial}
 
Substituting the radial expansions of spin coefficients and Weyl scalars into the non-radial equations (eqs.~(82)--(94)
of~\cite{Mao:2019ahc}, with $\Psi_i\to-\Psi_i$) expresses the radial integration constants in terms of the boundary
dyad $L_1^A$, the shear $\sigma_2$ (free data) and the initial data
$\psi_2^0+\bar\psi_2^0$, $\psi_1^0$ and $\Psi_0$. Keeping only linear terms for the spin coefficients and allowing quadratic ones for the Weyl scalars, we obtain
\begin{align}
 \a_1&=-\frac12\bar L_{1B}\left(L_1^A\p_A\bar L_1^B-\bar L_1^A\p_AL_1^B\right),\\
 \mu_1&=-\left(\eth\a_1+\eb\bar\a_1\right),\label{eq:mu1}\\
 \l_1&=\eth_u\bar\s_2,\label{eq:lam1}\\
 \n_0&=2\eb\g_0-2\Lambda\eth\bar\s_2, \label{eq:nu0}\\
 U_0&=\m_1,\\
\om_1&=\eb\s_2,\label{eq:om1}\\
 \psi_2^0-\bar\psi_2^0&=\l_1\s_2-\bar\l_1\bar\s_2 -\eb^2\s_2+\eth^2\bar\s_2, \label{eq:psi20}\\
 \psi_3^0&=\eth\l_1-\eb\m_1 -\L\left(\s_2\eb\bar\s_2-\bar\s_2\eb\s_2\right)
 -\L\bar\psi_1^0, \label{eq:psi30}\\
 \psi_4^0&=\eth_u\l_1-\eb\n_0+4\L\m_1\bar\s_2+\L^2\bar{\psi}_0^0, \label{eq:psi40}
\end{align}
where $\bar L_{1B}=q_{BC}\bar L^C_1$. The expression for $\a_1$ differs by a sign from the
corresponding expression in~\cite{Mao:2019ahc} because of the explicitly lowered
index and the different signature convention. Note that~\eqref{eq:psi30} corrects eq. (40) in this same reference, which mixes terms of different spin weight.\footnote{The derivation of this relation follows from the $r^{-2}$ coefficient of the NP equation (in NU gauge~\eqref{eq:gauge_choice})
\begin{equation*}
 \delta\lambda-\bar\delta\mu=\mu(\alpha+\bar\beta)+\lambda(\bar\alpha-3\beta)+\Psi_3.
\end{equation*}}
 
With $\im\,\gamma_0=0$, eqs.~(32)--(33) and (84) of \cite{Mao:2019ahc} give
\begin{equation}\label{eq:pu_L}
 \partial_uL_1^A=-2\gamma_0L_1^A-2\Lambda\sigma_2\bar L_1^A,\qquad
 \partial_u\alpha_1=\Lambda\eth\bar\sigma_2+2\Lambda\bar\alpha_1\bar\sigma_2
 -2\gamma_0\alpha_1-\bar\eth\gamma_0,
\end{equation}
which can be used to obtain
\begin{equation}
[\partial_u,\eth]\eta_s=-2\gamma_0\eth\eta_s-2\Lambda\sigma_2\bar\eth\eta_s
+2s\Lambda\bar\eth\sigma_2\,\eta_s-2s\,\eth\gamma_0\,\eta_s .
\end{equation}
Using
$[\eth_u,\eth]\eta_{s,\Delta}=[\partial_u,\eth]\eta_{s,\Delta}+2\gamma_0\eth\eta_{s,\Delta}-2\Delta\,\eth\gamma_0\,\eta_{s,\Delta}$
and \eqref{eq:nu0}, we can derive
\bea
[\eth_u,\eth]\et_{s,\Delta}&=-2\L\left[\s_2\,\eb\et_{s,\Delta}+\Delta\eb\s_2\,\et_{s,\Delta}\right]-(s+\Delta)\bar\n_0\,\et_{s,\Delta},\\
[\eth_u,\eb]\et_{s,\Delta}&=-2\L\left[\bar\s_2\,\eth\et_{s,\Delta}+\Delta\eth\bar\s_2\,\et_{s,\Delta}\right]+(s-\Delta)\n_0\,\et_{s,\Delta},\la{eq:ethu_eb}
\eea

Note that both commutators are first order in the perturbations. For the angular operators, iterating
$[\bar\eth,\eth]\eta_s=-2s\mu_1\eta_s$ gives
\begin{equation}
 [\bar\eth^{\,n},\eth]\eta_s=-2\sum_{m=0}^{n-1}(s-m)\,
 \bar\eth^{\,n-1-m}\big(\mu_1\bar\eth^{\,m}\eta_s\big).
\end{equation}
Since $\bar\eth\mu_1$ is first order by \eqref{eq:psi30}, at zeroth order this expression
reduces to
\begin{equation}\label{eq:zeroth_comm}
 [\bar\eth^{\,n},\eth]\eta_s=-n(2s-n+1)\,\mu_1\,\bar\eth^{\,n-1}\eta_s .
\end{equation}

\subsection{Weyl evolution equations}\la{app:weyl_ev}

A few simplifications are useful in deriving~\eqref{eq:evolution}. First, we can rewrite
\be
\left(\d+2s_{i+1}\bar\a\right)\Psi_{i+1}
=\om\p_r\Psi_{i+1}+\frac1r\left(\eth+S\eb\right)\Psi_{i+1},
\ee
with $S$ defined in~\eqref{eq:S}. We can also trade the angular derivative in $\D = \p_u+U\p_r+X^A\p_A$ for the spin-weighted covariant derivative $\eth$ by combining the terms 
\be
X^A\p_A-2s_i\g = -\sum_{m\ge0}\frac{\bar\psi_1^m\eth+\psi_1^m\eb}{(m+2)(m+3)}\frac{1}{r^{m+3}} +2s_i\left(\L r-\g_0-\sum_{m\ge0}\frac{\psi_2^m}{(m+2)}\frac{1}{r^{m+2}}\right),
\ee
which multiply $\Psi_i$. Finally, the $\mathcal O(\Lambda)$ part of $U\partial_r-2s_i\gamma+(i+1)\mu$ gives
\begin{equation}
 \Lambda\big[r^2\partial_r+(5-i)r\big]\Psi_i
 =-\Lambda\sum_{k\ge0}(k+1)\frac{\psi_i^{(k+1)}}{r^{5-i+k}}.
\end{equation}

The quadratic source in~\eqref{eq:evolution} is given by
\begin{align}
\mathcal S_i^k&=
-\s_2\,\eb\psi_{i+1}^{(k-1)}-(3-i+k)\eb\s_2\psi_{i+1}^{(k-1)} +i\,\n_0\psi_{i-1}^{k-1}
\nonumber\\[2pt]
&\quad-\sum_{m=0}^{k-2}\frac{(3i-2)m+5i-5-k}{(m+1)(m+2)}\,\psi_2^m\psi_i^{k-2-m}
-\sum_{m=0}^{k-2}\frac{m+i-k-3}{(m+1)(m+2)}\,\bar\psi_2^m\psi_i^{k-2-m}
\nonumber\\[2pt]
&\quad-\sum_{m=0}^{k-2}\frac{(5-3i)m+k+8-4i}{(m+1)(m+2)}\,\psi_1^m\psi_{i+1}^{k-2-m}
+i\sum_{m=0}^{k-2}\left[\frac{\psi_3^m}{m+1}-\frac{\L\bar\psi_1^m}{(m+1)(m+2)}\right]\psi_{i-1}^{k-2-m}
\nonumber\\[2pt]
&\quad+(3-i)\sum_{m=0}^{k-2}\frac{\psi_0^m\psi_{i+2}^{k-2-m}}{m+2}
+\sum_{m=0}^{k-3}\frac{\bar\psi_1^m\eth\psi_i^{k-3-m}+\psi_1^m\eb\psi_i^{k-3-m}}{(m+2)(m+3)}
\nonumber\\[2pt]
&\quad-\sum_{m=0}^{k-3}\frac{\psi_0^m\,\eb\psi_{i+1}^{k-3-m}}{(m+2)(m+3)}
-i\,\mu_1\sum_{m=0}^{k-4}\frac{\bar\psi_1^m\psi_{i-1}^{k-4-m}}{(m+2)(m+3)}.
\label{eq:source-nonr}
\end{align}

By~\eqref{eq:evolution}, the evolution equation for $\psi_i^k$ involves the
subleading coefficient $\psi_i^{k+1}$ through the term $(k+1)\L\psi_i^{k+1}$. In order to obtain closed recursive equations for the charges, we work perturbatively in the cosmological constant and construct the charge dictionary for the coefficients $\psi_i^0$ and the $\Psi_0$ tower order by order in
$\L$. Explicitly, we first obtain the zeroth order dictionary by imposing the charge evolution equations at $\L=0$, and then insert the expressions
into the $\cO(\L)$ equations.  

At $\L=0$, the first quadratic correction to the dictionary~\eqref{eq:chargedef} appears for $\psi_0^2$, which enters the $\cO(\L)$ evolution equation for $\psi_0^1$~\eqref{eq:psi_0^1}. In what follows, we give details on how to obtain the flat spin $4$ charge evolution equation and the corresponding map from the Weyl coefficient $\psi_0^2$ to the charge variables.

\paragraph{Spin 4 evolution at $\L=0$}

Setting $i=0,\, k=2$ in~\eqref{eq:evolution}, we have
\bea\la{eq:psi_0^2-evolution}
\eu\psi_0^2&=-\frac12\eth\eb\psi_0^1+5\m_1\psi_0^1-5\eb\s_2\psi_1^1-\s_2\eb\psi_1^1
+3\s_2\psi_2^2\nonumber\\
&\quad+\frac12\eth\left[\bar \s_2\,\eth\psi_0^0+5\eth\bar \s_2\psi_0^0\right] +5\,\psi_2^0\psi_0^0
+\frac52\,\bar\psi_2^0\psi_0^0
-5\psi_1^0\psi_1^0.
\eea

We substitute~\eqref{eq:lin_dict} inside quadratic terms in~\eqref{eq:psi_0^2-evolution} and recall the spin 3 relation $\psi_0^1\big|_{\Lambda=0}=-\eb Q_3$, uncorrected at quadratic order, to obtain
\bea
\eth_u\psi_0^2&=\frac12\eb^2\left[\eth Q_3+5\s_2 Q_2\right] + 3\eb\m_1 Q_3 - \frac52\eb^2\s_2 Q_2\nonumber\\
&\quad + 3\eth\bar \s_2\,\eth Q_2 + \frac12 \bar \s_2\eth^2 Q_2+\frac52\eth^2\bar \s_2 Q_2
+5Q_0 Q_2 +\frac52\,\bar Q_0 Q_2 - 5Q_1^2, \la{eq:s3_1}
\eea
where we used
\bea
\frac12[\eth,\eb^2]Q_3 &=5\m_1\eb Q_3+3\eb\m_1 Q_3,\\
5\eb\s_2\eb Q_2+\frac52\s_2\eb^2 Q_2 &= \frac12 \eb^2\left[5\s_2 Q_2\right] - \frac52\eb^2\s_2 Q_2.
\eea

We start by writing $\psi_0^2 = \frac12\eb^2 Q_4 + \cdots$ and compute the commutator
\be
[\eth_u,\eb^2]Q_4=\eb\left(\n_0Q_4\right)-\n_0\eb Q_4=\eb\n_0\,Q_4.
\ee

Using the non-radial (linearized) equations~\eqref{eq:psi20}--\eqref{eq:psi40} with $\L=0$,
\bea
\eb^2\s_2 &= \eth^2\bar \s_2 - Q_0+\bar Q_0,\\
\eb\m_1&=\eth\l_1-Q_{-1},\\
\eb\n_0 &=\eu\l_1-Q_{-2},
\eea
we can rewrite~\eqref{eq:s3_1} as
\bea
\frac12\eb^2[\eth_u Q_4-\eth Q_3-5\s_2 Q_2] &=
- \eth_u[\psi_0^2-\frac12\eb^2 Q_4] - \frac12\eu\l_1Q_4 + 3\eth\l_1 Q_3\nonumber\\ 
&\phantom{={}}+ 3\eth\bar \s_2\eth Q_2 + \frac12 \bar \s_2\eth^2 Q_2 + \cE, \la{eq:s3_2}
\eea
with 
\be
\mathcal E = \frac12Q_{-2}Q_4 -3Q_{-1}Q_3 +\frac{15}{2} Q_0 Q_2 - 5Q_1^2.
\ee

Note that we are able to cancel the extra terms on the RHS of equation~\eqref{eq:s3_2} with the quadratic completion
\be\la{eq:psi_0^2}
\psi_0^2\big|_{\Lambda=0}=\frac12\eb^2 Q_4 + \bar \s_2\eth Q_3 + 3\eth\bar \s_2 Q_3 - \frac12 \eth_u\left(\bar \s_2 Q_4\right) + \eth_u^{-1} \mathcal E,
\ee
where the action of the non-local operator $\eth_u^{-1}$ on a field $\et$ of boost weight $\Delta$ is defined by
\begin{equation}\label{eq:ethuinv}
 \eth_u^{-1}\eta\equiv e^{-2(\Delta-1)\Gamma}\int_{+\infty}^{u}\!du'\,
 e^{2(\Delta-1)\Gamma(u')}\,\eta(u'),\qquad
 \Gamma(u)\equiv \int_{+\infty}^{u}\!du'\,\gamma_0(u').
\end{equation}
 
Indeed, from~\eqref{eq:psi_0^2} we have
\bea
\eth_u\left[\psi_0^2-\frac12\eb^2 Q_4\right] &= \eth_u\left[\frac12\bar \s_2\eth Q_3 + 3\eth\bar \s_2 Q_3 - \frac12 \l_1 Q_4\right] + \mathcal E \nonumber\\
&= \frac12\bar \s_2\eth^2 Q_2 + 3 \eth\l_1 Q_3 + 3\eth\bar \s_2\eth Q_2 - \frac12\eu\l_1Q_4 + \cE,
\eea
where we used $\eth_u \bar \s_2 = \l_1$ and the linearized charge evolution equation $\eth_u Q_s=\eth Q_{s-1}$. Note that no commutator $[\eth_u,\eth] $ contributes, as all terms are already quadratic.

As a result, using the relation~\eqref{eq:psi_0^2}, we obtain the flat space spin 4 equation
\be
\frac12\eb^2\left[\eth_u Q_4-\eth Q_3-5\s_2 Q_2\right] = 0.
\ee

\section{Further proofs and useful formulas}

In this appendix we collect the details of the derivations accompanying the construction of the higher-spin charges in (A)dS$_4$ and the proof that they represent that $\mathcal{L}_{\Lambda}w_{1 + \infty}$ on the bulk gravitational phase space.

\subsection{Solution to the dual recursion relations}
\label{app:drr}

In this appendix we spell out the steps leading to the $\mathcal{O}(C, \Lambda)$ contribution to the solution to the dual recursion relations \eqref{T11n}. The first term in \eqref{eq:T11l} admits the simplification
\begin{equation}
    \begin{split}
         &- \sum_{k = 0}^{s - n - 1}\p^k(\p_u^{-1})^{k+1}\left[(\p_u^{-1}C \bar{\partial} + (n+k+1) \bar{\p} \p_u^{-1}C)  T_{n+k+1}^{(0,0)}\right] \\
         &= - \sum_{k = 0}^{s - n - 1}\p^k (\p_u^{-1})^{k+1}\left[(\p_u^{-1}C \bar{\partial} + (n+k+1) \bar{\p} \p_u^{-1}C) \left(\frac{u^{s - n - k - 1}}{(s - n - k - 1)!}\p^{s - n - k-1}\tau_s\right)\right]\\
         &= - \sum_{k = 0}^{s - n - 1} \left(\begin{matrix}
             \hat\Delta  - k - 2\\
             s - n - k - 1
         \end{matrix} \right) \p^k\left[(\p_u^{-1 - s +n}C \bar{\partial} + (n+k+1) \bar{\p} \p_u^{-1 - s + n}C) \left(\p^{s - n - k-1}\tau_s\right)\right].
    \end{split}
\end{equation}
Upon substituting \eqref{eq:q-ds}, the second term of \eqref{eq:T11l} becomes
\begin{equation}
\begin{split}
    &- \sum_{k = 0}^{s - n - 1} 
(\p_u^{-1}\partial)^k(\p_u^{-1}\bar{\partial}) T_{n - 1 + k}^{(0,1)}
\\
&= \frac{1}{2}\sum_{k = 0}^{s - n - 1} \sum_{p = 0}^{s - n - k - 1}(n+2+k+p) \bar{\p}\p^{k+p} (\p_u^{-1})^{p+k+2}(C \tau_{n+1+k+p})\\
    &=  \frac{1}{2}\sum_{k = 0}^{s - n - 1} \sum_{p = k}^{s - n  - 1}(n+2+p) \bar{\p}\p^{p} (\p_u^{-1})^{p+2}(C \tau_{n+1+p})\\
    &=  \frac{1}{2}\sum_{p = 0}^{s - n  - 1}(n+2+p) (p+1) \bar{\p}\p^{p} (\p_u^{-1})^{p+2}(C \tau_{n+1+p})\\
    &=  \frac{1}{2}\sum_{p = 0}^{s - n  - 1}(n+2+p) (p+1) \bar{\p}\p^{p} (\p_u^{-1})^{p+2}(\frac{u^{s-n-1-p}}{(s - n - 1 - p)!} \p^{s - n - 1- p}\tau_s C)\\
    &= \frac{1}{2}\sum_{p = 0}^{s - n  - 1}(n+2+p) (p+1)  \left(\begin{matrix}
        \hat\Delta - 3 - p\\
        s - n - p - 1
    \end{matrix} \right) \bar{\p}\p^{p} ( \p^{s - n - 1- p}\tau_s \p_u^{-s-1+n}C), \quad n \geq 0,
    \end{split}
\end{equation}
where in the third equality we swapped the sums and performed the sum on $k.$ The $n = -1$ case needs to be computed separately using the boundary condition $T_{-2}^{(0,1)} = 0$. In this case we obtain
\begin{equation}
\begin{split}
    &- \sum_{k = 0}^{s} 
(\p_u^{-1}\partial)^k(\p_u^{-1}\bar{\partial}) T_{k - 2}^{(0,1)} 
= \frac{1}{2}\sum_{p = 0}^{s}(1+p) p  \left(\begin{matrix}
        \hat\Delta - 3 - p\\
        s - p
    \end{matrix} \right) \bar{\p}\p^{p} ( \p^{s - p}\tau_s \p_u^{-s-2}C).
    \end{split}
\end{equation}
Finally, substituting \eqref{eq:drs-lin} into \eqref{eq:T11l}, the last term simplifies to  
\begin{equation}
    \begin{split}
        &-\frac{1}{2}\sum_{k = 0}^{s - n - 1} (n+3 +k) (\p_u^{-1}\p)^k \p_u^{-1}(C T_{n+2+k}^{(1,0)}) \\
        &=  \frac{1}{2}\sum_{k = 0}^{s - n - 1} (n+3 +k)(s - n - k) (\p_u^{-1}\p)^k \p_u^{-1}(C\frac{u^{s - n -k}}{(s - n -k)!} \p^{s - n -1-k} \bar{\p} \tau_s))\\
        &= \frac{1}{2} \sum_{k = 0}^{s - n - 1} (n+3 +k)(s - n - k) \left(\begin{matrix}
        \hat\Delta - k - 2\\
        s - n - k
    \end{matrix} \right) \p^k (\p_u^{-1-s+n} C \p^{s-n-1-k} \bar{\p} \tau_s).
    \end{split}
\end{equation}

\subsection{Higher-spin action}
\label{app:hsact}

In this appendix we express the action \eqref{dTuC} in terms of the solutions to the dual recursion relations constructed in Section \ref{sec:drr}. We will use the following identities
\begin{equation}
\label{eq:soft-t}
\begin{split}
 -2\Lambda \p T_{-1}^{(1,1)} &= 2 \Lambda \sum_{k = 0}^{s}\left( \begin{matrix}\hat\Delta - k - 2\\
    s - k \end{matrix} \right) \p^{k+1} \left(((\p_u^{-1})^{s + 2}C \bar{\p}+ k(\p_u^{-1})^{s +2} \bar{\p}C) \p^{s  - k}\tau_s\right)\\
 &- \Lambda\sum_{k = 0}^{s} (1+k) k \left(\begin{matrix}
        \hat\Delta - 3 - k\\
        s - k 
    \end{matrix} \right) \bar{\p} \p^{k+1} (\p^{s - k} \tau_s (\p_u^{-1})^{s+2} C)\\
    &- \Lambda \sum_{k = 0}^{s}(2 + k)(s +1  - k)\left(\begin{matrix}
        \hat\Delta - k - 2\\
        s +1 - k
    \end{matrix} \right)\p^{k+1} \left( (\p_u^{-1})^{s+2}C \p^{s - k}\bar{\p}\tau_s\right) ,
\end{split}
\end{equation}
\begin{equation}
    \begin{split}
        2 \p_u^{-1}C \bar{\p} T_{-1}^{(0,0)} =  \left(\begin{matrix}
            \hat\Delta - 1\\
            s+1
        \end{matrix} \right) 2 (\p_u^{-1})^{s+2}C \bar{\p} \p^{s+1}\tau_s,
    \end{split}
    \label{eq:1}
\end{equation}
\begin{equation}
    \begin{split}
        -2 \p_u^{-1} \bar{\p} C T_{-1}^{(0,0)} =  -\left(\begin{matrix}
            \hat\Delta - 1\\
            s+1
        \end{matrix} \right) 2 (\p_u^{-1})^{s+2} \bar{\p} C  \p^{s+1}\tau_s,
        \label{eq:2}
    \end{split}
\end{equation}
and 
\begin{equation}
    \begin{split}
        T_0^{(1,0)} C = -(s+2)\left(\begin{matrix}
            \hat\Delta - 1\\
            s+2
        \end{matrix} \right) \p^{s+1}\bar{\p} \tau_s  (\p_u^{-1})^{s+2}C.
        \label{eq:3}
    \end{split}
\end{equation}
It is straightforward to see that the $k = -1$ term of \eqref{eq:soft-t}  is equal to the sum of \eqref{eq:1}-\eqref{eq:3}. We conclude that 
\begin{equation}
\begin{split}
     \delta_T^{\Lambda} (\p_u^{-1}C) \left. \right|_{\mathcal{O}(\Lambda C)} &= 2 \Lambda \sum_{k = -1}^{s}\left( \begin{matrix}\hat\Delta - k - 2\\
    s - k \end{matrix} \right) \p^{k+1} \left(((\p_u^{-1})^{s + 2}C \bar{\p}+ k(\p_u^{-1})^{s +2} \bar{\p}C) \p^{s  - k}\tau_s\right)\\
 &- \Lambda\sum_{k = -1}^{s} (1+k) k \left(\begin{matrix}
        \hat\Delta - 3 - k\\
        s - k 
    \end{matrix} \right) \bar{\p} \p^{k+1} (\p^{s - k} \tau_s (\p_u^{-1})^{s+2}C)\\
    &- \Lambda \sum_{k = -1}^{s}(2 + k)(s +1  - k)\left(\begin{matrix}
        \hat\Delta - k - 2\\
        s +1 - k
    \end{matrix} \right)\p^{k+1} \left( (\p_u^{-1})^{s+2}C \p^{s - k}\bar{\p}\tau_s\right) .
     \end{split}
\end{equation}

\subsection{Proof of eq. \eqref{eq:higher-spin-act0}}
\label{app:bins}

In this appendix, we show that \eqref{eq:lac} simplifies to the second line in \eqref{eq:higher-spin-act0}. The $\Lambda$ correction to \eqref{eq:lac} contains two types of terms distinguished by whether $\bar{\p}$ acts on $\tau_s$ or on $C$. After applying the Leibniz rule and collecting the coefficients of the former and the latter, we find respectively
\begin{equation}
\begin{split}
    &\sum_{k = -2}^{s - 1} \sum_{p = 0}^{k+2}\left[ -2\left( \begin{matrix}\hat\Delta - k - 2\\
    s - k - 1 \end{matrix} \right) + (2+k)(k+1) \left( \begin{matrix}\hat\Delta - k - 3\\
    s - k - 1 \end{matrix} \right) \right.  \left. + (3+k)(s - k) \left( \begin{matrix}\hat\Delta - k - 2\\
    s - k  \end{matrix} \right)  \right]\\
    &\times \left(\begin{matrix} k + 2\\
    p \end{matrix} \right) (\p_u^{-1})^{s + 1} \p^{p}C \bar{\p} \p^{s  +1-p}\tau_s \\
    &= \sum_{p = 0}^{s+1}\left[-2\left( \begin{matrix}\hat\Delta + 1\\
    s - p + 1 \end{matrix} \right) + \bigl(p(\hat\Delta-2) +\hat\Delta\bigr)
\binom{\hat\Delta}{1 -p+s} + (1+p)(\hat\Delta-2)
\binom{\hat\Delta}{-p+s}\right] \\
&\times (\p_u^{-1})^{s + 1} \p^{p}C \bar{\p} \p^{s  +1-p}\tau_s 
\end{split}
\end{equation}
and 
\begin{equation}
    \begin{split}
      & \sum_{k = -2}^{s - 1}\sum_{p = 0}^{k+2} \left[ -2(1+k)\left( \begin{matrix}\hat\Delta -2 - k\\
    s - k - 1 \end{matrix} \right) + (2+k)(k+1) \left( \begin{matrix}\hat\Delta - k - 3\\
    s - k - 1 \end{matrix} \right) \right] \left(\begin{matrix} k + 2\\
    p \end{matrix} \right)\\
    &\times (\p_u^{-1})^{s +1} \bar{\p} \p^p C \p^{s  +1-p}\tau_s\\
    &=\sum_{p = 0}^{s+1}\left[ (1+p) p \binom{2+\hat\Delta}{1-p+s} -4p \binom{1+\hat\Delta}{1-p+s} +2\binom{\hat\Delta}{1-p+s} \right](\p_u^{-1})^{s +1} \bar{\p} \p^p C \p^{s  +1-p}\tau_s,
    \end{split}
\end{equation}
where we have performed the sum on $k$ after switching the order of the sums. 
We can finally read of the coefficients $A(p)$ and $B(p)$, which are given by \eqref{eq:A} and \eqref{eq:B}. 

\subsection{Commutators}
\la{App-comm}

For a helicity-$s$ field $\eta_s $ the following commutator actions hold
\begin{equation}
\begin{split}
    [\delta_T^\Lambda,\eth ]\eta_s &=-\Lambda\delta_T^\Lambda(\partial_u^{-1}C)\bar{\eth }\eta_s +\Lambda{s}\bar{\eth }\left(\delta^\Lambda_T(\partial_u^{-1}C)\right)\eta_s ,
    \\
[\delta^\Lambda_T,\bar{\eth }]\eta_s &=0.
\end{split}  
\la{commdD-app}
\end{equation} 

\begin{proof}
Since we consider traceless variations the boundary metric, the calculation is similar to the one done for $[\partial_u,\eth]$  \eqref{pucomm}, as we restricted to a pure-shear time evolution. A determinant-preserving variation of the metric can be written as 
\begin{equation}
    \delta q_{AB}=\bar{h}m_{0A}m_{0B}+h\bar{m}_{0A}\bar{m}_{0B},
\end{equation}
for some arbitrary helicity scalars $h,\bar h$.
The induced transformation on the dyad is then
\begin{equation}
    \begin{split}
        \delta m_0^A = -\frac{1}{2} h\bar{m}_0^A,
        \\
        \delta \bar{m}_0^A = -\frac{1}{2} \bar{h}{m}_0^A.
    \end{split}
\end{equation}
Recalling that the definition of the helicity scalar derivative $\eth $ acting on $\eta_s $ \eqref{eth} is 
\begin{equation}
\begin{split}
    \eth &\equiv m_0^A\partial_A+2s\beta,\\
    \beta&=-\frac{1}{2}\eth _Am_0^A,\\
    \bar{\eth }&\equiv \bar{m}_0^A\partial_A-2s\bar{\beta},
\end{split}
\end{equation}
and since the variation $\delta q_{AB}$ is traceless, it follows that
\begin{equation*}
    \delta\beta=-\frac{1}{2}\eth _A\delta m_0^A=\frac{1}{4}\eth _A(h\bar{m}_0^A)=\frac{1}{4}(\bar{m}_0^A\partial_Ah-2\bar{\beta}h).
\end{equation*}
Hence, we have that
\bea
    [\delta,\eth ]\eta_s &=(\delta m_0^A\partial_A +2s\delta\beta)\eta_s \cr
    &=\left(-\frac{h}{2}\bar{m}_0^A\partial_A+\frac{s}{2}(\bar{m}_0^A\partial_Ah-2\bar{\beta}h)\right)\eta_s \cr
    &=-\frac{h}{2}\bar{\eth }\eta_s +\frac{s}{2}(\bar{\eth }h)\eta_s .
\eea
Now we need to find $h$ in terms of the transformation
\begin{equation}
    \delta^\Lambda_T(\partial_u^{-1}C)=-2\eth T_{-1}+T_0C.
\end{equation}
Given that
\begin{equation}
\partial_uq_{AB}=2\Lambda C_{AB},\quad q_{AB}=q_{0AB}+2\Lambda\partial_u^{-1}C_{AB},
\end{equation}
we have that 
\begin{equation*}
    h\equiv m_0^Am_0^B\delta q_{AB}=2\Lambda m_0^A m_0^B\delta(\partial_u^{-1}C_{AB}).
\end{equation*}
If we restrict to one helicity and fix $\delta\bar{m}_{0A}=0$, setting $\bar{C}=0$ implies $\partial_u\bar{m}_0^A=0$. So we can move $\bar{m}$ in and out of everything and we have
\begin{equation}
    h=2\Lambda\delta_T^\Lambda(\partial_u^{-1}C).
\end{equation}
The first commutator in \eqref{commdD-app} follows. Taking the complex conjugate and sending $s\to-s$, the second commutator follows from the restriction $\bar C=0$ (it is also a consequence  of freezing $\delta\bar{m}_0=0$).
\end{proof}

\subsection{Closure of dual equations of motion}
\label{eq:closure}

In this appendix we will prove that the $\Lambda$-deformed algebroid bracket \eqref{T-algebroid} of two solutions $T$ and $T'$ of the dual equations of motion \eqref{Teom} satisfies \eqref{Teom}, namely that the dual equations are compatible with the algebra. The calculation is lengthy and not particularly insightful, so we will provide only the main features.

We work in the restricted phase space with $\bar C=0$. We define
\begin{equation}\label{eq:dualeomdefect}
\begin{split}
    E_s[T]&=\p_u T_s-\eth T_{s+1}+\frac{s+3}{2}CT_{s+2}+\Lambda\bar \eth T_{s-1},\quad s\geq-1,\\
    E_{-2}[T]&=-\eth T_{-1}+\frac{1}{2}CT_0.
\end{split}
\end{equation}
We want to prove that given $T,T'$ such that $T_{-2}=T'_{-2}=0$, $E_s[T]=0$ and $E_s[T']=0$ $\forall s\geq-1$, then $E_s\big[\,\llbracket T,T'\rrbracket^{\Lambda}\,\big]=0$. Let us rewrite the field-independent piece in the bracket
\begin{equation*}
    \begin{split}
        [T',T]^{\Lambda}_s&=\sum_{p=0}^{s+1}(p+1)T'_p\eth T_{s+1-p}+\Lambda\sum_{p=-1}^{s}(p-1)T'_p\bar\eth T_{s-1-p}-\frac{s+3}{2}CT'_0T_{s+2}-(T\leftrightarrow T')\\
        &=\sum_{p+q=s+1}(p+1)T'_p\eth T_{q}+\Lambda\sum_{p+q=s-1}(p-1)T'_p\bar\eth T_{q}+\frac{s+3}{2}T'_{s+2}\delta^{\Lambda}_T\left(\partial_u^{-1}C\right)-(T'\leftrightarrow T),
     \end{split}
\end{equation*}
where we added and subtracted $(s+3)T_{s+2}\eth T'_{-1}$, $(s+3)T'_{s+2}\eth T_{-1}$ and used \eqref{dTuC}. In the second line the sums need to be intended on the pairs $p,q\geq-1$. We start by computing the derivative of first two terms
\begin{equation}\label{eq:dualeomhalfstep}
\begin{split}
    &\partial_u\left[\sum_{p+q=s+1}(p+1)T'_p\eth T_q+\Lambda\sum_{p+q=s-1}(p-1)T'_p\bar\eth T_q-(T\leftrightarrow T')\right]\\
    &=\sum_{p+q=s+1}(p+1)
       \Big[(\partial_u T'_p)\eth T_q+T'_p\eth(\partial_u T_q)\Big]+\Lambda\sum_{p+q=s-1}(p-1)\Big[(\partial_u T'_p)\bar\eth T_q+T'_p\bar\eth( \partial_uT_q)\Big]\\
    &+\sum_{p+q=s+1}(p+1)
       T'_p[\partial_u,\eth] T_q-(T\leftrightarrow T')\\
    &=\sum_{p+q=s+1}(p+1)
       \Big[E_p[T']\eth T_q+T'_p\eth E_{q}[T]\Big]+\Lambda\sum_{p+q=s-1}(p-1)\Big[E_p[T']\bar\eth T_q+T'_p\bar\eth E_q[T]\Big]\\
    &+\sum_{p+q=s+1}(p+1)
       \Big[\left(\eth T'_{p+1}-\frac{p+3}{2}C T'_{p+2}-\Lambda\bar\eth T'_{p-1}\right)\eth T_q \\
       &+T_p'\eth\Big(\eth T_{q+1}-\frac{q+3}{2}C T_{q+2}-\Lambda\bar\eth T_{q-1}\Big)\Big]\\
    &+\Lambda\sum_{p+q=s-1}(p-1)
        \Big[\left(\eth T'_{p+1}-\frac{p+3}{2}C T'_{p+2}-\Lambda\bar\eth T'_{p-1}\right)\bar\eth T_q\\
        &+T_p'\bar\eth\Big(\eth T_{q+1}-\frac{q+3}{2}C T_{q+2}-\Lambda\bar\eth T_{q-1}\Big)\Big]\\
    &+\sum_{p+q=s+1}(p+1)
       T'_p[\partial_u,\eth] T_q-(T\leftrightarrow T').
\end{split}
\end{equation}
Now we need to reorganize the equation above. In order to do so, we rewrite the terms from the second line as
\begin{equation}\label{eq:arrayofequalities}
    \begin{split}
        &\sum_{p+q=s+1}(p+1)\left(\eth T'_{p+1}\eth T_q+T'_p\eth^2T_{q+1}\right) - (T\leftrightarrow T')\\
        &=\eth\bigg(\sum_{p+q=s+2}(p+1)T'_p\eth T_q\bigg)+(\eth T'_{-1})\eth T_{s+3}-(s+4)T'_{s+3}\eth^2T_{-1}-(T\leftrightarrow T'),\\
        &-\frac12\sum_{p+q=s+1}(p+1)\left[(p+3)CT'_{p+2} \eth T_q+(q+3)T'_p\eth(CT_{q+2})\right]- (T\leftrightarrow T')\\
        &=-\frac{s+3}{2}C\sum_{p+q=s+3}(p+1)T'_p\eth T_q  -\frac12 CT'_0\eth T_{s+3}+\frac{s+4}{2}T'_{s+3}\eth(CT_0)-(T\leftrightarrow T'),\\
        &-\Lambda\sum_{p+q=s+1}(p+1)\left(\bar\eth T'_{p-1}\eth T_{q}+T'_p\eth\bar\eth T_{q-1}\right)-(T\leftrightarrow T')\\
        &=-\Lambda\bar\eth\bigg(\sum_{p+q=s}(p+1)T'_p\eth T_q\bigg)+\Lambda\sum_{p+q=s}\Big[-(\bar\eth T'_p)\eth T_q+(p+1)T'_p[\bar\eth,\eth]T_q\Big]-(T\leftrightarrow T').
    \end{split}
\end{equation}
Similarly, we rewrite the terms of the fourth line as
\begin{equation}\label{eq:arrayofequalities2}
    \begin{split}
        &\Lambda\sum_{p+q=s-1}(p-1)\left(\eth T'_{p+1}\bar\eth T_q+T'_p\bar\eth\eth T_{q+1}\right)-(T\leftrightarrow T')\\
        &=\Lambda\eth\left(\sum_{p+q=s}(p-1)T'_p\bar\eth T_q\right)+\Lambda\sum_{p+q=s}\Big[-(\eth T'_p)\bar\eth T_q+(p-1)T'_p[\bar\eth,\eth]T_q\Big]\\
        &+3\Lambda(\eth T'_{-1})\bar\eth T_{s+1}-\Lambda s T'_{s+1}\bar\eth\eth T_{-1}-(T\leftrightarrow T'),\\
        &-\frac{\Lambda}{2}\sum_{p+q=s-1}(p-1)\bigg((p+3)CT'_{p+2}\bar\eth T_q+(q+3)T'_p\bar\eth(CT_{q+2})\bigg)-(T\leftrightarrow T')\\
        &=-\frac{s+3}{2}\,C\Lambda\sum_{p+q=s+1}(p-1)T'_p\bar\eth T_q\\
        &+\Lambda C\sum_{p+q=s+1}(p+1)T'_p\bar\eth T_q-\frac{\Lambda}{2}(\bar\eth C)\sum_{p+q=s+1}(p-1)(q+1)T'_p T_q\\
        &-\frac{3\Lambda}{2}CT'_0\,\bar\eth T_{s+1}+\frac{\Lambda s}{2}T'_{s+1}\bar\eth(CT_0)-(T\leftrightarrow T'),\\
        &\Lambda\sum_{p+q=s-1}(p-1)\left[-\Lambda\bar\eth T'_{p-1}\bar\eth T_q - \Lambda T'_p\bar\eth^2T_{q-1}\right]-(T\leftrightarrow T')\\
        &=-\Lambda^2\bar\eth\bigg[\sum_{p+q=s-2}(p-1)T'_p\bar\eth T_q\bigg]-(T\leftrightarrow T').
    \end{split}
\end{equation}
Plugging the right-hand sides of \eqref{eq:arrayofequalities}, \eqref{eq:arrayofequalities2} and using the commutators \eqref{eq:ethbarethcomm} and \eqref{pucomm} in \eqref{eq:dualeomhalfstep} we obtain
\begin{equation}
    \begin{split}
        \partial_u A_{s}[T',T]&=A_{s}\left[E[T'],T\right]+A_s[T',E[T]]+\eth A_{s+1}[T',T]\\
        &-\frac{s+3}{2}CA_{s+2}[T',T]-\Lambda\bar\eth A_{s-1}[T',T]\\
        &+\bigg[(s+4)T'_{s+3}\eth E_{-2}[T]+E_{-2}[T]\,\eth T'_{s+3}\\
        &+\Lambda s\,T'_{s+1}\bar\eth E_{-2}[T]+3\Lambda E_{-2}[T]\bar\eth T'_{s+1}-(T\leftrightarrow T')\bigg]
    \end{split}
\end{equation}
where we introduced the shorthand notation
\begin{equation}
    A_{s}[T',T]\equiv \sum_{p+q=s+1}(p+1)T'_p\eth T_q+\Lambda\sum_{p+q=s-1}(p-1)T'_p\bar\eth T_q-(T\leftrightarrow T').
\end{equation}
In the sums above the lower bounds $p,q\geq -1$ are to be intended. It follows that on-shell of $T$ and $T'$ we have
\begin{equation}\label{eq:almostEOMbracket}
\begin{split}
    E_{s}\big[A[T',T]\, \big]&=(s+4)T'_{s+3}\eth E_{-2}[T]
 +E_{-2}[T]\eth T'_{s+3}+\Lambda s\,T'_{s+1}\bar\eth E_{-2}[T]+3\Lambda E_{-2}[T]\,\bar\eth T'_{s+1}
\\
&-(T\leftrightarrow T').
\end{split}
\end{equation}

We see that we are getting closer in reconstructing the dual equations for the bracket. In particular, at each grade $r$ we have that
\begin{equation}
    [T',T]^\Lambda_r-A_r[T',T]=\frac{(r+3)}{2}T'_{r+2}\delta^{\Lambda}_T\left(\partial_u^{-1}C\right)-(T'\leftrightarrow T)
\end{equation}
Applying the equation of motion operator $E_s[\cdot]$ on both sides of the equality above yields
\begin{equation}
    \begin{split}
        E_s\left[[T',T]^{\Lambda}\right]-E_{s}\big[A[T',T]\big]&=
        (s+3)\partial_u\Big(T'_{s+2}E_{-2}[T]-T_{s+2}E_{-2}[T']\Big)\\
        &-(s+4)\eth\Big(T'_{s+3}E_{-2}[T]-T_{s+3}E_{-2}[T']\Big)\\
        &+\frac{(s+3)(s+5)}{2}\,C\Big(T'_{s+4}E_{-2}[T]-T_{s+4}E_{-2}[T']\Big)\\
        &+\Lambda(s+2)\bar\eth\Big(T'_{s+1}E_{-2}[T]-T_{s+1}E_{-2}[T']\Big).
     \end{split}
 \end{equation}
On the other hand, on-shell of the dual equations of $T$ and $T'$, the only surviving terms in \eqref{eq:almostEOMbracket} are the one coming from $E_{-2}[T]$ and $E_{-2}[T']$
\begin{equation}
    \begin{split}
        E_s\big[A[T',T]\,\big]&=(s+4)T'_{s+3}\eth E_{-2}[T]+E_{-2}[T]\,\eth T'_{s+3}\\
        &+\Lambda s\,T'_{s+1}\bar\eth E_{-2}[T]+3\Lambda E_{-2}[T]\,\bar\eth T'_{s+1}
       -(T\leftrightarrow T').
    \end{split}
\end{equation}
Combining the two expressions above we obtain that
\begin{equation}\label{eq:almostdualeomclosure}
    \begin{split}
        E_{s}\big[[T',T]^{\Lambda}\big]&=(s+3)E_{-2}[T]\left(\partial_u T'_{s+2}-\eth T'_{s+3}+\frac{s+5}{2}C\,T'_{s+4}+\Lambda\bar\eth T'_{s+1}\right)\\
        &+(s+3)T'_{s+2}\partial_u E_{-2}[T]+2\Lambda\bigg((s+1)T'_{s+1}\bar\eth E_{-2}[T]+E_{-2}[T]\,\bar\eth T'_{s+1}\bigg)-(T\leftrightarrow T')\\
         &=\frac{s+3}{2}T'_{s+2}\delta_{T}^{\Lambda}C+\left(\Lambda(s+1)T'_{s+1}\bar\eth\left(\delta_T^{\Lambda}\left(\partial_{u}^{-1}C\right)\right)+\Lambda\delta_T^{\Lambda}\left(\partial_{u}^{-1}C\right)\bar\eth T'_{s+1}\right)-(T\leftrightarrow T')\\
         &=\frac{s+3}{2}T'_{s+2}\delta_{T}^{\Lambda}C-[\delta^\Lambda_T,\eth]T'_{s+1}-(T\leftrightarrow T'),
    \end{split}
\end{equation}
where we used the commutator \eqref{commdD-app} and the fact that $T_{s+1}$ has helicity $-(s+1)$. We have almost finished, we need to evaluate the field-dependent correction to the bracket. In order to do so we compute
\begin{equation}
    \begin{split}
        \partial_u(\delta^\Lambda_TT_s')&\heq\delta_T^\Lambda\left(\eth T'_{s+1}-\frac{s+3}{2}CT'_{s+2}-\Lambda\bar\eth T'_{s-1}\right)\\
        &=[\delta_T^{\Lambda},\eth]T'_{s+1}+\eth\left(\delta^\Lambda_TT_{s+1}'\right)-\frac{s+3}{2}C(\delta_T^\Lambda T'_{s+2})-\frac{s+3}{2}(\delta_T^\Lambda C) T'_{s+2}-\Lambda\bar\eth (\delta_T^\Lambda T'_{s-1}).
    \end{split}
\end{equation}
Equivalently, the following identity holds
\begin{equation}\label{eq:almostdualeomclosure2}
    E_s[\delta^\Lambda_TT']=[\delta_T^{\Lambda},\eth]T'_{s+1}-\frac{s+3}{2}(\delta_T^\Lambda C) T'_{s+2}.
\end{equation}
Combining \eqref{eq:almostdualeomclosure} and \eqref{eq:almostdualeomclosure2} implies our thesis
\begin{equation}
    E_{s}\big[\llbracket T', T\rrbracket^{\Lambda}\big]\heq0.
\end{equation}

\section{Bulk-boundary dictionary}

The computations in this appendix support the relation between the (A)dS$_4$ bulk charges and their algebra and 2d CFT primaries and their OPE established in Section \ref{sec:TZ}.

\subsection{Conformal primary gravitons from graviton modes}
\label{sec:cpm-gm}

In this Appendix we evaluate the integral transform \eqref{eq:def-cpg}. We start by computing
\begin{equation}
\label{app:lt}
\begin{split}
    &\int_{-\infty}^{\infty} du (u+i\epsilon)^{1 - \Delta}  \left(e^{i\omega u} a_+^{\dagger}(\omega \hat{q}) + e^{-i\omega u} a_-(\omega \hat{q}) \right) \\
    &=  \frac{i^{1-\Delta}}{\Gamma(\Delta - 1)} \int_0^{\infty} d\omega_0 \omega_0^{\Delta - 2}  2\pi \delta(\omega_0 - \omega) a_-(\omega \hat{q}) = \frac{ i^{1 - \Delta}2 \pi}{\Gamma(\Delta - 1)} \omega^{\Delta - 2} a_-(\omega \hat{q}),
    \end{split}
\end{equation}
where the first term dropped out since $\omega > 0,~ \omega_0 > 0$. Substituting this result into \eqref{eq:def-cpg}, we obtain
\begin{equation}
\label{app:Gd}
    G_{\Delta}^-(z) = i^{1-\Delta}\frac{\kappa}{4\pi}\int_0^{\infty} d\omega \omega^{\Delta - 1} a_-(\omega \hat{q}).
\end{equation}
It is straightforward to see that the conjugate $i\epsilon$ prescription in \eqref{app:lt} picks out the Hermitian conjugate mode in \eqref{app:Gd}.

\subsection{$\mathfrak{sl}$$(2)$-covariant OPE blocks}
\label{app:sl-cov}

$\mathfrak{sl}$$(2)$-covariance of the OPE is equivalent to 
\begin{equation}
     \delta G_{\Delta_1}^-(z_1)G_{\Delta_2}^-(z_2) + G_{\Delta_1}^-(z_1)\delta G_{\Delta_2}^-(z_2) \sim -i \frac{\kappa^2}{8\pi } \frac{1}{\bz_{12}} \sum_{n = 0}^{\infty} B(\Delta_1 - 1 + n, \Delta_2 - 1) \frac{z_{12}^{n+1}}{n!} \p^n \delta G_{\Delta_1 + \Delta_2}^-(z_2),
\end{equation}
where $\delta G_{\Delta}^-$ are transformed conformal primary graviton under the $\mathfrak{sl}$$(2)$ subalgebra of the Lorentz algebra generated by the vector fields
\begin{equation}
    L_{-1} = \p_z, \quad L_0 = z \p_z, \quad L_1 = z^2 \p_z.
\end{equation} 
Translation and scaling symmetry are immediate, so it remains to check invariance under $L_1$ whose action on $G_\Delta^-$ is given by
\begin{equation}
    \delta G_{\Delta}^{-} = \left[(\Delta - 2) z + z^2 \p_{z} \right]G_{\Delta}^-(z).
\end{equation}
Using the identity
\begin{equation}
\begin{split}
(z_1^2 \p_{z_1} + z_2^2 \p_{z_2}) G_{\Delta}^{-}(z_2 + t z_{12}) &=  \left(t z_1^2 + (1 - t) z_2^2 \right) \p_{y} G_{\Delta}^-(y)\\
&= \left(t z_{12}(z_1 + z_2) + y^2 - 2 t z_2 z_{12} - t^2 z_{12}^2 \right) \p_{y} G_{\Delta}^-(y)\\
&= \left(y^2 + t(1 - t) z_{12}^2 \right) \p_{y} G_{\Delta}^-(y), \quad y = z_2 + t z_{12},
\end{split}
\end{equation}
we find that $\mathfrak{sl}$$(2)$ imposes the following constraint on the OPE block
\begin{equation}
\begin{split}
   &\left[ (\Delta_1 - 2 + c) z_1  + (\Delta_2 - 2 + c) z_2 \right]  \int_0^{1} dt t^{a - 1}(1 - t)^{b - 1} G_{\Delta}^-(y)\\
   &+ \int_0^{1} dt t^{a - 1}(1 - t)^{b - 1} t(1 - t) z_{12}^2  \p_{y} G_{\Delta}^-(y) = \int_0^{1} dt t^{a - 1}(1 - t)^{b - 1} (\Delta_1 + \Delta_2 - 2) y   G_{\Delta}^{-}(y),
   \end{split}
\end{equation}
where we have used the integral representation \eqref{eq:OPE-block}. \\
\\

Next, writing $\p_{y} G(y) = \frac{1}{z_{12}}\p_t G(t)$ and integrating by parts, we find
\begin{equation}
\begin{split}
    \left[ (\Delta_1 - 2 + c) z_1  + (\Delta_2 - 2 + c) z_2 \right]  &\int_0^{1} dt t^{a - 1}(1 - t)^{b - 1} G_{\Delta}^-(y)\\
   &-\int_0^{1} dt t^{a - 1}(1 - t)^{b - 1} z_{12}( a - (b + a)t)   G_{\Delta}^-(y)\\
   &= \int_0^{1} dt t^{a - 1}(1 - t)^{b - 1}(\Delta_1 + \Delta_2 - 2)(z_2 + t z_{12})  G_{\Delta}^-(y).
   \end{split}
\end{equation}
This identity can only be satisfied for all $z_1, z_2$ if the coefficients of $z_1, z_2$ and $z_{12}$ match, leading to the system of equations
\begin{equation}
\label{eq:sl2bar}
\begin{split}
    (\Delta_1 - 2 + c) - a &= 0, \\
    (\Delta_2 - 2 + c) + a &= \Delta_1 + \Delta_2 - 2, \\
    a+b &= \Delta_1 + \Delta_2 - 2,
    \end{split}
\end{equation}
whose unique solution is
\begin{equation}
    c = 1, \quad a = \Delta_1 - 1, \quad b = \Delta_2 - 1.
\end{equation}

\subsection{Transpose of the higher-spin action}
\label{app:transpose-ops}

In this section we derive the transpose of the higher-spin action \eqref{eq:higher-spin-act} with respect to the symplectic form \eqref{Omega-rest} 
\begin{equation}
    \Omega^\Lambda = -\frac{4}{\kappa^2} \int_{\mathscr{I}_{\geq0}} \delta Q_{-2} \wedge \delta \left(\p_u^{-1} C\right).
\end{equation}
Let us denote the higher-spin differential operator in \eqref{eq:higher-spin-act} by $\mathcal{D}_s$. Then 
\begin{equation}
    \int_{\mathscr{I}_{\geq0}} \delta Q_{-2} \wedge \p_u^{-1}\mathcal{D}_s  \delta C = \int_{\mathscr{I}_{\geq0}} \mathcal{D}_s^T \delta Q_{-2} \wedge  \delta \p_u^{-1}C,
\end{equation}
where $\mathcal{D}^T_s$  is obtained by integrating by parts on the sphere, as well as in $u$ using the identity 
\begin{equation}
     \int_{\mathscr{I}_{\geq0}} \delta Q_{-2} \wedge \p_u^{-1}\hat\Delta  \delta C = \int_{\mathscr{I}_{\geq0}} (-\hat\Delta) \delta Q_{-2} \wedge  \delta \p_u^{-1}C.
\end{equation}

The transpose of the flat space higher-spin differential operator \eqref{flat-hsa} can be computed using the identity 
\begin{equation}
    \sum_{n = p}^s (-1)^n (n+1)\binom{2 - \hat\Delta}{s - n} \binom{n}{p} = (-1)^s(1+p)\binom{s+\hat\Delta-1}{s-p},
\end{equation}
which yields
\begin{equation}
\begin{split}
     \int_{\mathscr{I}_{\geq0}} \delta Q_{-2} \wedge \p_u^{-1}\delta^0_s \delta C &= \int_{\mathscr{I}_{\geq0}}\sum_{p = 0}^s (-1)^s (1+p) \binom{s+\hat\Delta - 1}{s - p}  \p^{s - p}\tau_s \p^p \delta Q_{-2} \wedge \p_u^{1 - s} \delta \p_u^{-1}C\\
     &= -\int_{\mathscr{I}_{\geq0}}\sum_{p = 0}^s (1+p) \binom{\hat\Delta}{s - p}\p^{s - p}\tau_s \p^p\p_{u,\infty}^{1 - s} \delta Q_{-2} \wedge  \delta\p_u^{-1}  C
     \end{split}
\end{equation}
where in the last line we used 
\begin{equation}
    \int du \alpha(\hat\Delta) f \p_u^{-s} g = (-1)^s \int du \alpha(\hat\Delta - s) g \p_{u,\infty}^{-s}f.
\end{equation}

For the $\Lambda$ correction, the  integration by parts on the sphere is straightforwardly evaluated using the identities
\begin{equation}
\begin{split}
\sum_{p = k}^{s + 1}(-1)^p A(p) \left(\begin{matrix}p\\
k \end{matrix}\right) &= (-1)^k\left[
\left(k(\hat\Delta-2)+\hat\Delta\right)
\binom{\hat\Delta-k-1}{1-k+s}
-2\binom{\hat\Delta-k}{1-k+s}
\right]\\
&= (-1)^{1+s}
\left[
\left(k(\hat\Delta-2)+\hat\Delta\right)
\binom{1+s-\hat\Delta}{1-k+s}
-
2\binom{s-\hat\Delta}{1-k+s}
\right]
\cr
&\equiv \widetilde{A}(k;\hat\Delta)
\end{split}
\end{equation}
and
\begin{equation}
\begin{split}
\sum_{p = k}^{s + 1} (-1)^p B(p) \left(\begin{matrix}p\\
k \end{matrix}\right) &= (-1)^{k+1}
\left[
\bigl((3-k)k -2\bigr)
\binom{\hat\Delta-k-1}{1-k+s}
+
2(k-1)
\binom{\hat\Delta-k-1}{-k+s}
\right]\\
&= (-1)^{s}
\left[
\bigl((3-k)k-2\bigr)
\binom{1+s-\hat\Delta}{1-k+s}
-
2(k-1)
\binom{s-\hat\Delta}{-k+s}
\right]\\
&\equiv \widetilde{B}(k;\hat\Delta).
\end{split}
\end{equation}
Putting everything together, we obtain
\begin{equation}
\label{eq:hsqp}
\begin{split}
   \mathcal{D}^T_s Q_{-2} &= -\sum_{k = 0}^s (1+k) \binom{\hat\Delta}{s - k}\p^{s - k}\tau_s \p^k\p_{u,\infty}^{1 - s}  Q_{-2}
   \\
   &-\Lambda \sum_{k = 0}^{s + 1} (-1)^{- s - 1}\p_{u,\infty}^{-s-1} (\widetilde{A}(k;-\hat\Delta) - \widetilde{B}(k;-\hat\Delta))\bar{\p} \p^{s + 1 - k} \tau_s \p^k Q_{-2} 
   \\
    &+\Lambda \sum_{k = 0}^{s + 1}(-1)^{- s - 1}\p_{u,\infty}^{-s-1}\widetilde{B}(k;-\hat\Delta) \p^{s + 1 - k} \tau_s \bar{\p}\p^k Q_{-2},
    \end{split}
\end{equation}
where in the first equality, the pseudo-differential operator acts on everything in front. 

Equation \eqref{eq:hsqp} can be further simplified using the identity
\begin{equation}
\begin{split}
  \widetilde{A}(k;-\hat\Delta) - \widetilde{B}(k;-\hat\Delta)=  \frac{
(-1)^{s}
\left(
5+s+\hat\Delta +k(-1+s+\hat\Delta)
\right)
\Gamma(1+s+\hat\Delta)
}{
\Gamma(2-k+s)\Gamma(k+\hat\Delta)
},
\end{split}
\end{equation}
and commuting $\p_u^{-s-1}$ past the coefficients, yielding\\

\begin{equation}
\begin{split}
    \mathcal{D}^T_s Q_{-2} &= -\sum_{k = 0}^s (1+k) \binom{\hat\Delta}{s - k}\p^{s - k}\tau_s \p^k\p_{u,\infty}^{1 - s}  Q_{-2}\\
    &+\Lambda\sum_{k = 0}^{s + 1}(4 - 2k + \hat\Delta(1 + k))\left(\begin{matrix}
        \hat\Delta - 1\\
        s - k + 1
    \end{matrix} \right)\bar{\p} \p^{s  + 1 - k} \tau_s  \p_{u,\infty}^{-s-1}  \p^k Q_{-2} \\
    &-\Lambda \sum_{k = 0}^{s  + 1} (k-1)\left(2 \left(\begin{matrix}
        \hat\Delta - 1\\
        s + 1 - k
    \end{matrix} \right) - k \left(\begin{matrix}
        \hat\Delta \\
        1 + s - k
    \end{matrix} \right)\right)\p^{s + 1 - k} \tau_s \bar{\p} \p_{u,\infty}^{-s-1} \p^k Q_{-2}.
    \end{split}
\end{equation}
We finally conclude that
\begin{equation}
    \d^\Lambda_s Q_{-2}=-\mathcal{D}^T_s
Q_{-2},
\end{equation}
which follows from the identity
\bea
\d^\Lambda_s Q_{-2}&=
\{\cQ_s^\Lambda[T],Q_{-2}\}=
-\f{4}{\kappa^2} \{\int_{\scri\geq0} Q_{-2} \mathcal{D}_s (\p_u^{-1} C),Q_{-2}\}
\cr
&=
-\f{4}{\kappa^2} \{\int_{\scri\geq0}  \mathcal{D}^T_s Q_{-2} (\p_u^{-1} C),Q_{-2}\}
=-\mathcal{D}^T_s Q_{-2}.
\eea

\subsection{Higher-spin action on $C^{\Lambda}$}
\label{app:hsactc}

In this Appendix, we compute the action of the higher-spin symmetry on $C^{\Lambda}$ appearing in the definition of the $\mathfrak{sl}$$(2)$ primary defined in \eqref{eq:cc-lin}. We recall its definition
\begin{equation}
    C^{\Lambda} = \left(1 + \Lambda \p_u^{-2} \p \bar{\p} (\hat\Delta+1) \right) C,
\end{equation}
which parallels that of the charge $Q_{-2}^{\Lambda}$. 

To compute $\delta_s^{\Lambda} C^{\Lambda}$, we will need \eqref{eq:higher-spin-act} together with
\begin{equation}
\begin{split}
\delta_{s}^0 C &=  \sum_{p = 0}^s (p+1)\left(\begin{matrix}
        \hat\Delta + 2\\
        s - p
    \end{matrix} \right)\p^{s - p}\tau_s \p_u^{1 - s} \p^p C \\
    &= \sum_{p = 0}^s (p+1)\left(\begin{matrix}
        \hat\Delta + 2\\
        s - p
    \end{matrix} \right)\p^{s - p}\tau_s  \p^p (1 - \Lambda \p_u^{-2}(\hat\Delta -s +2) \p \bar{\p})\p_u^{1 - s}C^{\Lambda} + \mathcal{O}(\Lambda^2),
    \la{ds0C}
    \end{split}
\end{equation}
and
\begin{equation}
\begin{split}
  \p_u^{-2} \bar{\p} \p(\hat\Delta + 1) \delta^0_s C &=  \p_u^{-2}(\hat\Delta + 1) \sum_{p = 0}^s (p+1)\left(\begin{matrix}
        \hat\Delta + 2\\
        s - p
    \end{matrix} \right)\left( \bar{\p} \p^{s - p + 1}\tau_s \p_u^{1 - s} \p^p C + \bar{\p} \p^{s - p}\tau_s \p_u^{1-  s} \p^{p + 1}C \right)\\
    &+\p_u^{-2}(\hat\Delta + 1) \sum_{p = 0}^s (p+1)\left(\begin{matrix}
        \hat\Delta + 2\\
        s - p
    \end{matrix} \right)\left(  \p^{s - p + 1}\tau_s \p_u^{1 - s} \bar{\p}\p^p C + \p^{s - p}\tau_s \p_u^{1-  s}  \bar{\p} \p^{p + 1}C \right)\\
     &=  (\hat\Delta - 1) \sum_{p = 0}^s (p+1)\left(\begin{matrix}
        \hat\Delta \\
        s - p
    \end{matrix} \right)\left( \bar{\p} \p^{s - p + 1}\tau_s \p_u^{-1 - s} \p^p C + \bar{\p} \p^{s - p}\tau_s \p_u^{-1-  s} \p^{p + 1}C \right)\\
    &+ (\hat\Delta - 1) \sum_{p = 0}^s (p+1)\left(\begin{matrix}
        \hat\Delta \\
        s - p
    \end{matrix} \right)\left(  \p^{s - p + 1}\tau_s \p_u^{-1 - s} \bar{\p}\p^p C +  \p^{s - p}\tau_s \p_u^{-1-  s} \bar{\p} \p^{p + 1}C \right) \\
   & = (\hat\Delta - 1) \sum_{p = 0}^{s+1} \left( (p+1)\left(\begin{matrix}
        \hat\Delta \\
        s - p
    \end{matrix} \right) +p\left(\begin{matrix}
        \hat\Delta \\
        s - p +1
    \end{matrix} \right) \right) \bar{\p} \p^{s - p + 1}\tau_s \p_u^{-1 - s} \p^p C\\
    &+ (\hat\Delta - 1) \sum_{p = 0}^{s+1} \left( (p+1)\left(\begin{matrix}
        \hat\Delta \\
        s - p
    \end{matrix} \right) +p\left(\begin{matrix}
        \hat\Delta \\
        s - p +1
    \end{matrix} \right) \right)  \p^{s - p + 1}\tau_s \p_u^{-1 - s} \bar{\p}\p^p C.\\
    \end{split}
    \end{equation}
Adding up all these contributions, we obtain
\begin{equation}
\label{eq:actc}
\begin{split}
    \delta_s^{\Lambda} C^{\Lambda} &= \delta_s^0 C^{\Lambda}\\
    &- \Lambda\sum_{p = 0}^{s+1} \left[A(p) \bar{\p} \p^{s  +1-p}\tau_s (\p_u^{-1})^{s + 1} \p^{p}C^{\Lambda}  + B(p)\p^{s  +1-p}\tau_s(\p_u^{-1})^{s +1} \bar{\p} \p^p C^{\Lambda}  \right]\\
    &-\Lambda (\hat\Delta - s)\sum_{p = 0}^{s+1} p\left(\begin{matrix}
        \hat\Delta + 2\\
        s - p +1
    \end{matrix} \right)\p^{s - p + 1}\tau_s \p_u^{-1 - s}  \p^{p} \bar{\p} C^{\Lambda}\\
    &+\Lambda(\hat\Delta - 1) \sum_{p = 0}^{s+1} \left( (p+1)\left(\begin{matrix}
        \hat\Delta \\
        s - p
    \end{matrix} \right) +p\left(\begin{matrix}
        \hat\Delta \\
        s - p +1
    \end{matrix} \right) \right)  \p^{s - p + 1}\tau_s \p_u^{-1 - s} \bar{\p}\p^p C^{\Lambda}\\
    &+\Lambda(\hat\Delta - 1) \sum_{p = 0}^{s+1} \left( (p+1)\left(\begin{matrix}
        \hat\Delta \\
        s - p
    \end{matrix} \right) +p\left(\begin{matrix}
        \hat\Delta \\
        s - p +1
    \end{matrix} \right) \right) \bar{\p} \p^{s - p + 1}\tau_s \p_u^{-1 - s} \p^p C^{\Lambda} + \mathcal{O}(\Lambda^2)\\
    \end{split}
\end{equation}
 Finally, we use the identities 
    \begin{equation}
    \begin{split}
   & A(p) - (\hat\Delta - 1) \left( (p+1)\left(\begin{matrix}
        \hat\Delta \\
        s - p
    \end{matrix} \right) +p\left(\begin{matrix}
        \hat\Delta \\
        s - p +1
    \end{matrix} \right) \right) = (\hat\Delta - s - 3)\left(\begin{matrix}
        \hat\Delta + 1\\
        1 + s - p
    \end{matrix} \right),\\
   & B(p) -(\hat\Delta - 1) \left( (p+1)\left(\begin{matrix}
        \hat\Delta \\
        s - p
    \end{matrix} \right) +p\left(\begin{matrix}
        \hat\Delta \\
        s - p +1
    \end{matrix} \right) \right) + (\hat\Delta - s) p\left(\begin{matrix}
        \hat\Delta + 2\\
        s - p +1
    \end{matrix} \right) \\
    &= (1 - s)\left(\begin{matrix}
        \hat\Delta + 1\\
        1 + s - p
    \end{matrix} \right)
    \end{split}
    \end{equation}
    to simplify \eqref{eq:actc}, namely
    \begin{equation}
        \begin{split}
             \delta_s^{\Lambda} C^{\Lambda} &= \delta_s^0 C^{\Lambda}\\
    &- \Lambda\sum_{p = 0}^{s+1} \Big[(\hat\Delta - s - 3)\left(\begin{matrix}
        \hat\Delta + 1\\
        1 + s - p
    \end{matrix} \right) \bar{\p} \p^{s  +1-p}\tau_s (\p_u^{-1})^{s + 1} \p^{p}C^{\Lambda}  \\
    &+ (1 - s)\left(\begin{matrix}
        \hat\Delta + 1\\
        1 + s - p
    \end{matrix} \right)\p^{s  +1-p}\tau_s(\p_u^{-1})^{s +1} \bar{\p} \p^p C^{\Lambda} \Big] + \mathcal{O}(\Lambda^2).
        \end{split}
    \end{equation}

\section{Derivation of the $\mathcal{L}_{\Lambda}w_{1+\infty}$ charge algebra}\la{app:algebra}

We can use the transpose relations
\be
 \hat\Delta^T=1-\hat\Delta,\quad  (\p_{u,\infty}^{-1})^T =-\p_{u}^{-1},
\ee
together with 
\be
 (\p_{u}^{-1})^r u^p=\frac{p!}{(p+r)!}u^{p+r},
\ee
to prove the useful identity for a  polynomial $F$
\be
\int_0^\infty d u\,u^p F(\hat\Delta)(\p_{u,\infty}^{-1})^r X
 =(-1)^r\frac{p!}{(p+r)!}F(-p)
 \int_0^\infty d u\,u^{p+r}X.
 \la{master-u-app}
\ee
We will also use the generalized binomial, for integers $q\geq1$ and $k\geq0$,
\begin{equation}
 \binom{-q}{k}=(-1)^k\binom{q+k-1}{k},
 \la{negative-binomial-app}
\end{equation}
and  the rewriting \eqref{Qs0u} of the linear spin-$s$ charge.

\vspace{0.5cm}
\noindent
{\it The $\cO(\Lambda^0)$ contribution.}
We insert the first line of \eqref{dsQ}, with $s=s_1$, into the charge \eqref{Q0s} with spin $s_2$ and apply \eqref{master-u-app} to obtain
\begin{align}
\left.\delta^\Lambda_{\tau_{s_1}}\cQ^{\Lambda(0)}_{s_2}[\tau]\right|_{\Lambda^0}
&=- \f8{\kappa^2} \frac{1}{(s_1+s_2)!}
\sum_{n=0}^{s_1}(n+1)
\binom{s_1+s_2-n}{s_1-n}
\int d^2z\,\mathcal{T}^-_{s_1+s_2-1}
\p^n\left[(\p^{s_2+2}\tau_{s_2})(\p^{s_1-n}\tau_{s_1})\right].
\end{align}
Integrating by parts, we can then write
\be
\left.\delta^\Lambda_{\tau_{s_1}}\cQ^{\Lambda(0)}_{s_2}[\tau]\right|_{\Lambda^0}
&= \f8{\kappa^2} \frac{1}{(s_1+s_2)!}\int d^2z\,\mathcal{T}^-_{s_1+s_2-1}\,K_{s_1|s_2},
\ee
with
\be
K_{s_1|s_2}&=
-\sum_{n=0}^{s_1}(n+1)\binom{s_1+s_2-n}{s_1-n}
 \p^n\left[(\p^{s_2+2}\tau_{s_2})(\p^{s_1-n}\tau_{s_1})\right]
 \cr
 &=-\sum_{r=0}^{s_1}
 \left[\sum_{n=r}^{s_1}(n+1)\binom{s_1+s_2-n}{s_1-n}\binom{n}{r}\right]
 (\p^{s_2+2+r}\tau_{s_2})(\p^{s_1-r}\tau_{s_1})
 \cr
 &=-\sum_{r=0}^{s_1}(r+1)\binom{s_1+s_2+2}{s_1-r}
 (\p^{s_2+2+r}\tau_{s_2})(\p^{s_1-r}\tau_{s_1})
 \cr
 &=
 -\sum_{j=-1}^{s_1-1}(s_1-j)\binom{s_1+s_2+2}{j+1}X_j,
 \la{Kab-j-app}
\ee
where in the last step we have introduced
\begin{equation}
 X_j\equiv (\p^{s_1+s_2+1-j}\tau_{s_2})(\p^{j+1}\tau_{s_1}),
 \label{Xj-def-app}
\end{equation}
and performed the relabelling $r=s_1-j-1$.
Interchanging $s_1\leftrightarrow s_2$ gives
\begin{equation}
 K_{s_2|s_1}
 =-\sum_{k=-1}^{s_2-1}(s_2-k)\binom{s_1+s_2+2}{k+1}
 (\p^{s_1+s_2+1-k}\tau_{s_1})(\p^{k+1}\tau_{s_2}).
\end{equation}
To rewrite this in the same $X_j$ basis, set $j=s_1+s_2-k$.  Then
\begin{equation}\label{minusKba-j-app}
 -K_{s_2|s_1}
 =\sum_{j=s_1+1}^{s_1+s_2+1}(j-s_1)\binom{s_1+s_2+2}{j+1}X_j.
\end{equation}
Combining \eqref{Kab-j-app} and \eqref{minusKba-j-app}, and observing that the missing value $j=s_1$ has zero coefficient, gives the single full-range sum
\begin{equation}
 K_{s_1|s_2}-K_{s_2|s_1}
 =-\sum_{j=-1}^{s_1+s_2+1}(s_1-j)\binom{s_1+s_2+2}{j+1}X_j.
 \label{antisym-flat-fullrange-app}
\end{equation}

It remains to identify this coefficient with the Leibniz expansion of the expected bracket.  Expanding
\be
&\p^{s_1+s_2+1}\left[(s_2+1)\tau_{s_2}\p\tau_{s_1}-(s_1+1)\tau_{s_1}\p\tau_{s_2}\right]
\cr
&=\sum_{j=0}^{s_1+s_2+1}
\binom{s_1+s_2+1}{j}
\left[(s_2+1)
(\p^{s_1+s_2+1-j}\tau_{s_2})(\p^{j+1}\tau_{s_1})
-(s_1+1)(\p^{s_1+s_2+2-j}\tau_{s_2})(\p^j\tau_{s_1})\right]
\cr
&=\sum_{j=-1}^{s_1+s_2+1}
C_jX_j,
\label{flat-final-kernel-app}
\ee
where
\begin{equation}
 C_j=(s_2+1)\binom{s_1+s_2+1}{j}-(s_1+1)\binom{s_1+s_2+1}{j+1}.
 \label{Cj-def-app}
\end{equation}
Using
\be
\begin{split}
 \binom{s_1+s_2+1}{j}=\frac{j+1}{s_1+s_2+2}\binom{s_1+s_2+2}{j+1},
 ~~
 \binom{s_1+s_2+1}{j+1}=\frac{s_1+s_2+1-j}{s_1+s_2+2}\binom{s_1+s_2+2}{j+1},
 \end{split}
\ee
we find
\be
 C_j
 &=\frac{(s_2+1)(j+1)-(s_1+1)(s_1+s_2+1-j)}{s_1+s_2+2}
 \binom{s_1+s_2+2}{j+1}
 \cr
 &
 =-(s_1-j)\binom{s_1+s_2+2}{j+1},
 \label{Cj-result-app}
\ee
matching exactly the coefficient in
\eqref{antisym-flat-fullrange-app}. Hence,  \eqref{flat-kernel-proved} follows.

\vspace{0.5cm}
\noindent
{\it The $\cO(\Lambda)$ contribution.}  
We now evaluate the second and third structures in \eqref{dsQ}. For the curvature term of the action with spin $s_1$, inserted into the spin-$s_2$ charge, we see from  \eqref{master-u-app} 
that every curvature term is proportional to
\begin{equation}
 \mathcal{T}^-_{s_1+s_2+1}=\int_{ 0}^{+\infty} d u\,u^{s_1+s_2+2}Q^\Lambda_{-2}.
\end{equation}
After combining the  the $u$-transpose and angular integrations by parts, we can write
\begin{equation}\label{curv-oneorder-app}
 \left.\delta^\Lambda_{\tau_{s_1}}\cQ^{\Lambda(0)}_{s_2}[\tau]\right|_{\Lambda}
 = \f8{\kappa^2}\frac{\Lambda}{(s_1+s_2+2)!}
 \int d^2z\,\mathcal{T}^-_{s_1+s_2+1}
\left(K^{(1)}_{s_1|s_2}+K^{(2)}_{s_1|s_2}\right),
\end{equation}
where the first curvature structure contributes
\begin{align}
 K^{(1)}_{s_1|s_2}
 ={}&(s_1+s_2-2)
 \sum_{n=0}^{s_1+1}
 \binom{s_1+s_2+2-n}{s_1+1-n}
 \p^n\left[(\p^{s_2+2}\tau_{s_2})
 (\p^{s_1+1-n}\bar \p\tau_{s_1})\right],
 \label{K1nested-app}
\end{align}
while the second contributes
\begin{align}
 K^{(2)}_{s_1|s_2}
 ={}&-(s_1-1)
 \sum_{n=0}^{s_1+1}
 \binom{s_1+s_2+2-n}{s_1+1-n}
 \p^n\bar \p\left[(\p^{s_2+2}\tau_{s_2})
 (\p^{s_1+1-n}\tau_{s_1})\right].
 \label{K2nested-app}
\end{align}

Using Leibniz in \eqref{K1nested-app} and interchanging the order of summation gives
\begin{align}
K^{(1)}_{s_1|s_2}
&=(s_1+s_2-2)
\sum_{r=0}^{s_1+1}
\left(\sum_{n=r}^{s_1+1}
\binom{s_1+s_2+2-n}{s_1+1-n}\binom nr
\right)
(\p^{s_2+2+r}\tau_{s_2})
(\p^{s_1+1-r}\bar \p\tau_{s_1})
\cr
&=(s_1+s_2-2)
\sum_{r=0}^{s_1+1}
\binom{s_1+s_2+3}{s_1+1-r}
(\p^{s_2+2+r}\tau_{s_2})
(\p^{s_1+1-r}\bar \p\tau_{s_1})
\end{align}
where we used
\begin{equation}
 \sum_{n=r}^{s_1+1}
 \binom{s_1+s_2+2-n}{s_1+1-n}\binom nr
 =\binom{s_1+s_2+3}{s_1+1-r}.
 \label{Vandermonde-app}
\end{equation}
Now we set $j=s_1+1-r,
  L=s_1+s_2+3$ and write
\begin{equation}
 K^{(1)}_{s_1|s_2}
 =(s_1+s_2-2)\sum_{j=0}^{s_1+1}
 \binom Lj
 (\p^{L-j}\tau_{s_2})(\p^j\bar \p\tau_{s_1}).
 \label{K1reduced-app}
\end{equation}
The same convolution applies to \eqref{K2nested-app}, so we can write
\begin{equation}
 K^{(2)}_{s_1|s_2}
 =-(s_1-1)\bar\p
 \sum_{j=0}^{s_1+1}
 \binom Lj
 (\p^{L-j}\tau_{s_2})(\p^j\tau_{s_1}).
 \label{K2reduced-app}
\end{equation}
Thus the order $\Lambda$ curvature kernel is 
\bea
K^\Lambda_{s_1|s_2}
&=K^{(1)}_{s_1|s_2}+K^{(2)}_{s_1|s_2}
\cr
&=\sum_{j=0}^{s_1+1}\binom Lj
\left[(s_1+s_2-2)
(\p^{L-j}\tau_{s_2})(\p^j\bar \p\tau_{s_1})
-(s_1-1)\bar\p\left(
(\p^{L-j}\tau_{s_2})(\p^j\tau_{s_1})
\right)\right].
\label{Kabordered-app}
\eea
The full antisymmetrized kernel is therefore given by
\begin{align}
K^\Lambda_{s_1,s_2}\equiv K^\Lambda_{s_1|s_2}-K^\Lambda_{s_2|s_1}
&=(s_1+s_2-2)
\sum_{j=0}^{s_1+1}\binom Lj
(\p^{L-j}\tau_{s_2})(\p^j\bar \p\tau_{s_1})
\cr
&-(s_1+s_2-2)
\sum_{j=0}^{s_2+1}\binom Lj
(\p^{L-j}\tau_{s_1})(\p^j\bar \p\tau_{s_2})
\cr
&-(s_1-1)\bar \p
\sum_{j=0}^{s_1+1}\binom Lj
(\p^{L-j}\tau_{s_2})(\p^j\tau_{s_1})
\cr
&+(s_2-1)\bar \p
\sum_{j=0}^{s_2+1}\binom Lj
(\p^{L-j}\tau_{s_1})(\p^j\tau_{s_2}).
\label{Kantisym-app}
\end{align}
We now show explicitly that these four truncated sums combine into two complete Leibniz expansions.

Consider first monomials
\begin{equation}
 X_j=(\p^{L-j}\tau_{s_2})(\p^j\bar \p\tau_{s_1}).
\end{equation}
For $0\leq j\leq s_1+1$, the first line of \eqref{Kantisym-app} contributes
\begin{equation}
 (s_1+s_2-2)\binom Lj X_j.
\end{equation}
When $\bar \p$ in the third line acts on $\tau_{s_1}$, it contributes
\begin{equation}
 -(s_1-1)\binom Lj X_j.
\end{equation}
Their sum is
\begin{equation}\label{lowrange-app}
 \big[(s_1+s_2-2)-(s_1-1)\big]\binom LjX_j
 =(s_2-1)\binom LjX_j.
\end{equation}
This gives precisely the desired coefficient for the low range
$0\leq j\leq s_1+1$.

The missing range $s_1+2\leq j\leq L$ comes from the fourth line of \eqref{Kantisym-app}, when $\bar \p$ acts on $\tau_{s_1}$ rather than on $\tau_{s_2}$:
\begin{equation}
 (s_2-1)
 \sum_{k=0}^{s_2+1}\binom Lk
 (\p^{L-k}\bar \p\tau_{s_1})(\p^k\tau_{s_2}).
\end{equation}
If we set
$j=L-k$, recalling that  $L=s_1+s_2+3$, the sum above becomes
\be
(s_2-1)
\sum_{j=s_1+2}^{L}\binom Lj
(\p^{L-j}\tau_{s_2})(\p^j\bar \p\tau_{s_1}).
\ee
Combining this with \eqref{lowrange-app} fills the entire range $0\leq j\leq L$:
\begin{align}
 &(s_2-1)\sum_{j=0}^{L}\binom Lj
 (\p^{L-j}\tau_{s_2})(\p^j\bar \p\tau_{s_1})
=(s_2-1)\p^L(\tau_{s_2}\bar \p\tau_{s_1}).
 \label{complete-s_1-app}
\end{align}
Finally, the same argument with $s_1\leftrightarrow s_2$ gives
\begin{equation}\label{complete-s_2-app}
 -(s_1-1)\sum_{j=0}^{L}\binom Lj
 (\p^{L-j}\tau_{s_1})(\p^j\bar \p\tau_{s_2})
 =-(s_1-1)\p^L(\tau_{s_1}\bar \p\tau_{s_2}),
\end{equation}
from which \eqref{Ktotalderivative} follows.

\bibliographystyle{bib-style2.bst}
\bibliography{biblio-w}

\end{document}